\documentclass[11pt,letterpaper]{article}
\ifdefined\pdfinfoomitdate\pdfinfoomitdate=1\fi
\ifdefined\pdftrailerid\pdftrailerid{}\fi
\newcommand{\later}[2]{\ref{#1}}
\usepackage[T1]{fontenc}
\usepackage{lmodern}
\usepackage{focs-submission}
\usepackage{amsmath,amssymb,amsthm,mathtools,booktabs}
\usepackage{microtype,tikz}
\usetikzlibrary{arrows.meta,positioning,calc}

\usepackage[
  hidelinks,
  bookmarksnumbered,bookmarksdepth=3,bookmarksopen,bookmarksopenlevel=0,
  pdfauthor={Minyu Chen and Guoqiang Li}
]{hyperref}
\hypersetup{pdftitle={Finite Quasigroup Isomorphism in n\string^O((log n)\string^(1-\unichar{949})) Time}}
\usepackage[figure]{hypcap}
\usepackage[nameinlink,capitalize,noabbrev]{cleveref}

\makeatletter
\renewcommand*{\toclevel@part}{0}
\makeatother
\crefname{part}{Part}{Parts}
\Crefname{part}{Part}{Parts}

\newtheorem{theorem}{Theorem}[section]
\newtheorem{lemma}[theorem]{Lemma}
\newtheorem{proposition}[theorem]{Proposition}
\newtheorem{corollary}[theorem]{Corollary}
\theoremstyle{definition}

\numberwithin{equation}{section}

\newcommand{\F}{\mathbb F}
\DeclareMathOperator{\GL}{GL}
\DeclareMathOperator{\SL}{SL}
\DeclareMathOperator{\Aut}{Aut}
\DeclareMathOperator{\rank}{rank}
\DeclareMathOperator{\Span}{span}

\DeclareMathOperator{\Hom}{Hom}
\DeclareMathOperator{\End}{End}
\DeclareMathOperator{\im}{im}
\DeclareMathOperator{\Sym}{Sym}
\DeclareMathOperator{\Alt}{Alt}
\DeclareMathOperator{\soc}{Soc}
\DeclareMathOperator{\rad}{Rad}
\DeclareMathOperator{\poly}{poly}
\DeclareMathOperator{\cl}{cl}
\DeclareMathOperator{\Iso}{Iso}

\allowdisplaybreaks[2]
\title{\bfseries Finite Quasigroup Isomorphism in
  \(\boldsymbol{n^{O((\log n)^{1-\varepsilon})}}\) Time}
\author{%
  \begin{tabular}{@{}c@{\qquad\qquad}c@{}}
    Minyu Chen & Guoqiang Li\\
    \normalsize Shenzhen Technology University &
    \normalsize Shanghai Jiao Tong University\\
    \normalsize\texttt{chenminyu@sztu.edu.cn} &
    \normalsize\texttt{li.g@sjtu.edu.cn}
  \end{tabular}}
\date{}

\begin{document}
\pagenumbering{arabic}
\pagestyle{plain}
\pdfbookmark[0]{Title and abstract}{nav.title}
\maketitle

\begin{abstract}
Given the multiplication tables of two quasigroups of order \(n\),
we compute the full isomorphism coset in deterministic time
\(2^{O((\log n)^{2-\varepsilon})}\) for an absolute \(\varepsilon>0\).
This improves the \(n^{\log_2 n+O(1)}\) bound of Miller's generator
search. On isomorphic inputs we return one isomorphism and generators
of the source automorphism group. Otherwise the transcript of the
rejecting computation gives a certificate verifiable within the same time bound.
The result applies to groups given by Cayley tables and to isotopy
and main-class equivalence of Latin squares.

The saving comes from determining the images of many orbits at once.
For a subquasigroup \(S\), consider the orbits of the group generated
by left and right translations by \(S\). The product of two orbits
may meet several others. When adjoining any one or two orbits to
\(S\) gives little growth, we use these incidences to narrow the
search or to define addition on short words. Minimizing an entropy
functional then gives linear coordinates for a large family of orbits.
To lift coordinate maps to the table, we solve
cocycle equations on abelian sections and enforce pair consistency
on nonabelian simple factors. Each time we retain an \(r\)-dimensional
space, the known subquasigroup grows by a factor of at least
\(2^{r/2}\). The dimensions therefore sum to at most \(2\log_2 n\)
along any search path.
\end{abstract}

\section{Introduction}\label{sec:intro}

A \emph{quasigroup} is a nonempty set \(Q\) with a binary operation
\(*\) such that any two entries of \(x*y=z\) determine the third.
Its multiplication table is a Latin square. An isomorphism
\(u:Q\to Q'\) is a bijection satisfying \(u(x*y)=u(x)*'u(y)\).
We consider complete tables and take logarithms to base two.

Miller's algorithm~\cite{Miller78,Gill25} rests on a doubling
argument. If \(S\) is a proper nonempty subquasigroup and \(x\notin S\),
then \(x*S\) is disjoint from \(S\). Thus \(1+\log n\) generators
suffice. Trying all images of the generators and extending by the
multiplication table takes \(n^{\log n+O(1)}\) time.

The addition table of \(\F_2^d\) already has
\(\prod_{i=0}^{d-1}(2^d-2^i)=2^{d^2-O(1)}\) automorphisms.
A power saving in the exponent therefore requires a compact
description of the answer. We also allow explicit colors on tuples
of any fixed bounded arity, to be preserved by the isomorphism.

\begin{theorem}[Complete tables]\label{thm:main}
For some absolute \(\varepsilon>0\), a deterministic algorithm
computes the isomorphism
coset of two quasigroups of order \(n\) in time
\begin{equation}\label{eq:time}
 2^{O(d^{2-\varepsilon})}=n^{O((\log n)^{1-\varepsilon})},\qquad d=\log n ,
\end{equation}
with a further polynomial factor in the input length for extra colors.
It returns a representative \(u\) and generators of the source automorphism
group \(G\) with \(\Iso(Q,Q')=uG\), or a certificate of emptiness with
length and verification time within the same bound.
\end{theorem}

\begin{corollary}[Latin squares and groups]\label{cor:latin}
The conclusion holds for independent permutations of rows, columns
and symbols of Latin squares, also allowing permutations of the three
roles, and for finite groups given by Cayley tables.
\end{corollary}

Whether nonisomorphism admits polynomial-size certificates remains
open. The result does not cover partial tables or general graph isomorphism.

\paragraph{What replaces a quotient?}
For a subquasigroup \(S\), let the left and right translations by
\(S\) act on \(Q\). Once the map on \(S\) is fixed, a single point
image determines the map on its orbit. The orbits, however, need
not carry a quotient multiplication.

Consider \(x*y=-x-y\) on \(\F_3^r\) for \(r\ge2\), with \(S=\{0\}\).
Both translations are negation, so the outside orbits are
\([x]=\{x,-x\}\). For independent \(x,y\), their setwise product is
\[
 [x]*[y]=[x+y]\cup[x-y].
\]
The product is ambiguous, yet it recovers a line. Together with
\([x]\) and \([y]\), the two possible outputs are precisely the
four points of the projective line they span. For general tables, division
lets us reason in all three orientations of the incidence relation.
If adjoining one or two orbits gives little growth, we can bound
the number of completions of any two entries. From this bound we
either narrow the search or recover local projective geometry.

\paragraph{Symmetries of the coordinates.}\label{thm:laws}
To compare the resulting linear actions we use the classification
of finite simple groups (\S\later{fac:inputs}{8.1} and
\S\later{lin:inputs}{9.1.3}). If \(P\le\GL(W)\) is primitive
and irreducible over a prime field with \(|P|>|W|^{40}\), then
\(P\) has a normal quasisimple subgroup \(R\) of index at most
\(|W|^2\) for which \(W\) contains a classical or deleted permutation
\(R\)-module. For the large faithful irreducible classical actions
we realize prescribed isomorphisms of simple central quotients up
to duality and commuting scalars.

\subsection{Two structural results}
For a nonabelian simple group \(T\), let \(\mu(T)\) be its least
proper subgroup index. Assign weight \(l\) to \(\Alt(l)\) and
\(\log\mu(T)\) to all other \(T\). Let \(\Omega(J)\) be the sum of
these weights over the nonabelian composition factors of \(J\),
with multiplicity.
\begin{theorem}[Composition factors]\label{thm:weight}
For every finite quasigroup \(Q\) and \(J\le\Aut(Q)\),
\(\Omega(J)\le12\log |Q|\). For subgroups of the autotopism
and paratopism groups the bound is \(24\log |Q|\).
\end{theorem}
Permutations of a basis of \(\F_2^d\) show that the bound has the
correct order of magnitude.

The geometry gives addition only on short words.
Let \(X\) be a finite alphabet containing zero and closed under
\(\F_p\)-scaling. Equality through length \(s\) distinguishes singleton
letters and respects permutations, zero, scalar arithmetic, substitution
and cancellation whenever all intermediate words fit. Let \(X_j\)
denote the values of sums of at most \(j\) letters, including the
empty sum. We assume no ambient group.

\begin{theorem}[Finite-length covering]\label{thm:local}
Put \(a=1+\lceil\log(|X_2|/|X|)\rceil\) and
\(B=a(\lceil\log p\rceil+\lceil\log(2a)\rceil)\).
If \(s\ge 2^{60}B\), then \(2^{O(B)}\) translates of some space
\(H\subseteq X_{2^{34}B}\) of size at most \(|X|\) cover \(X\).
Allowing size \(|X|2^{O(B)}\), we may take the greatest minimizer
\(H^\circ\) of \(2\mathsf H(\xi\bmod H)+\log|H|\) over spaces in
\(X_{2^{34}B}\), where \(\xi\) is uniform on \(X\) and \(\mathsf H\)
denotes entropy. This choice is invariant under isomorphisms.
Computing its full table takes \(2^{O(B(\log |X|+B))}\) bit operations and equality tests.
\end{theorem}

\subsection{Related work}

Group actions underlie the graph isomorphism algorithms of
Luks~\cite{Luks82} and Babai~\cite{Babai16}. To encode a table,
give elements and cells distinct colors. Join each cell \(x*y=z\)
to \(x,y,z\) in a single copy of \(Q\) through three vertices
colored by role. Encoding colors by leaf counts gives a graph of
order \(O(n^2)\). The algorithm of Chen and Li~\cite[Theorem~1.1]{ChenLiGraph26}
thus gives a \(2^{o((\log n)^2)}\) bound. For the fixed power saving
in \eqref{eq:time} we use both divisions to control orbit products.

Gill, Mammoliti and Wanless~\cite{Gill25} canonically label Latin squares
in polynomial time on average. Johnson et al.~\cite{Johnson26} place
quasigroup isomorphism in \(\mathsf{NC}\) when one input is central.

Cohomology governs the lifting of group isomorphisms~\cite{GrochowQiao17}.
Building on Sun~\cite{Sun23}, Ivanyos et al.~\cite[Theorem I.3]{IvanyosEtAl24}
obtained \(n^{\widetilde O(\sqrt{\log n})}\) time for \(p\)-groups of
Frattini class two with \(p\) odd.
Grochow et al.~\cite[Theorem 1.1]{GrochowEtAl26} obtained
\(n^{O(\sqrt{\log n})}\) for \(p=2\).
Sun~\cite{Sun26} treats all groups of nilpotency class two.
Here we must first construct the underlying linear space.

Qiao and Zhang~\cite{QiaoZhang26} and Zhao~\cite{Zhao26} propose
polynomial-time algorithms for group and quasigroup isomorphism,
respectively. Our proof uses neither bound. \Cref{sec:linear}
relates our tensor algorithm to that of Qiao and Zhang.
\Cref{thm:local} adapts Correia's projection and masking argument~\cite{Correia26}
to words of bounded length.

\section{Outline of the proof}\label{sec:overview}
\subsection{Orbits and the cost of branching}\label{ov:one}

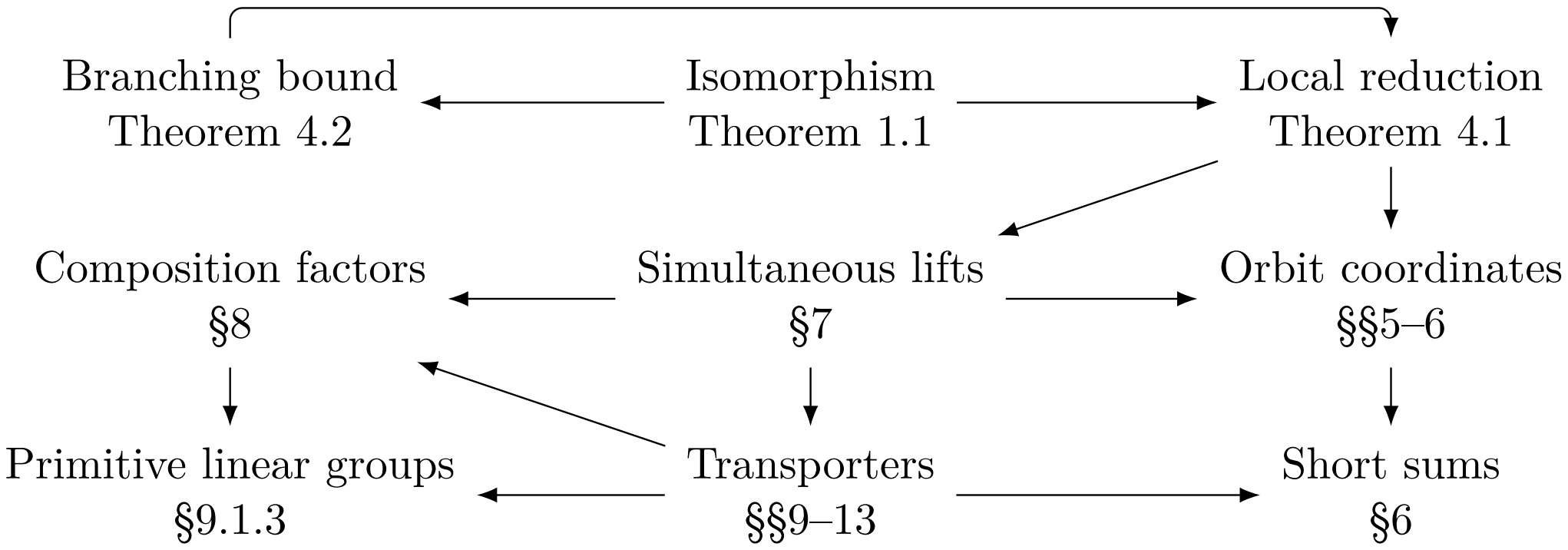
\begin{figure}[b]
\centering
\begin{tikzpicture}[
 x=1cm,y=1cm,>=Latex,
 box/.style={align=center,minimum height=.88cm,
   inner sep=3pt,font=\normalsize},
 edge/.style={->,line width=.45pt,shorten >=2pt,shorten <=2pt}
]
\node[box] (cost) at (0,0) {Branching bound\\\cref{out:price}};
\node[box] (main) at (5,0) {Isomorphism\\\cref{thm:main}};
\node[box] (step) at (10,0) {Local reduction\\\cref{out:step}};
\node[box] (weight) at (0,-1.69) {Composition factors\\\S\later{sec:factors}{8}};
\node[box] (natural) at (0,-3.38) {Primitive linear groups\\\S\later{lin:inputs}{9.1.3}};
\node[box] (glue) at (5,-1.69) {Simultaneous lifts\\\S\later{sec:glue}{7}};
\node[box] (coord) at (10,-1.69) {Orbit coordinates\\\S\S\later{sec:geometry}{5}--\later{sec:selector}{6}};
\node[box] (solver) at (5,-3.38) {Transporters\\\S\S\later{sec:linear}{9}--\later{sec:positions}{13}};
\node[box] (sums) at (10,-3.38) {Short sums\\\S\later{sec:selector}{6}};
\foreach \a/\b in {main/cost,main/step,step/coord,step/glue,
 glue/weight,glue/solver,glue/coord,coord/sums,solver/weight,solver/sums,
 weight/natural,solver/natural}
 \draw[edge] (\a)--(\b);
\draw[edge,rounded corners=3pt] (cost.north)--++(0,0.33)-|(step.north);
\end{tikzpicture}
\caption{An arrow \(A\to B\) means that \(A\) uses \(B\).
The proof of \cref{out:step} concludes in \S\ref{budget:outcomes}.
Of the results in \S\ref{sec:linear}, \S\ref{sec:factors} uses only
\cref{lin:primitive}(i), proved independently of \S\ref{sec:factors}.}\label{fig:dag}
\end{figure}

Suppose we know the coset of admissible maps on \(S\). To adjoin an
orbit \(Y\), we guess its image \emph{as a set}. For each map on \(S\),
translations and their inverses propagate one point image to all of \(Y\).
\Cref{out:step} computes the coset on \(\langle S,Y\rangle\) without
listing the maps on \(S\), in \(2^{O(d^2/z)}\) time for
\(z=\lfloor d^\varepsilon\rfloor\). Only the orbit image contributes
to branching (\cref{fig:dag}).

An enlargement of gain \(g\) multiplies \(|S|\) by \(2^g\).
Since \(\sum g\le d\), we can afford \(O(gd/z)\) bits of choices.
A \emph{mark} prescribes the image of a union of \(m\) outside orbits.
If \(0<m\le 2^{d/z}\), a single orbit image costs at most \(d/z\)
bits and gives gain at least one. An orbit of gain \(>2z\) or
a pair of gain \(>3z\) likewise justifies its cost.

\paragraph{The local alternative.}\label{ov:cost}
Suppose \(m>2^{d/z}\) and no outside orbit or pair in the subtable
generated by \(S\) and the mark gives rapid growth. \Cref{out:step}
narrows the mark, finds two small sets of joint gain \(>z^6\), or
extends the coset with gain at least \(d/(2z)\). In the first case
\(t\) orbit parameters specify a family of size strictly between
\(C^{t+1}\) and \(m/C^{t+1}\) before removing the index of \(S\),
where \(C=2^{8z}\). We either replace the mark or recurse in the
smaller table (\cref{ov:guide}).

\subsection{Orbit maps and lifts in the additive case}\label{ov:short}
Consider the addition table of \(U\oplus V\), where \(U=V=\F_2^2\).
Fix \(A\in\GL(U)\) on \(S=U\oplus0\). For a basis \(a,b\) of \(V\),
the point \((0,a)\) has twelve possible images, four in each outside
orbit. The orbits \(U\times\{x\}\) add according to their indices,
so their permutations are the six elements \(B\in\GL(V)\).
Translations by \(S\) force every lift of \(B\) to have the form
\[
 (u,x)\longmapsto(Au+t_x,Bx),\qquad t_0=0 .
\]
Of the \(4^3\) choices of shifts, precisely \(4^2\) satisfy
\[
 t_{a+b}=t_a+t_b .
\]
All other equations follow by cancellation in characteristic two.
The lifts form a coset of the shears \((u,x)\mapsto(u+Lx,x)\),
\(L\in\Hom(V,U)\). In dimensions \(r,t\), just \(rt\) elementary
shears describe \(2^{rt}\) lifts. For a general quasigroup we must
construct both the coordinates and the equations for the shifts.

\subsection{Linear structure from orbit incidence}\label{ov:geometry}
In the example over \(\F_3\) orbit products recover the lines.
In the generated subtable write \(R(i,j,k)\) if \(Y_i*Y_j\)
meets \(Y_k\), with \(Y_0=S\). Any two indices leave at most \(C\)
choices for the third. Indeed, by multiplication or division each
possible orbit lies in the subtable generated by the two and \(S\),
of size at most \(2^{3z}|S|\), and has size at least \(|S|\).

\paragraph{Exchange and contraction.}
For each short list \(B\) start with \(F(B)=B\cup\{0\}\). In parallel
apply one step of all three orientations of \(R\) and test the fibers
\(\{x\in A:y\in F(Bx)\}\) in the preceding table, with \(A\) the mark.
A large fiber puts \(y\) in \(F(B)\), a small one puts its elements in
\(F(By)\), and an intermediate one gives a smaller mark. We also test
the enlarged sets and fibers of short incidence predicates. At stability
an \(x\) essential for deriving \(y\) can be replaced by \(y\).
Truncation gives a matroid.

For a fixed bracketing, division recovers one input orbit from the
others and the output up to bounded ambiguity. If all short circuits
were parallel pairs, too few independent sequences could share an
output. Repeating the count in separated neighborhoods gives a large
component in which every pair lies in a short circuit. For an
independent pair, contracting all but the pair and a third circuit
element gives a line with an interior point.

\paragraph{Stability under contraction.}
A contraction can reveal points on an old line. Wait until the
maximum number \(\lambda\) of interior points can grow by at most
a factor \(3/2\) over the next short contractions. Long lines on
jointly independent endpoints contribute multiplicatively to the
generated subtable size, giving \(\lambda+2<C^3\), so this occurs soon.

Suppose a contraction reveals a direction on \(xy\). Before contracting,
realize at least \(\lambda\) interior points on each of \(xt,yt\)
for a fresh \(t\). Contract also the new direction. The lines
coincide, with at least \(\lambda/2\) coincident pairs of interior
points. Each pair witnesses at most one direction. This lets us
replace the original contraction by a fresh one. A third choice
independent of two competing choices reconciles their ranks.
On small supports coplanar lines now intersect, giving projective
coordinates over a field of order \(q<2C^3\). Counting points on
pairs of old directions bounds the doubling of the alphabet \(X\)
of their vectors and zero by \(2^{O(z^6)}\).

\paragraph{Sums beyond a single chart.}
Partial sums need not fit in a chart. For \(l\ge2\), to test
\(v_1+\cdots+v_l=0\) choose fresh independent directions \(t_i\) and form
\[
 u_i=t_{i+1}-t_i+v_i,\qquad t_{l+1}=t_1 .
\]
Each edge lies in a chart. We declare the sum zero if the edges
have rank less than \(l\). In a vector space the fresh directions
force equal coefficients in a dependence. Here we must prove the
sum rules from ranks alone. Peeling leaves shows every proper
edge subset is independent. Merging adjacent edges removes one
fresh direction and one unit of rank, giving invariance under
changing a direction or interchanging letters.

For cancellation, split the cycle into paths \(P,Q\) with a common
chord. If \(P\) sums to zero it spans the chord. Delete one edge
of \(P\) from a dependent cycle. The rest of \(P\) peels off
independently of \(Q\) and the chord. The rank deficit forces
\(Q\) to span the chord as well.

\paragraph{A canonical subspace.}
For \(X\) uniform on the letters, consider the minimum of
\[
 \Psi(U)=2H(X\bmod U)+\log|U|-\log|X|.
\]
This is the entropy of the coset label plus the entropy gain from
adding a uniform element of \(U\). To bound it, sample differences
in successive quotients and minimize inside their spans. The drop
in growth under addition of an independent copy pays for each
enlargement. Pairing terms of a shortest expression and counting
disjoint translates of a dense fiber shortens the representatives.

Submodularity suggests summing optimizers. The sum may exceed the
word radius, but the span of its two-letter differences preserves
all labels and can be shortened. Minimality forces equality, giving
a greatest optimizer \(H^\circ\). Starting at zero, take a best
small extension, breaking ties by dimension. An extension escaping
\(H^\circ\) would improve strictly on intersection with it, and a
sufficiently large allowed increment prevents an early stop.

We specify the images of the component, contraction, frame and an
origin in a coset meeting many directions. Unary and binary tables
mark vectors on old directions and identify vectors on the same
direction. This names \(m2^{-O(z^7)}\) orbits with \(O(dz^3)\)
bits of choices, giving potential gain \(\log m-O(z^7)\ge d/(2z)\).
Which linear maps of the names lift to the points?

\subsection{The obstruction to simultaneous extension}\label{ov:example}
Refine the partition by directions using multiplication and division,
keeping \(S\) separate. A stable class, or \emph{batch}, may cut across
an old orbit. If two small batches generate more than \(2^{z^6}|S|\)
points over \(S\), their gain pays for their images. Otherwise each
batch needs at most \(z^6\) generators over \(S\). In a product
triple two batch maps and the map on \(S\) force the third. Thus
at most \(d\) root batches suffice. We retest the projections on
each layer. A solution in the quotient may require a different
correction on every row of up to three batches. The kernel must
supply a single correction.

Even a bit of freedom per batch exhibits the obstruction. Consider
\[
 x_1+x_2=a,\qquad x_2+x_3=b,\qquad x_3+x_1=c
 \quad\text{over }\F_2 .
\]
Each equation projects onto both coordinates. A common solution
exists precisely when \(a+b+c=0\), with solution set
\((0,a,a+b)+\langle(1,1,1)\rangle\). On a longer cycle the
unique nonzero dual relation still uses every edge. An inconsistent
system can thus have every proper subsystem soluble.

In an elementary abelian layer let \(K_v\) be the free changes in
batch \(v\) and \(L_J\) the changes allowed on list \(J\). The map
generalizing the three pair sums is
\[
 \partial:\bigoplus_v K_v\longrightarrow
 \bigoplus_J\left(\bigoplus_{v\in J}K_v\right)/L_J .
\]
The row errors \(b(g)\) of a source lift satisfy
\(b(gh)=b(g)+g b(h)\). Changing the lift adds an element of
\(\im\partial\), so \(\bar b(\pi g)=[b(g)]\) depends only on the
base map \(\pi g\). A common lift exists precisely when the
prescribed error class lies in the orbit of zero under
\(y\mapsto\bar b(\pi g)+(\pi g)y\).

\paragraph{Controlling long relations.}
A dual vector \(\lambda\) combines local tests, with boundary
\(\partial^*\lambda\) giving the free-variable coefficients.
Group short vectors by small spaces containing their boundaries
and impose the entire kernel on each span. For the remaining
relations take a product \(\Delta\) of three ordered differences,
on disjoint blocks in matching characteristic and using one lift
three times otherwise. After a common conjugation the good batches
are fixed as sets, \(\Delta\) kills their coordinates and their points
form a set \(E\) of density \(\delta\ge2^{-O(z)}\).

If a fraction \(u\) is missing, \(E\cup(x*E)\) misses \(u^2\)
in expectation over \(x\), by unique division. With a best choice
at each of \(h\) steps the missing fraction is at most
\begin{equation}\label{pre:cover}
 (1-\delta)^{2^h}\le\exp(-\delta 2^h).
\end{equation}
Once coverage exceeds half, two histories and a division recover
any batch using at most \(2h+1\) ternary rows for \(h=O(z)\) extra roots.

Fix one recovery map per batch. Subtracting its dual correction
throughout a relation makes the corrections cancel. Applying
\(\Delta^\top\) in reverse order puts the remaining boundaries on at
most eight translates of the extra roots. They sum to zero, so the
transformed relation lies in a kernel already imposed. By duality
\(\Delta\) kills the residual module. We solve the affine equation
on the surviving group and lift a representative, its translates
by generators and the kernel.

On nonabelian layers the diagonal blocks prescribe bijections.
Keep a pair only if it extends through every third position with
the same base map. At stability require a surviving diagonal choice
at every position. A root choice propagates uniquely along a tree,
and the test enforces all remaining edges. We finally check all products.

\subsection{Transporters and changes of basis}\label{ov:actions}
We need affine transporters and transporters between colorings
of positions such as directions or table cells.

\paragraph{Composition factors with multiplicity.}
If \(J/R\) is a simple product with \(R\) soluble, mark a factor
at \(x\) if the last derived subgroup of its preimage moves \(x\).
Every factor marks at least half the table. Marks outside the image
of the point stabilizer charge \([J:RJ_x]\). Those inside charge
\(|Rx|\) and force the factor to mark at least three quarters of
the table. The two orbit sizes multiply to \(|Jx|\).

In the socle modulo the radical, split the letters of each alternating
factor into blocks of size five to nine. Take the alternating group
on each block and use the full preimage of the resulting product.
Weighting a simple factor \(T\) by \(\min\{\log|T|,3\log\mu(T)\}\)
pays for the original factors, their outer actions and their
permutations. For linked choices each nontrivial component touches
at least half the table, and the successive indices in each batch
telescope.

\paragraph{Abelian sections.}
On a cyclic orbit, an aperiodic coloring has a unique shift to its
least rotation. For an abelian orbit we count colors on fibers of
homomorphisms into the cyclic group of the same exponent. The rows
with a unique shift determine the coloring (\S\later{sec:translations}{11}).

For example, let \(f\) indicate one color on a binary space \(A\)
and \(N_{\lambda,i}\) count it on \(\{x:\lambda(x)=i\}\). Then
\[
 \sum_{\lambda\in A^*}(-1)^{\lambda(x)}
       (N_{\lambda,0}-N_{\lambda,1})=|A|f(x).
\]
Each \(y\ne x\) cancels since half the functionals separate it from
\(x\). Constant rows contribute zero. The other shifts must come
from a common group element. Three differences expand into eight
terms, so tests on eight rows force the residual error modulo
translations to satisfy the annihilation condition in \cref{ov:example}.
After restriction, the ordered triple differences give a filtration
whose classical factors are subquotients of tensor products of at
most two small modules, even in characteristic two
(\S\S\later{sec:linear}{9}--\later{sec:cocycle}{10}).

\paragraph{Linear equivalence of Boolean functions.}\label{ov:bit}
The need for a change-of-basis algorithm is intrinsic to quasigroup
isomorphism. Let $f,g$ be nonzero Boolean functions on $V=\F_2^m$ vanishing at zero.
Define an uncolored quasigroup on $V\oplus\F_2$ by
\[
 (x,i)*_f(y,j)=(x+y,i+j+\mathbf1_{x=y}f(x)).
\]
Division recovers the vector first, then the bit. Multiplying by
the only nonidentity square $(0,1)$ swaps the two points over each
$x$. An isomorphism induces a linear map $A$ on the addition table
of these pairs. Squares give $f=g\circ A$, and every such invertible
$A$ lifts by fixing the second coordinate. \Cref{sec:open} extends
the reduction to isotopy and main-class equivalence.
For arbitrary Boolean truth tables on \(\F_2^m\), \cref{tab:main}
computes the full coset of linear equivalences, or detects emptiness,
in deterministic time \(2^{O(m^{2-10^{-8}})}\).

\paragraph{From prediction to exact comparison.}
To match complete arrays of vectors and covectors, seek a balanced
subspace or independent vectors with few possible images. Failure
forces small definable sets to have small span. An intermediate set
would have low additive energy, since high energy supplies a subspace
by entropy minimization. Passing to smaller fibers when possible,
a return estimate bounds the number of representations of most short
words with prescribed suffix constraints. On a grid, the span bound
forces a relation among first summands. Counting parallelograms now
contradicts low energy. This excludes intermediate sets and bounds
the number of color patterns on short lists.

For each Boolean digit \(f\) of the color collect the large Fourier
frequencies of \(f(x)f(x+h)\). For almost all \(h\) each is \(Bh\)
for one of a few linear maps \(B\). Symmetric maps yield quadratic
predictors after testing the diagonal and short relations. Two
Cauchy--Schwarz estimates control the other maps. Appreciable
remaining ambiguity would realize every binary pattern on a small
three-dimensional grid by independent sampling. The error bound
transfers these patterns to the table, a contradiction.

Repeating the argument on the errors confines them to graphs
expressing one variable linearly in the others. Restrict the
\emph{original} table to each graph and induct on the number of
variables. A common matrix basis for each ordered pair of slots
suffices throughout, and the source order resolves overlaps. Exact comparison
now takes a simultaneous congruence per prime followed by scalar
phase comparisons on small orbits. Flag refinement restarts from
the original array.

\paragraph{From complete arrays to arbitrary positions.}
For the ranks and orbit sizes of our terminal natural actions,
the stabilizer of a short tuple of vectors and covectors fixes
the given position.
Pull back the coloring to the tuple orbit, give unused tuples a
separate color and intersect the answer with the prescribed subgroup.
The flag recursion of \S\later{sec:tables}{12} removes shear quotients
using \S\later{sec:translations}{11} and its affine solver alone.
Thus \S\later{sec:positions}{13} may use complete arrays after
removing abelian sections, restoring constraints in reverse order.

A joint extension of gain \(g\) retains at most \(2g\) new bits
of vector coordinates. Their total is \(O(d)\). Counting explicit
positions separately allows \(2^{O(d^2/z)}\) work per node even
for temporary groups of log order \(d^2z^{O(1)}\).

\subsection{The branching bound}\label{ov:guide}
At the start of a call let \(T\) be generated by \(S\) and the
mark. Fix \(v=\log(|T|/|S|)\) and return after gain at least
\(v/2\). A smaller mark of current radius \(v'\) replaces the
old one if \(v'\ge3v/4\) and starts a subcall otherwise. These
tests use only the source, even if the target choice fails.

A parameter image costs at most \(v\) bits. Each replacement
reduces \(\log m\le v\) by at least \(8z\) per parameter, for
a total cost at most \(v^2/(8z)\). A subcall specified by
\(t\) parameters starts with at least \(2^{8zt}\) orbits,
so its launch costs at most \(tv\le vv'/(8z)\).

At depth \(j\), a completed call of radius \(v_i\) occupies an
interval of length at least \(v_i/2\) on the \(\log |S|\) axis.
These intervals are disjoint. Including one possible unfinished
call, their radii sum to at most \(3d\). Since the largest radius
is at most \((3/4)^jd\), the contributions from replacements and
from launches \(i\to k\) together are at most
\[
 \frac{1}{8z}\left(\sum_i v_i^2+\sum_{i\to k}v_i v_k\right)
 \le \frac{6d^2}{8z}\sum_{j\ge0}(3/4)^j
 =\frac{3d^2}{z}.
\]
The mixed term uses the sum at depth \(j+1\), since depth alone
does not control the number of siblings.

Ordinary growth costs \(O(gd/z)\) for gain \(g\). The two-batch
cost \(O(dz^3+gz^6)\) satisfies the same bound because \(g>z^6\)
and \(z^7\le d\). Joint extensions cost \(O(dz^3)\) each and gain
at least \(d/(2z)\). Since \(\sum g\le d\), at most \(2z\) such
extensions occur. A path therefore costs \(O(d^2/z+dz^4)=O(d^{2-\varepsilon})\)
bits. Dividing unit mass equally at each branch gives every leaf,
including a rejection, mass at least \(2^{-O(d^{2-\varepsilon})}\).
Together with polynomial depth and \(2^{O(d^2/z)}\) work per node,
this yields \eqref{eq:time}. In \cref{sec:mainproof} we show how
to recover the full coset from the successful leaves.

\clearpage
\proofpart{search}{The reduction to one search step}
\section{Tables and transporters}\label{sec:prelim}
We write \(x\backslash z=y\) and \(z/y=x\) when \(x*y=z\).
The two division tables can be constructed in one pass through the
multiplication table. A finite set closed under multiplication is
closed under both divisions, since its translations are injective.
Let \(\langle A\rangle\) denote the subquasigroup generated by \(A\).
A marked subset is represented by a unary color common to both tables.

Maps compose from right to left. In an allowed coset \(uG\), the
transporter between two objects is the set of maps taking the first
to the second. If nonempty it is \(vJ\) for any solution \(v\) and
the source stabilizer \(J\le G\). Pulling a target back by \(v\)
reduces further restrictions to \(J\). We keep generators on all
simultaneous domains, using full preimages for quotient subgroups
and standard permutation group operations~\cite{DixonMortimer96}.
\begin{lemma}[Merging]\label{pre:merge}
If after projection the nonempty cosets \(u_iG_i\) cover a transporter
exactly, it equals \(u\langle G_i,u^{-1}u_i:\text{all }i\rangle\)
for any one representative \(u\).
\end{lemma}
\begin{proof}
Each displayed generator stabilizes the source by comparison of
solutions, and the coset contains every \(u_iG_i\).
\end{proof}

\begin{proof}[Proof of \cref{cor:latin} from \cref{thm:main}]
Fix a row \(a\) and a column \(b\), and put
\(L_a(y)=a*y,\ R_b(x)=x*b\). On symbols define
\(u\circ v=(u/b)*(a\backslash v)\), with identity \(a*b\).
For each of the \(n^2\) possible image pairs \(a',b'\), an isotopy
with those images induces an isomorphism
\(\sigma\) of the resulting operations, and conversely its row and column maps are
\begin{equation}\label{pre:origins}
 \rho(x)=\sigma(x*b)/'b',\qquad \kappa(y)=a'\backslash'\sigma(a*y).
\end{equation}
Substitution of \(u=x*b,v=a*y\) verifies the equation, and the identities
correspond. For a role permutation \(\tau\) reorder the target first.
Write \(A=(R_b,L_a,1)\) and \(B=(R'_{b'},L'_{a'},1)\)
for the two triples of coordinate maps. On the \(3n\) tagged points
the lift of a representative and the lift of a source generator \(g\)
are, respectively,
\begin{equation}\label{pre:lifts}
 (i,x)\longmapsto(\tau i,B_i^{-1}\sigma A_i x),\qquad
 (i,x)\longmapsto(i,A_i^{-1}g A_i x).
\end{equation}
Both coordinates in the second lift refer to the source, even when
\(A_i\ne B_i\).
By \cref{pre:merge} the full transporter is recovered from \(kn^2\)
queries, with \(k=1\) for isotopy and \(k=6\) for main
classes. The decision is negative exactly when all queries fail.
For extra colors, fix a role sequence \((i_j)_j\). Color \((u_j)_j\)
in a loop query by the input colors on the tagged tuples
\(((i_j,A_{i_j}^{-1}u_j))_j\) and
\(((\tau i_j,B_{i_j}^{-1}u_j))_j\), respectively. By \eqref{pre:lifts}
this preserves the test with the same arity. For groups a
multiplicative bijection suffices.
\end{proof}

\subsection{Output size and parameters}\label{pre:output}
Set \(b_n=1+\lfloor d\rfloor\). A generating tuple determines an
automorphism, so \(|\Aut(Q)|\le n^{b_n}\). For tagged points first
specify the roles and two origin images. The loop identity is then
fixed in normalized coordinates, leaving at most \(\lfloor d\rfloor\)
free generators by doubling. The order bound is \(6n^{2+\lfloor d\rfloor}\).
Every strict enlargement of a subgroup at least doubles its order.
Thus \(b_n(b_n+1)\) and \(3+b_n(b_n+2)\) entries suffice,
respectively. This also covers \(n=1\).

\begin{table}[ht]
\centering
\setlength{\belowcaptionskip}{3pt}
\caption{Parameters of the search.}\label{pre:params}
\begin{tabular}{@{}ll@{}}
\toprule
\(n,d,b_n\) & order, \(\log_2 n\), and \(1+\lfloor d\rfloor\)\\
\(z,C,\alpha\) & \(\lfloor d^\varepsilon\rfloor,\ 2^{8z},\ 1/(4z)\)\\
\(s,c,a_K\) & closure arity \(z^{12}\), growth threshold \(z^6\), support parameter \(z^2+4\)\\
\(M,m\) & current subtable size and number of marked orbits\\
\(u,v,g\) & \(\log m\), call radius, increase in \(\log M\)\\
\(A,B,L\) & local bounds for log order, log degree, matrix bits divided by \(b_n^2,b_n,b_n\)\\
\(\sigma,\tau_0\) & \(10^{-8}\) for table transport, \(10^{-10}\) for the parameter window\\
\bottomrule
\end{tabular}
\end{table}

\section{The search on marked orbits}\label{sec:outer}

A search state consists of a coset of isomorphisms between subtables
\(S,S'\) of size \(M\), together with the auxiliary linear actions
from earlier steps. The matrix kernel acts faithfully on \(S\).
All other stored actions are induced by these data. Let \(Y_0=S\)
and let \(Y_i\), \(i\ne0\), be the outside orbits of the group
generated by left and right translations by \(S\). Each contains
\(S*x\) for any member \(x\), so has size at least \(M\). A mark \(A\)
specifies the image of a union \(X_A\) of \(m\) outside orbits.
Put \(u=\log m\) for \(m>0\). An enlargement of gain \(g\) multiplies
\(M\) by \(2^g\).

Isomorphisms intertwine translations and their inverses. These preserve
\(T_A=\langle S,X_A\rangle\), whose orbits are therefore the ambient
orbits it meets. Whenever a mark is created, replaced or refreshed, we
reject unequal orbit counts or unequal sizes of the two generated
tables before branching. The ambient size parameter remains \(n\).

\paragraph{The invariant.}\label{out:record}
An isomorphism of the full tables survives precisely when it respects
every point and set mark and its restriction to \(S\) belongs to the
projected coset. A nonempty projected coset need not have a full extension.

\begin{theorem}[Local reduction]\label{out:step}
With the parameters of \cref{pre:params} and sufficiently small fixed
\(\varepsilon>0\), at every state reached by the search one can impose colors of bounded
arity or extend to the closure of \(S\) and a single orbit with
prescribed set image. In each case one obtains the full admissible
coset, possibly empty.

Suppose \(u>d/z\) and any \(t\in\{1,2\}\) distinct outside orbits in
\(T_A\) have gain at most \(z(t+1)\). Within \(T_A\) and its target,
with \(n\) unchanged, one can realize one of the following alternatives.
\begin{enumerate}
\item \emph{Smaller mark.} At most \(s\) orbit parameters, say \(t\)
of them, determine a set \(D'\) of indices with
\begin{equation}\label{out:gap}
 C^{t+1}<|D'|<m/C^{t+1}.
\end{equation}
Their images determine the target set. Index zero, if present, is then removed.
\item \emph{Two batches.} Two sets each generate at most \(2^cM\)
points over \(S\) and have joint gain \(g>c\). The orbits meeting them
generate the same subtables. Locating and adjoining these orbits costs
at most \(O(dz^3)+2d+gc\) bits of choices.
\item \emph{Joint extension.} With \(O(dz^3)\) bits of choices one
obtains a generated subtable of gain \(g\ge d/(2z)\), the full coset
for this choice and a new auxiliary space of log size at most \(2g\).
\end{enumerate}
The source determines the alternative, parameters and intended gain.
Every solution is covered, and a failed target test eliminates only its
own branch. The work per node is \(2^{O(d^2/z)}\).
\end{theorem}

\paragraph{Preservation of earlier constraints.}
A common bijection of complements extends the representatives on \(S\),
so the source generators fix the complement pointwise. Let \(E(x,y)\)
mean agreement on all pending membership bits. Then
\(E(x,w),E(t,w),E(t,y)\Rightarrow E(x,y)\), since each bit has this
property and conjunction preserves it. Disagreement on the known set,
including its own orbit mark, causes rejection. These constraints
remain in force on return.

\paragraph{Encoding.}
Matrix bits count \(\sum_p m_p\log p\) for a representation into
\(\prod_p\GL_{m_p}(p)\). We count bit operations with polynomial
dependence on input length. Take $\varepsilon=1/h$ for a fixed positive
integer $h$. Then $z$ is the largest integer $j$ with $j^h\le\lfloor d\rfloor$.
For \(n\ge2\), \(b_n\le2\log_2 n\).
Below the fixed thresholds we use direct comparison before dividing by \(z\).
For each arity we rank the ordered tuples of input colors jointly on
both sides, prefixing each entry by its length. This preserves all
comparisons in polynomial input time and leaves
at most \(2\sum_{j=0}^k n^j\) ranks for arities up to \(k\).

For the integer estimates in
\S\S\later{sec:cocycle}{10}, \later{sec:translations}{11} and
\later{sec:positions}{13} put \(d=b_n\)
locally and \(\operatorname{bits}(a)=1+\lfloor\log_2\max(1,a)\rfloor\).
Keep the original \(z\), including at powers of two.

\subsection{Recursion on marked families}\label{out:procedure}
The initial branching fixes the image of one point and takes closure.
As long as \(S\ne Q\) we start a call marking all outside orbits.
The initial sizes \(a=|S|\) and \(b=|T_A|\) remain fixed until the call
returns, even if the mark changes. Its radius is \(v=\log(b/a)\),
where \(1\le v\le d\) and \(u\le v\). The stopping condition, tested
before processing the mark, is
\begin{equation}\label{out:stop}
 \log(M/a)\ge v/2 \quad\Longleftrightarrow\quad ab\le M^2 .
\end{equation}
After any growth to \(S_1\), each active mark is replaced by the
outside \(S_1\)-orbits meeting its previous union \(X_A\). Every old orbit lies in
\(S_1\) or in one new orbit. The new translations preserve \(T_A\)
and the old generators are covered, so
\begin{equation}\label{out:refresh}
 |A_1|\le|A|,\qquad \langle S_1,X_{A_1}\rangle=T_A .
\end{equation}
All previously imposed set marks and conditions remain in force.

If \(m^z\le n\), we branch on the image of one marked orbit within
the target mark, absorb it, refresh the marks and test \eqref{out:stop}
immediately. Otherwise we examine ordered pairs of outside orbits in
\(T_A\), allowing repetitions. For a pair with \(t\) distinct entries
of joint gain \(g>z(t+1)\), we branch on their orbit images and absorb
them. If no such pair exists, including the case of equality, we apply
\cref{out:step}. The last two alternatives give immediate growth.
In the first, put \(D=D'\setminus\{0\}\).
By integrality and the orbit sizes,
\[
 (t+1)\log C\le u'=\log|D|\le v'=\log(|T_D|/|S|),\qquad
 u'<u-(t+1)\log C .
\]
Replace \(A\) by \(D\) exactly when
\begin{equation}\label{out:keep}
 v'\ge3v/4 \quad\Longleftrightarrow\quad b^3M^4\le a^3 |T_D|^4 .
\end{equation}
Otherwise launch a call on \(D\) and resume the refreshed old mark
on return.
Even for disjoint marks the subcall stays inside \(T_A\).
Replacements keep \(|T_A|\ge a2^{3v/4}\), so the mark cannot
empty before the stopping test. Every orbit parameter, even outside
\(A\), has at most \(2^v\) possible images in the located target table.

\begin{proposition}[Total cost]\label{out:price}
Given \cref{out:step}, the search takes time \eqref{eq:time}.
\end{proposition}
\begin{proof}
Consider the logarithm of the product of the branching degrees along
a path. The source operations and their order are independent of the
target, so we can compute the sequence once and include its cost even
on early rejection. After \(d\) initial bits each
small-mark absorption spends at most \(d/z\) bits for gain at least one.
Rapid growth costs \(tv\le gd/z\). Two batches cost
\(O(dz^3)+2d+gc=O(gd/z)\) since \(g>z^6\) and \(z^7\le d\).
These growth intervals are disjoint. At most \(2z\) joint extensions
spend \(O(dz^4)\) altogether. For a final failure we use the intended gain, already fixed on the source.

In a call the decreasing \(u\) pays for replacements, at most
\(v^2/\log C\) bits. A launch costs \(tv\le vv'/\log C\).
At depth \(j\), starting at zero, completed calls use disjoint
growth intervals of length at least \(v_i/2\). There is at most
one unfinished call, including a failed launch. Thus
\begin{equation}\label{out:level}
 \max_{i\text{ at }j}v_i\le(3/4)^j d,\qquad
 \sum_{i\text{ at }j}v_i\le3d .
\end{equation}
Multiplying each maximum by the sums at that level and the next gives
\[
 \sum_i v_i^2+\sum_{i\to k}v_i v_k
 \le6d^2\sum_{j\ge0}(3/4)^j=24d^2 .
\]
The second sum runs over launches. Path cost is
\(O(d^2/z+dz^4)=O(d^{2-\varepsilon})\).
There are \(O(1+\log d)\) levels, at most \(3d\) calls per level,
at most \(d\) replacements per call and at most \(d\) true enlargements.
A node with no continuations is a rejecting leaf unless it is
a completed success. Divide unit mass equally among the children
of each branching node, including failures. Each leaf receives at
least \(2^{-O(d^{2-\varepsilon})}\). Multiply the resulting leaf bound
by one plus the polynomial depth and by the per-node work.
\end{proof}

\subsection{Proof of the main theorem}\label{sec:mainproof}
\begin{proof}[Proof of \cref{thm:main} given \cref{out:step}]
Every isomorphism survives along the branch given by its parameter
images. Indeed, closure commutes with the isomorphism,
\eqref{out:refresh} preserves its restriction, and \cref{out:step}
accounts for every extension. Conversely, at \(S=Q\) the stored
record checks every product. After imposing the remaining colors
and projecting away auxiliary coordinates, the successful leaves
cover the desired transporter exactly. This union may have overlaps
and an intermediate union need not be a coset. We apply \cref{pre:merge}
at the root, where the union is known to be a transporter. If all
leaves fail, the rejecting computation certifies emptiness.
\Cref{out:price} gives the bound for large \(n\), and direct enumeration
suffices for the finitely many smaller orders.
\end{proof}

\paragraph{Negative instances.}
The verifier first checks the dimensions, ranges and both cancellation
laws, so malformed tables are distinguished from negative instances.
A certificate of nonisomorphism records the deterministic computation,
including all failed choices. The verifier checks the input, each
transition, termination and the rejecting output. Even quadratic
overhead preserves \eqref{eq:time}. Failure of a particular certificate
has no implication for the existence of an isomorphism.

It remains to prove \cref{out:step}. The essential case is that of a
large family of orbits in which every pair generates a small subtable.
The next two sections derive a linear structure on a large subfamily
from the incidence relation of the orbits.
\clearpage
\proofpart{coordinates}{Coordinates for a family of orbits}
\section{Arithmetic from orbit incidence}\label{sec:geometry}
For \(x*y=-x-y\) in \cref{sec:intro}, two independent directions
determine a projective line by a single multiplication of orbits.
We now have only a ternary relation with small fibers. Unless a
test yields a smaller mark as in \eqref{out:gap}, we derive an
exchange law for short lists and construct local projective spaces.
The difficulty is to compare sums that lie in no single chart.
The cycle criterion of \cref{geo:cycle} reduces these comparisons to
rank. The resulting alphabet is the basis of the two direction tables
in \cref{geo:coordinates}.

Work inside the current \(T_A\). Write \(\Omega_0\) for its orbit indices and
\(R(i,j,k)\) if some product from \(Y_i*Y_j\) lies in \(Y_k\).
Assume \(M\le |Y_i|\le CM\), at most \(C\) completions of any two slots of \(R\),
and \(m=|A|\ge n^\alpha\). In this section \(a\) is a support cost, unrelated to the
list length \(a_K\). Take
\begin{equation}\label{geo:sizes}
\begin{aligned}
 k&=\lceil2/\alpha\rceil+4,& h&=10k^2,& h'&=2h+2,& a&=2h'+1,\\
 r_0&=64,& K&=10^6 a r_0^2,& b&=h+(10+10\lceil\log C\rceil)K .
\end{aligned}
\end{equation}
Put \(p_0=10(b+K+r_0+10)\). The slack used below is
\begin{equation}\label{geo:slack}
 C\ge10,\qquad s\ge10^6p_0^3,\qquad m\ge(Cs)^{100s},\qquad
 s_\oplus=\left\lfloor\frac{s}{10^7p_0}\right\rfloor .
\end{equation}
A set defined by a test with \(t\) parameters is \emph{small}
if it has size at most \(C^{t+1}\) and \emph{large} if it has
size at least \(m/C^{t+1}\). The structural assertions about
the stabilized closure assume that no test has intermediate size.

\subsection{A bounded closure and its witnesses}
For \(B\subseteq\Omega_0\) with \(|B|\le s\), let \(F(B)\) initially
be \(B\cup\{0\}\). Juxtaposition denotes adjoining elements. Each
round enlarges these sets simultaneously by the following three rules,
evaluated on the previous round.
\begin{enumerate}
\item Insert any third entry of \(R\) given two in \(F(B)\).
Include \(F(B\setminus\{x\})\) for \(x\in B\) and, if \(|B|<s\), include \(F(Bx)\)
for \(x\in F(B)\).
\item For \(|B|<s\) and \(y\in\Omega_0\), test
\(T(B,y)=\{x\in A:y\in F(Bx)\}\) with \(|B|+1\) parameters.
If large, add \(y\) to \(F(B)\). If small, add the entire fiber to \(F(By)\).
\item For the predicates below on \(A^l\) with a parameter list \(P\) of length
\(u\), \(u+l\le p_0\), start with their truth set \(E_l\).
For \(j=l,\ldots,1\), test the last-coordinate fiber over each prefix of length
\(j-1\) in \(E_j\) with \(u+j-1\) parameters.
The large fibers define \(E_{j-1}\) by their prefixes.
Insert each small fiber into the closure of the parameters and prefix, ignoring
repetitions in the closure argument.
\end{enumerate}
Each updated \(F(B)\) is itself tested with \(|B|\) parameters.
On both sides, the predicates in the third rule are false in
each round unless the preceding table has the following four
properties on the indicated domains. It contains its argument,
respects deletion, satisfies \(F(Bx)\subseteq F(B)\) for \(x\in F(B)\),
and satisfies \(y\in F(B)\) or \(T(B,y)\subseteq F(By)\) for every \(y\).
These properties alone suffice for the rank argument in
\cref{geo:closure}, so the following predicates can now be evaluated
using the truncated rank. A circuit is a minimal
dependent set. After contracting \(B\) use rank differences
\(r(BX)-r(B)\). A loop has rank zero and parallel nonloops form
a pair of rank one.
\begin{itemize}
\item On the nonloops of \(A\), join two distinct points in a circuit of size at
most \(2k\), including parallel pairs. With \(x\) fixed, test adjacency and
independence of \(x,y\) jointly as a predicate on \(y\), and separately membership
of \(y\) in the component of \(x\).
\item In a component \(D\) specified by one point, require \(Bxy\) independent,
\(B,x,y\) drawn from \(D\), \(|B|\le b\), and at least \(v\) nonloop parallel
classes on the line of \(x,y\) after contracting \(B\).
Count only elements of \(D\) in the rank-two flat.
Use every integer \(1\le v\le C^{b+3}\), taking either \(x,y\) or \(B\) as
parameters and the other list as variables.
For fixed endpoints use the first endpoint to specify the component.
For fixed contraction charge one extra component parameter. Test
independence of the contraction in either case.
\end{itemize}

\begin{lemma}[Exchange and witness density]\label{geo:closure}
At stabilization the closures satisfy
\begin{equation}\label{geo:exchange}
 |F(B)|\le C^{|B|+1},\qquad
 x\in A,\ y\in F(Bx)\setminus F(B)\ \Longrightarrow\ x\in F(By)
\end{equation}
whenever the arguments fit. Independence on \(A\) truncated to \(\lfloor
s/5\rfloor\) is matroid independence. If the final predicate on \(A^l\) has a
witness increasing the rank of its parameters by \(l\), its density is at least
\begin{equation}\label{geo:witness}
 \delta_{u,l}=C^{-ul-l(l+1)/2}.
\end{equation}
The density bound for an independent extension of a fixed prefix of length \(i\) is
\(\delta_{u+i,l-i}\) on the suffixes.
\end{lemma}
\begin{proof}
We first bound the growth in one round, assuming the size
bound in the previous round. The first rule uses at most \(s+C^{s+1}\) closures and
\(3C^{2s+3}\) direct candidates per set.
The large fibers in the second rule give at most \(C^{2|B|+4}\) distinct \(y\), by
summing over \(x\). Small fibers each contribute at most \(C^{|B|+2}\), with at most
\(2(s+1)\) predecessor choices for a given destination, since a
predecessor may coincide with the destination.
In the last rule at most \((s+1)^{s+1}\) orders and repetitions realize any given
destination, and all formats and thresholds together cost at most \((Cs)^{3s}\).
Thus the union has size below \((Cs)^{10s}\), strictly below the large endpoint by
\eqref{geo:slack}. Testing the union gives the desired bound.
The formats number at most \(2+2(b+1)C^{b+3}\). Pad each
nonempty parameter set to an ordered \(s\)-tuple and allow the empty
set separately. The number of strict rounds is at most
\(|\Omega_0|^{s+2}\le n^{s+2}\) since every change adds an entry.
The predicates themselves need not be monotone.

The simultaneous definition matters when a test gives a set
of intermediate size. In forming the entire round we apply the
small-fiber update to every fiber below the large threshold and
record all intermediate sizes separately. The size induction only
concerns rounds with no intermediate size.

Suppose such a test occurs. Its ordered parameter list includes
the prefix where applicable and has length \(|B|,|B|+1,u+j-1\)
for a row, a trace and a prefix test, respectively. Replacing this
length by the number \(t\) of distinct parameters preserves both
strict inequalities of \eqref{out:gap}. For each assignment of their
images, we evaluate the \emph{same} round, predicate, threshold and
prefix length in the target, using the target root outside the
support. Equivariance of the rounds ensures that the correct
assignment reproduces the set, even if a different test fails
earlier in the target order. Deleting the root makes the lower
bound weak. The cost includes all assignments before identifications.

Now \(F\) is monotone, and \(x\in F(B)\) implies \(F(Bx)=F(B)\).
Hence \(B'\subseteq F(B)\) implies \(F(B')\subseteq F(B)\) when \(|B|+|B'|\le s\),
by adding and deleting terms. The second rule gives exchange even when \(y\notin
A\). In particular adjacent interchanges preserve independence.
If an independent list lies in the closure of a shorter list, replace entries of the
latter successively by the independent entries, keeping those already inserted
first. Exchange at the first prefix that spans the next entry preserves closure and
replaces an unused entry. This is impossible once all entries have been replaced.
Thus a larger independent set augments a smaller one, proving the assertion.
Below the truncation rank its closure is \(F\cap A\).

For an independent witness, none of the successive last-coordinate
fibers can be small. Otherwise its entry would belong to the preceding closure.
Multiplying the large thresholds down the resulting prefix tree proves
\eqref{geo:witness}. Stop the backward reading at any fixed prefix to get the last
assertion. Requiring independence also over an extra list of length \(v\) discards
at most \(l C^{u+v+l+1}/m\) of all lists, by exposing the entries in order.
For \(u+v+l<s/5\) this is less than half the asserted density by \eqref{geo:slack},
since \(u+l\le p_0\).
\end{proof}

\subsection{A connected restriction and a short contraction}\label{geo:component}
There is a circuit of size between three and \(2k\).
Otherwise take the at least \(m^k/2\) ordered independent \(k\)-tuples, using
\eqref{geo:exchange}. Start with a fixed point of \(S\), then left-associate a product
with a representative of each successive orbit. Its initial name is
in every closure. Given two tuples with the same output orbit, each entry of the first
lies in the closure of the second and the remaining entries of the first.
Follow the second product forward and use the two divisions backwards along the
first. The absence of nonparallel circuits forces the entry to be equal or parallel
to one in the second tuple. Each parallel class has size at most \(C^2\), so each
output admits at most \((kC^2)^k\) tuples, even allowing the matching
position to be chosen independently for every entry. This contradicts
\(m^k/2>n(kC^2)^k\) by \eqref{geo:slack} and \(m\ge n^\alpha\).

Take a component \(D\) containing such a circuit.
Every point in it has an independent neighbor, since along a chain of parallel edges
a point may replace the corresponding member of a nonparallel circuit.
Thus each point has at least \(m/C^2\) independent neighbors by \eqref{geo:witness}.
A shortest path of length at least \(4k\) would provide \(k\) centers at mutual
distances at least four. Choose a neighbor at each center.
No short circuit can touch two different neighborhoods, since its members would be
adjacent. Each tuple is independent and the preceding product comparison forces
equal or parallel choices at each corresponding position.
This would give \((m/C^2)^k\le nC^{2k}\), again impossible.
For any two distinct points, restrict to the union of circuits on a connecting path.
This uses at most \(8k^2\) points. Intersecting circuits can be
joined within their union \cite{Oxley11}. Indeed for exclusive
endpoints eliminate a common element retaining the first endpoint.
If the second endpoint is absent, the new circuit has a point outside
the first circuit. Eliminate that point with the second circuit,
retaining the second endpoint. The resulting circuit meets the first
or it would be properly contained in the second. Its union with the
first has shrunk, so induction applies. We obtain one circuit of
length at most \(h\) through both endpoints.

Write \(\ell_B(x,y)\) for the line size in directions after an independent
contraction \(B\), for \(Bxy\) independent in \(D\).
A further contraction independent over \(Bxy\) preserves all ranks within the flat
of \(xy\) modulo \(B\), by extending independent lists.
Given an independent pair \(x,y\), contract all but a third point of a circuit
through them, leaving \(x,y\) untouched.
Use its actual length (at most \(h\)). By the line predicate and \eqref{geo:witness} we can obtain a
third direction this way with a contraction independent over any prescribed short
data containing \(x,y\). This construction starts in the original \(D\).
If \(x,y\) were independent after a previous independent contraction, that
contraction remains independent over the pair after the fresh choice, so the third
direction persists.

\begin{lemma}[Stabilizing the line length]\label{geo:long}
There is an independent contraction \(B\) with \(|B|+K\le b\) and an attained line size
\(L_0\ge3\) after contraction such that for every further independent contraction of
length at most \(K\) the maximum line size is at most
\begin{equation}\label{geo:ratio}
 2+\tfrac32(L_0-2),\qquad L_0<C^3.
\end{equation}
Moreover, after any preceding additional independent contraction, a prescribed
independent pair can be made to have line size at least \(L_0\) by contracting
at most \(h'\) fresh points independent over the data. We may
complete each short witness to the exact required length by
independent extension.
Here and below all auxiliary lists together must fit the avoidance bound in
\cref{geo:closure}.
\end{lemma}
\begin{proof}
Let \(w(B)=M^{-1}\sum_{i\in F(B)}|Y_i|\).
The union is a subquasigroup by closure, so adjoining a point outside doubles its
size. For distinct directions \(x,y\) modulo \(B\), \(F(Bx)\cap F(By)=F(B)\).
A new point of the intersection would by exchange span both directions over \(B\),
even if it lay outside \(A\). More explicitly, exchange gives \(x,y\in F(Bz)\) for
such a point \(z\), and \(z\in F(Bx)\) then gives \(y\in F(Bx)\). Hence
\[
 (1+\ell_B(x,y))w(B)\le w(Bxy),\qquad 1\le w(B)\le C^{|B|+2}.
\]
For any attained line size \(L\) at a contraction \(B\) of length
at most \(b\), choose a component representative independent of
the witness. The line predicate is available since
\(\ell_B\le |F(Bxy)|\le C^{b+3}\).
By \eqref{geo:witness} there are at least
\(\delta_{b+1,2}m^2\) qualifying pairs. Choose \(l=b+2\) such pairs,
each independent over \(B\) and all earlier pairs, by the avoidance
bound. Contract them successively. Independence preserves the
directions on each chosen line. Thus
\((1+L)^l\le C^{b+2l+2}=C^{3l}\).
Neither maximization nor padding of \(B\) is needed.

The same argument realizes \(L\) on a pair \(x,y\) independent over
any prescribed short data, including a further contraction \(T\)
and desired endpoints \(x',y'\) independent modulo \(BT\).
Work modulo \(BT\).
On \(xx'\) obtain a third direction \(z\) using \(h\) fresh contractions.
Contract \(z\) as well. It was outside the flat of the data together with \(y\),
since \(x\) can be recovered from \(x',z\).
It was also outside the flat of \(x,y\), since \(x'\) can be recovered from \(x,z\).
Thus the long line survives, \(x,x'\) become parallel and \(y\) stays fresh.
Repeat on \(yy'\). The total extra length is \(2h+2=h'\), independent over the
prescribed data.

Contract at most \(h\) points to obtain a line of size \(L_0\ge3\).
If a further contraction of length at most \(K\), including the
empty one, has a line violating \eqref{geo:ratio}, append this
contraction and use the new attained size. Two improvements more
than double the interior count. There are fewer than
\(6\lceil\log C\rceil\) improvements, leaving room in \(b\).
\end{proof}

\subsection{Moving a direction off given data}
Fix \(B\) as in \cref{geo:long}. Closures and ranks now refer to \(D\) contracted by
\(B\), with an optional further initial independent contraction of length at most
\(K/4\). Write \(\parallel_U\) for parallel nonloops after also contracting \(U\).

\begin{lemma}[Fresh representatives]\label{geo:fresh}
Let a list \(P\) of at most \(r_0\) original points have rank \(r\ge1\).
Suppose \(U\) is independent over \(P\), \(|U|\le K/4\), and
\(z'\in\cl(P,U)\setminus\cl(U)\). Given data \(E\) of length at most \(s/10\)
including these entries, there exist \(V\) independent over \(E\), of length at most
\(a(r-1)\), and \(v\in D\) satisfying
\begin{equation}\label{geo:move}
 v\in\cl(P,V)\setminus\cl(V),\qquad z'\parallel_{UV}v .
\end{equation}
\end{lemma}
\begin{proof}
If $z'$ is parallel modulo $U$ to a basis element of $P$, use it.
This covers rank one. In rank two write the basis as $x,y$, so the
remaining case has $z'$ interior to $xy$ modulo $U$.

\smallskip\noindent\emph{Counting coincidences.}
Take $t$ independent over $E$. By \cref{geo:long}, $2h'$ fresh
contractions $T$ over $E,t$ give $\lambda=L_0-2$ interior directions
on each of $xt,yt$, even before contracting $U$. Choose representatives
$u_i,v_j$ of that many directions on the two lines. They persist
modulo $U$, which is independent over $x,y,t,T$. Contracting $z'$
now identifies $x,y$ while preserving each set of interiors since
$z'$ was on neither line. By \eqref{geo:ratio} the common line has
at most $3\lambda/2$ interiors. Hence at least $\lambda/2$ pairs
coincide. Equivalently, before contracting $z'$,
\begin{equation}\label{geo:coincide}
 \{u_i,v_j,z'\}\text{ is a circuit for at least }\lambda/2
 \text{ pairs }(i,j).
\end{equation}
Indeed distinct lines $xt,yt$ shared no interior.
For one such pair take $V=(T,u_i)$ and $v=v_j$.
The list $V$ is fresh since $x,u_i$ recover $t$ modulo $T$.
Now $y,t$ span $v_j$, and contracting $u_i$ makes $z'$ parallel
to $v_j$. This proves \eqref{geo:move} with $|V|=a$.

In higher rank let \(y\) be the last element of a basis.
Contract \(y\) temporarily and use induction on the remaining basis with the same
\(U,z'\). This gives \(V_1,v_1\). Undo the contraction of \(y\).
Modulo \(V_1\), \(v_1\) is spanned by \(P\) and is independent of \(y\).
These facts persist modulo \(U\) because \(U,V_1\) are jointly independent over
\(P\). Modulo \(V_1,U\), \(z'\) is spanned by \(v_1,y\).
Apply rank two starting modulo \(V_1\), with support \(v_1,y\), replacing \(U\)
while avoiding all the data. This gives \(V_2,v_2\), and \(V_1V_2\) has length at
most \(a(r-2)+a\). For the budgets, with \(j\) initial extra contractions, maintain
\(j+|U|+(a+2)(r+1)\le K\). The first call increases \(j\) by one and lowers rank by
one. The second increases \(j\) by at most \(a(r-2)\) and lowers rank to two.
The data to avoid increase by at most \((a+2)(r_0+1)\) over the initial bound.
Thus all line estimates and avoidance tests used in the induction fit.
\end{proof}

\subsection{Incidence on bounded supports}
Return to the contraction by \(B\) alone. Let \(D_*=D\setminus F(B)\).
A code \((P,U,z')\) has \(P\) from \(D_*\), \(1\le |P|\le r_0\), \(\rank P=r\), and
\(U,z'\) as in \cref{geo:fresh} with \(|U|\le a(r-1)\).
Put \(j_*=\lfloor s/(3000p_0)\rfloor\), \(j_0=3j_*\).
For a list of at most \(j_0\) codes choose fresh
representatives in order, avoiding all original data and all previous choices.
Contract the fresh lists jointly and read the rank of the fresh points.
Call this the joint rank. All supports, original lists and three families of
replacements together use less than \(s/10\) entries by \cref{geo:sizes,geo:slack}.
The potentially long joint contraction is used only to measure rank.
Individual replacements always start from \(B\).

\begin{lemma}[Joint ranks]\label{geo:consistent}
Joint rank is well defined and consistent on sublists.
Identifying codes of joint rank one gives points of a simple matroid \(\widehat M\)
with these ranks up to truncation at \(\lfloor j_0/3\rfloor\).
\end{lemma}
\begin{proof}
Take a third family avoiding both choices. For a code on $P$ with
old list $U$, write $V,W$ for its lists in the first and third
families. All three lists are jointly independent over $P$.
Modulo $U,V,W$ the two new points are parallel to the old one.
Drop $U$ since both new points lie in $\cl(P,V,W)$, over which $U$
is independent. Contracting the other fresh lists preserves these
parallels and the ranks within either family by joint independence
over the supports. Compare the second and third choices likewise.
In particular original representatives work whenever their lists are
jointly independent over all supports.

Restricting a choice gives consistency. Realizing three codes gives
transitivity of parallelism. Realizing two lists of at most
$j_*$ codes together permits replacement of parallel elements and
proves augmentation after truncation. A code representing a loop
by an empty auxiliary list can be retained for bookkeeping. It
contributes no projective point.
\end{proof}

In the matroid of \cref{geo:consistent} write $\pi(x)$ for the point of $(x,\varnothing,x)$ and
$\Pi(P)=\cl_{\widehat M}(\pi(P))$ for $|P|\le r_0$.
Fresh choices preserve the independence of any original element
independent over the supports. Every point of $\Pi(P)$ can be
recoded on $P$. Indeed, move its code to a list $U$ independent
over both supports. The rank test puts the representative in
$\cl(P,U)\setminus\cl(U)$. Apply \cref{geo:fresh} on $P$ and
compare in the joint contraction.

The same argument allows us to add a point to a realization.
Realize up to six points on $P$ modulo $W$. After further fresh
contractions $V$ with $|WV|\le6ar_0+2a<K/4$, any nonloop in the flat
of $P$ modulo $WV$ can be recoded on $P$, preserving all joint
ranks with every subset of these points at once. Apply \cref{geo:fresh} to $WV$ avoiding
the realization. In the common contraction the new point is parallel
to the desired one, and the new list and $W$ are jointly independent
over $P$.

\paragraph{Local projective spaces.}
Every line of $\Pi(P)$ has a third point by \cref{geo:long} and
recoding. To intersect distinct coplanar lines, realize them as
$xy,tz'$ modulo $W$ with $t$ off $xy$. Then $z'$ is spanned by
$x,y,t$ and independent of $t$. Apply \cref{geo:fresh} starting
modulo $W$ with support $x,y$ and temporary contraction $t$.
After the fresh contraction the resulting $v$ lies on $xy$,
independent of $t$, and becomes parallel to $z'$ on contracting $t$.
Thus $v$ lies on $tz'$ as well. Recode it on $P$.

For $\rank P\ge4$ we have four noncoplanar points. Intersecting
lines $AB,CD$ have joint rank at most three, so $AC,BD$ also meet
when distinct and defined. Veblen--Young coordinatization
\cite[Theorem 3.4]{Cameron00} and the finite division ring theorem
give a projective space over a finite field. To construct the
coordinates from incidence alone, we enlarge a proper nonempty
line-closed set \(H_\infty\), starting with a singleton. On seeing
\(o\) outside it take the union of the lines \(ox\) for
\(x\in H_\infty\) if this union is proper. It is line-closed by
intersecting coplanar lines. A point skipped because the union was
full stays ineligible. After one pass each line containing an
outside point meets \(H_\infty\) exactly once. This procedure uses
incidence even when the given global rank has been truncated.
In affine coordinates choose an origin and a unit on one axis.
Parallel constructions and central projections give the field
and vector operations on point labels. For a projection with
input on the base line use an auxiliary point off that line and
two projections. The construction presupposes the incidence axioms.
Below we need only the local intersections and the rank test.

To check ranks take an original basis $P'y$ of $P$. Represent any
point other than $\pi(y)$ by $z'$ modulo $U$, independent of $y$.
As above apply \cref{geo:fresh} modulo $U$, with support $P'$ and
temporary contraction $y$. It gives a point of $\Pi(P')$ collinear
with $z'$ and $y$ after recoding on $P'$ (joint list length at most
$2ar_0$). By induction the original basis generates $\Pi(P)$ by
lines. Conversely a projective basis spans in the matroid by line
closure. In detail, coordinate span is contained in matroid closure
by induction on sums, so the difference between coordinate and
matroid rank is nondecreasing on adjoining points. It vanishes
on the full flat by the two generating arguments. Thus the ranks
agree on every subset. Extend smaller original bases to rank
four to treat their flats. No common field coordinates on different
flats have been assumed.

\subsection{Counting the new directions}
Fix \(\lambda=L_0-2\). For an independent original list \(Ixy\), \(|I|\le a\), we
claim
\begin{equation}\label{geo:line}
 \#\{\text{directions on }xy\text{ in }\widehat M/I\}\le 2+2\lambda .
\end{equation}
As in \eqref{geo:coincide}, choose $t$ and $W$ of length $2h'=a-1$
jointly independent over $Ixy$ and fix $\lambda$ interior representatives
$u_i,v_j$ on $xt,yt$ modulo $I,W$. For each interior direction $Z$
on $xy$ modulo $I$, choose a fresh representative $z'$ with list $V$
avoiding its support and $I,x,y,t,W$. This one choice realizes $Z$ jointly with each pair $u_i,v_j$,
since they are spanned by the same reference data. No simultaneous
rank test on all $\lambda^2$ pairs is needed. Contracting $W$
preserves the flat of $xy$ modulo $I$.

Now \eqref{geo:coincide} applies with $V$ playing the role of $U$.
The extra length is at most $a+(a-1)+a(r_0-1)+1<K$.
Thus $Z$ lies on at least $\lambda/2$ of the lines $u_iv_j$ modulo
$I,W$, counting pairs. Each pair accounts for at most one $Z$.
Two distinct directions would still be independent modulo $I,W$,
forcing the line of the pair to equal $xy$. But $x,u_i$ recover
$t$, which is independent of $xy$ modulo $I,W$. Dividing $\lambda^2$ by $\lambda/2$ proves \eqref{geo:line}.
Include four fixed independent original points $e_1,\ldots,e_4$
in each arithmetic chart. Their first line fixes the field order
$q\le2\lambda+1=2L_0-3<2C^3$, since the $q-1$ points
$[e_1+k e_2]$, $k\ne0$, are distinct interior points. Read the
common prime characteristic as the least prime divisor of $q$.

A flat generated by \(j\le a+1\) independent original points \(w_1,\ldots,w_j\)
contains at most \(j(2\lambda+1)^{j-1}\) points for \(j>0\).
For each point \(Z\) select \(i\) for which \(Z\) can replace \(w_i\).
For each \(l\ne i\) contract all basis points but \(w_i,w_l\) and read the direction
of \(Z\). It is a nonloop distinct from the direction of \(w_l\).
In counting possible readings take just one representative
per distinct direction. These readings and \(i\) identify \(Z\).
Indeed two distinct points with the same \(i\) can be completed to a basis by
\(j-2\) of the points other than \(w_i\), since just one of them together with those
\(j-1\) points spans. The omitted \(w_l\) gives a reading that distinguishes the
pair. Rank one is immediate. This proof works for \(j>r_0\).

Let \(\mathcal P_2\) consist of the points on supports of at most two original
directions. Then
\begin{equation}\label{geo:pairs}
 |\mathcal P_2|\le m C^{3a(b+a)}.
\end{equation}
To see this, fix one support \(x,y\) for each nonoriginal \(Z\).
In the proof of \eqref{geo:line} with \(I\) empty, there are at least \(m/(2C^2)\)
choices of \(t\). For each there are at least
\(m^{a-1}/D_0^2\) choices of \(W=W_1W_2\), where
\(D_0=2C^{(b+3)h'+h'(h'+1)/2}\).
Indeed apply \eqref{geo:witness} with endpoints \(x,t\) and
prefix \(B\). The fresh suffix exists by \cref{geo:long}.
Avoid \(y\) after the prefix test. This gives at least
\(m^{h'}/D_0\) choices. For each choice repeat for \(y,t\)
with prefix \(B,W_1\), avoiding \(x\). The two prefixes with
their extensions have length at most \(b\). Both densities are
measured in \(A\), even though all successful entries lie in \(D\).

For each choice record \(W,u_i,v_j\) for one coincident pair.
With \(Z\) fixed, \(t\in F(B,W,x,u_i)\) leaves at most
\(C^{b+a+2}\) possibilities. Conversely every contributing \(Z\)
lies in the flat of the record, with at most
\((a+1)(2\lambda+1)^a\) points. Counting at most \(m^{a+1}\) records
and adding original directions bounds \(|\mathcal P_2|/m\) by
\[
  1+2C^2D_0^2 C^{b+a+2}(a+1)(2\lambda+1)^a
  \le C^{3a(b+a)} .
\]
For the last inequality use \(2\lambda+1\le C^4\),
\(a+1\le C^a\), \(a=2h'+1\), \(b\ge10\).

\subsection{Oriented vectors and the cycle test}
Choose an interior point of \(e_1e_2\), and call it \([e_1+e_2]\).
Brackets denote directions, and the same letters now also denote representatives in
a chart. Once a representative of \(e_1\) is chosen, the representative of \(e_2\)
is determined. On a direction \([x]\ne[e_1]\) encode a nonzero vector by the point
\([e_1+x]\) together with \([x]\). On \([e_1]\) use \([e_2+x]\).
There are \(q-1\) choices per direction.
The codes use just incidence and the fixed interior point.

The sum is independent of the chart. For nonparallel inputs
\(x,y\) let \(L\) be their line. If \([e_1]\in L\), take a frame
point \([t]\) outside \(\langle L,e_2\rangle\). Otherwise take one
outside \(\langle L,e_1\rangle\). The excluded rank is at most
three. Thus \(t\) is independent of any direction on \(L\) together
with its reference \(a=e_1\) or \(e_2\). Choose a common mark for
\(t\), converting \([e_1+t]\) to \([e_2+t]\) if necessary.
For independent \(a,t,x\), intersect the lines joining \([a+t]\) to
\([x]\) and \([a+x]\) to \([t]\). Project the intersection from
\([a]\) onto the line through \([t],[x]\), obtaining \([t+x]\).
This changes the reference reversibly. Intersecting the lines from
\([t+x]\) to \([y]\) and from \([t+y]\) to \([x]\) gives
\([t+x+y]\). Projection from \([t]\) onto \(L\) recovers the sum
direction. Conversion back recovers the same vector label in both
charts. For nonzero parallel inputs choose a vector \(w\) on another
frame direction. Compare \(x+(y+w)\) with \((x+y)+w\) using only
the preceding case and addition of zero. Cancel \(w\) in the second
chart. This also treats a zero sum in characteristic two.

Each local calculation on six letters needs at most ten original
points including the frame. A sum lies in the joint support flat
unless zero. Its support for rank calculations is its one direction,
or the empty set for zero. Repeated addition gives prime-field scalar
multiples. No identification of the full coordinate fields is used.
Take \(X\) to consist of zero and all oriented vectors on \(\pi(D_*)\).
With \(p\) the characteristic,
\begin{equation}\label{geo:double}
 |X|=1+(q-1)|\pi(D_*)|,\qquad |X+X|\le1+(q-1)|\mathcal P_2|.
\end{equation}

\begin{proposition}[Cycle test]\label{geo:cycle}
Incidence and joint ranks give, equivariantly, the short-sum operations over
\(\F_p\) required in \cref{sec:selector}, with word length \(s_\oplus\).
Equality on two-term sums agrees with the operation in \eqref{geo:double}.
\end{proposition}
\begin{proof}
For a word \(v_1,\ldots,v_l\) choose oriented original directions \(t_1,\ldots,t_l\)
jointly independent over the input letters. Scan the alphabet,
adding the first letter that raises the rank at each step. The
original directions have rank at least \(400s_\oplus+10\):
outside the closure of any shorter independent prefix there is
another point by \eqref{geo:exchange}, \eqref{geo:slack} and
\(|D|\ge m/C^2\), and \(j_*\ge400s_\oplus+10\).
The frame is needed for reading sums but need not be avoided here.
For \(l\ge2\) make the nonzero edge vectors
\[
 u_i=t_{i+1}-t_i+v_i,\qquad t_{l+1}=t_1 .
\]
Define \(\mathsf Z(v)\) to mean \(\rank_{\widehat M}\{[u_i]\}<l\).
The empty word passes and a singleton passes exactly for zero.
Allow temporary words of length \(100s_\oplus\).
Even three auxiliary lists, original entries, edges and replacements together fit
below \(j_0/3\) by \eqref{geo:slack}.

Count edges with their indices, even for coincident directions.
Every proper sublist of edges is independent.
In the resulting paths a leaf \(t_i\) is recoverable from its edge, the adjacent
vertex and the letter on that edge by local arithmetic.
If that edge were spanned by the remaining edges, \(t_i\) would be spanned by the
other auxiliary directions and the original data. Delete the edge and continue.
The argument still applies over any extra points spanned without using the leaf.

Replace the second of two consecutive edges through \(t_i\) by their sum
\[
 u_{i-1}+u_i=t_{i+1}-t_{i-1}+v_{i-1}+v_i ,
\]
dropping it if zero. The span is unchanged by local recovery in both directions.
Now the first edge contributes exactly one to the rank since no other support needs
\(t_i\). This also works for \(l=2\), when the sum is simply the sum of the two
letters. Hence changing \(t_i\), or interchanging the two letters, leaves the test
unchanged. Two auxiliary lists can be changed one entry at a time to a third list
independent over both, proving choice independence.
Likewise we can avoid both supports for different representatives of the same
letter.

When the letter sum is a letter, merge the pair into it.
The length and rank each drop by one, with the singleton case given by the two-edge
calculation. We can insert or remove zero and opposite pairs.
For a comparison of two pairs place the four letters, four
auxiliaries and frame in one chart. Three successive differences
of the four auxiliary vertices are independent modulo the letters.
The sum of the four edges is the letter sum in this chart. The
rank of the edges is therefore three plus the rank of that sum.
Thus the test reads exactly the equality used in \eqref{geo:double}.
Multiplying all letters and auxiliaries simultaneously by a nonzero prime-field
scalar preserves every edge direction.

For a zero word $v$ and $|v|+|w|\le100s_\oplus$ we claim
\begin{equation}\label{geo:cancel}
 \mathsf Z(vw)\ \Longleftrightarrow\ \mathsf Z(w).
\end{equation}
Assume both words nonempty. Their paths $P,Q$ share endpoints
$t,t'$. The chord $b'=[t-t']$ closes either path with a zero letter.
By the merge rule $P$ with this chord is dependent, hence a circuit
by leaf removal. Replace the first edge of $P$ by the chord without
changing the span. Reverse the chord for the second path, which
preserves its direction. Peel from the break, with $Q$ and the
chord held fixed. Each
interior leaf is absent from $Q$ and the chord, so
\[
 \rank(P\cup Q)=|P|-1+\rank(Q\cup\{b'\}).
\]
The threshold on the right is $|Q|+1$, even if $Q$ is a single
edge with the same direction as the chord. Dependence is precisely
the zero test on $w$ with a zero appended.
Empty words are immediate.

Declare \(v=w\) when \(\mathsf Z(v,-w)\) holds.
Each input has length at most \(s_\oplus\). Opposite pairs give
reflexivity, using \(2|v|\le100s_\oplus\), and negation gives
symmetry.
Concatenate two zero words by \eqref{geo:cancel} and remove the opposite middle
words to get transitivity. The same operations permit substitution in a larger sum
and cancellation of equal terms. Simultaneous scaling, the zero case and the merging
of multiples of one letter give the scalar laws and distributivity.
Each check involves just a bounded number of words of length at most \(s_\oplus\),
regardless of how their equalities were obtained.
\end{proof}

\section{A canonical subspace from short sums}\label{sec:selector}

A covering by translates of a small subspace does not by itself
give coordinates suitable for isomorphism. Two presentations of the
same orbit relation might lead to different covering spaces. We
resolve this ambiguity by minimizing an entropy functional and
proving that its minimizers have a greatest element \(H^\circ\).
For two candidate spaces the sum has representatives in \(X_{2r}\),
where equality is still defined. It need not a priori have representatives
in \(X_r\), the domain of the minimization.

Let $X$ be a finite alphabet containing zero and closed under
scalars in $\F_p$. Write $X_j$ for the values of sums of at most
$j$ letters, including the empty sum. Equality through length $s$
distinguishes singleton letters. It respects permutations, zero,
scalar arithmetic, substitution and cancellation whenever all
words in the step fit.
An \emph{actual space} in $X_j$ is a vector space of values represented
there whose addition and scalar multiplication tables follow from
these rules. We assume no ambient group.
Let $\mu$ be uniform on $X$. Write $\mathsf H$ for entropy in bits and
$\pi_A$ for the label identifying values whose difference belongs to $A$.
Put
\begin{equation}\label{ent:constants}
\begin{aligned}
 M&=\log|X|,&\kappa&=\log(|X_2|/|X|),& L&=\lceil\log p\rceil,\\
 a&=1+\lceil\kappa\rceil,& G&=L+\lceil\log(2a)\rceil,& B&=aG,\quad r=2^{34}B .
\end{aligned}
\end{equation}

\begin{theorem}[Canonical selection and covering]\label{ent:canonical}
If $s\ge2^{60}B$, the minimum over actual spaces in $X_r$ of
\begin{equation}\label{ent:psi}
 \Psi(A)=2\mathsf H(\pi_A\mu)+\log|A|-M
\end{equation}
has a greatest minimizer $H^\circ$, carried linearly to its counterpart by
every isomorphism of the short sums. Writing $\psi=\Psi(H^\circ)$, we have
\begin{equation}\label{ent:canbounds}
 \psi\le5r/32,\qquad
 |\log|H^\circ|-M|\le\psi,\qquad \log|\pi_{H^\circ}X|\le\psi+\kappa .
\end{equation}
We can find it, including short representatives, in $2^{O(B(M+B))}$ bit
operations and equality tests. In this time we can also find $H\subseteq X_r$
with
\begin{equation}\label{ent:cover}
 M-r\le\log|H|\le M,\qquad |\pi_H X|\le 2^r,\qquad H=\langle H\cap(X-X)\rangle .
\end{equation}
\end{theorem}

\begin{proposition}[Full groups]\label{ent:complete}
Let $X$ be any nonempty explicit subset of a finite abelian group of
exponent dividing a positive integer $P$, with $D$ the logarithm
of the group order.
Use $L=\max(1,\lceil\log P\rceil)$ and $\kappa=\log(|X-X|/|X|)$.
Over all subgroups the greatest minimizer exists, satisfies the two
order and covering bounds in \eqref{ent:canbounds}, and can be found in
\[
 2^{O((D+1)(\psi+L))}\poly(\text{input length}),\qquad
 \psi\le512(L+\log(\max(1,D)+2))\kappa.
\]
\end{proposition}

\paragraph{Linear relations of bounded length.}
Consider the free coefficient space \(\F_p^X\).
A vector of weight \(j\) spells a word of length at most \(j\),
one scaled letter per nonzero coordinate. When adding two words,
combine coefficients on each common axis and remove zero terms.
No longer word is used, also in characteristic two. Hence on operands
of weight at most \(R=\lfloor s/2\rfloor\) the observation of a sum
respects translation and cancellation. The observation need have no
algebraic meaning outside the length bound. A completely readable
formal subspace \(D\) gives a group of values \(D/N\), where \(N\)
is the kernel of observation on \(D\). A linear section exists over
the prime field. A table of this kind can equivalently specify the
values, one short spelling per value and the operation tables. Distinct
spellings can denote the same element. Inclusion and uniqueness
throughout are statements about values.

\subsection{A common sampling estimate}
Convolution always uses independent copies. In particular \(2Y\)
doubles one sample, whereas \(Y+Y'\) adds independent samples.
All entropies use the distribution of the value after identifying
equal words. Write $U_J$ for the uniform law on $J$
and set
\[
\begin{aligned}
 d_R(Y,Z)&=\mathsf H(Y-Z)-(\mathsf H(Y)+\mathsf H(Z))/2,&
 d_+(Y,Z)&=d_R(Y,-Z),\\
 h_J(Y)&=\mathsf H(Y+U_J)-\mathsf H(Y),&
 k(Y)&=d_+(Y,Y).
\end{aligned}
\]
For $C$ independent of the pair $A,B$,
\begin{equation}\label{ent:triangle}
 \mathsf H(A-B)+\mathsf H(C)\le\mathsf H(A-C)+\mathsf H(B-C).
\end{equation}
The two differences determine $A-B$ and retain $\mathsf H(C)$ bits even
given $A,B$. Thus $d_R$ obeys the triangle inequality. Also
$2d_R(A,B)\ge|\mathsf H(A)-\mathsf H(B)|$ by conditioning. Adding independent
noise decreases the entropy gain from another independent summand, by data
processing for mutual information.

The following projection and masking argument builds on
Correia~\cite{Correia26}. Restricting the optimizing laws to the given
supports lets us use the actual, possibly nonuniform law in each quotient.
\begin{lemma}[Masking]\label{ent:mask}
Fix a law $\nu$ on the letters or in an abelian group of exponent dividing
$P\ge1$. In the former case put $P=p$. Take $L=\max(1,\lceil\log P\rceil)$,
$t\ge1$, $b=20\lceil\log(4t+4)\rceil$. In the local case assume
$s\ge10^5(t+1)(L+1)$. There is a law $Y$ on $\operatorname{supp}\nu$ and
a number $k\ge0$ such that for the span $J$ of $t$ independent differences
$Y_j-Y'_j$ of copies of $Y$,
\begin{equation}\label{ent:penalty}
 k+d_R(Y,\nu)/b\le(1+2/b)d_R(\nu,\nu),\qquad
 \mathbb E h_J(Y)\le(b+1+14L)k .
\end{equation}
\end{lemma}
\begin{proof}
On the two supports $\operatorname{supp}\nu,-\operatorname{supp}\nu$ minimize
$d_+(Y,Z)+(d_R(Y,\nu)+d_R(-Z,\nu))/b$. The two closed
probability simplexes include laws with zero weights. Entropy
is continuous there. Take a minimum before dropping zero atoms.
Put $k=d_+(Y,Z)$ and $h=(\mathsf H(Y)+\mathsf H(Z))/2$.
Comparison with $(\nu,-\nu)$ proves the first inequality.

\paragraph{Projection.}
Form $l$ independent columns of independent $Y,Z$, permitting fixed
exchanges. Write $R,S$ for row sums, $A_j,B_j$ for the entries,
$Q_j=A_j+B_j$, and $e=(\mathsf H(R)+\mathsf H(S))/2-h$.
Given $C_j=(R,S,(A_i,B_i)_{i<j})$ the rows stay independent. The last
column is determined, so by the chain rule
\[
 \tfrac12\sum_{j<l}(\mathsf H(A_j\mid C_j)+\mathsf H(B_j\mid C_j))=(l-1)h-e .
\]
Compare each conditional pair with the minimum, undoing its exchange.
For a fresh $\nu$ the expected increase of $d_R(A,\nu)$ upon conditioning
on $C$ is $\frac12 I(A:C)-I(A-\nu:C)$, also with $A$ negated.
The total penalty increase is thus at most $e/b$. Consequently
\[
 (l-1)(h+k)-e-e/b
 \le\sum_{j<l}\mathsf H(Q_j\mid C_j)
 \le l(h+k)-\mathsf H(R+S).
\]
For the last bound condition only on the total and earlier column sums.
In particular $\mathsf H(R+S)\le h+e+k+e/b$.
Alternate the entries along each row. Doubling gives
$e_{2l}\le(1+1/b)e_l+k$ from $e_1=0$.
For $m$ the least power of two at least $t+1$, let $N$ sum $m$ copies
each of $Y,Z$. At most $b/20$ doublings to $2m$, then one more application
of the projection bound, give
\begin{equation}\label{ent:masknoise}
 \mathsf H(N)\le h+bk,\qquad d_0=\mathsf H(N+N')-\mathsf H(N)\le2k .
\end{equation}

\paragraph{Masking.}
Take independent uniform $c_j\in\{0,\ldots,P-1\}$ with bits $c_{ij}$,
a fresh copy $Y_0$, and independent masks $N_i$ of law $N$. For $0\le i<L$ set
\[
 A_i=\mathbf 1_{i=0}Y_0+\sum_j(c_{ij}Y_j+(1-c_{ij})Y'_j),\quad
 B_0=\sum_jY'_j,\quad V_i=A_i-B_0,\quad T_i=V_i+N_i .
\]
Each $A_i$ sums at most $m$ independent copies of $Y$. Using $-N'$
as intermediate variable in \eqref{ent:triangle}, completing to three
and two copies of $N$ respectively and using data processing gives
\[
 \mathsf H(T_i)+\mathsf H(N)\le
 \mathsf H(A_i+N_i+N')+\mathsf H(B_0+N')\le2\mathsf H(N)+3d_0 .
\]
Bits of a coefficient may be dependent. The full coefficient and
sample array is independent of the masks. For $V=\sum_i2^iV_i$,
conditional independence of the masked observations given all $V_i$ gives
$I(V:(T_i)_i)\le\sum_i(\mathsf H(T_i)-\mathsf H(N))$. The remaining
entropy is at most $\mathsf H(\sum_i2^iN_i)$ by subtraction.
For independent copies $R,S,F$ of $N$, \eqref{ent:triangle} through
$-R$ and then $-F$ gives
\[
 \mathsf H(F-S)\le\mathsf H(N)+2d_0,\qquad
 \mathsf H(R+2S)\le\mathsf H(R+S+F)+\mathsf H(F-S)-\mathsf H(N)
 \le\mathsf H(N)+4d_0 .
\]
Thus each further noise term costs at most
$I(N_i:N_{i-1}+2N_i)\le4d_0$, by dropping earlier summands and
applying data processing before scaling. This works even for $p=2$.
Using \eqref{ent:masknoise} and $h-\mathsf H(Y)\le k$,
\[
 \mathsf H(V)\le\mathsf H(N)+(3L+4(L-1))d_0
 \le\mathsf H(Y)+(b+1+14L)k .
\]
Given the differences, $V$ has law $Y+U_J$. Indeed uniform coefficients
map onto $J$ with equal fibers. Locally one first uses the formal
span and then divides by its observed zero kernel. Each observed
value has the same number of formal preimages, and only the quotient
order counts. Representatives have length at most $2t$.
Each digit and mask uses fewer than $20(t+1)$ letters, scaling acts
letterwise and the stated budget covers all substitutions and cancellations.
\end{proof}

\begin{lemma}[Sampling in a group]\label{ent:sample}
In a finite abelian group as in \cref{ent:mask}, with log order
bounded by a local parameter $n\ge1$, some subgroup $A$ satisfies
\begin{equation}\label{ent:samplebound}
 d_R(\nu,U_A)\le256(L+\log(n+2))d_R(\nu,\nu).
\end{equation}
\end{lemma}
\begin{proof}
We first note that differencing increases the entropy of a law
concentrated at one point. Suppose $Z$ is zero with probability
$1-u$, where $0<u\le1/64$. Put $l=\log(1/u)$ and let $H_+$ be
the conditional entropy off zero. Exactly one of two independent
copies is nonzero with probability $r=2u(1-u)$. Given this event
their difference has entropy at least $H_+$, by conditioning on
which copy is nonzero. The probability of a nonzero difference
lies in $[r,2u]$. With $h_2$ denoting binary entropy,
\[
 \mathsf H(Z-Z')\ge h_2(r)+rH_+\ge\tfrac54\mathsf H(Z).
\]
Indeed $h_2(r)\ge(15/8)u(l-1)\ge(5/4)u(l+3/2)\ge(5/4)h_2(u)$
since $l\ge6$. The claim includes $u=0$.

Take $t=\lceil256n\rceil$ in \cref{ent:mask}. Given the sampled
span $A=J$, let $w$ be the probability that a fresh difference
falls outside it. Among $t+1$ differences at most $n$ lie outside
the span of the others, since adding them first doubles the order
at each step. Hence $\mathbb Ew\le n/(t+1)$. By Markov's inequality
we may fix a sample with $w\le1/64$ and
$h_A(Y)\le2(b+1+14L)k$. If $k=0$ the latter holds almost surely.

The largest atom of $Z=\pi_A Y$ has mass at least its collision
probability $1-w$. Translate it to zero. Conditioning on both
input labels gives
$\mathsf H(Y-Y'\mid Z-Z')\ge\mathsf H(Y\mid Z)$, whence
\[
 \mathsf H(Y)-\log|A|\le\mathsf H(Z)
 \le4d_R(Z,Z)\le4d_R(Y,Y)\le8k .
\]
Thus $d_R(\nu,U_A)\le d_R(\nu,Y)+h_A(Y)+4k$ by the triangle
inequality. Keep the penalty and \(k\) in the same inequality.
With \(D_0=\log(n+2)\ge3/2\) and \(C_0=2(b+1+14L)+4\),
we have \(20\le b\le20(11+D_0)\), \(b\le C_0\) and
\[
 d_R(\nu,Y)+C_0 k\le C_0(1+2/b)d_R(\nu,\nu)
 \le256(L+D_0)d_R(\nu,\nu)
\]
by \eqref{ent:penalty}.
\end{proof}

Since $\Psi(A)=2d_R(\mu,U_A)$ and $d_R(\mu,\mu)\le\kappa$ by the
size of the difference set, this proves the bound on $\psi$ in
\cref{ent:complete}. The trivial group is immediate.

\subsection{A subspace with small entropy cost}

Write $\delta_J(\nu)=k(\nu)-k(\pi_J\nu)$.
Translate each conditional law on a $J$-coset into $J$ and denote it by
$\nu_i$, where $i$ has law $\pi_J\nu$. For independent labels $i,j$,
\begin{equation}\label{ent:drop}
 h_J(\nu)=\log|J|-\mathbb E_i\mathsf H(\nu_i),\qquad
 \delta_J(\nu)\ge\mathbb E_{i,j}d_+(\nu_i,\nu_j)\ge0 .
\end{equation}
Indeed conditioning on both input labels gives at least as much information
as conditioning on the sum label. Also $h_A(\nu)=\mathbb E_i h_A(\nu_i)$
for $A\le J$, and $h_A\le h_J$ since $U_A+U_J$ is uniform on $J$.

These identities apply with arbitrary weights, including in a
quotient of the short words. One needs only a label and a group
coordinate in each fiber. For fixed input labels the output label
is fixed, and the difference of two output coordinates is the
difference of the two sums of input coordinates. A change of chosen
origin adds a constant that cancels. On passing to \(A\le J\) refine
each label by its \(A\)-coset and choose representatives once per
coset. No addition on the label set is required.

\begin{lemma}[One objective for growth and selection]\label{ent:contract}
Let $n\ge\max(1,\log|J|)$ and $C_n=1026(L+\log(n+2))$.
Over $D\le J$ minimize $2h_D(\nu)-\log|D|$, the objective
\eqref{ent:psi} for $\nu$ up to an additive constant.
Any minimizer $A$ is generated by differences of support points and satisfies
\[
 \log[J:A]\le2h_J(\nu),\qquad h_A(\nu)\le C_n\delta_A(\nu).
\]
\end{lemma}
\begin{proof}
Comparison with $J$ gives the index bound. Regenerating $A$ by
the indicated differences preserves the labels, so any proper
decrease in size would improve the objective.

Now use the conditional laws in \eqref{ent:drop} for $A$. For $D\le A$,
\[
 2\mathbb E_j d_R(\nu_j,U_D)
 =2h_D(\nu)-\log|D|+\mathbb E_j\mathsf H(\nu_j).
\]
Its minimum at $D=A$ is $h_A(\nu)$. Choose $i$ with
$\mathbb E_j d_R(\nu_i,-\nu_j)\le\delta_A(\nu)$ by \eqref{ent:drop}.
Thus $d_R(\nu_i,\nu_i)\le2\delta_A(\nu)$. Take $D$ given by
\cref{ent:sample} for $\nu_i$ inside $A$. The triangle inequality
through $\nu_i$ and $-U_D=U_D$ bound the displayed average, including
the factor two, by $2(512(L+\log(n+2))+1)\delta_A(\nu)$.
\end{proof}

\begin{lemma}[Paired sums]\label{ent:short}
If $W$ is generated by $T=W\cap(X-X)$, every element has length
at most $4h_W(\mu)+2$ whenever the final substitutions fit.
\end{lemma}
\begin{proof}
Translate a largest fiber into $W$ to obtain $Y$ of size at least
$|W|2^{-h_W(\mu)}$ by \eqref{ent:drop}. Pair consecutive terms of a shortest
expression with $l$ terms from $T$, ignoring the last if necessary.
Translate $Y$ by all sums of subsets of the pairs. A collision makes the
difference of two such sums an element of $Y-Y\subseteq T$. Subtract that
difference with the sign cancelling a whole pair. All other terms merely
change scalar, and restoring the difference costs one term, a contradiction.
Thus $2^{\lfloor l/2\rfloor}|Y|\le |W|$ and $2l\le4h_W(\mu)+2$.
This argument takes place inside
the table of $W$, where partial sums can always be replaced by their
stored representatives.
\end{proof}

\paragraph{Growth in quotients.}
Start at $H=0$, keeping generators in $X-X$, representatives of length
at most $r$ and
\begin{equation}\label{ent:invariant}
 h_H(\mu)\le2^{28}G\big(k(\mu)-k(\pi_H\mu)\big)\le2^{28}B.
\end{equation}
While $M-\log|H|>2^{31}B$, put $\nu=\pi_H\mu$ and
$t=\lceil2^{28}B/L\rceil$. Then
\begin{equation}\label{ent:quotientgrowth}
 \log|\pi_H X|\le\mathsf H(\nu)+\kappa,\qquad
 d_R(\nu,\nu)\le 2k(\nu)\le2\kappa .
\end{equation}
Indeed subtracting the largest fiber, of size at least
$|X|2^{-\mathsf H(\nu)}$, from one representative per label gives
disjoint sets in $X-X$, here equal to $X_2$.
The second estimate follows from \eqref{ent:drop}.

Take $Y,J$ from \cref{ent:mask} in the quotient. We have
$2^{27}B\le t\log p\le2^{29}B$, $b\le2^{10}\lceil\log(2a)\rceil$.
If $u$ is the mass under $Y$ of any coset of the span of earlier differences,
\[
 \mathsf H(\nu)-4(b+2)\kappa\le\mathsf H(Y)
 \le1+ut\log p+(1-u)(\mathsf H(\nu)+\kappa).
\]
Since $\mathsf H(\nu)\ge M-\log|H|>2^{31}B$, we have $u<1/8$.
Fixing one member of each fresh pair bounds the chance of a rank failure
by $1/8$. Thus $\dim J\ge t/2$ with probability at least $3/4$.
Also \cref{ent:triangle,ent:penalty} give
\[
 \mathbb E h_J(\nu)\le\mathbb E h_J(Y)+2d_R(Y,\nu)\le2^{14}B .
\]
Choose such a high-rank sample with $h_J(\nu)\le2^{16}B$.
Apply \cref{ent:contract} with $n=2^{29}B$, so $C_n\le2^{28}G$.
The minimizer $A$ has
$\log|A|\ge t(\log p)/2-2\cdot2^{16}B>2^{25}B$.

Lift $A$ to the union $H'$ of its $H$-cosets, using $2t$-letter lifts from
the samples. Sums and scalar multiples of the lifts agree with the
prescribed lifts modulo $H$. Thus $H'$ is an actual space of length
$r+2t$, generated by lifts in $X-X$ and the generators of $H$.
Successive quotient labels agree, both on letters and on their sums, giving
\[
 h_{H'}(\mu)-h_H(\mu)=h_A(\nu),\qquad
 k(\pi_H\mu)-k(\pi_{H'}\mu)=\delta_A(\nu).
\]
So \eqref{ent:invariant} persists and \cref{ent:short} restores length $<r$.
Take each quotient directly in the original window. Two values
have the same label exactly when their difference is in the table,
and that difference has a unique value there. An operand radius
\(b'\) is safe if \(2b'+r\le R\) and \(2r\le R\). This allows
testing the difference, adding two witnesses and reducing the sum.
Use \(b'=\lfloor s/10\rfloor\). Masking needs
$10^5(t+1)(L+1)<2^{50}B$ and each lifting or shortening test uses fewer
than $100(r+2t+1)$ letters.
The log order increases by at least one and never exceeds $M+2^{28}B$.
At termination
\begin{equation}\label{ent:strongref}
 \psi\le\Psi(H)=M-\log|H|+2h_H(\mu)\le(2^{31}+2^{29})B=5r/32 .
\end{equation}

\subsection{Computing the greatest optimizer by enlargement}
\begin{proof}[Completion of the proofs of \cref{ent:canonical,ent:complete}]
For occupied cosets $C$ let $m_C=|X\cap C|$. We have
\begin{equation}\label{ent:counts}
 \Psi(A)=\mathsf H(\pi_A\mu)+h_A(\mu)
 =\log(|X||A|)-\frac{2}{|X|}\sum_C m_C\log m_C .
\end{equation}
The first two summands are nonnegative and differ by $M-\log|A|$.
The disjoint translates in \eqref{ent:quotientgrowth} therefore give both
size bounds in \eqref{ent:canbounds} for every optimizer, in either setting.

For feasible $A,D$, the intersection $I=A\cap D$ is feasible and $J=A+D$
has a table in $X_{2r}$ in the local case. Indeed, addition on $A\oplus D$
has kernel $\{(u,-u):u\in I\}$ by cancellation, using fewer than $10(r+1)$
letters. The $I$-label is equivalent to the pair of labels, whose mutual
information dominates the entropy of their common $J$-label. Since
$|I||J|=|A||D|$, we obtain
\begin{equation}\label{ent:codim}
 \Psi(I)+\Psi(J)\le\Psi(A)+\Psi(D),\qquad
 \log[A:I]+\log[D:I]\le\Psi(A)+\Psi(D).
\end{equation}
For the latter, bound $\log|J|-\log|I|$ by $\Psi(J)+\Psi(I)$.

Every such $J$ with $\Psi(J)\le\psi$ is a feasible optimizer.
Only the local case needs proof. In $J$ take $J_0=\langle J\cap(X-X)\rangle$.
This preserves the labels and lowers the objective by $\log[J:J_0]$.
By \cref{ent:short,ent:strongref} its elements have length at most
$4h_{J_0}+2\le4\psi+2<r$. Minimality forces $J=J_0$.
Thus optimizers are closed under sums and intersections. Write $A_*$ for
their greatest member. In particular, for feasible $W$,
\begin{equation}\label{ent:stay}
 W\nsubseteq A_*\quad\Longrightarrow\quad
 \Psi(W+A_*)>\psi\quad\Longrightarrow\quad\Psi(W\cap A_*)<\Psi(W).
\end{equation}

Start with \(U=0\). Among allowed extensions \(W\ge U\), including
\(U\), minimize the objective, breaking ties by largest order. Locally
allow exactly the tables in \(X_r\) generated over \(U\) by differences
of letters with
\begin{equation}\label{ent:trial}
                 |W|\le2^r|U|.
\end{equation}
In the full group allow all extensions of log index at most \(t+L\),
initially \(t=1\). Inductively \(U\le A_*\). An escaping \(W\) would
have a better intersection by \eqref{ent:stay}. Locally, for any
intermediate \(J\) meeting the index bound use the replacement
\[
  J'=U+\langle J\cap(X-X)\rangle\le J,\qquad
  \Psi(J')=\Psi(J)-\log[J:J'] .
\]
This works inside \(J\), since it preserves the partition of letters.
In particular it makes the intersection an allowed trial at no larger
score. Every chosen extension therefore stays in \(A_*\).

For \(U\le J\le A_*\), writing \(w=\log[J:U]\), we have
\[
  \Psi(J)-\Psi(U)=2(h_J-h_U)-w\le 2\psi-w .
\]
Locally take arbitrary generators inside \(A_*\) until reaching
\(A_*\) or crossing log index \(r-L\). The last step costs at most
\(L\), so \eqref{ent:trial} holds. In the latter case
\(w\ge r-L>2\psi\). Replace \(J\) by \(J'\) only now. Strict
improvement persists, or if \(J=A_*\), minimality gives \(J'=J\).
Thus whenever \(U<A_*\) there is progress, including a larger tied
extension. In a full group stop at a stationary step if
\(2\Psi(U)\le t\), and otherwise double \(t\). When \(t\ge2\psi\)
either \(A_*\) is allowed or successive prime indices give
\(t\le w\le t+L\) inside \(A_*\). Ties again suffice. Thus the stop
is exact and \(t\le1+4\psi\). There are at most \(M+\psi\)
strict moves. Enumerating at most \(t+L\) extra generators per
trial gives the asserted full-group cost.

\smallskip\noindent\emph{Integer comparisons.}
Let \(N=|X|\), \(n_2=|X_2|\). The parameter \(a\) in
\eqref{ent:constants} is one plus the least \(j\ge0\) with
\(n_2\le 2^j N\). Compute the integer
\(\lfloor(n_2+N-1)/N\rfloor\) before taking the ceiling binary log.
The other ceilings use integer powers in the same way. Compare
objectives by cross multiplication of
\begin{equation}\label{ent:score}
  \frac{|W|^N}{\prod_C m_C^{2m_C}}
   =\frac{|W|^N}{\prod_{x\in X}|\{y\in X:x-y\in W\}|^2}.
\end{equation}
The denominator is at most \(N^{2N}\). For the full-group stopping
test, multiply this fraction by \(N^N\), square, and compare to
\(2^{tN}\). Equality permits stopping. 
\smallskip\noindent\emph{The additional order bound.}
This is the last step for \cref{thm:local}. The search uses $H^\circ$ itself. The covering space below
need not be canonical. For the last assertion of
\cref{ent:canonical} descend through hyperplanes until the order is
at most $|X|$. The deficit is at most $\max(\psi,L)$ and $h$ has only
decreased. By \eqref{ent:quotientgrowth} the log number of occupied labels
is at most $\max(\psi,L)+\psi+\kappa<r$. Regenerate by differences inside
the space. The labels persist and differences from a point of a largest
fiber give the lower bound in \eqref{ent:cover}.
\end{proof}

For the graph subgroups in \cref{tab:centers} we will use
a direct integer objective on the subgroup lattice.

\subsection{Construction from short representatives}\label{ent:scan}
To finish the time bound in \cref{ent:canonical}, we describe how
to test extensions using only short representatives. List each
letter once. The zero letter pads lengths zero and one in the count of distinct
two-term sums. For spelling words there is also a blank symbol.
The dictionaries of lengths \(r\) and \(8r\) have respectively
\((N+1)^r\) and \((N+1)^{8r}\) entries before identifying equal values.
Normalize a spelling by the first equal entry in the larger dictionary.
For each short value retain its first realization in the smaller one.
The two choices need not coincide. The difference, addition and
inverse operations lift the stored values, calculate on representatives
and normalize again. The equality test rejects words outside its
prescribed radius. All the comparisons just specified lie inside it.

Take lists of \(r\) ordered pairs of letters. For each list translate
all values of \(U\) by the \(p^r\) combinations of the differences.
A trial generated by differences needs at most \(r\) of them by
doubling. Pad it with zero differences. Conversely each list spells the
image of \(U\oplus\F_p^r\) with representatives of length at most \(3r\).
Taking the quotient by the observed zero kernel removes precisely the
repetitions. Require every distinct value to be in the short dictionary
and test \eqref{ent:trial} on the resulting cardinality. Testing size
before removing repetitions would discard valid extensions.

Select by \eqref{ent:score}, retaining the larger order in a tie,
and run exactly
\[
  1+\lfloor\log N\rfloor+\left\lfloor(5r+31)/32\right\rfloor
\]
rounds, allowing stationary rounds. This covers \(M+5r/32\).
The \(N^{2r}|U|p^r\) translations per round are counted before
identifications. Since \(L\le r\), \(\log|U|\le M+5r/32\), their log
count is at most \(3r(M+r)\). Even direct dictionary scans, operation
tables and the integer arithmetic take \(2^{O(B(M+B))}\) bit
operations and calls to word equality. On relabeling, the output
values induce exactly one additive isomorphism with the prescribed
effect on every spelling. This is linear over the prime field. The
order of scanning and the basis of the returned table need not
be preserved.

\subsection{Coordinates for the selected orbits}\label{sec:coordinates}
In the notation of \cref{sec:geometry}, let \(M=|S|\), \(m=|A|\)
and \(a,b\) be as in \eqref{geo:sizes}. The chart field has order
\(q\) and characteristic \(p\). Applied with word length \(s_\oplus\),
\cref{ent:canonical} yields a space on which two relations suffice
to describe the selected directions. The full-group version,
\cref{ent:complete}, will also be used in \cref{sec:tables}.

\begin{proposition}[Direction tables]\label{geo:coordinates}
With the parameters of \cref{pre:params} and sufficiently small fixed
\(\varepsilon\), unless a gap test succeeds, one can locate a set \(D_1\subseteq A\)
and a prime-field space \(H\) satisfying
\begin{equation}\label{geo:gain}
 \log |D_1|\ge\log m-O(z^7),\quad \log |H|\le\log m+O(z^7),\quad \log p=O(z).
\end{equation}
The orbits in \(D_1\) are named by directions.
Each name class together with \(S\) generates at most \(MC^{b+3}\) points.
Two color tables, unary and binary on \(H\), describe the allowed permutations of the
names before extension to points is checked. Every genuine table isomorphism is covered by one of \(2^{O(dz^3)}\)
parameter images. Internal computations take \(n^{O(s)}\) time.
\end{proposition}
\begin{proof}
As in \cref{geo:component}, each point of the component \(D\) has at least
\(m/C^2\) independent neighbors by \eqref{geo:witness}. Deleting \(F(B)\) removes
at most \(C^{b+1}\) points by \eqref{geo:exchange}. Thus
\(|D_*|\ge m/C^2-C^{b+1}\ge m/(2C^2)\) by \eqref{geo:slack}.
Each direction class through \(x\) is contained in \(F(Bx)\), of size at most
\(C^{b+2}\). Its orbits and \(S\) therefore generate at most \(MC^{b+3}\) points.
By \cref{geo:pairs,geo:double} and the multiplicity bound,
\[
 |X|\le2C^3m,\qquad
 \kappa\le1+(b+4+3a(b+a))\log C .
\]
Here the \(q-1\) orientations cancel in the ratio, using the
inclusion of zero on both sides. The numerical hypotheses of
\cref{ent:canonical} are checked in \cref{sec:budget}. Write \(r_L\)
for \(r\) from \eqref{ent:constants}. Construct \(H=H^\circ\) on each
side. For \(v\in X\) let \(D(v)\) consist of the original indices in
\(D_*\) having a nonzero letter on their direction in \(v+H\).
Maximize \(|D(v)|\) on the source side and set \(D_1=D(v)\).
On the target use the image of \(v\). One origin per occupied coset
covers all indices. These sets may overlap, and several indices may
have the same direction. Hence
\begin{equation}\label{geo:origin}
  m/(2C^2)\le |D_*|\le |\pi_H X|\,|D_1|
                    \le 2^{\psi+\kappa}|D_1|.
\end{equation}
Thus the loss in the first inequality of \eqref{geo:gain} is at most
\(1+2\log C+21r_L/32\) and the excess in the second is at most
\(1+3\log C+5r_L/32\). We used \(\kappa\le r_L/2\). The generated
table contains at least \(M|D_1|\) points.

For \(h\in H\) record whether \(v+h\) is a nonzero letter.
For two such entries record whether their directions agree, assigning a separate
value to ineligible pairs. The classes of this equivalence on the marked entries are
precisely the names. After fixing the image of \(v\), an isomorphism of the data
acts linearly on \(H\) and carries the two tables.
Conversely any linear isomorphism transporting the two tables
specifies a unique bijection of occupied names. A name may occupy
many positions, all retained. No position has two different names.
Pointwise extension still has to be tested.

Choose a source frame by four greedy rank increases among the
original directions. Scan the pair directions for the mark on its
first line. This takes at most \(5|\mathcal P_2|\) entries. On the
target guess the images of a component representative and the
contraction, then a list of at most nine codes for the four directions,
the two distinguished frame entries and their mark, and \(v\) (zero
or two points). With separators, a code uses at most
\(64+64(2h'+1)+1\) original indices. Even encoding each position
and padding in base \(n+1\), these lists use at most
\(8\cdot10^{15}z^3 d\) bits eventually since \(b\le3\cdot10^{15}z^3\)
and \(h'=O(z^2)\). The greedy choices need not commute with
relabeling. Their images occur among the trials.
On a putative target, recompute the equivariant data and check
the same hypotheses, including the closure sizes, relative line bound, ranks and
arithmetic rules, rejecting an image only for a failed necessary test.
Ranks can be computed by trying orders of lists, since \(s!\le n^s\).
The closure rounds, code comparisons and joint realizations all use lists of total
length \(O(s)\). Testing words of the allowed length also does, since \(s_\oplus
p_0=O(s)\). The selector's internal work fits the same bound.
No independent choice in a rank calculation has to be transported.
\end{proof}

\proofpart{extension}{Common lifts and composition factors}
\section{Gluing local extensions}\label{sec:glue}
A linear map preserving the two direction tables need not lift to
a map of points. We refine the partition by directions into classes
called batches. Separate lifts on triples of batches need not agree
on overlaps. Unless two of the batches give the growth required in
\cref{out:step}, we compute the coset of common lifts.

Consider a proposed joint extension in \cref{sec:outer}, with the
parameters of \cref{budget:path}.
Fix its marked subquasigroup \(S\), the stored transporter on \(S\)
and its auxiliary coordinates, and a choice of the parameter images
in \cref{geo:coordinates}. Write \(D_1\) for the selected orbit indices,
\(Y_x\) for the orbit indexed by \(x\), and put
\begin{equation}\label{glue:table}
 T=\Big\langle S,\bigcup_{x\in D_1}Y_x\Big\rangle,\qquad
 |T|\ge |S|\,|D_1| .
\end{equation}
The inequality holds since the orbits are disjoint and each contains
at least \(|S|\) points. In this section \(a=a_K=z^2+4\) controls the supports in
\eqref{glue:dual}. Every multiplication row uses at most
\emph{three} batches. Set \(c=z^6\ge(b+3)\log C\), with \(b\)
the bound on the contraction length. Here we impose unary marks
and multiplication. Other colors of fixed arity can be postponed
to \cref{sec:mainproof}.

\begin{theorem}[Joint extension]\label{glue:main}
Use the incoming record of
\cref{budget:stored} with \eqref{budget:persistent} after adjoining
the new space to its prior list, and with every nonabelian simple
section of the old matrix kernel of order at most \(n^c\).
In particular the combined matrix volume is at most \(2d\).
In \(2^{O(d^2/z)}\) time one can obtain one of the following
outputs.
\begin{enumerate}
\item Two named batches, each generating at most \(2^c|S|\)
points over \(S\), together generating more than \(2^c|S|\).
Each has at most \(n\) possible target batches.
\item The complete coset, possibly empty, of isomorphisms on \(T\)
respecting the allowed action, the auxiliary coordinates, the
direction tables, batch names and current colors. It covers the
restrictions of all full isomorphisms with the specified parameter
images.
\end{enumerate}
\end{theorem}

If the first alternative fails, each batch has small closure over
\(S\), so extension over a bounded number of batches can be tested
directly. For a layer \(U/W\) over \(U/V\) the active factors are
\(K_v=V_v/W_v\). The implication that two batch maps determine a third
survives projection (\cref{glue:force}). On elementary abelian layers
we reduce compatibility to a cocycle equation. On nonabelian layers
the row projections give bijections between choices at simple factors.

In bounding the cost of \cref{act:transport,act:records},
we distinguish the kernel introduced by the current quotient
(\cref{glue:base}) from the action already present on \(S\)
(\cref{fac:mass}). The bounds in \cref{budget:inside} concern the
solution groups themselves and are independent of their construction.

\subsection{The stable partition of the generated subtable}\label{sec:batch}

We distinguish \(S\) by a permanent color. Each point of a selected
orbit receives as its initial color the set of positions of \(H\)
representing its direction. Other points outside \(S\) receive the
empty set. In each round the new color of \(x\notin S\) consists
of its old color and all ordered pairs of old colors witnessing
\(x\) by multiplication or division, with the operation specified.
With the first input \(y\) fixed, the other inputs for
\(y*t=x,\ t/y=x,\ y\backslash t=x\) are respectively
\(y\backslash x,x*y,y*x\). Thus each new row needs at most
\(3|T|\) witnesses before removing repetitions. For \(S\) append
nothing.

After \(|T|\) rounds the partition is stable since each strict
refinement increases the class count. Call its classes batches,
with \(I\) indexing those outside \(S\) and \(B_0=S\).
A batch can be a proper part of a translation orbit. If one point
of a nonroot batch has a witness of a given kind, every point of
that batch has such a witness with the same two input batches.
For \(B_0\) no such assertion is needed. A closed set containing
\(S\) and two batches contains every batch obtained from them.
Also, in any actual isomorphism of a subtable containing them,
the two maps and the map on \(S\) determine the third map.

\paragraph{Growth of a pair of batches.}
Call a batch small if
\begin{equation}\label{glue:size}
              |\langle S,B_v\rangle|\le2^c|S|.
\end{equation}
Every batch meeting the initial generating set is small by
\cref{geo:coordinates}. If two small batches jointly violate the
bound, they are distinct and outside \(S\), giving the first
alternative of \cref{glue:main}. Otherwise the union of all small
batches is closed under multiplication. Indeed a product
belongs to a batch contained in the joint closure of the two
input batches and \(S\). This union contains the generating set,
so every batch is small. A target for a genuine solution must
satisfy the corresponding bounds.

\paragraph{Transporting names without a point isomorphism.}
Start with the allowed action on \(S\) and the auxiliary additive
isomorphisms on the new space. Equal orders and annihilation of
the target by the source prime suffice to identify the elementary
abelian groups, including two trivial groups with different prime
tags. Use a basis identification and generators consisting of
diagonal scalings and elementary shears.

For a coset \(rH_0\) maintain the induced name bijections \(F(g)\)
with
\begin{equation}\label{glue:names}
     F(gh^{-1}k)=F(g)F(h)^{-1}F(k).
\end{equation}
Then \(u\mapsto F(r)^{-1}F(ru)\) is a source action of \(H_0\).
Pull the target records back by \(F(r)\). At each round transport
the two families of distinct rows by \cref{act:records}, using
indicator functions for individual comparisons. The rows include
the previous names. On success, look up the transported row and
its inverse in the two lists. Distinctness forces a bijection,
and uniqueness gives \eqref{glue:names} at the next round.
Store the resulting table. For a fixed parameter a replay uses
only the preceding table, even if the parameter is later rejected.
The first comparison reads at most \(2n(1+4n^2)\) labels and each
later one at most \(4n(3n+1)\). Thus \(26n^3\) reads and \(n(n+1)\)
stored pairs suffice per parameter, allowing a linear search for a
read. For small record orbits their union can have
\(2^{(2+2100z)b_n}\) entries. Use the enlarged position allowance
of \cref{act:rooted}, keeping the matrix volume unchanged.

This process retains every final match. Indeed a final match
carries any witnessed edge to a target edge. For a specified
nonroot target point, stability supplies a witness at that very
point. Induction gives the required input names one round earlier.
Apply the same argument to the inverse. Conversely, after the
rounds impose all three edge relations on the final name triples,
sizes, the root tag and vector incidence on names times \(H\), and
both direction tables on \(H^2\). Use \cref{act:transport} on
their disjoint union. Prefix tests alone need not suffice. The
final name map is unique for a given auxiliary linear map by the
induction just proved. In particular the index action factors
through the matrix projection. For a reference bijection on points
use the supplied bijection on \(S\) and pair equal-length lists
in matched batches by ordinal position. Pull back target products
and colors along this bijection. It need not preserve products.

\paragraph{Isomorphisms of the local subtables.}
For \(\mathcal J=\{J\subseteq I:|J|\le3\}\) form
\begin{equation}\label{glue:row}
        X_J=S\cup\bigcup_{v\in J}B_v,\qquad T_J=\langle X_J\rangle .
\end{equation}
A row passes if the prescribed maps extend to an isomorphism on
the generated tables preserving all unary marks. The requested
set \(X_J\) and its individual batches must go to their specified
images. Merely mapping the closure to the closure is insufficient.
Row tests compose, invert and are closed under \(pq^{-1}r\)
when the intervening endpoints and row indices agree. An implication
from two batches to a third uses the row on their union, deleting
duplicate names and omitting \(0\).

Scan each batch once, retaining a point only if it lies outside the
closure already generated over \(S\). By doubling, at most \(c\)
points are retained and at most \(c+1\) saturations are needed.
Unions of these lists generate the corresponding \(T_J\).
Try all images of the retained points, at most \(n^{c|J|}\) tuples
(one if empty). Reject a target violating the root bound, since
a match would identify the corresponding closures.
Use \cref{budget:ordinary} with the whole tuple fixed. Compare
initial coincidences in both directions, then evaluate old points
and ordered products together for \(n+1\) rounds and test the final
colors, including membership in the requested sets. Keep the same
parameter throughout. A singleton trial costs at most \(n+4\)
comparisons including the name check. The extension is forced on
the closure, and its values elsewhere are immaterial.

The stationary round matters. For addition on \(\mathbb Z/5\)
interchange rows 3 and 4 in the target and prescribe \(0,1\)
to map to themselves. Two rounds reach the entire table and
both pass. The next round detects the disagreement at \((3,0)\).

\subsection{Two ways to extract roots}\label{glue:roots}

\begin{lemma}[Roots for counting]\label{glue:countroots}
There is a set of root batches \(Z_*\) with
\(|Z_*|\le\log(|T|/|S|)\) from which all batches follow by the
three-way implications and \(S\).
\end{lemma}
\begin{proof}
Exhaust the implications after each choice. The union of the
known batches with \(S\) is then closed under multiplication and
both divisions. If it is proper, add any missing batch. Even one
new point doubles the size of the subquasigroup. This proves the
bound. We use it to count freedom, without enumerating the joint
images of the roots.
\end{proof}

\begin{lemma}[Forcing with ternary rows]\label{glue:onerow}
Designate some batches as good, including \(S\), with union of
density at least \(2^{-h}\) in \(T\), for an integer \(h\ge0\).
There are at most \(h\) common extra root batches \(\Sigma\).
For each batch \(i\) there is a family \(\mathcal R_i\) of at most
\(2h+1\) rows, each of width at most three, whose implications
recover \(i\) from the good batches and \(\Sigma\).
\end{lemma}
\begin{proof}
Start with the good union \(A\). Replace it \(h\) times by
\(A\cup xA\), each time choosing \(x\) to minimize the missed
fraction. By \eqref{pre:cover} this fraction at most squares, so
it ends at most \((1-2^{-h})^{2^h}\le e^{-1}<1/2\).
Put the batches of all the \(x\)'s into \(\Sigma\), ignoring
\(S\) and repetitions. Every covered point has a history using
at most \(h\) multiplication rows. For any point \(v\) in batch
\(i\), there is \(y\) with \(y,v*y\in A\) at the end. Use the
two histories and one right division. If an output coincides with
an input the implication is immediate. This proof charges the
number of rows used. Putting all roots and both starting batches
in a single row would instead require width \(h+3\).
\end{proof}

\paragraph{One conjugate for all batches.}
For each triple test \eqref{act:test} we shall need one conjugate
for which a \(2^{-h}\) fraction of the points lie in batches fixed
as sets and satisfying \eqref{glue:good}. We explain how the
density is used. The construction of the lifts, including a
possible nontrivial kernel, is in \cref{act:place}. The distribution
of conjugators may depend on the test and must be fixed before
looking at a particular batch. If each batch succeeds with
probability at least \(2^{-h}\), summing its indicator over
\emph{points} gives the common choice. Counting batches with equal
weight would not suffice. Only existence is used.

Here is the elementary count for a split block of size \(e\) in
a space \(V\) over \(\F_Q\). Let \(A\) contain the support vectors
and \(B\) be the common nullspace of the support functionals.
Suppose \(e+\dim A\le\dim B\) and \(e<\dim V\). Among all pairs
\(X:\F_Q^e\to V,\ Y:V\to\F_Q^e\), at least a fraction
\begin{equation}\label{glue:frames}
 Q^{-e(\dim A+\operatorname{codim}B+2e)}
\end{equation}
satisfy \(YX=1,\ \im X\le B,\ YA=0\). Choose the columns of
\(X\) in \(B\) with linearly independent images modulo \(A\),
losing at most \(\operatorname{codim}B+e\) field entries per column.
Specifically prescribe their projections onto an \(e\)-dimensional
quotient of \(B\) vanishing on \(A\cap B\). Then prescribe \(Y\)
on \(A+\im X\). All split pairs are conjugate by determinant-one
maps, adjusting on the complement. Assign the identity to invalid
draws. This count fixes the complement as well as the moving space.

\subsection{Independent batch maps and local projections}\label{glue:local}

\label{glue:independent}

Call the allowed group on \(S\), with its old coordinates and
the current matrix space, the original base. For a base map \(h\)
allow a bijection \(B_i\to B'_{hi}\) if it extends with \(h|_S\)
over the singleton table \(T_{\{i\}}\).
First find the entire coset of parameters admitting such a choice
separately at every batch. Use \cref{act:records} for the family
of singleton tests, including same-side tests. For one search
store all comparisons \(A_{xy}\), including empty answers,
on pairs of side-tagged batches. There are at most \(4n^2\).
For \(A_{xy}=r\langle L\rangle\), equality of translated records is
\begin{equation}\label{glue:memo}
 [g,x]=[h,y]\quad\Longleftrightarrow\quad
              r^{-1}h^{-1}g\in\langle L\rangle .
\end{equation}
This is a membership query. A comparison in a restricted coset
has its own cost. Count a fresh table for the source self-comparison
when needed.

For the representative and each retained generator assemble the
singleton witnesses. They agree on \(S\). Only their restrictions
to the prescribed batches are used elsewhere. In a source
self-comparison at the identity, restrict each successful map to
its batch and extend by the identity on all other batches. These
at most \(n^{c+1}\) single-coordinate elements generate the
whole kernel since its factors are independent. This constructs a
transporter with source group \(\Gamma\) and original base kernel
\begin{equation}\label{glue:indkernel}
        \prod_{i\in I} K_i^0,\qquad |K_i^0|\le n^c .
\end{equation}
The root coordinate, if used, is trivial. Use only permutation
operations on this product. We never enumerate its elements.
Singleton tests need not give a common extension. For addition
modulo seven with \(S=\{0\}\) and opposite pairs as batches, they
allow \(3!\,2^3=48\) permutations, while six preserve addition.
This example concerns the row test for a general partition.

Work with an actual subgroup \(U\le\Gamma\), the corresponding
target group and an allowed representative. Maintain two products
normalized by \(U\) and transported to their target counterparts. They satisfy
\[
 W=\prod_v W_v\le V=\prod_v V_v\le U,\qquad V_v\le K_v^0.
\]
The current base is \(B=U/V\), the active groups are
\(K_v=V_v/W_v\), and initially \(V\) is \eqref{glue:indkernel}
and \(W=1\). The problem in \(U/W\) is to impose, for every list,
\begin{equation}\label{glue:condition}
 \begin{gathered}
 \text{after independent right corrections by \(w_v\in W_v\)
 for \(v\in J\),}\\
 \text{the indicated maps extend over \(T_J\) as in \cref{sec:batch}.}
 \end{gathered}
\end{equation}
These corrections may differ between lists. In the final problem
\(W=1\). A fixed base lift may be adjusted arbitrarily and
independently on the right by the \(V_v\).

\paragraph{The group used by a comparison.}
Write \(\mathcal H=U/W\) and \(\pi:\mathcal H\to B\).
Its kernel is the embedded independent product, with embedding
\(\iota\). If a base is specified inside a larger ambient group,
work in the actual image of \(\pi\), using the projected generators.
For retained coordinates \(P\), the denominator in the stabilizer
of the markings is
\begin{equation}\label{glue:den}
     Z(P)=\prod_{i\in P}W_i\prod_{i\notin P}V_i .
\end{equation}
A marked simple factor uses the preimage of the unmarked factors
within that batch. The extra log order is at most \(c|P|d\).

Use a faithful \(B\)-set \(X\) and an auxiliary \(\mathcal H\)-set
\(Y\) having a point \(y_i\) for every coordinate such that
\begin{equation}\label{glue:detect}
          \iota(t)y_i=y_i\quad\Longleftrightarrow\quad t_i=1 .
\end{equation}
Initially take the old points and vector positions for \(X\),
and \(c\)-tuples of table points for \(Y\). The chosen roots of
batch \(i\), padded by a point of \(S\), work by uniqueness on the
generated subtable. For a normal coordinate product
\(N=\iota(\prod_i N_i)\), a kernel element fixes the orbit \(Ny_i\)
exactly when \(t_i\in N_i\). Hence the kernel of the action on
\(X\sqcup(Y/N)\) is precisely \(N\). The \(X\) component is
essential. In a coarse call use \(Y/N\) as the auxiliary set.
For the subsequent fine call use the returned group on
\(X\sqcup(Y/N)\) as base, retaining \(Y\). With
\(s_0=\prod_i|K_i|\) the quantity
\[
      |X|+(1+\lfloor\log s_0\rfloor)|Y|
\]
does not increase along a branch, since in the fine child \(s_0\)
has at least halved. Tabulate for each old label the first label of
its orbit, by traversal with the single-coordinate generators.
Store integer indices. The same orbit search must not be repeated
recursively to compare two new labels.

\paragraph{Reading an original row.}
Throughout the recursion keep a subgroup \(U_0\) of the initial
lifting group, a surjection \(p:U_0\to\mathcal H\), lifts and
kernel generators, and a left offset \(r_0\). A test at \(y\)
passes precisely when some \(x\) with \(p(x)=y\) passes the
original test at \(r_0x\), with the fixed target identification.
The action on source indices and the original base is read from
\(x\), without the offset. For a restriction \(gW_0\) replace
\(U_0\) by \(p^{-1}W_0\) and \(r_0\) by \(r_0\widehat g\)
using any lift. The inverse substitution is
\(x\mapsto\widehat g^{-1}x\). At a coarse quotient append lifts
of the new kernel generators. This adds at most \(n^{1+c}\)
entries and at least halves \(s_0\). The list length plus
\(n^{1+c}\lfloor\log s_0\rfloor\) cannot increase. A fine call
returns to the parent data and takes the full preimage of the
coarse answer.

For a specified assignment on \(X_J\), a direct test generates
the graph in the product of the two tables. Both projections
must be injective and every pair must satisfy the colors. This is
necessary since any extension contains the generated graph. It
suffices since the projections are onto the respective closures.
The assignment \(0\mapsto0,1\mapsto2\) in \(\mathbb Z/4\) shows
why functionality alone is insufficient. Reject more than \(n\)
pairs. Otherwise at most \(n+1\) rounds, each with at most
\(n^2\) products, suffice. With \(v_J=\prod_{i\in J}|K_i|\), the
number of original tests in the disjunction for a current row
times \(v_J\) is at most \(n^{3c}\). At a coarse quotient the
extra choices multiply by exactly the ratio of the old to the
new row volume. Restrictions and fine steps cannot increase
the product. Thus scanning every correction at a fixed base
costs at most \(n^{6+3c}\) original tests, including empty rows.

\paragraph{Base projection.}
For each specified row image \(J\mapsto J'\), impose the index
condition first. On the resulting coset \(gW_0\), lift \(g\)
and take the full preimage of \(W_0\) in the original group as
above, now using \(p_0=\pi p\). Retain the joint image
\begin{equation}\label{glue:jointimage}
       x\longmapsto (p_0(x),x|_{X_J}).
\end{equation}
With left offset \(r_0\widehat g\) on original points, apply the
row test by the equality-of-evaluations construction in
\cref{sec:batch}. The point restriction is now given, so there is
no new root guess. Project the full answer to the base.
The extra kernel of \eqref{glue:jointimage} is determined by at
most three original batch coordinates and has order at most
\(n^{3c}\). This calculation uses all lifts over the specified base
coset. A single chosen lift can fail even when another succeeds.

Use \cref{act:rectangle} to impose the projections for all rows.
The same base parameter now admits a lift in every row, possibly
different lifts. Store one such lift per row for the representative
and each generator. In the identity fiber write
\begin{equation}\label{glue:rowgroup}
 L_J\le\prod_{i\in J}K_i,\qquad P_{i,J}=\operatorname{pr}_i L_J .
\end{equation}
Only these small row groups are enumerated. For fixed base lift
\(g\) use the right correction tuples \(t\) with \(g\iota(t)\)
passing the row. This is a left coset of \(L_J\) after restriction
to \(J\). A homogeneous correction \(x\) is detected by two
passing tuples \(y,yx\) in that order.

\paragraph{One coordinate shared across the rows.}
For each \(i\) require the value there to admit a completion in
every row separately. In a nonempty row omitting \(i\) all values
are allowed. An empty row allows none. At a fixed base intersect
the allowed sets at each \(i\), then take the product of those
intersections. To compute the corresponding base coset we give
the single-coordinate comparison required by \cref{act:rectangle}.

Let \(E_i\) consist of all labels satisfying \eqref{glue:detect}
for \(i\). Testing single-coordinate translations suffices since
the other axes generate the kernel of coordinate \(i\).
Under conjugation \(E_i\) is sent to \(E_j\) exactly when those
coordinate kernels correspond. The action factors through \(B\)
because translations preserve each set. Identify equal \(E_i\) only
in this comparison. Trivial coordinates can coincide here, but later
rows still use the original batch permutation. To retain \(i\) for a
specified image \(E_j\), first obtain the base coset \(gW_0\)
carrying \(E_i\) there. Put \(X_0=\pi^{-1}W_0\) and \(O=X_0y_i\).
The joint image on the base and \(O\) distinguishes \(x,x'\in X_0\)
exactly up to \(x'=x\iota(t)\) with \(t_i=1\).
Indeed every point of \(O\) detects this same coordinate. Its extra
kernel over the base has order at most \(n^c\). Use the base
projection procedure on this image, now retaining one coordinate
in addition to the three row coordinates. This realizes the required
edge test with no recursive call to the single-coordinate test.

For clarity, rectangular closure of these edges uses the moving
row indices. For edges represented by \(x,y,z\) as in
\eqref{act:rectlaw}, align the row of \(y\) with the image row
of \(x\), and use the same input row for \(z\) as for \(y\).
With right corrections \(X',Y',Z'\) the corresponding correction
for \(zy^{-1}x\) is
\({}^{x^{-1}y}(Z'(Y')^{-1})X'\), where \({}^u t=utu^{-1}\)
in the embedded product. The coordinate kernel conditions keep
its specified value trivial. Conversely, over a common base lift
\(r\), write the separate witnesses as \(r\iota(t^{(i)})\) and
assemble \(t_i=t^{(i)}_i\). This enforces just the unary conditions.

For the resulting subgroup \(U'\le U\), put \(V'=U'\cap V\). Then
\[
 V'/W=\prod_i\bigcap_{J\ni i} P_{i,J},\qquad
 U'/V'\hookrightarrow U/V .
\]
If any projection was proper, the active product order drops by
at least a factor of two. Restart with \(U',V',W\), checking every
row again. For example the abstract constraints \(x=0,y=1,x=y\)
pass the separate tests and fail on restart. Full projections alone
also do not suffice, as an odd cycle of binary disequalities shows.

\subsection{Layers that preserve the forcing implications}\label{sec:layers}

For a trivial active product the common projection solves the problem.
Otherwise choose the least prime $p$ for which some $K_v$ has
an elementary abelian minimal normal subgroup of characteristic $p$.
Let $N_i$ be the product of all such subgroups of $K_i$, using $1$
for an empty product. If there is no such prime, take all minimal
normal subgroups instead. In the latter case $N_i$ is a product
of nonabelian simple groups. The $N_i$ are characteristic and
transported by the allowed maps. Find the minimal normal subgroups
as the minimal nontrivial normal closures of single elements by
enumeration. Repeating inside a product of nonabelian simple groups
finds its individual factors. Let $N$ be the preimage of
$\prod_i N_i$ in $V$.

\begin{lemma}[Forcing survives projection]\label{glue:force}
For a forcing implication with inputs $I_0$, output $v$ and
$J=I_0\cup\{v\}$, the output is a homomorphism
$\phi:L_{\rm in}\to K_v$ on the input projection of $L_J$.
At a split, after the tests restore full coordinate projections,
$\phi$ is onto and
\begin{equation}\label{glue:projection}
 H=L_{\rm in}\cap\prod_{i\in I_0}N_i\qquad\Longrightarrow\qquad
 \phi(H)\le N_v .
\end{equation}
\end{lemma}
\begin{proof}
At entry the output is unique by actual extension over $T_J$.
Uniqueness gives a homomorphism. At the end of the projection
tests, \eqref{glue:rowgroup} gives surjectivity both for $\phi$ and
for each input projection $L_{\rm in}\to K_i$.
If the output already occurs among the inputs, take the indicated
projection. The permanent batch carries the trivial group.

In the elementary abelian case each $N_i$ is a sum of simple
$L_{\rm in}$-modules by surjectivity. The invariant subspace $H$
and its image are therefore semisimple. The simple summands of
$\phi(H)$ are minimal normal subgroups of $K_v$, as required.
In the other case each projection of $H$ is normal in $K_i$ and
contained in $N_i$, hence is a product of some of its simple
factors. By \cref{fac:diagonal} the subdirect product $H$ is a
product of nonabelian simple groups. So is its image, normal in
$K_v$. The product on each conjugation orbit of its simple
factors is minimal normal in $K_v$, proving \eqref{glue:projection}.

For two lifts agreeing on the coarse input coordinates their
relative input belongs to \(H\). Thus \eqref{glue:projection}
gives uniqueness of the coarse output. The fine row kernel is a
subgroup of the entering row kernel. Both this step and further
restrictions preserve uniqueness. We use surjectivity only after
the projection tests stabilize.
\end{proof}

\paragraph{Successive solution.}
When \(W<N<V\), solve first with data \((U,V,N)\).
This projects each row exactly because \(N\) is an independent
product in \(U\). Take the whole preimage \(U_1\) of the
source group of the resulting coset, with a representative,
and solve \((U_1,N,W)\). Over a particular coarse lift \(x\), choose in each row one
allowed right correction \(z_J\) from the discarded product.
Then \(xt\) is a full solution precisely when the \emph{same} tuple
\(t\) has \(t|_J\in z_J(L_J\cap\prod_{i\in J}N_i)\) in every row.
This uses left cancellation only. The coarse conditions permit
separate corrections. The projection of the final solutions can
be strictly smaller than the coarse answer. If the latter is empty
skip the fine step. Otherwise form the coarse preimage
\emph{before} the fine call by lifting the coarse generators and
adjoining the discarded coordinate kernels. Translate the fine
answer on the left by the stored lift of the coarse representative.
Only the kernel satisfying all the fine conditions is retained
on return. Start each
subproblem with the projection restrictions. When \(N=V\)
the remaining nontrivial cases are elementary abelian groups
of a single characteristic and products of nonabelian simple
groups. We solve them below. The quantity \(\sum_v\log|V_v/W_v|\)
is divided between the two children of a proper split with no
increase in its sum. Each nontrivial terminal problem consumes
at least one unit, and strict preliminary reductions consume
at least one unit. More precisely, for initial active order \(s_0\)
the homogeneous tree has at most \(1+3\lfloor\log s_0\rfloor\)
nodes. For \(s_0>1\), induction gives \(2^{r'+1}\le s_0^3\) for
its node count \(r'\). At a split the two orders multiply to
\(s_0\) and both exceed one. A unary step ending at order one
costs two nodes. Including projections gives at most
\(2+6\lfloor\log s_0\rfloor\) visits. The initial independent
product has \(\log s_0\le cdn\).

For any stage with projected answer \(b\langle L\rangle\), lift
\(b\) and each \(bt\), \(t\in L\), to legal elements \(r,h_t\).
Use \(r^{-1}h_t\) and the homogeneous kernel generators for the
source group. The differences project onto \(L\) and the kernel
accounts for all remaining choices. No section is assumed to be
a homomorphism.

\subsection{Elementary abelian layers and a common correction}
\label{sec:errors}

Let \(K_v\) be vector spaces over \(\F_\ell\), allowing dimension
zero. Conjugation by any lift of \(h\in B\) induces the same
maps on these spaces. Since a legal lift exists separately in
each list, \(h L_J=L_{hJ}\). Form
\begin{equation}\label{glue:boundary}
 \begin{aligned}
 E&=\bigoplus_v K_v,\qquad
 D=\bigoplus_J D_J,\qquad D_J=\Big(\bigoplus_{v\in J}K_v\Big)/L_J,\\
 \partial &:E\longrightarrow D,\qquad
 z\longmapsto (z|_J\bmod L_J)_J .
 \end{aligned}
\end{equation}
The map is equivariant. A small permutation representation
for the module uses the union of single-row duals, identifying
their zeros. Evaluation at these probes embeds \(D\) into the
permutation module since the probes span \(D^*\). Thus subquotients
of \(D\) are also sections of this module. There are at most
\(1+|\mathcal J|n^{3c}\) probes, allowing one zero even for no
nonzero rows.

\paragraph{Source errors and the cross-table target.}
For a source lift \(g\in\mathcal H\), let \(b(g)_{gJ}\) be the
class of a \emph{left} correction making \(g\) source-legal
at \(J\). The correction is unique modulo \(L_{gJ}\).
The action on row labels uses inverse images when reading the
value at a target row. Multiplication of corrected lifts gives
\begin{equation}\label{glue:cocycle}
 b(gh)=b(g)+g b(h),\qquad b(\iota(x))=-\partial x .
\end{equation}
Indeed the correction for \(h\) moves past \(g\) by conjugation.
Thus \(b:\mathcal H\to D\) induces the cocycle
\(\bar b:B\to M_{\rm all}=D/\partial E\), \(\bar b(\pi g)=[b(g)]\).

Fix a cross-table representative \(u\) over the surviving base
coset and use it to identify indices. For each row \(J\) choose
a source correction \(x_J\) making \(u\iota(x_J)\) legal there.
At output index \(i\), compare \(ug\) to \(u\iota(x_i)\).
By composition and inversion the former is legal on \(g^{-1}i\)
if and only if
\((u\iota(x_i))^{-1}ug=\iota(-x_i)g\) is source-legal
on \(g^{-1}i\). Thus
\(w_i=-(\partial x_i)_i\) is well defined and a simultaneous
correction exists precisely when
\begin{equation}\label{glue:target}
            \bar b(\pi g)=[w]\quad\text{in }M_{\rm all}.
\end{equation}
This derivation does not apply a source cocycle to \(u\), which
can have a different codomain.

For the actual computation let \(r_g\in D\) contain the classes
of the first successful \emph{right} corrections for \(ug\) in
each source row. Since \(b(g\iota(x))=b(g)-g\partial x\),
\begin{equation}\label{glue:offset}
       w=-r_1,\qquad b(g)=g r_g-r_1,\qquad
       ug\iota(x)\text{ passes all rows}\iff\partial x=r_g.
\end{equation}
Thus the scans compute both the target and the errors, also when
the group projection has no homomorphic section. For this fixed
lift there are at most \(|I|n^c\) columns and
\(|\mathcal J|n^{3c}\) scalar rows in the linear system.

\paragraph{Two lists fixed before restriction.}
Use the ternary rows \(\mathcal J\) in \eqref{glue:row}.
On the original base
of this layer, before any solution of \eqref{glue:target}, set
\[
 \begin{aligned}
 \Lambda&=\{\lambda\in D^*:|\{J:\lambda_J\ne0\}|\le8(1+a)\},\\
 \mathcal U&=\{\textstyle\bigoplus_{v\in T_0}K_v^*:
                    T_0\subseteq I,\ |T_0|\le8a\}.
 \end{aligned}
\]
The lists are invariant under the row and coordinate actions.
We may index roots by their supports \(T_0\), even when trivial
coordinates give repeated subspaces. The two list sizes and
\(|U_0|\) for \(U_0\in\mathcal U\) are bounded by
\((1+|\mathcal J|n^{3c})^{8(1+a)}\), \((n+1)^{8a}\)
and \(n^{8ca}\), respectively. All are \(2^{z^{O(1)}d}\). To form the first list, use words
of length at most \(8(1+a)\) in the single-row duals. Every required
functional has such a word, at most one letter per occupied row.
For a root support \(R\), retain a functional exactly if
\(\lambda(\partial\iota_i x)=0\) for every \(i\notin R\),
\(x\in K_i\), where \(\iota_i\) now denotes the coordinate inclusion
in \(E\). Remove duplicates before adjoining scalar positions.
Define
\begin{equation}\label{glue:dual}
 \begin{aligned}
 Y_{U_0}&=\{\lambda\in\Lambda:\partial^*\lambda\in U_0\},&
 Z_{U_0}&=\Span(Y_{U_0})\cap\ker\partial^*,\\
 Z&=\sum_{U_0\in\mathcal U} Z_{U_0},&
 M&=Z^\perp/\partial E\le M_{\rm all}.
 \end{aligned}
\end{equation}
Orthogonality is in \(D\). The entire kernel on each span is
taken, so a member of \(Z_{U_0}\) may involve every row.
Both \(Z\) and \(M\) are invariant.

\paragraph{Transporting the detected equations.}
We first solve modulo \(M\). Put \(v_0=0,v_1=w\).
To compare side \(i\) at \(U_0\) with side \(j\) at \(U_1\), take
\(h\in B\) with \(hU_0=U_1\) and any lift \(g\in\mathcal H\).
Require \(y=b(g)+h v_i-v_j\) to annihilate \(Z_{U_1}\).
By \eqref{glue:cocycle}, replacing \(g\) by \(\iota(z)g\) subtracts
\(\partial z\) from \(y\), so the test depends only on \(h\).
It holds exactly when some \(z\in E\) satisfies
\[
 \lambda(y)=\langle\partial^*\lambda,z\rangle
                 \qquad(\lambda\in Y_{U_1}).
\]
Indeed, evaluation at \(y\) on \(\Span(Y_{U_1})\) factors through
\(\partial^*\) exactly when it vanishes on \(Z_{U_1}\).
Extend the resulting functional to \(E^*\) to obtain \(z\).
The lift \(\iota(z)g\) now matches every listed vector.

The lift \(g\) acts on individual probes by
\[
 (\lambda,t)\longmapsto
 (h\lambda,t+\langle h\lambda,b(g)\rangle),
 \qquad \lambda\in Y_{U_0},\quad t\in\F_\ell .
\]
Here \(h\lambda=\lambda\circ h^{-1}\). The cocycle identity gives
the composition rule. Changing the lift as above changes the
increment by \(-\langle\partial^*(h\lambda),z\rangle\), which
need not vanish on a single probe. Mark the graph \(t=\lambda(v_i)\)
on side \(i\), transport it to the other graph and project to \(B\).
For a fixed root \(U_0\) the action factors through
\(\mathcal H_{U_0}/\iota(U_0^\perp)\) since
\(\partial^*\lambda\in U_0\) for every listed probe.
The kernel over the base has size \(|U_0|\), regardless of
faithfulness on the graph. Generate the invisible translations
on the individual off-root coordinates. The orbits of those
translations, together with the base action of \eqref{glue:detect},
give a faithful representation of the quotient.

In an incoming coset \(rL\) find a lift \(q\) with \(\pi q\in rL\)
carrying the specified root to its image. If none exists return
the empty entry. Work on the source root with
\(\pi^{-1}L\cap\mathcal H_{U_0}\), pulling the target back to
\(b(q^{-1})+q^{-1}v_j\). Project the entire graph transporter
and multiply by \(\pi q\) on the left. These comparisons satisfy
\eqref{act:rectlaw} by composition with the middle witness inverted.
Use \cref{act:rectangle} on the roots. One translation must work
for all listed functionals at a fixed root. Different roots may
use different translations, so this tests exactly the annihilator
of their sum \(Z\).

If the answer is empty, reject. Otherwise let \(g_0\) be any lift
of the returned base representative, and \(B'\) the full projected
source stabilizer. Reset the target to
\begin{equation}\label{glue:reset}
        [g_0^{-1}(w-b(g_0))]\in M .
\end{equation}
The restriction of \(\bar b\) to \(B'\) takes values in \(M\).
For an explicit presentation of \(Z^\perp\), use one shared
variable \(y\in D\) and one private \(u_R\in E\) per root, imposing
\(\lambda(y)=(\partial^*\lambda)(u_R)\) for all the selected
root--functional pairs. Projection of the nullspace gives a
spanning list \(y_j\). An operator \(A\) known to descend to
\(M\) induces zero exactly when every system
\(\partial x_j=Ay_j\) is consistent. This avoids enumerating \(M\).
For instance, apply this test to \(g-1\) on generators of the
stable derived subgroup of \(B'\). It tests solubility of the
image on \(M\). A negative result would only rule out the
soluble-image shortcut. We use one solver for both cases.

\paragraph{A common correction for all ternary rows.}
Restrict \(B'\) as in \cref{act:triple}. In each specified test
let \(\Delta=(s_1-1)(s_2-1)(s_3-1)\), in this order. Denote the
operators on \(E,D\) by \(\Delta_E,\Delta_D\). By \cref{act:place}
and the averaging in \cref{glue:roots} take a common conjugate with
good batches \(G_+\), including the permanent batch with zero space,
of density at least \(2^{-h}\). The three maps fix each good index
and
\begin{equation}\label{glue:good}
         (\Delta_E x)_i=0\qquad(i\in G_+,\ x\in E).
\end{equation}
The vanishing in \eqref{glue:good} concerns only the good coordinates.
To pass to the full residual quotient, we use \(3(2h+1)\le a\) and
the fact that a multiplication relation involves at most three batches.

Choose \(\Sigma,\mathcal R_i\) by \cref{glue:onerow}.
By \cref{glue:force}, following the two histories gives
\[
 x|_{G_+\cup\Sigma}=0,\quad(\partial x)|_{\mathcal R_i}=0
           \quad\Longrightarrow\quad x_i=0 .
\]
Thus the coordinate map \(x\mapsto x_i\) factors through
\(x\mapsto (x|_{G_+\cup\Sigma},(\partial x)|_{\mathcal R_i})\).
Extending this factorization linearly to the product of the two
codomains and setting the first argument to zero gives
\(B_i:D\to K_i\) supported on \(\mathcal R_i\). We choose \(B_i\)
once for each batch, independently of the row being corrected.
For \(B_*=(B_i)_i\) we have \(B_*\partial x=x\) whenever
\(x|_{G_+\cup\Sigma}=0\). Moreover
\((1-\partial B_*)^*\lambda=\lambda-B_*^*\partial^*\lambda\).
Consequently \(P=1-\partial B_*\) satisfies
\begin{equation}\label{glue:cancel}
 P\partial x=0\quad\text{if }x|_{G_+\cup\Sigma}=0,\qquad
 P^*\lambda=\lambda\quad(\lambda\in\ker\partial^*).
\end{equation}
Neither idempotence nor equivariance of \(P\) is required.

Write a relation \(\lambda\in\ker\partial^*\) as a sum of its
row parts \(\lambda_J\), and let \(\mu_J=P^*\lambda_J\).
They sum to \(\lambda\) by the second identity in \eqref{glue:cancel}.
Choosing the maps anew for each row would lose this cancellation.
By the first identity, \(\partial^*\mu_J\) is supported on
\(G_+\cup\Sigma\). Each \(\mu_J\) uses at most
\(1+3(2h+1)\) rows, since \(\partial^*\lambda_J\) meets at most
three batches.

On the dual, the transpose \(\Delta_D^\top\) uses inverse group
elements in reverse order. Equivariance gives
\(\partial^*\Delta_D^\top=\Delta_E^\top\partial^*\).
Let \(F\) consist of the at most eight terms of the dual group
expansion. By \eqref{glue:good}, the boundaries of all
\(\Delta_D^\top\mu_J\) are supported on the same \(F\Sigma\),
of size at most \(8h\). Each transformed part occupies at most
\(8(1+a)\) rows. For \(U_0=\bigoplus_{i\in F\Sigma}K_i^*\) they
therefore belong to the same \(Y_{U_0}\). Individual boundaries
can be nonzero. Their sum has boundary zero, so
\begin{equation}\label{glue:annihilate}
  \Delta_D^\top\lambda=\sum_J\Delta_D^\top\mu_J
             \in Z_{U_0}\subseteq Z .
\end{equation}
For \(m\in Z^\perp\), pairing \(\Delta_D m\) with any
\(\lambda\in\ker\partial^*\) gives zero. Thus \(\Delta_D m\in
\partial E\), proving \(\Delta M=0\). The lists were fixed before
restriction, so invariance undoes the common conjugation.

\paragraph{Lifting the residual coset.}
Apply \cref{act:triple} to \eqref{glue:reset} on the whole surviving
group. Solubility of an ambient action is unnecessary. To lift
a residual solution, choose any lift \(g\) and solve
\[
         \partial x=b(g_0g)-w,\qquad
         \text{and return }u\iota(x)g_0g .
\]
By \eqref{glue:cocycle} this is equivalent to \eqref{glue:offset}
in left coordinates. The reset ensures solvability. Conversely
any common solution passes the root comparisons and the residual
equation. It suffices to lift the representative and its translates
by the projected generators as in \cref{sec:layers}. Include the shifts
from a basis of \(\ker\partial\), which generates additively
because the field is prime. The procedure returns the full coset
even for a noninjective projection.

\subsection{Simple factors and pair consistency}\label{glue:walks}
Let the $K_v$ be direct products of nonabelian simple groups. Make each
simple factor $T_x$ a position $x$. A base map $h$ permutes the positions
unambiguously, since lifts differ by inner automorphisms. At fixed $h$,
the choices at $x$ are the conjugation maps $\lambda_x:T_x\to T_{hx}$
of one lift followed by an arbitrary inner automorphism.
They are independent and determine a unique lift modulo $W$ by centerlessness.

Each $L_J$ projects fully onto every batch, so by \cref{fac:diagonal}
it is a product of diagonal blocks, each meeting each batch at most
once. Relative to a legal lift every common block gives a bijection
between choices at its positions. Indeed, if the source and target
diagonals are given by $f:T_x\to T_y$ and $f'$ respectively,
$\lambda_y f=f'\lambda_x$ identifies the two correcting inner
automorphisms, hence the correcting elements.
Different rows may impose different bijections on the same pair.

\paragraph{One closure rule.}
For every ordered pair $x,y$ keep a relation $R_{xy}$ on triples $(h,a,b)$
of a base map and choices at the two endpoints. Require $a=b$ for $x=y$.
Initially impose all row projections on the pair. Update simultaneously by retaining a triple precisely when
\begin{equation}\label{glue:consistency}
 \text{for every }z\text{ there exists }c\text{ with }
 (h,a,c)\in R_{xz}\quad\text{and}\quad(h,c,b)\in R_{zy}.
\end{equation}
Any common lift survives. At stability require $h$ to lie in the projection
of every $R_{xx}$.

These conditions suffice. Fix such an $h$. In each connected component
of the bijection graph choose a root $x$ and a surviving $(h,a,a)$.
By \eqref{glue:consistency} at $(x,x)$ there is a choice $b$ at every $y$
with $(h,a,b)\in R_{xy}$. Within this component it is unique. Induct on
distance from $x$, using the predecessor as $z$ and the edge bijection to
$y$. Now take \emph{any} neighbor as $z$. Uniqueness forces the same
values, so every edge holds, including all parallel and nontree edges.
An isolated vertex needs only its root value.

\paragraph{Constraints on the base map.}
Let \(P\) be the set of simple positions. For \(i\in P\) put
\(N_{-i}=\iota(\prod_{j\ne i}T_j)\) and let \(\mathcal X_i=Y/N_{-i}\)
be the orbit set with owner \(i\). For \(i\) in batch \(v\) mark
\(i\) by \(N_{-i}y_v\). Lifts act on \(\mathcal X=\coprod_i\mathcal X_i\)
by \(g(N_{-i}y)=N_{-gi}gy\) since \(gN_{-i}g^{-1}=N_{-gi}\). Tabulate each orbit partition once
with the single-coordinate generators outside \(i\).

A kernel element \(\iota(t)\) fixes the mark exactly when \(t_i=1\).
Indeed if \(\iota(t)y_v=\iota(b)y_v\) with \(b_i=1\),
then \eqref{glue:detect} gives equality on batch \(v\).
Conversely, \(t_i=1\) gives \(\iota(t)\in N_{-i}\).
Apply this to the quotient of two lifts of the same base.
Their marks agree precisely when their choices at \(i\) agree.

Store the base coset \(C_s(i,j;x,y)\) for given endpoint marks
at round \(s\), permitting the empty set. Initially transport
the ordered pair of marks, obtaining \(rW_0\) or failure.
For coincident endpoints the two prescribed marks must coincide.
For each row seek a lift in \(rW_0\) with the \emph{same} projection
\(g\). The common variable in the restricted row problem is
\(\pi(r)^{-1}g\in\pi(W_0)\). The row family includes the empty row,
so an answer always witnesses membership in this image.
Apply the row projection procedure on this actual image, using the
restricted cover of \(W_0\), and multiply back by \(\pi(r)\).

Reading only the preceding table, \eqref{glue:consistency} becomes
\begin{equation}\label{glue:grid}
\begin{aligned}
 C_{s+1}(i,j;x,y)&=C_s(i,j;x,y)\cap\bigcap_k\bigcup_{\ell} V_{k\ell},\\
 V_{k\ell}&=\bigcup_{z\in \mathcal X_\ell}
   \bigl(C_s(i,k;x,z)\cap C_s(k,j;z,y)\bigr).
\end{aligned}
\end{equation}
Here a base maps every \(k\) to a unique \(\ell\) and permutes
the positions. Both halves of a witness use one middle mark.
The matrix with entries \(C_s(i,j;x,y)\cap V_{k\ell}\) satisfies
\eqref{act:rectlaw}. To see this, represent endpoint choices
by lifts. At step zero the ternary rule is the row rule.
For \(pq^{-1}r\), when \(r\) inserts position \(k\), insert
\(q^{-1}rk\) in the other two comparisons. Compose the three
middle lifts by the same ternary product. The result works
in both halves. This proves the rule inductively, requiring
the joined positions to agree across witnesses, while the
three marks there may differ. The rule with fixed endpoints
also makes each nonempty union for a prescribed owner a coset.
Merge it by \cref{pre:merge}, then intersect with the old entry
and with the requested coset. Thus at most \(|\mathcal X|+2\) intersections
per query suffice for \cref{act:rectangle}.

Intersect two cosets by acting on the square of a faithful base
set, coloring its diagonal. A pair preserves the diagonal
exactly when its entries agree. Each intersection uses two
copies of the original action and returns to one. Finally apply
the same coverage test to the diagonal entries, allowing all
marks at the specified target position. Work inside \(\pi(\mathcal H)\)
also when \(P\) is empty.

For a bound on the number of rounds, separate the source and
target position pairs and lift each relation to triples in
\(\mathcal H^3\) giving the base and the two endpoint choices.
The ternary rule makes each such preimage an empty set or a
coset, so a strict change at least halves its size or empties
it. These preimages serve only for counting. Put
\(S_*=\max(n+4,n^c)\). There are at most \(ncd\le S_*^3\)
positions. Since the auxiliary set never grows,
\(|\mathcal X|\le |P||Y|\le S_*^4\).
The initial order bound gives \(\log|\mathcal H|\le S_*^4\).
Consequently we may take
\begin{equation}\label{glue:gridprice}
 s_*=|P|^4(3S_*^4+1)\le S_*^{17},\qquad
 (1+s_*)|P|^2|\mathcal X|^2+1\le S_*^{32}
\end{equation}
rounds and total matrix searches respectively.

\paragraph{The fiber over an admissible base map.}
Fix any lift. The right corrections allowed on a row form
\(b_J L_J\). A homogeneous change \(x\) works if some \(y,yx\)
both work. For a pair projection enumerate the row and the two
endpoint batches, padding by identities elsewhere. This uses
at most \(n^{5c}\) tuples per row and prescribed pair, before
charging the row tests. Read coincident endpoints from the same
tuple. Remove any value lacking support at another position
until stable. At most \(L=\sum_i|T_i|\) passes suffice.

Pin one value and repeat this deletion. If the old domains
admit a solution and every new domain is nonempty, the pinned
component is forced by its paths. Stability checks all its
edges, so splice this component into the old solution.
The feasibility hypothesis matters. Pinning an isolated position
leaves all domains of a disjoint two-color odd cycle nonempty.
Keep each accepted pin when choosing the next one, and verify
the final assignment. For the homogeneous kernel try each tagged
value once, preferring identity elsewhere. A solution restricted
to its pinned component and extended by identity still works.
Uniqueness there and the identity preference recover it.
After verification and deduplication these at most
\(L\le\sum_v|K_v|\) single-component changes generate the kernel.
Recover the projected coset by the lift rule of \cref{sec:layers}.

\subsection{The kernel of an intermediate quotient}\label{glue:kernels}

Write $\Xi(G)$ for the sum of the log orders of the nonabelian
composition factors of $G$, with multiplicity. It is additive on
extensions and monotone on sections. Indeed, intersect a composition
series with a subgroup. Each resulting factor embeds in the original
one, so a cyclic factor still contributes zero and every other
contribution is bounded by the original log order.

\begin{lemma}[Intermediate groups]\label{glue:base}
In each current base $U/V$ the kernel $K'$ over the original base
satisfies
\begin{equation}\label{glue:order}
 \log|K'|\le\sum_{v\in Z_*}\log|K_v^0|\le cd^2 .
\end{equation}
For every section of $K'$ isomorphic to a product of nonabelian
simple groups $T_i$ we have
\begin{equation}\label{fac:z12b}
 \sum_i\log|T_i|\le\Xi(K')\le2cd .
\end{equation}
\end{lemma}
\begin{proof}
The root batches control the order of the kernel. The sharper
estimate for \(\Xi\) follows by counting the points in the support
of each simple component, with multiplicity across the layers.

First consider the homogeneous row solution \(D_A\) of any
system \(A\) that retains the batch implications. It satisfies
\begin{equation}\label{glue:charge}
  |T|\Xi(D_A)\le 2\sum_{x\in T}\log|K_{v(x)}|,
  \qquad x\in B_{v(x)},\quad K_0=1.
\end{equation}
For an elementary abelian leaf the left side vanishes. At a
simple leaf, the bijections in \cref{glue:walks} give
\(D_A=\prod_C D_C\) over connected components. Cycles can
restrict the root values, but projection of \(D_C\) to any of its
positions is injective. Ignore components with \(D_C=1\), which cost
nothing. A nonidentity element supported on one remaining \(C\) is
nontrivial at exactly the batches meeting \(C\). If \(x\) is in their union,
at least one of \(y,x*y\) is in the union for each \(y\), by
\cref{glue:force}. Hence it has at least \(|T|/2\) points.
All components meeting one batch inject jointly into its group,
using disjoint positions. Count their log orders over points
to obtain \eqref{glue:charge} even for unequal batch sizes.

A unary restriction preserves \(D_A\) up to isomorphism and
can only decrease the right side. At a split the image of
\(D_A\) lies in the coarse solution group and the kernel is
the fine homogeneous solution group. Add the two induction
bounds using subgroup monotonicity and the product formula
for each coordinate order. This proves \eqref{glue:charge}
even before full projections are obtained.

Put \(b_i=\log|K_i^0|\). At entry to each call maintain
\begin{equation}\label{glue:reserve}
\begin{aligned}
 \log|K'|+\sum_{i\in Z_*}\log|K_i|
    &\le\sum_{i\in Z_*} b_i,\\
 |T|\Xi(K')+2\sum_{x\in T}\log|K_{v(x)}|
    &\le2\sum_{x\in T} b_{v(x)} .
\end{aligned}
\end{equation}
Both hold initially, on restriction and on entering the coarse
call. At entry to the fine call the extra kernel over the old
base is the \emph{whole} coarse homogeneous solution. Its
order is bounded by the product of the coarse root orders
by \cref{glue:countroots,glue:force}, regardless of the length
of \(Z_*\). Its \(\Xi\) is bounded by \eqref{glue:charge}.
The image of the new \(K'\) is contained in the old \(K'\).
Adding these costs leaves the fine coordinate terms in
\eqref{glue:reserve}. This also applies at the return of a
terminal solution. Since \(b_i\le cd\) and \(|Z_*|\le d\),
the two estimates follow. The argument uses the structure
of the new kernel only at a solution step.
\end{proof}

\subsection{Returning to the multiplication table}\label{sec:return}

\begin{proof}[Completion of the proof of \cref{glue:main}]
At \(W=1\) a single bijection on \(T\) passes all row tests.
Given \(x,y\in T\), the three points \(x,y,x*y\) use at most
three external batches. The test on their union proves the
product identity. Likewise a row containing a point proves
its unary colors. Conversely an isomorphism preserving all
current names and colors restricts to every generated row.
Thus these tests are exact. This converse to the local
reduction requires a common map without independent row
corrections. Higher-arity colors, if postponed, still require
their own test. Retain the whole coset until that test and
any further auxiliary constraints have been imposed.

Project the generators and translate only the representative.
On the point action alone the doubling argument of \cref{pre:output}
gives at most \(b_n(b_n+1)\) generators. It requires the generating
list and a membership test.

The size estimates and bounded nesting in \cref{sec:budget}
give $2^{O(d^2/z)}$ work by \cref{act:transport} and Lemmas~\labelcref{act:triple} and~\labelcref{act:records}.
A transcript may check
each concrete local action, quotient, row kernel, flag and coset,
then the final graph. In \eqref{glue:dual} any supplied invariant
sublists still require solving both the detected equations and
the entire residual module. Omitting a test cannot certify
infeasibility.
\end{proof}

\section{Composition factors of table actions}\label{sec:factors}
The order of an automorphism group can be as large as
\(2^{\Theta((\log |Q|)^2)}\). For the extension problem the relevant
quantity is the contribution of its nonabelian composition factors.
Let \(\mathcal C(J)\) be the multiset of these factors, and let
\(w(T)\) be the weight in \cref{thm:weight}. Then
\begin{equation}\label{fac:weight}
 \Omega(J)=\sum_{T\in\mathcal C(J)} w(T)
 \le\sum_{T\in\mathcal C(J)}\log|T|=\Xi(J)\le\log|J|.
\end{equation}
Both sums are additive on extensions. A nonidentity automorphism
moves at least half of \(Q\). This fact gives a bound on \(\Omega\)
by averaging over points, while a bound on \(\Xi\) also requires
control of the individual factor orders.

Let \(\Lambda\) sum \(\lambda(T)=\min\{\log|T|,3\log\mu(T)\}\)
over the same factors. For \(W=\Lambda,\Omega\) put
\(W^+(J)=W(J)+\log|J|-\Xi(J)\), counting cyclic factors at log order.
The weights are additive and bounded by \(\log|J|\).
Only \(\Xi\) is used monotonically on sections (\cref{glue:kernels}).
We bound \(x=\Xi(K)\) in \cref{fac:kill} by \eqref{fac:h29}.

\subsection{Primitive permutation groups and simple factors}\label{fac:inputs}
By \cite[Theorem 1.1]{Maroti02}, a faithful primitive group \(J\)
of degree \(m>1\) satisfies at least one of the following.
\begin{enumerate}
\item \(m\le24\), covering Mar\'oti's Mathieu actions.
\item For some \(l,r\) with \(r\ge1,\ 2^r\le m\), \(J\) has a normal
copy of \(\Alt(l)^r\) and a map to \(\Sym(r)\) with kernel embedding in
\(\Sym(l)^r\). Indeed in the product case \(m=\binom{l}{k}^r\)
and the top projection of the wreath product works.
\item \(\log|J|\le(1+\log m)\log m\).
\end{enumerate}

For nonabelian simple \(T\), \(\mu(T)\) is its least faithful
transitive degree by simplicity. Thus \cite[Lemma 2.6]{JaikinPyber11}
gives \(|\operatorname{Out}(T)|\le\mu(T)\). In the permutation and
socle arguments we use only \(|\Aut(T)|\le|T|^2\) and
\(\Xi(\operatorname{Out}(T))\le\log\mu(T)\).

For primitive linear groups we use only the index and degree
estimates of \cref{lin:primitive}(i). Their proof in
Appendix~\ref{app:primitive} is independent of the weight bound below.

\begin{theorem}[Weight bound]\label{fac:mass}
Put \(c_1=9/2\) and \(C_{\rm tab}=\tfrac83 c_1=12\).
For any quasigroup \(Q\) of order \(n\) and \(J\le\Aut(Q)\),
\(\Omega(J)\le C_{\rm tab}\log n\). For subgroups of the
autotopism or paratopism group twice this bound suffices.
\end{theorem}

\begin{lemma}[Permutation and linear actions]\label{fac:ambient}
For \(J\le\Sym(m)\), \(m\ge1\), both \(\Omega^+(J)\) and
\(\Lambda^+(J)\) are at most \(2(m-1)\).
For \(J\le\GL(E)\) over a prime field, \(L=\log|E|>0\),
one has \(\Lambda(J)\le c_1L-2\). If \(J\) is soluble and
irreducible, then \(\log|J|\le\min\{4L-2,5L-4\}\).
\end{lemma}
\begin{proof}
In a subgroup of a product the kernel on the first \(i-1\) coordinates
projects normally into the original image at \(i\). Additivity bounds
either weight by the sum over the coordinate images.
Induct on orbits and then on blocks. For \(b\) blocks the bound is
\(2(b-1)+2\sum_B(|B|-1)=2(m-1)\).
For \(m\le4\) use \(m!\le4^{m-1}\). For \(m\ge5\) a primitive
group not containing \(\Alt(m)\) has order less than
\(3^m\le4^{m-1}\) by \cite[Corollary 1.2]{Maroti02}.
If it contains \(\Alt(m)\), the two costs are at most \(m+1\)
and \(3\log m+1\), both at most \(2(m-1)\) for \(m\ge5\).

In the linear case splitting at a proper invariant subspace leaves
an abelian kernel of shears, of zero \(\Lambda\)-weight. For an
irreducible imprimitive group take a permuted direct decomposition.
Each block stabilizer acts irreducibly on its block, since translating
an invariant subspace gives a direct sum invariant under the group.
The block kernel projects normally into each such image.
For soluble irreducible groups the same block argument applies
to log order. In both inductions, saving two bits on each of the
\(b\) blocks pays \(2(b-1)\) for their permutation and leaves two.

Now let \(J\) be primitive. If \(4|J|\le|E|^4\), then
\(\Lambda(J)\le\log|J|\le4L-2\).
Otherwise \cref{lin:primitive}(i) gives \(L\ge4\) and a normal
quasisimple \(D\triangleleft J\). Thus \(J\) is insoluble.
For \(T=D/Z(D)\) we have \(\mu(T)\le |E|\) and
\([J:D]\mu(T)\le |E|^2\), whence
\[
 \Lambda(J)\le\log[J:D]+3\log\mu(T)
 \le 2L+2\log\mu(T)\le4L\le c_1L-2 .
\]
For soluble irreducible \(J\), the resulting \(4L-2\) bound gives
\(5L-4\) when \(|E|\ge4\). For \(|E|<4\) a single basis vector
determines each operator, so \(\log|J|\le L\le5L-4\).
\end{proof}

\paragraph{Two projection orders.}
For $H\le D=\prod_i T_i$ write $A_i,B_i$ for the projections to $T_i$
of the elements supported in $[1,i]$ and $[i,s]$, respectively,
where $s$ is the number of factors. Taking successive kernels from
either end, and commutators on the overlap, gives
\begin{equation}\label{fac:overlap}
 \prod_i[T_i:A_i]=\prod_i[T_i:B_i]=[D:H],
 \qquad [A_i,B_i]\le H\cap T_i .
\end{equation}

\begin{lemma}[Diagonal factors]\label{fac:diagonal}
A subgroup projecting onto every factor of a product of nonabelian
simple groups is a product of full diagonals on disjoint sets of factors.
\end{lemma}
\begin{proof}
Adjoin one coordinate at a time. The kernel on earlier coordinates
projects to a normal subgroup of the new simple group. If full, the
new coordinate is independent. Otherwise the earlier product maps
onto it. Exactly one factor maps onto it, since the images are normal
and commute. This map is an isomorphism.
\end{proof}

\begin{lemma}[A soluble transitive normal subgroup]\label{fac:transitive}
Let $G\le\Sym(m)$ have a soluble transitive normal subgroup $R$,
with $G/R$ a direct product of nonabelian simple groups. Then
$\Lambda(G/R)\le c_1\log m$.
\end{lemma}
\begin{proof}
Induct on $m$, the case $m=1$ being immediate. Take a smallest
nonsingleton block $\Delta$, possibly the whole set. Let $k=|\Delta|$,
$K$ the kernel on blocks and $N=K\cap R$. The action on blocks
charges $G/KR$ at most $c_1\log(m/k)$ by induction. We must charge
$K/N$, a product of some of the simple factors, at most $c_1\log k$.

Write $K^\Delta$ for the induced group on $\Delta$. We have
$K^\Delta/N^\Delta\simeq K/N$. Indeed, the kernels on individual
blocks are normal in $K$ and conjugate by $R$, which acts trivially
on $K/N$. They have identical images there. This common image is
a product of simple factors, hence perfect. Taking the iterated
commutator over all blocks preserves the image but gives a subgroup
of the trivial intersection.

The block stabilizer induces a primitive group on $\Delta$.
If $N^\Delta\ne1$, take a minimal nontrivial normal subgroup of
that primitive group contained in $N^\Delta$. It is elementary
abelian by solubility, transitive by primitivity and hence regular.
For $k=p^a$, the stabilizer action modulo this subgroup embeds in
$\GL_a(p)$ by conjugation, giving the bound by \cref{fac:ambient} applied to the image of
$K^\Delta$ modulo this elementary abelian group. Its quotient
$K^\Delta/N^\Delta$ can only cost less.
If $N^\Delta=1$, then $K^\Delta$ centralizes the transitive action
of the setwise stabilizer of $\Delta$ in $R$, since commutators
lie in $N$. An element of this centralizer is determined by the
image of one point, so $|K^\Delta|\le k$.
\end{proof}

\subsection{Counting the factors that move a point}\label{fac:lifts}
Let \(D=\prod_i T_i\) with \(T_i\) nonabelian simple. For \(H\le D\),
\begin{equation}\label{fac:missing}
 \sum_{T_i\not\le H}\lambda(T_i)\le3\log[D:H].
\end{equation}
Indeed \(A_i,B_i\) are normal in the projection of \(H\) to \(T_i\).
For a missing \(T_i\) they cannot both be full by \eqref{fac:overlap}
and perfection. If one is full, the other is trivial by simplicity.
Otherwise both indices are at least \(\mu(T_i)\). Thus the sum of
their log indices is at least \(\tfrac23\lambda(T_i)\) in either case.
Sum over \(i\) and use \eqref{fac:overlap}.

\begin{proposition}[Simple products over a soluble kernel]\label{fac:product}
If \(J\le\Aut(Q)\) maps onto \(D\) by \(\pi\) with soluble kernel \(R\),
then \(\Lambda(D)\le\tfrac43c_1\log n\).
\end{proposition}
\begin{proof}
Let \(P_i\) be the last derived subgroup of \(E_i=\pi^{-1}(T_i)\).
It maps onto \(T_i\) by perfection. Mark \(i\) at \(x\) if \(P_i\)
moves \(x\). Its fixed set \(F_i\) has size at most \(n/2\).
Indeed for any moved \(x\), \(F_i\) and \(x*F_i\) are disjoint,
since fixing \(y,x*y\) forces \(x\).

Put \(B=Rx\) and \(H=\pi(J_x)\). A mark is \emph{retained} if
\(T_i\le H\), \emph{missing} otherwise. A retained mark forces
\(|F_i|\le n/4\). Indeed \(E_i\cap J_x\) maps onto \(T_i\),
so its last derived subgroup does too and lies in \((P_i)_x\).
This nontrivial stabilizer fixes both \(F_i\) and \(x*F_i\)
pointwise, hence \(2|F_i|\le n/2\).

Let \(L\) be the preimage of the product of all \(T_i\le H\).
It preserves \(B\) since \(L\le RJ_x\). For its kernel \(N\) on
\(B\), \(\pi(N)\triangleleft\pi(L)\) is a subproduct.
For each factor therein \(N\cap E_i\triangleleft E_i\) maps onto
\(T_i\), so \(E_i/(N\cap E_i)\) is an image of \(R\).
Thus \(P_i\le N\), precluding a mark. The remaining factors give
\(L^B/R^B\), of weight at most \(c_1\log|B|\) by
\cref{fac:transitive} since \(R^B\) is soluble and transitive.

Charge \(2\lambda(T_i)\) per missing mark and
\(\tfrac43\lambda(T_i)\) per retained mark. Each factor contributes
at least \(\lambda(T_i)\) on average. It marks at least three
quarters of the points if ever retained, and at least half otherwise.
By \eqref{fac:missing} the total at \(x\) is at most
\(6\log[D:H]+\tfrac43 c_1\log|B|\le\tfrac43 c_1\log n\),
as \([D:H]\,|B|=[J:RJ_x][RJ_x:J_x]=|Jx|\).
\end{proof}

\begin{proof}[Proof of \cref{fac:mass}]
Let \(G\le\Aut(Q)\), \(R=\rad G\) and \(S=\soc(G/R)=\prod_{i=1}^b T_i\).
If \(G=R\) the weight is zero. Otherwise \(C_{G/R}(S)=1\), as a
minimal normal subgroup there would lie in \(Z(S)\). Modulo \(S\) the kernel on
factors embeds in \(\prod_i\operatorname{Out}(T_i)\).
Use monotonicity of \(\Xi\) on this kernel and \cref{fac:ambient}
on the permutation image to obtain
\[
 \Omega(G)\le\sum_i\bigl(w(T_i)+\Xi(\operatorname{Out}(T_i))+2\bigr).
\]

In each \(T=T_i\) choose a simple product \(D_i\) so that
\(2\Lambda(D_i)\) pays the summand. For nonalternating \(T\) keep
\(T\) itself. A nontrivial cyclic subgroup gives
\(|T|\ge2\mu(T)\), so \(2\log\mu(T)+2\le2\lambda(T)\).
For \(T=\Alt(l)\), \(\mu(T)=l\) by order. Partition the letters
into blocks of five, adding any remainder to the last block.
Take the product of their alternating groups. For \(5\le b\le9\),
\(b\le3\log b\) by concavity and \(b\le\log|\Alt(b)|\).
Hence \(l+\log l+2\le2l\le2\Lambda(D_i)\).
Apply \cref{fac:product} to the full preimage of \(D=\prod_iD_i\)
in \(G\). Thus \(\Omega(G)\le2\Lambda(D)\le\tfrac83c_1\log n\)
without lifting \(D\) as a subgroup.
Applying this to an additive table gives the full linear
\(\Omega\)-bound \(C_{\rm tab}L\) using only the linear
\(\Lambda\)-bound.

On the \(n^2\) cells use the product of Krape\v{z} and
Petri\'c \cite[(3.2)--(3.3)]{Smith20}
\[
 (a,b)\ast(c,d)=(u,v)
 \quad\Longleftrightarrow\quad Q(a,d)=Q(u,b)=Q(c,v).
\]
Cycling the cells gives both divisions. Autotopisms act faithfully
by their first two components, which determine the symbol map.
Conversely a product-form cell isomorphism recovers that map by
fixing \(b\) and using the column bijection. We need no converse for
arbitrary cell bijections. Permuting roles adds a soluble quotient,
even at \(n=1\).
\end{proof}

\subsection{Removing nonabelian factors}\label{fac:consequences}
To apply \cref{thm:weight} in \cref{glue:base}, suppose
\(\log|T|\le b\) for all \(T\in\mathcal C(K)\). Then
\begin{equation}\label{fac:h29}
 \Xi(K)\le 5\sqrt b\,\Omega(K).
\end{equation}
In fact \(\log |T|\le25 w(T)^2\). Use the factorial bound in
alternating type. Otherwise apply \cref{fac:inputs} to the faithful
primitive action of degree \(m=\mu(T)\). For \(m\le24\) use \(m!\).
In the product case \(r<2^r\le m\), so the top action is trivial.
Some base projection is faithful. Thus \(l\ge m\), and for \(m>24\)
the normal alternating power is nontrivial. It equals \(T\), forcing
alternating type. The remaining order bound suffices directly.
Now sum \(\log |T|\le 5\sqrt b\,w(T)\).

The search caps all nonabelian simple \emph{sections}. This bound
passes to sections and extensions. Indeed, if \(N\triangleleft G\)
and \(H\le G\) maps onto a simple group, \(H\cap N\) maps onto it
or the map factors through \(HN/N\). Thus products of batch groups
take the maximum cap.

\begin{lemma}[Reduction to a soluble kernel]\label{fac:kill}
For \(K\triangleleft G\) put \(x=\Xi(K)\). Let \(G\) be a permutation
group or a quotient of one, with \(K\) given by generators.
One can find a normal subgroup \(J\) with \(K\cap J\) soluble and
\begin{equation}\label{fac:index}
       \log [G:J]\le x(2+\log(2+x))
\end{equation}
and list its cosets in time polynomial in the input size and
\(2^{x(2+\log(2+x))}\).
\end{lemma}
\begin{proof}
Put \(R=\rad K\), \(S=\soc(K/R)=\prod_{i=1}^r T_i\) and
\(J/R=C_{G/R}(S)\). Since \(C_{K/R}(S)=1\), we have \(J\cap K=R\).
Conjugation gives \([G:J]\le r!\prod_i|T_i|^2\) by \cref{fac:inputs}.
Now \(r\le\log|S|\le x\) gives \eqref{fac:index}, including \(x=0\).
For computing \(R,S,J/R\) see
\cite[problems P16(i), P15(i), P6(i)]{KantorLuks90}.

In fact \(J/R=C_{G/R}(K/R)\), since \([J/R,K/R]\le C_{K/R}(S)=1\).
Any \(B\triangleleft G\) with \(B\cap K\) soluble satisfies
\([B,K]\le B\cap K\le R\), so \(B\le J\). For generators \(T\) of \(K\),
\begin{equation}\label{fac:test}
 g\in J \iff \langle[g,t]:t\in T\rangle^G\text{ is soluble}.
\end{equation}
Indeed membership puts these commutators in \(R\), and every soluble
normal subgroup of \(G\) in \(K\) lies in \(R\).
The normal closure is essential. For \(G=K=S_5\), \(g=(1\,2)\)
and \(T=\{g,(1\,2\,3\,4\,5)\}\), the commutators alone generate a
group of order three although \(g\notin J\).

Take a permutation cover \(\pi:\widehat G\twoheadrightarrow G\)
with kernel \(D\), possibly trivial. Form \(C=\langle[\hat g,\hat t]:t\in T\rangle^{\widehat G}\)
using arbitrary lifts of \(g,T\).
Normal closure and each derived step commute with \(\pi\), so
\eqref{fac:test} is equivalent to \(C^{(b)}\le D\), even for
insoluble \(D\). Indeed for a base of length \(v\) in degree \(m\ge1\),
\(|C|\le m^v<2^{b+1}\) with \(b=v(1+\lfloor\log m\rfloor)\),
so the derived series stabilizes by step \(b\).
For normal closure and
solubility in quotients see \cite[problems P3(i), P14(i)]{KantorLuks90}.

At each derived step normally close the pairwise commutators
of generators. Compute normal closures by conjugating and sifting,
retaining only generators that enlarge the subgroup. At most \(b\)
such additions are possible per closure. A matrix action prefix
gives its kernel generators by pointwise stabilization. With
\(h\) ambient generators and
\(r'=[G:J]=[\widehat G:\pi^{-1}J]\), traversal and Schreier recovery
use at most \(2h(r'+1)(r')^2\) polynomial-time pair tests, allowing
\(r'-1\) discoveries, one unsuccessful pass and recovery.
\end{proof}

\proofpart{linear}{Linear constraints and translations}
\section{Linear actions on tensor products}\label{sec:linear}

Let \(X,Y\) be representations of a finite group \(G\) over \(F=\F_p\),
each of dimension at most \(m\). On an invariant subquotient of
\(X\otimes_F Y\), solving \(c(g)=w\) for a cocycle \(c\) amounts
to transporting \(0\) to \(w\) under \(u\mapsto gu+c(g)\).
The orbit can have size \(p^{\Theta(m^2)}\). Under the hypotheses
of \cref{lin:tensor} we compute the full transporter in \(p^{O(m)}\)
time up to a polynomial in the explicit input length.

For one tensor this time bound also follows from Qiao and
Zhang~\cite[\S3.5, Definition~17 and Theorem~7.1]{QiaoZhang26}.
The faithful permutation action encodes \(G\), so only \(X\) and
\(Y\) contribute to their dimension parameter. Our proof also
bounds the number of recursive calls in \eqref{lin:calls}.

When the two actions share large simple factors we must compare
their natural modules for a \emph{specified} projective isomorphism.
An operator on one tensor factor need not descend to the subquotient.
We construct pairs that do descend and recover bilinear forms.
This gives the affine algorithm in \cref{act:triple}. The analysis
of natural modules also gives the reduction to vectors and covectors
in \cref{lin:pullback}.

Tensors and duals are over \(F\) unless specified. We count bits
with \(\log\) and field-size exponents with \(\log_p\), allowing a
fixed polynomial in the explicit input length. The radical filtration
for congruence follows \cite[\S4]{QiaoZhang26}.

\subsection{Reducing to the large linear factors}\label{lin:reduction}
The reduction isolates the large classical factors (\cref{lin:cut})
and constructs a filtration by tensor subquotients using ordered
triples from three families of difference operators (\cref{lin:filter}).
\subsubsection{Exact operations on a solution coset}\label{lin:ops}
A group is supplied on an explicit permutation domain, possibly
with additional representations given on the generators. We use
the polynomial-time permutation and quotient group operations of
\cite[Section 4]{KantorLuks90}, including normal closure, intersection
under normalization, centralizers under normalization, composition and
chief series, and the following two operations. For a specified class
$\Sigma$ of simple factors, $O_\Sigma(G)$ is the largest normal
subgroup with all factors in $\Sigma$, and $O^\Sigma(G)$ the smallest
normal subgroup with such a quotient. For all cyclic simple groups
the latter is the last derived subgroup used in \cref{fac:product}.
We also use a single prime order or a cutoff on orders. Specify
$\Sigma$ on the factor list of $G$. For a quotient
$\widehat G/D$ we give generators of $D\triangleleft\widehat G$
and of $\widehat G$, and represent elements by lifts.

For a point stabilizer chain, the orbit at each stage comes with
a word \(t_y\) taking the base point to \(y\). The next group must
be contained in the current group, fix the base point and contain
\(t_{sy}^{-1}s t_y\) for every generator \(s\) and every orbit point
\(y\). These conditions suffice by Schreier's lemma. With trivial
last group the orbit sizes therefore multiply to the group order.
Inserting a missing image requires repeating the affected tests,
but there are at most the square of the degree many entries.
Straight-line programs represent the words, and the chain compresses
the generators. The same sifting relations certify additional actions
by reduction to unique products of representatives. Placing an
enumerable action first in a disjoint union gives its kernel and lifts.
Here only vector spaces of dimension \(O(m)\) require enumeration.

Given membership in \(K\), traverse left cosets from \(K\) under
the \(l\) generators of \(H\) and their inverses. For \(st\in vK\)
retain \(v^{-1}st\in K\). With \(b\) reachable cosets these at most
\(2lb\) corrections generate \(H\cap K\) by word decomposition.
Check reachability and closure. The orbit size is
\(b=[H:H\cap K]\). Reaching \(aK\) gives \(H\cap aK\) within this
bound. The traversal uses neither \(K\le H\) nor normality.

\paragraph{Bounds for sifting and compression.}\label{lin:sift}
For a faithful base \(U\) on at most \(N\) points use one table \(T\).
At a point \(x\) try the identity first, then the entries fixing
the preceding prefix. With a match \(tx=gx\) continue with
\(t^{-1}g\). At failure insert the current remainder. The sum
over the base of the numbers of distinct images from eligible
entries increases at each insertion and is at most \(M=|U|N\).
Check the \(j\) input elements and all \(at\) with
\(a\in T\cup T^{-1},\ t\in\{1\}\cup T\).
When all pass, the filtered table at the next point also passes
its own product tests, since its products fix the first point
and the identity is tried first. Induct on the tail and then
on left multiplication of words. In \(g=th\), the tail \(h\)
lies in the next generated group, and \(at\) passes, hence
\(ag\) passes. This proves completeness without uniqueness
of the first-point images. For \(M>0\) there are at most \(M\)
rounds of \(j+2M(M+1)\) tests, including the final round,
since the identity already supplies an image at each level.
An empty faithful base gives the trivial group.

For a homomorphism to a group with a base of length \(l\) on
\(N'\) points one can instead keep just the target chain in
the source group \(G\), compressing by source membership at
each row. This uses at most \(lN'\) representatives and
\(2l\lfloor\log|G|\rfloor N'\) Schreier candidates, besides
the initial compression. The last group is the kernel.
Only image elements are guaranteed lifts. Lift a coset there
by lifting its representative and generators and adjoining
generators of the kernel. We need an explicit target action or
equivalent lifting data even if the source already acts faithfully.

\begin{lemma}[Affine equations on a flag, cf.~{\cite[Lemmas~3.5--3.6]{QiaoZhang26}}]\label{lin:affine}
Let $G$ act on an $F$-space $M$ and let
$c(gh)=c(g)+gc(h)$. The equation $c(g)=w$ can be solved first
on a quotient and then on the invariant kernel, with one call on each.
If $N\triangleleft G$ acts trivially on $M$, the equation reduces
to one on $G/N$ with values in $M/c(N)$. In each case one obtains the
entire coset of solutions, with polynomial overhead in the explicit
data and $p$.
\end{lemma}
\begin{proof}
The equation transports the affine origin to $w$ and can be checked
using affine matrices on the sifting relations. For simultaneous
passage to a group quotient with kernel \(N\) and a module quotient
by \(D\), require \(N\) to act trivially modulo \(D\) and
\(c(N)\subseteq D\). These conditions make both the action and
the equation independent of lifts. Given a quotient answer
$uJ$ modulo $D\le M$, solve on $J$ with target
$u^{-1}(w-c(u))\in D$. For a flag $(M_i)$ and a subquotient $U/W$,
the induced flag $((M_i\cap U)+W)/W$ has factors that are subquotients
of the old factors. This also splits a direct sum in any chosen order.

On $N$ the map $c$ is a homomorphism. Its image $E$ is the prime-field
span of the generator values and $c(gng^{-1})=gc(n)$.
Thus $c\bmod E$ descends to $G/N$. For a lifted solution $u$,
choose \(n\in N\) with \(c(n)=w-c(u)\) by a linear combination
and return \(nu\). For a lift \(h\) of each generator of the
quotient zero stabilizer left multiply by an element of \(N\)
with value \(-c(h)\). Realize each linear combination as a product
of powers in a fixed order. Commutativity is needed only in the image.
These adjusted lifts together with $\ker(c|_N)$ generate the exact
zero stabilizer. Compute the latter kernel one coordinate at a time
using the $p$ possible values.
\end{proof}

\subsubsection{Constructing the finite algebras}\label{lin:algebra}
The centers can be large, so we detail the bit bound
(see also \cite{Ronyai90}).
\begin{lemma}[Matrix units over finite fields]\label{lin:alglem}
For a unital $F$-algebra $\mathcal A$ of dimension $h$ given by structure
constants one can compute, in time polynomial in $p,h$, the radical $R$,
the quotient map and matrix units for
\begin{equation}\label{lin:wedderburn}
 \mathcal A/R\simeq\prod_j\operatorname{Mat}_{a_j}(K_j)
\end{equation}
with $K_j$ finite fields. If $\mathcal A$ acts faithfully in dimension
$M$, then $a_j[K_j:F]\le M$ for every $j$.
\end{lemma}
\begin{proof}
Existence follows from the radical theorem, Artin--Wedderburn and
the finite division ring theorem. On a faithful module every component
occurs on a composition flag. Otherwise a lift of its identity would
be strictly triangular along the flag and hence nilpotent, which is
impossible in the image. This proves \(a_j[K_j:F]\le M\).
Equivalently, for \(e=E_{11}\) in a simple quotient, there is
a vector \(v\) killed by no lift of \(e\). Otherwise successively
kill the current images of basis vectors by such lifts. Their
product lifts \(e\) and acts as zero. Fix one lift \(b\). For each
column \(x\) take a lift \(r_x\) of a matrix with first column \(x\).
The \(r_xbv\) are distinct since a nonzero difference of columns
can be sent to the first unit vector by left multiplication.

Return the zero algebra immediately. Let \(m_j\) be the
multiplicity of the simple module \(j\) in a composition flag
of the faithful module. Use the left regular module for an
algebra given by structure constants. These positive integers need not be computed. Starting with
$J_0=\mathcal A$, assume $J_i$ is the preimage of the components with
$p^i\mid m_j$. For \(x,y\in J_i\) and its representation \(L\), compute
\begin{equation}\label{lin:radical}
 [t^{p^i}]\det(1-tL_{xy})=
 -\sum_{p^i\mid m_j}(m_j/p^i)
  \operatorname{Tr}_{K_j/F}(\operatorname{tr}(x_jy_j)).
\end{equation}
Indeed the determinant along the composition flag contains the
simple determinants to powers \(m_j\). The omitted components
contribute one. Divide \(m_j\) by \(p^i\) in the integers before
reduction to \(F\). The \(p^i\)th power dilates degrees over \(F\).
Thus the coefficient
is bilinear and by nondegeneracy of both trace pairings its left kernel
is $J_{i+1}$. Numerical characteristic polynomials on basis pairs
suffice, taking both bases in \(J_i\). After
\(1+\lfloor\log_p M\rfloor\) rounds only \(R\) remains. A
composition flag certifies the formula and need never be computed.
The prime field matters. For example, replacing \(y\) by
\(y(xy)^{p-1}\in J_i\) preserves the determinant polynomial
because Frobenius fixes its coefficients. A direct proof by
first nonzero degrees must use \((1+u)^k=1+u^k\) as a polynomial
identity to conclude that \(k\) is a power of \(p\). Evaluation
only on the prime field would lose this information.

In the center of the quotient the solutions of $x^p=x$ form the
product of the prime subfields. For each basis element $x$, split the
current idempotents with $1-(x-c)^{p-1}$ for $c\in F$. Keep only
nonzero pieces. At most $h$ survive at once, and the final pieces
are precisely the simple components. Indeed a pair left together
would agree on the fixed subspace although each component identity
belongs to it. For each final \(e\) take the unital quotient by
\(\{x:ex=0\}\). The orthogonal idempotents sum to one, giving
a joint isomorphism. Read \(K\) as the center and the matrix
degree as the integer square root of the dimension over \(K\).
For \(M=h>0\), coefficient tests and splitting trials together
number at most \((1+\lfloor\log_p h\rfloor+p)h^2\).
The same two steps applied to
$K[t]/(f)$ factor a univariate polynomial over any represented
finite field $K$. Compute the minimal polynomial of $t$ over $K$ in
each residue field and determine multiplicities by division.
A common field containing two given fields can be obtained from any
field component of their tensor product over $F$.

Consider a simple component abstractly isomorphic to
$\operatorname{Mat}_b(K)$, $b>1$, and write $q=|K|$.
To find a nonzero singular element choose a noncentral $a$.
Test \(p\)-power Frobenius on \(K[a]\). A nonzero kernel element
is nilpotent. A nonscalar fixed element over \(F\) gives a
nonzero nonunit by subtracting a suitable prime-field scalar,
since \(X^p-X\) splits. Either is singular in the matrix algebra.
Otherwise Frobenius is injective and the only idempotents are
zero and one. Some power of any nonzero element is idempotent
and remains nonzero, so \(L=K[a]\) is a field of degree
\(r>1\) dividing \(b\).
If $r<b$ recurse in its centralizer $\operatorname{Mat}_{b/r}(L)$.
If $r=b$, solve $yx=x^q y$ for every basis element $x$ of $L$.
In the model $\End_K(L)$ any nonzero solution is a multiple of
Frobenius, so $y^b=u\in K^\times$. Choose $z\in L$ with
$N_{L/K}(z)=u^{-1}$. Then $(zy)^b=1$. The first $b$ powers starting
at $1$ are linearly independent by independence of field embeddings.
Thus $zy-1$ is nonzero and singular.

Here is an explicit norm preimage procedure for $v\in K^\times$.
Set \(a_0=q-1,\ M_0=(q^b-1)/a_0\). Start with
\((c,r,x)=(a_0,M_0,v)\). Maintain
\(cr=q^b-1,\ x^c=1,\ x^{M_0/r}=v\).
While \(e=\gcd(r,a_0)>1\), replace the triple by
\((ce,r/e,z)\), where \(z^e=x\). Existence follows from cyclicity,
since the exponent of \(x\) relative to a generator is divisible
by \(r\). Moreover \(e\mid\gcd(M_0,a_0)=\gcd(b,a_0)\), so
\(e\le b\). When the loop stops, \(c\) divides a power of
\(a_0\), hence \(rs\equiv1\bmod c\) is soluble. Return \(x^s\),
whose norm is \(v^{rs}=v\).

There are at most \(\lfloor\log |L|\rfloor\) root extractions.
Intersect the root polynomial with \(X^{|L|}-X\) by a gcd.
For each prime-field basis element \(t\) of \(L\), retain the
first positive-degree gcd with
\(\operatorname{Tr}_{L/F}(tX)-\alpha\), \(\alpha\in F\).
Nondegeneracy of trace leaves one linear factor. Compute all
powers by repeated squaring modulo the current polynomial.
This avoids factoring the extension degree or enumerating \(L\).

Starting in the regular module of the simple component, take the
smaller of the image and kernel of a nonzero singular element
of its module endomorphism algebra whenever the module is
nonsimple. At multiplicity \(t\) that algebra is a full matrix
algebra of degree \(t\). Each step at least halves the multiplicity,
so \(\lfloor\log b\rfloor\) steps suffice.
A basis over the center now realizes the component as matrices and
inverting this isomorphism supplies matrix units. Each centralizer
recursion follows just one smaller algebra. The claimed polynomial
bound follows. The answer is verified by checking multiplication,
the quotient kernel, field relations and nilpotence of the ideal.
\end{proof}

For a representation form the algebra generated by its matrices.
Use the radical powers on the module and matrix units on successive
quotients to obtain a composition flag. Add the field scalars if
subspaces over a specified extension field are required. To find
the fields of definition use just the algebra generated over $F$ by
the group. A simple center splits over an algebraic closure according
to its embeddings. In particular a semisimple representation becomes
isotypic over the closure exactly when its image algebra is a single
matrix algebra over the base field. Intertwiners and the embeddings
of the fields are obtained by linear equations and the field operations
above.

\subsubsection{Primitive linear groups and projective equivalence}\label{lin:inputs}
Write \(\operatorname{bits}(m)=1+\lfloor\log m\rfloor\) for \(m>0\)
and \(\operatorname{bits}(0)=1\). A quasisimple group is perfect
with nonabelian simple central quotient.

The primitive case of \cref{fac:ambient} requires only a bound on
the index of a normal quasisimple subgroup and the least degree of
its simple quotient. For the tensor algorithm we also need to locate
a classical or deleted permutation module \emph{inside} the given
representation. The joint action can prescribe an isomorphism
of simple central quotients. We must realize that isomorphism
on the two classical modules up to duality and commuting scalars.

\begin{proposition}[Primitive law]\label{lin:primitive}
Let \(p\) be prime and \(P\le\GL(W)\) irreducible and primitive on
\(W=\F_p^a\), \(a>0\). No nontrivial direct sum decomposition
of \(W\) has its summands permuted by \(P\).

\textup{(i)} If \(4|P|>|W|^4\), then \(a\ge4\) and there is a
quasisimple \(R\triangleleft P\) such that, for \(T=R/Z(R)\),
\(\mu(T)\le |W|\) and \([P:R]\mu(T)\le |W|^2\).

\textup{(ii)} If \(|P|>|W|^{c_*}\), where \(c_*=40\), the subgroup
\(R\) in \textup{(i)} can be chosen to admit an injective additive
\(R\)-map \(U\to W\) for a nonzero \(\F_p R\)-module \(U\) of
one of the following types.
\begin{enumerate}
\item \emph{Linear.} Over a field \(K\) the action is linear
and contains \(\SL_K(U)\).
\item \emph{Form.} Over a finite field \(K\) the action is linear
and preserves a nondegenerate reflexive sesquilinear form \(B\).
Here \(B\) is linear in the second variable, with
\(B(y,x)=\epsilon\sigma(B(x,y))\) for a field automorphism
\(\sigma\) and scalar \(\epsilon\). We may also specify a quadratic form \(Q_0\) preserved by \(R\),
with \(Q_0(cx)=c^2Q_0(x)\) and
\(Q_0(x+y)-Q_0(x)-Q_0(y)=B(x,y)\). The image contains every
commutator of two \(K\)-linear isometries of all the specified data.
\item \emph{Deleted.} There is an \(\F_p\)-linear surjection onto \(U\) from the
sum-zero space on a nonempty finite set of letters over \(\F_p\).
Its kernel is contained in the constants. Each element acts through
a permutation of the letters and every even permutation is realized.
\end{enumerate}
\end{proposition}

\begin{proposition}[Projective law]\label{lin:matching}
Let \(R,S\) be quasisimple, acting faithfully and irreducibly on
nonzero finite spaces \(X,Y\) over the same \(\F_p\), each of linear or
form type as above. Suppose
\(|R|>|X|^{35}\) and \(|S|>|Y|^{35}\). For every isomorphism
\(\alpha:R/Z(R)\to S/Z(S)\) there is an additive isomorphism
\(e:X_0\to Y\), where \(X_0=X\) or \(X_0=X^*\) with the
prime-field contragredient action, such that
\begin{equation}\label{lin:projective}
 \alpha(\bar r)=\bar s
 \ \Longrightarrow\
 \rho_Y(s)^{-1}e\rho_{X_0}(r)e^{-1}
       \in C_{\GL_{\F_p}(Y)}(\rho_Y(S)).
\end{equation}
\end{proposition}

The proof of \cref{lin:primitive} in Appendix~\ref{app:primitive}
uses the action of one large projective factor on lines to bound
both \(\mu(T)\) and \(|\operatorname{Out}(T)|\). Primitivity makes
every simple \(R\)-summand \(V\) faithful. In (ii), \(|R|>|V|^{35}\)
excludes the small-base case of Lee and Liebeck~\cite[Theorem~1]{LeeLiebeck18}.

For \cref{lin:matching}, both dimensions over the respective matrix
fields exceed \(35\). Appendix~\ref{app:projective} shows that
\(\alpha\) is induced by a semilinear map, possibly after dualizing
in linear type. In characteristic two it is essential to retain
any specified quadratic form. Its polar form alone would give the
full symplectic group.

\paragraph{Agreement on the derived group.}\label{lin:common}
We need no recognition algorithm or chosen lift of \(\alpha\)
to apply the projective law.
On a group mapping into \(R\times S\) with the prescribed projective
pairing, write \(F,H\) for the two transported actions on \(Y\).
By \eqref{lin:projective}, \(\gamma(g)=H(g)^{-1}F(g)\)
centralizes the entire target image. Hence
\[
 \gamma(gh)=H(h)^{-1}\gamma(g)H(h)\gamma(h)=\gamma(g)\gamma(h).
\]
By irreducibility the commuting ring is a finite field.
Thus \(\gamma\) has abelian image and \(F,H\) agree on the
derived group. Dualization preserves the kernel since
functionals separate points.

In the full fiber product over \(\alpha\) the derived group
projects onto both groups by perfection. Both projections are
injective by agreement and faithfulness, giving a lift \(R\to S\).
This lift is unique since the pointwise ratio of two lifts is
a homomorphism from the perfect group \(R\) to \(Z(S)\).
The algorithm below uses the actual joint image.

\subsubsection{Recovering the field and the form}\label{lin:frames}
For the group \(R\) of \cref{lin:primitive}(ii), the
\hyperref[lin:copy]{homogeneity argument} shows that every nonzero
\(R\)-submodule of \(W\) is faithful even if \(p\mid |R|\). Evaluating
central operators on one nonzero vector of a simple copy gives
\(|Z(R)|<p^a\).

For a classical copy \(U\), the field embeds by evaluation.
Write \(|K|=p^f\) and \(t=\dim_K U\). Then \(ft\le a\) and
\(|R|\le p^{ft^2}\) by the images of a basis. Perfection gives
\(\SL_t(K)\) or the derived group of the stated isometries.
In the second case take \(B\) linear in its second variable and
write \(B(y,x)=-\eta\sigma(B(x,y))\), so \(\eta=-\epsilon\)
in \cref{lin:primitive}(ii). Interchanging twice gives
\(\sigma^2=1,\ \eta\sigma(\eta)=1\).
Distinguish the presence of a quadratic form by a flag which
is retained upon restriction. When present, \(\sigma=1,\eta=-1\)
and \(B(x,x)=2q(x)\). When absent, \(B(x,x)\) vanishes modulo
the image of \(t\mapsto t-\eta\sigma(t)\). Indeed the resulting
map is additive and invariant, and the homogeneous restriction
has no trivial constituent.

\paragraph{Splitting planes.}
Use \(N(x)=q(x)\) when marked and \(N(x)=B(x,x)\) otherwise.
In dimension at least five there is a nonzero \(u\) with \(N(u)=0\).
Choose independent mutually orthogonal \(x,y,z\) successively.
If none works, the ratios of their values lie in the fixed
field. There the squares form more than half of the field
by counting fibers, so two scaled sets of squares, one translated,
intersect. This solves \(N(ax+by+z)=0\).
Normalize \(B(v,u)=1\) and replace \(v\) by \(v+tu\), using
\(t=-q(v)\) when marked and \(B(v,v)+t-\eta\sigma(t)=0\)
otherwise. Read the two coordinates of \(x\) as
\(B(v,x),-\sigma(\eta)B(u,x)\). Any legal first pair works.
After \(\lfloor\max(t-3,0)/2\rfloor\) pairs the complement
has dimension at most four. The successive searches over pairs
use fewer than \(2|U|^2\) candidates in total.

\paragraph{A matrix unit.}
For \(t\ge9\) the algebra of the image contains all
\(x\mapsto c\lambda(x)u\), for some fixed nonzero \(u\), a
surjective \(K\)-linear functional \(\lambda\) and all \(c\in K\).
In the linear case subtract the identity from shears. In the
form case use three hyperbolic pairs. On one half take the
shears \(1+cE_{ij},1+E_{jk}\) with distinct indices and act
by the conjugate inverse transpose on the other half. They
preserve both the pairing and the marking and are commutators
of such isometries using a third index. Multiply their differences
from the identity. Only \(cE_{ik}\) on the first half remains.
A nonzero such operator cannot vanish on a simple summand
by homogeneity. Hence every nonzero submodule contains \(u\)
and semisimplicity makes \(U\) simple. Any commuting additive
map sends \(u\) to a scalar multiple of \(u\), by applying the
operator to a preimage of \(1\) under \(\lambda\). It equals
that scalar on the whole cyclic module. Thus
\(K=\End_R U\) and the multiplicity is \(a/(ft)\).

\paragraph{Recovery of the form.}
Use a smallest nonzero cyclic subspace as \(U\). Obtain the
commuting field by linear equations or by closing \((x,y)\)
under addition and generators in \(U^2\) for fixed \(x\ne0\)
and each \(y\). The first projection is onto, so a closure
of size \(|U|\) is exactly a graph. Discard one exceeding this
size. The accepted graphs together have at most \(|U|^2\)
entries. A basis over the field gives the actual natural rank.
For the linear test, use a fixed column and row \(o\).
Test the two shears at \(io,oi\) for \(i\ne o\) and coefficients
in a prime-field basis. Addition and commutators produce every
shear. At most \(2tf\) requests suffice. Sift the proposed base
images, then verify the full matrix, including any fixed complement.

For a form, find one nonzero invariant prime-field pairing
\(F_0\) by a linear system. Every such pairing is nondegenerate
and any other has the form \(F_0(cx,y)\), \(c\in K\), by
taking the ratio of the maps to the dual. Enumerate the
commuting field by adjoining prime-field multiples of one basis
vector at a time, removing duplicates. For a functional
\(\tau:K\to\F_p\) with \(\tau(1)=1\), try each \(c\) and solve
\[
            \tau(db)=F_0(cx,dy)\qquad(d\in K).
\]
There is at most one \(b\), by testing the inverse of a nonzero
difference. Taking \(F_0(cx,y)=\tau(B(x,y))\) recovers \(b=B(x,y)\).
Use any coordinate nonzero on \(1\), scaled accordingly. The
field trace can vanish on \(1\). Read \(\sigma,\eta\) at
\(B(x,y)=1\) from \(B(ax,y),-B(y,x)\).
For a possible marking start with
\(q(gx-x)=B(x,x)-B(gx,x)\) on generator displacements.
Close under \(q(x-y)=q(x)+q(y)-B(x,y)\).
Their additive span is invariant and nonzero, hence all of \(U\).
Cap the search at \(|U|\) rounds even for an invalid candidate.
Verify every identity and the generator actions. There are at
most \(2|U|\) candidate labels, including both choices of flag.
Check the required roots by their complete actions. Existence
of a passing model under the stated hypotheses justifies this
search. Failure of a model test alone is never a certificate
of nonisomorphism.

\subsubsection{Large natural components}\label{lin:large}
We give two versions of the conclusion, to isolate the sole use
here of \eqref{lin:projective}. A split factor is \(\SL_r\)
or the elementary group on \(r\) hyperbolic pairs. In form type
these are \(\mathrm{SU}_{2r}\) in either characteristic,
\(\mathrm{Sp}_{2r}\) in odd characteristic and \(\Omega^+_{2r}\)
in either characteristic. For a symplectic input in characteristic
two we impose a split quadratic refinement on the retained pairs.
The identification follows from \cref{lin:generate} and the table
in Appendix~\ref{lin:matrix-models}, since \(r\ge18\). For the orders see
\cite[Theorem 1.6.22 and Table 1.3]{BHR13}.

\begin{lemma}[Large classical factors]\label{lin:cut}
Let \(G\) act faithfully on an \(m\)-dimensional \(\F_p\)-space.
Set \(h=\operatorname{bits}(m)\) and take
\(\ell\ge43,\ \ell^2\ge m\max(h,35,c_*)\).
There are two restrictions
\(G\ge H_0\ge H_1\) with \(H_0\) characteristic and a surjection
\(\chi:H_1\to\prod_i C_i\) onto split factors such that
\begin{equation}\label{lin:filtercost}
\begin{aligned}
 [G:H_1]&\le p^{(h+\ell+6)m},&
 O_p(G)&\le K=\ker\chi,\quad [K,K]\le O_p(G),\\
 \sum_i f_i t_i&\le m,&4&\mid r_i,\qquad 2r_i+10\ge\ell .
\end{aligned}
\end{equation}
Here \(f_i\) is the field degree, \(t_i\ge\ell\) the natural
dimension before trimming, and \(r_i\) the final linear dimension
or number of hyperbolic pairs. In fact, by \cref{lin:matching},
\(K=O_p(G)\) and the composition factors of the space, restricted
to \(H_1\), are sums of natural, dual and trivial modules over the
prime field. Empty products are allowed.
\end{lemma}
\begin{proof}
For an integer \(M\ge1\) permit normal steps with abelian quotient
or quotient of order at most \(M\). Intersecting a chain with a
subgroup gives such a chain again. Thus by finiteness there is a
least reachable endpoint \(D_M(G)\). It is characteristic and
perfect, since one more abelian step is allowed. Taking images
and pulling chains back gives
\begin{equation}\label{lin:residual}
 f(D_M(G))=D_M(f(G)),\qquad D_M(G)=D_M(B)
 \quad\text{for any reachable }B\le G .
\end{equation}
For the second identity intersect a chain to the least endpoint
with \(B\). Equivalently the allowed composition factors of the
quotient are cyclic or of order at most \(M\).

\emph{The flag kernel.}
Take a composition flag with \(s\) factors, and let \(\pi\)
be the joint action on the factors, with image \(W\).
Any mixed product of \(s\) differences \(g-1\), \(g\in\ker\pi\),
vanishes, since each lowers the flag. Repeating one letter
shows that each element has \(p\)-power order. Conversely a normal
\(p\)-group has a nonzero fixed vector on each factor by counting
orbits, and hence fixes the factor by normality. Thus
\(\ker\pi=O_p(G)\). For elements lowering the flag by \(a,b\)
steps their commutator lowers by \(a+b\), since
\(([g,k]-1)kg=(g-1)(k-1)-(k-1)(g-1)\).
For \(s>0\) the class is at most \(s-1\) and the derived length
at most \(\lceil\log s\rceil\). For \(s=0\) faithfulness gives
the trivial group. Put
\begin{equation}\label{lin:threshold}
       M=p^{\ell^2},\qquad
 H_0=\pi^{-1}D_M(W)=D_M(G)O_p(G).
\end{equation}

\emph{Primitive blocks.}
On each factor choose a permuted direct decomposition with as
many blocks as possible. Stabilizing a single block gives a
primitive irreducible image \(P_j\) of degree \(a_j\). A proper
invariant space or further permuted decomposition would transport
to every block, contradicting irreducibility or maximality.
Let \(H\) be the kernel of the block permutation in \(W\), with
row maps \(f_j\). Its index is at most \(m!\le p^{hm}\le M\).
Also \(f_j(H)\) is normal of index at most \(M\) in \(P_j\).
Apply \cref{lin:primitive}(ii) to \(P_j\), even if \(f_j(H)\)
is smaller, when \(|P_j|>M\ge p^{c_*a_j}\).

Let \(R_j=D_M(P_j)\). If \(|P_j|\le M\) this is trivial.
Otherwise take the resulting \(R\triangleleft P_j\).
We can step to \(R\), since its index is at most
\(p^{5a_j}\le M\). If \(|R/Z(R)|\le M\), go to the center and then to one.
If \(|R/Z(R)|>M\), no proper normal step from \(R\) is possible,
so \(R_j=R\). In particular equality at the cutoff discards the
row. Since \(|Z(R)|<p^{a_j}\), the cost in \(\log_p\) on a
discarded row is at most
\(\min(a_j^2,\ell^2+6a_j)\le(\ell+6)a_j\).
A retained row pays at most \(6a_j\), including its center.

\emph{Repeated projections.}
Write \(N=D_M(H)=D_M(W)\) and \(T=\bigcap_j f_j^{-1}(R_j)\)
in \(H\). By \eqref{lin:residual}, \(N\) projects onto each
\(R_j\). Modulo centers apply \cref{fac:diagonal} to the
nontrivial rows of \(N\). Each \(x\in T\) normalizes this
diagonal product, acting by inner conjugation on its coordinates.
On linked coordinates the conjugations must agree under the
diagonal isomorphism. Centerlessness makes the conjugating
elements themselves agree in the simple quotients. Thus \(x\)
agrees with some \(n\in N\) modulo every center. Joint faithfulness
gives
\begin{equation}\label{lin:joint}
 T=NZ(T),\qquad T'=N,\qquad
 [H:N]\le\prod_j [P_j:R_j]|Z(R_j)|.
\end{equation}

Group the nontrivial rows by the preimages of their centers in \(N\).
For each class \(A\) its joint image \(B_A\) is perfect with
simple central quotient. The kernels on all other classes map
onto \(B_A\) since they map onto its simple quotient and \(B_A\)
is perfect. Their intersection still maps onto it by taking
commutators. Hence \(N\simeq\prod_A B_A\). Projection to one
row of \(A\) may lose a central subgroup. Faithfulness requires
the chosen ordinary kernel to be contained in every ordinary
kernel in its class. Minimality alone fails for the two quotients
of \(\SL_6(7)\) by the scalar subgroups of orders two and three.
Using one representative per class therefore gives an abelian
kernel on \(N\), proving the two inclusions in \eqref{lin:filtercost}
once omitted rows have been set to the identity in this image.

\emph{Restrictions on the active rows.}
The deleted case on \(b\) letters has \(b\le a_j+2\) and
\(|R_j|\le b!\) by faithfulness. For \(a_j\ge8\) one has
\((a_j+2)!\le a_j^{a_j}\) by induction, and otherwise
\((a_j+2)!\le32^{a_j}\). Thus this case cannot be retained.
In the other cases
\(p^{35a_j}\le M<|R_j/Z(R_j)|\le p^{a_jt}\),
so \(t>35\). By \cref{lin:frames} each embedded copy is simple.
On a simple copy \(U_j\), \(|R_j|>|U_j|^{35}\), since
\(|U_j|\le p^{a_j}\). Apply \cref{lin:matching} on these copies
to the actual diagonal isomorphism for any two rows in the same
class \emph{before} dropping low ranks. The discrepancy in
\eqref{lin:projective} vanishes on \(N=N'\). Thus the ordinary kernels
agree and their simple actions are identified up to duality.
This gives the stronger assertion, using all copies in the
homogeneous restriction. The weaker assertion needs no such
identification.

\emph{Second restriction.}
For selected rows of rank \(t<\ell\) require identity, at price
at most \(p^{ft^2}\le p^{\ell a_j}\). On a retained
\(X=K^t\), in linear type take \(r=4\lfloor t/4\rfloor\).
Fix the complement pointwise \emph{and} preserve the projection
onto it. The two coset records are the images of its basis and
\(\operatorname{pr}g^{-1}\), costing at most \(|X|^6\).
Fixing only vectors would leave shears.

For forms with \(\sigma\ne1\) scale by \(1-\sigma(\eta)\)
if \(\eta\ne1\), and by \(\sigma(u)-u\ne0\) otherwise.
The multiplier \(c\) has \(\sigma(c)=-c\eta\), so the pairing
becomes Hermitian. Take \(r=4\lfloor(t-3)/8\rfloor\) hyperbolic
pairs by \cref{lin:frames}. The complement has dimension at most
ten. Fix it pointwise. Orthogonality preserves the remaining
block. Within the full group preserving its polarization the
split elementary group has index at most \(|K|^{6r}\le|X|^3\)
by \cref{lin:elementary}. This includes the quadratic refinement
in characteristic two. The elementary group respects the required
mark and belongs to the derived group by perfection. Intersect
inside the polarization group to bound the index on the actual
subgroup. Thus \(|X|^{13}\le p^{\ell a_j}\) pays for the whole
step. The selected rows are independent, and the final restriction
on their image is faithful on the retained blocks. Summing the
above costs proves \eqref{lin:filtercost}.
\end{proof}

\subsubsection{Elementary generators and the two restrictions}
\label{lin:construction}
For use here and in the tensor algorithm, transpose the pairing
convention of \cref{lin:frames}. On \(V=K^I\oplus K^I\) use
\[
 B_0((x,y),(u,v))=x\cdot\sigma(v)-\eta y\cdot\sigma(u),
 \qquad Q(x,y)=x\cdot y .
\]
Write \(e_{d,i}(t)\) for an entry in half \(d\in\{+,-\}\)
and \(\pi_{d,i}\) for its coordinate. Set \(\bar d=-d\),
\(\lambda_+=1,\ \lambda_-=-\sigma(\eta)\),
\(\tau_{d,i}=\lambda_d\pi_{\bar d,i}\), and
\(\alpha_a(x)=-B_0(x,a)\).
For \(a=e_{f,k}(t),\ k\ne i\), use
\begin{equation}\label{lin:root}
 U(d,i,a)x=x+e_{d,i}(\alpha_a(x))+\tau_{d,i}(x)a .
\end{equation}
The two coefficients of \(\pi_{\bar f,k}\) in \(\alpha_a\)
are \(w_+(t)=\eta\sigma(t)\) and \(w_-(t)=-\sigma(t)\).
Opposite signs give a transvection and its contragredient.
In linear type take only these, adjoining the dual space to
the natural one. With a form take all signs, including the lower
shears with parameter \(\sigma(\eta)\).
Write \(E(J)\) for the group generated on indices in \(J\).
Each move preserves \(B_0\) and, if \(x+\eta\sigma(x)\)
vanishes identically, \(Q\). For three different indices \(i,k,l\),
\(d=\bar e\), \(u=U(d,i,e_{e,k}(x))\) and
\(v=U(\bar d,i,e_{f,l}(1))\), direct multiplication gives
\begin{equation}\label{lin:rootcomm}
 uv=U(e,k,e_{f,l}(\sigma(x\lambda_d)))vu .
\end{equation}
For \(x=0\) both sides equal \(v\). Otherwise each ordered product
of differences has one nonzero entry, and their difference kills both initial images.
Use \(-\lambda_{\bar d}\eta=\sigma(\lambda_d)\).
Thus \(E(J)\) is perfect for \(|J|\ge3\).

\begin{lemma}[Two-column elimination]\label{lin:elementary}
For \(\varnothing\ne J\subseteq I\), let \(A\) be a group
of linear isometries containing \(E(J)\), preserving the halves
in linear type. If \(x+\eta\sigma(x)\) vanishes identically
require also preservation of \(Q\). For \(b=|I\setminus J|\),
\([A:E(J)]\le |V|^{2b+2}\).
Without the quadratic condition one further factor \(|V|\) suffices.
\end{lemma}
\begin{proof}
In the exceptional case the values of \(Q\) on the images of
the \(2|I|\) basis vectors determine its pullback by homogeneity
and polarization. Their number of possible lists is \(|V|\).
Fix both columns in every omitted pair, and reserve \(j\in J\)
to the end. On each remaining pair \(i\ne j\) reduce the positive
and then the negative column by left operations on the unprocessed
indices. For the first pivot, add a multiple of another nonzero
entry in its half to make it one. If needed create such an entry
using \(j\) from the pivot or by a paired shear from the opposite
half. For the second pivot the pairing with the first column
already gives one. Clear both entries at each other index by
a Levi move and, in form type, a paired shear using the pivot.
These fix the partner unit vector and preserve earlier zeros.

It remains to clear \(e_{d,i}(1)+e_{\bar d,i}(y)\).
In linear type \(y=0\). Otherwise self-pairing gives
\(y=\mu_{\bar d}(y)\) for \(\mu_+(c)=\eta\sigma(c)\),
\(\mu_-(c)=\sigma(\eta)\sigma(c)\).
Solve \(c+\mu_{\bar d}(c)=-y\). For a nonidentity field
involution this follows by scaling the trace to the fixed line.
For the identity involution use division by two where available
or the fact that the fixed space is zero. In the remaining case
\(Q\) forces \(y=0\). With the Levi move \(r\) adding the pivot
to \(d,j\) and the paired shear \(u\) from \(d,j\) to
\(\bar d,i\) of coefficient \(c\), the word \((ru)^{-1}(ur)\)
adds precisely \(c+\mu_{\bar d}(c)\) times the pivot at the
opposite entry. This proves the reduction. The remaining pair
has at most \(|V|^2\) values. Equality after left elimination
gives \(ab^{-1}\in E(J)\), so encode inverses for left cosets.
\end{proof}

\paragraph{Computing the restrictions in \cref{lin:cut}.}
On a nonzero space enumerate the cyclic closures of its nonzero
vectors under subtraction and generators. A strict round adds
an element. A proper closure splits the task between it and its
quotient. Enumerate the resulting tagged factors on their disjoint
union, of degree \(\sum p^{a_i}\le p^m\) and base length \(m\),
omitting zero factors. If every \(a_i\le\ell\), then
\(D_M(G)\) kills each factor since \(p^{a_i^2}\le M\).
Thus \(H_1=H_0=O_p(G)\) at index at most \(p^{\ell m}\).
The joint image itself could have order greater than \(M\).
Failure of this size test just invokes the general construction.

On an irreducible factor, for each nonzero starting vector
take its orbit \(O\) and a greedy basis \(B\) from it.
A separable part \(C\subseteq O\), whose span is complementary
to the span of the rest, equals \(O\cap\Span(C\cap B)\) by
projection. Test only the \(2^{|B|}\) masks on \(B\). The
projections commute, as seen on \(O\), so these parts are closed
under intersection and complement. Their atoms give a permuted
direct decomposition. Starting inside a block of any competing
decomposition recovers a refinement of it. Thus maximizing over
starts suffices. For representatives \(r_j\) carrying a reference
block to block \(j\), the action there is \(r_{gj}^{-1}gr_j\).
Store coordinates and these maps once.

The quotient operations of \cref{lin:ops} suffice to compute \(D_M\).
We give a second construction using low-rank displacements.
Set \(b=\lfloor\ell^2/2\rfloor\)
and assume \(b\ge m\max(h,c_*,8)\), as at the application.
Only for \(|P_j|>M\) form candidates. At the lower cutoff \(p^b\)
the retained group \(R=D_{p^b}(P_j)\) must be quasisimple, since
the alternative gives \(|P_j|\le p^{b+6a_j}\le M\).
Every normal subgroup of order greater than \(p^b\) contains
\(R\), by intersecting with \(R\) and using the center bound.
A noncentral element of \(R\) normally generates \(R\).
Write \(a_j=ftu\), with multiplicity \(u\). Now \(a_jt>b\)
and a root has nonzero displacement of rank at most
\(2fu\le s_j=\lfloor4a_j^2/\ell^2\rfloor\). It is noncentral
since its displacement has a nontrivial kernel on a simple copy.
Represent a displacement by \(s_j\) vectors and the coefficients
of the images of a basis, giving \(p^{2a_js_j}\) arrays. Test
membership and actual rank, deduplicate, and take a smallest
normal closure of order strictly above \(p^b\). This recovers
\(R\). Test the central quotient against \(M\) with a strict
inequality. With \(T\) from \eqref{lin:joint}, lift a generating
list of \(T\), take its pairwise commutators and adjoin generators
of \(\ker\pi\). Their normal closure in \(G\) is \(H_0\) since
\(T'=D_M(W)\) is normal, even if \(T\) need not be.

\paragraph{Selecting representatives and testing \(H_1\).}
Group rows by their kernels after projectivizing, using
commutators with a generating list to test centrality.
Compute the ordinary action on a simple copy as in
\cref{lin:frames}. A second way to find a pairing on this copy
is to try the \(|U|\) dual rows \(P(z,-)\) for one cyclic vector
\(z\). Propagate using \(P(gx,y)=P(x,g^{-1}y)\) and additivity.
Check regularity, invariance and linearity in the second argument.
For \(\SL_t\) two shears with the same target and distinct sources
force the corresponding row to vanish on two different hyperplanes.
For form type, comparing to the true pairing gives a commuting
additive operator, hence \(P\) is a nonzero scalar multiple of it.
Recover \(\sigma(a)\) by \(P(az,y)/P(z,y)\) at a nonzero sample.

For a possible refinement take \(w=gz-z\ne0\) and propagate
\(Q(w)=-P(w,z)\), \(Q(a-b)=Q(a)-Q(b)-P(a-b,b)\) by invariance
and cyclicity. First seek hyperbolic directions with vanishing
auxiliary values. On failure discard the table and restart
without it. A true marking guarantees the first search succeeds.
Success alone does not establish a marking. In unnormalized
directions \(u,v\), the split value on \(au+bv\) is \(abP(v,u)\).
Test the split quadratic condition for symmetric \(P\), including
the alternating input in characteristic two. Scan all ordered
pairs \(u,v\) in the retained space with
\(P(u,u)=P(v,v)=P(v,u)=0\), requiring both split quadratic
values to vanish when \(P\) is symmetric. Include zero and
proportional pairs. Use
\begin{equation}\label{lin:scanroot}
       R(u,v)x=x+\sigma(P(x,u))v-P(v,x)u .
\end{equation}
Negating \(v\) gives the inverse. Replacing \(P\) by \(cP\)
replaces \(v\) by \(\sigma(c)v\) for the old pairing, a
bijection on all allowed second parameters. Hence we obtain
the elementary group on the retained space, extended by the
identity. The equality with the coordinate group in this rank
range is proved below.
Test membership by sifting. Use the same chosen representatives
for the traversal inside \(H_0\) and for \(\chi\). Its kernel is
the common kernel of their ordinary, pre-trim actions on \(H_1\).

All vector, field and pair tables above have size \(p^{O(m)}\).
With \cref{lin:ops} the direct construction on the flag uses
\(p^{O(m)}\) time up to input polynomials and the cost of any
index traversal. The additional array count for the list version
is charged at the application in \cref{act:diagonal}.

\begin{lemma}[Two descriptions of the elementary group]\label{lin:generate}
In the form case, on \(r>12\) split pairs, \eqref{lin:scanroot} and
\eqref{lin:root} generate the same group. For \(r\ge18\) it is
the derived group of the linear isometries of \(P\), with \(Q\)
also imposed when \(P\) is symmetric.
\end{lemma}
\begin{proof}
Use \(P(x,u)=B_0(u,x)\). Call an endpoint pure if supported in
one half. The coordinate moves are \(R(e_{d,i}(1),a)\).
Opposite pure endpoints give elements of the special linear
copy on one half with its prescribed action on the other.
The same copy conjugates a pair of distinct unit axes on one
side to any two independent pure endpoints on that side, by
correcting the determinant on a spare coordinate. To obtain
dependent endpoints as well, use the following identity for a
hyperbolic pair \(a,b\), \(B_0(a,b)=1\), perpendicular to
the two allowed endpoints \(u,v\).
\begin{equation}\label{lin:join}
 R(a,u)R(b,v)R(a,u)^{-1}=R(b+u,v)=R(b,v)R(u,v).
\end{equation}
Indeed the first move sends \(b\) to \(b+u\) and fixes \(v\).
The second equality uses \(u\perp b\). A pure pair perpendicular
to a list of \(l\) vectors exists among any \(>2l\) indices,
since the two projected annihilators have codimension at most
\(l\) each. This proves generation on all pure endpoints.

For \(a\) pure and \(u,v\) the two halves of a singular vector
perpendicular to it, both halves are perpendicular to \(a\).
The product \(R(a,u)R(a,v)\) differs from \(R(a,u+v)\)
by the term
\(-\sigma(B_0(a,x))B_0(v,u)a\) at \(x\).
Self-pairing gives \(B_0(v,u)=\eta\sigma(B_0(v,u))\).
Thus \(B_0(v,u)=t+\eta\sigma(t)\) for some \(t\), by the
trace argument of \cref{lin:elementary}. If that map vanishes
identically, the quadratic condition gives \(B_0(v,u)=0\).
The missing positive correction is the commutator of
\(R(a,tc)\) and \(R(a,f)\) for a spare pure pair \(c,f\)
perpendicular to \(a\), \(B_0(c,f)=1\). Now \eqref{lin:join}
using another spare pair gives arbitrary endpoints. This proof
also works inside any split orthogonal remainder of rank \(>12\).

The group is perfect by \eqref{lin:rootcomm} and normal in the
isometries by conjugating endpoints. Modulo it every isometry
is supported on any prescribed last pair by the column operations
of \cref{lin:elementary}. Represent two cosets on disjoint pairs.
They commute, proving the derived-group assertion.
\end{proof}

\subsubsection{Three ordered tests}\label{lin:blocks}
We need only a dimension bound for the two tensor factors.
This allows the tests to be performed in a central extension.
Throughout this subsection \(F=\F_p\).

\begin{lemma}[A tensor filtration]\label{lin:filter}
Let \(H\le G\) and let \(V\) be a finite \(F[G]\)-module.
In each of three ordered lists put pairs \((P,s)\) with \(P\)
a \(p\)-subgroup of \(G\) normalized by \(H,s\), and \(s\)
centralizing \(H\). Require the following properties.
\begin{enumerate}
 \item \(A_P=P/[P,P]P^p\) has dimension at most \(m\), and
 no nonzero additive character \(P\to F\) is fixed by \(s\).
 \item In each list the groups \(P\) together generate a group
 containing \(H\). Each later \(s\) centralizes every earlier \(P\).
 \item For any choice of one pair per list, in order,
 \((s_1-1)(s_2-1)(s_3-1)V=0\).
\end{enumerate}
Every simple section of \(V|_H\) is a subquotient of a tensor
of at most two of the \(H\)-modules \(A_P^*\), allowing the
trivial module as an empty tensor. One may replace each \(A_P\)
by any small module mapping onto it equivariantly. The order of
\(P\) itself is unrestricted.
\end{lemma}
\begin{proof}
For a simple section \(X\) of an \(H\)-module \(E\), choose
an \(H\)-invariant domain \(D\le E\) minimal among those
mapping onto \(X\), with map \(f_0\). Every proper invariant
subspace of \(D\) lies in \(\ker f_0\) by simplicity and
minimality. Thus if an additive \(H\)-invariant relation
\(R\le D\oplus Y\) projects onto \(D\) and some \(x\in D\)
cannot be paired with zero, \(X\) occurs in \(Y\). Indeed
\(y\mapsto f_0(x)\) on the second projection is well defined.

Process the lists from right to left. Start with \(E=V\).
It is enough that the current \(E\le V\) be stable under \(H\)
and all the still unused \(P\)'s. If the groups of the last
unused list all fix \(D\) pointwise, \(X\) is trivial. Otherwise
choose a moving \(P\) and put \(B=(s-1)E\). This space satisfies
the stability requirement for the earlier lists. If \(s-1\)
is nonzero on \(D\), its graph places \(X\) in \(B\).

Suppose then that \(s\) fixes \(D\) pointwise. The nonzero span
\(U=\langle(u-1)x:u\in P,\ x\in D\rangle_F\) is \(P\)-stable
since \(v(u-1)=(vu-1)-(v-1)\). Take a nonzero \(P\)-fixed
functional on \(U\) by the orbit count modulo \(p\), and
extend it to \(\lambda\) on \(V\).
The functions \(\chi_x(u)=\lambda((u-1)x)\) are additive in
\(u\), and some is nonzero. Thus
\(\lambda((s-1)(u-1)x)=\chi_x(sus^{-1})-\chi_x(u)\)
is additive and for some \(x\) is nonzero.

Choose representatives \(u_a\) for \(a\in A_P\) and put
\(L_x(a)=(s-1)(u_a-1)x\). Pair \(x\) with all
\(t\in\Hom_F(A_P,B)\) satisfying
\begin{equation}\label{lin:read}
  \lambda(h\,t(a))=\lambda(L_{hx}(ha))
                  \qquad(h\in H,\ a\in A_P).
\end{equation}
The right side is linear in \(a\). Although \(L_x\) need
not be additive, \(L_x(a)\) meets the conditions at \(a\)
because \(hu_ah^{-1}\) represents \(ha\). Thus take these
values on a basis and extend linearly. Using all \(h\)
makes the relation \(H\)-invariant, and the preceding
nonvanishing excludes zero for some \(x\). It follows that
\(X\) occurs in \(A_P^*\otimes B\).

Filter \(B\) by simple sections. Tensoring over the field
is exact, so in either case one simple section of \(B\)
suffices to continue. After all three lists the current
space is zero. Hence a nonzero section must have terminated
in the trivial case with at most two added factors.
Dualizing a surjection embeds the dual, proving the last
assertion.
\end{proof}

\paragraph{Constructing the flag.}
Given actions of \(H\) on \(V\) and on the small replacing
modules, compute composition flags by \cref{lin:alglem} on
\(V\) and on each candidate tensor, including shorter products.
Compare simple factors by solving the intertwining equations
on generators. Any nonzero solution is an isomorphism. Thus a
single match for each factor of \(V\) supplies its presentation
as a tensor subquotient. The argument works on a common group
mapping onto the acting group. It never searches for the
relations \eqref{lin:read} or enumerates \(P\).
The number of candidates is quadratic in the total list length
and the work is polynomial in the explicit dimensions and \(p\).

\subsection{Solving the equation on tensor subquotients}\label{lin:solve}
For ordinary tensors the affine problem reduces to simultaneous
congruence (\cref{lin:forms,lin:ordinary}). Passing to a quotient
can destroy the individual coordinates of a bilinear form. The
key observation in \cref{lin:detect} is that equivariant maps into
ordinary tensors still detect the second differences needed in
\cref{lin:algorithm}.
\subsubsection{Simultaneous congruence in every characteristic}
\begin{lemma}[Isometric congruence]\label{lin:forms}
On an $N$-dimensional $F$-space with nondegenerate symmetric form $J$,
the transporter between two ordered lists of bilinear forms in the
isometry group of $J$ is computable in time $p^{O(N)}$ times a
polynomial in the input length. One may prescribe vector images.
\end{lemma}
\begin{proof}
Write the forms as $J(A_i-,-)$ and $J(B_i-,-)$, and let $*$ be
the $J$-adjoint. First seek an invertible simultaneous intertwiner
$u$ for the two tuples including their adjoints. In the commutant of
the direct sum tuples, the projections onto the summands are conjugate
exactly when such an intertwiner exists. Indeed use the intertwiner
and its inverse to exchange summands, or restrict a conjugacy.
By \cref{lin:alglem} compare the ranks of the two idempotents in each
simple component modulo the radical. Equal ranks give a conjugacy by
matching images and kernels. Lift the conjugating unit arbitrarily,
which preserves invertibility since the radical is nilpotent. For
idempotents $e,f$ now equal modulo the radical,
$s=ef+(1-e)(1-f)$ satisfies $es=sf$ and is a unit congruent to $1$.
This corrects the conjugacy in the algebra itself.

Let $\mathcal E$ be the commutant of the source tuple and adjoints.
It is stable under $*$ and contains the self-adjoint unit $h=u^*u$.
The invertible intertwiners are $u\mathcal E^\times$. Hence the task is
\begin{equation}\label{lin:norm}
 x^*x=h,\qquad x\in\mathcal E^\times,
\end{equation}
and $ux^{-1}$ is then the required isometry.

\emph{Modulo the radical.}
The involution preserves the radical $R$ of $\mathcal E$ and permutes
the simple components of \eqref{lin:wedderburn}. On an exchanged pair
identify one algebra with the opposite of the other. A self-adjoint
unit \((h_0,h_0)\) has solution \((h_0,1)\). On the first
coordinate alone take diagonal and shear generators \(a\).
The map \(a\mapsto a(a^*)^{-1}\) is a homomorphism there since
the supports are disjoint. Its image is the full isometry group
of the pair.

On a fixed factor \(\End_K(V)\), let \(\sigma\) denote the
induced field automorphism. Choose \(l(v)=1\) for a linear
functional \(l\), set \(T_x(y)=l(y)x\), take \(0\ne w\)
fixed by the nonzero idempotent \(T_v^*\), and choose
\(\psi(w)=1\) with \(\psi\) linear. Then
\[
 B(x,y)=\psi(T_x^*y),\qquad B(ax,y)=B(x,a^*y).
\]
This form is \(\sigma\)-semilinear in \(x\), linear in \(y\)
and nondegenerate since \(B(v,w)=1\) and each nonzero \(x\)
can be sent to \(v\) by some \(a\). Moving \(T_v^*\) off \(w\)
gives \(B(x,w)=\sigma(l(x))\) and \(B(w,x)=l(x)B(w,v)\).
Writing \(y=aw\) gives \(B(y,x)=\delta\sigma(B(x,y))\)
with \(\delta=B(w,v)\). We need an isometry from \(B(x,hy)\)
to \(B(x,y)\). The forms have the same symmetry.

For comparison and generation use
\begin{equation}\label{lin:rankone}
 R_{z,s}(x)=x-s^{-1}B(z,x)z,\qquad
 s\ne0,\quad B(z,z)=s+\delta\sigma(s).
\end{equation}
Expansion proves isometry. For \(x,y\) of equal norm use
\(z=x-y,\ s=B(z,x)\). If \(s\ne0\), the formula sends \(x\)
to \(y\) and fixes all \(u\) with \(B(x,u)=B(y,u)\).
For nonzero common norm \(\beta\) also require agreement on
whether \(x^\perp,y^\perp\) are alternating. Here is why this
test suffices when \(B(y,x)=\beta\).
If some \(t\ne1\) has \(t\sigma(t)=1\), go through \(ty\).
Otherwise use \(-1\) and \(\sigma(t)/t\) for nonzero \(t\)
to see that the characteristic is two and \(\sigma=1\).
Then \(\delta=1\). For two alternating complements,
\(B(u,u)=B(x,u)^2/\beta=B(y,u)^2/\beta\) forces \(x=y\).
In the other case take \(v_0\perp x,\ w_0\perp y\) of norm
\(\beta\) by bijectivity of squaring. Go through \(v_0\) if
\(B(y,v_0)\ne\beta\). Otherwise
\[
 w_0+\beta^{-1}B(x,w_0)(x+v_0)
\]
has norm \(\beta\) and is perpendicular to both vectors.

For an alternating form join nonzero vectors through a vector
outside their two perpendicular hyperplanes. With the first
vector \(u\) of a hyperbolic pair fixed, join partners \(x,y\)
directly when \(B(y,x)\ne0\) and through \(x+u\) otherwise.
Thus for a nonisotropic line or an alternating hyperbolic pair,
any passing target can be aligned with the image under any
isometry. Enumerate candidates and recurse on just one pair
of complements. Reject if no candidate passes. The zero space
ends the recursion. Applying the same alignment to an automorphism
shows inductively that \eqref{lin:rankone} generates the whole
group, since moves in a complement extend by the same formula.
There are at most \(|V||K|\) moves. For \(P=p^N\), each such
\(|V|\le P\) by \cref{lin:alglem}, and the semisimple list has
at most \(\lfloor\log|\mathcal E|\rfloor(P^3+P^2+P)\) entries,
including the exchanged factors. Lift these generators and
adjoin \(1+y\) for prime-field basis lifts of each
\(R^i/R^{i+1}\) to include all of \(1+R\).

\emph{Lifting.}
Given a solution $x_i$ modulo $R^i$, put
$H_i=\{g\in\mathcal E^\times:g^*g\equiv1\bmod R^i\}$.
All solutions at that level are $H_i x_i$. Define
\begin{equation}\label{lin:obstruction}
 M_i=R^i/R^{i+1},\qquad
 Q_i=\ker(1-*)/\im(1+*)\ \text{ on }M_i,\qquad
 e_i(x_i)=[x_i^{-*}h x_i^{-1}-1]\in Q_i,
\end{equation}
where $x^{-*}=(x^{-1})^*$. Left multiplication by $1+y$, $y\in R^i$,
lifts precisely when the expression in brackets is $y+y^*$ modulo
$R^{i+1}$. Replacing $x_i$ by $gx_i$ changes the class by the affine
action
\[
 z\longmapsto g^{-*}z g^{-1}+[g^{-*}g^{-1}-1].
\]
For odd $p$ the space $Q_i$ vanishes. For $p=2$ it is a right
$\mathcal E/R$-module via $[z]\bar a=[a^*za]$. The radical kills $M_i$
on both sides and a change by $y+y^*$ is harmless. The cross term for
$a+b$ is $(1+*)(a^*zb)$, so the action is additive in the scalar
argument, and the product law is immediate. It is linear over the
prime field, even when extension-field scalars are twisted.
The linear part of the affine action is right multiplication by
\(\bar g^{-1}\). Pull it back to \(\mathcal E\) and take its
right ideals \(I_j\) supported in the first \(j\) matrix rows.
Starting at a proper submodule \(D\) of \(Q_i\), choose
\(x\notin D\) and the first \(j\) with \(D+xI_j>D\).
The increment is an image of \(I_j/I_{j-1}\), encoded by one
row. Hence at most \(\lfloor\log|Q_i|\rfloor\) steps, each
of index at most \(p^N\), suffice. Read the flag in reverse.
At each step use \cref{lin:affine} with
\(c(t^{-1}x)=t^{-1}(c(x)-c(t))\) to enumerate the required
cosets. Use the cocycle of the affine action based at \(e_i(x_i)\)
and target \(-e_i(x_i)\). If an exact \(x'\) exists then
\(x'x_i^{-1}\) passes, so an empty answer rejects. Otherwise
write the answer as \(vJ_i\) and correct \(vx_i\) on the left
by solving the linear equation for \(y\).

The stabilizer of zero is already $vJ_i v^{-1}$. Correct each generator
of this stabilizer by the same rule at $h=x_i=1$. Adjoin the kernel
inside $1+R^i$, generated by lifts \(1+y\) of a prime-field basis of
$\ker(1+*)$ on $M_i$ and by $1+R^{i+1}$. These generate $H_{i+1}$
since the zero stabilizer gives exactly its image modulo $R^i$.
At $R^r=0$ the solutions are $H_r x_r$, so the isometries sought
are precisely $u x_r^{-1}H_r$.

\emph{Vector conditions.}
Adjoin one orthogonal line of norm one. On arguments
\((x,s),(y,t)\), add the form \(st\) and the cross forms
\(sJ(v,y)\), with \(v'\) in the corresponding target forms.
The line form preserves the old space and forces a sign
\(\alpha^2=1\) on the quotient. The cross forms give
\(\alpha gv=v'\) for the restriction \(g\). Apply the
homomorphism of signed restriction to the representative
and generators. Every solution lifts with \(\alpha=1\).
All these arguments allow empty lists, degenerate input forms
and \(N=0\). Only the ambient \(J\) must be nondegenerate.
\end{proof}
\subsubsection{Cocycles on ordinary tensors}\label{lin:ordinarysec}
\begin{lemma}[Coboundaries]\label{lin:ordinary}
Take a product of special linear groups and the form groups
\(E(I)\) of \eqref{lin:root} over finite fields of characteristic
\(p\). The linear dimensions and the numbers of pairs are at
least nine. An ordinary slot is trivial or a copy of one natural
module or its prime-field dual. On a sum of ordinary slots and
their pairwise tensor products every cocycle has the form
\(g\mapsto gz-z\). The product may act through a quotient.
For a single special linear group the conclusion also holds on
arbitrary invariant subquotients of one slot or two slots of
like orientation. No condition on divisibility of the rank is
needed here.
\end{lemma}
\begin{proof}
If \(c(h)=hz-z\) on a subgroup, \(gz-c(g)\) depends only on
the left coset. At index prime to \(p\) average these vectors.
The result is fixed by the affine action \(v\mapsto gv-c(g)\),
giving a potential on the group.

\paragraph{Two projections for a shear.}
In a linear factor partition the coordinates into at least three
blocks of sizes three and four, possible starting at nine. Use
the companion matrices of
\[
 f_3=X^3-X-1,\qquad f_4=X^4-2X^2-X+1.
\]
Each has determinant one. Take as \(s_i\) the companion on
block \(i\) raised to the \(p\)-part of its order. It is still
annihilated there by \(f=f_{\dim i}\) by Frobenius and can now
be averaged. The unmodified cubic can have repeated roots in
characteristic \(23\). For \(g=X^{\deg f}f(1/X)\) one has
\(lf+bg=1\), with
\[
 (l,b)=(-X,1-X)\quad\text{or}\quad
 (X^3-3X-1,2+2X-X^2-X^3)
\]
respectively. Thus \(P_i=(1+f)bg\) is one modulo \(f\), zero
modulo \(g\), and zero at \(1\).

Subtract a coboundary to make \(c\) zero on the product of
the cyclic groups generated by the \(s_i\), using the averaging
argument there. For the shears \(u(X)=1+X\) from block \(j\)
to \(i\), put \(D(X)=c(u(X))\). Conjugation by \(s_i,s_j^{-1}\)
acts on \(X\) by the forward matrices on the left and right.
Consequently if \(\lambda D\) is additive then
\[
 \lambda D=\lambda P_i(s_i)D
           =\lambda P_i(s_i)P_j(s_j^{-1})D=\lambda\Pi D ,
\]
by following powers in the parameter space, one variable at a
time. In our uses the shears fix \(\Pi M\) pointwise on the
target \(M\). Write \(W\) for their fixed space. If \(D\bmod W\)
is nonzero, its values span a nonzero invariant space in \(M/W\)
by the cocycle equation. Its dual has a nonzero fixed point by
orbit counting for a \(p\)-group. Extend that functional and
pull it back to \(\lambda\) on \(M\). Invariance on the span
makes \(\lambda D\) additive, a contradiction since \(\Pi M\le W\).
Now \(D\) takes values in \(W\), so is additive and \(D=\Pi D\).

On the tensor product the two projections together select only
terms with one entry on each of \(i,j\), in opposite orientations.
Indeed terms fixed in both slots by one test vanish. On the
others the two tests act on different slots. The combined
operator descends to every invariant subquotient, even when the
two ordered terms separately do not. It is zero on a single
slot and on equal orientations. For opposite orientations use
\(\End_F(K^t)\) with conjugation. The image is the rectangle
\((i,j)\), fixed by the shears. This verifies the required fixed
space assertion in every case used.

\paragraph{The mixed rectangle.}
For distinct \(i,j,k\), applying the cocycle identity to
\((1+X)(1+Y)=(1+Y)(1+XY)(1+X)\) gives
\begin{equation}\label{lin:leibniz}
 D_{ik}(XY)=XD_{jk}(Y)+D_{ij}(X)Y .
\end{equation}
Take a smallest block \(k\), \(K\)-linear embeddings \(L_i\)
of that block into each other with left inverses \(R_i\), and
a vector and functional \(e,\phi\) on \(k\) with \(\phi(e)=1\).
Set \(Z_i(v)=D_{ik}(v\phi)e\). Putting \(Y=v\phi\) gives
\(D_{ij}(X)=Z_iX-XZ_j\) away from \(k\). For one \(i\ne k\)
put \(Z_k=R_i(Z_i L_i-D_{ik}(L_i))\). Factor
\(Y=(YR_i)L_i\) for a rectangle from \(k\) to \(j\ne i,k\).
Equation~\eqref{lin:leibniz} gives \(D_{jk}(Y)=Z_jY-YZ_k\).
Now \(j\) gives the same formula for \(Z_k\), so it supplies
the missing column entry at \(i\). For the missing row apply
\eqref{lin:leibniz} to \(L_lX\) with \(l\ne k,j\) and cancel
\(L_l\). The \(Z_i\) need only be additive. The potential is
\(-\operatorname{diag}(Z_i)\). The shears generate since
commutators through a different block give internal shears
and elementary elimination gives \(\SL\).

\paragraph{Forms.}
Write \(z^*=\eta\sigma(z)\) and \(A^\dagger=\sigma(A)^t\).
Use the Levi copy with blocks \(A,A^{-\dagger}\) for \(A\in\SL_r(K)\),
and \(u(Z)(x,y)=(x+Zy,y)\) with parameters spanned additively by
\(X_{ij}(z)=zE_{ij}+z^*E_{ji}\). The off-diagonal ones are
roots. For \(i\ne j,\ k\ne i,\ A=1+tE_{ki}\) one has
\begin{equation}\label{lin:slide}
       AX_{ij}(z)A^\dagger=X_{ij}(z)+X_{kj}(tz).
\end{equation}
Taking \(k=j\) supplies the trace diagonals. In characteristic
two with \(\sigma=1\) these vanish. This is the group preserving
the split refinement. The argument does not use all symmetric
parameters in that case.

Compose \(B_0\) with a prime-field functional taking \(1\)
to \(1\) to identify duals, and a tensor square with
endomorphisms. Restriction to the Levi copy gives ordinary
linear slots, so normalize \(c\) to vanish there.
Read \(c(u(Z))\) in the lower-left block, then in the diagonal
blocks, then in the upper-right block. Each reading is additive
once the earlier ones vanish, by conjugation by \(u(Z)\).
For vectors start with the lower half. Each additive reading
is Levi equivariant. For a parameter \(X_{kj}(z)\), \(k\ne j\),
read row \(a\) on input supported at \(b\), choosing \(i\)
outside \(\{k,j,a,b\}\). By \eqref{lin:slide} the reading is a
shear difference. It can be nonzero only at positive output
\(a=k\) or negative input \(b=k\). Interchanging endpoints
requires the analogous condition at \(j\). Hence only the
upper-right block survives, at \((k,j),(j,k)\). For a vector
neither half survives. Diagonals follow from \eqref{lin:slide}.

For the surviving entry \(B_{ij}(z,u)\) at row \(i\) on
\(ue_j\), sliding either endpoint gives
\[
 B_{kj}(tz,u)=tB_{ij}(z,u),\qquad
 B_{ik}(z\sigma(t),u)=B_{ij}(z,\sigma(t)u).
\]
At \(t=1\) every ordered pair gives the same function. Thus
\(B_{ij}(z,u)=c_0zu\) for one scalar \(c_0\), and the potential
\(\operatorname{diag}(0,c_0 I)\) works on the subgroup \(J\)
generated by the Levi copy and the upper shears.

\paragraph{The averaging index.}
Let \(A\) be the positive half and \(P\) its stabilizer in
the form group \(G\). The determinant on \(A\) has kernel \(J\).
After Levi correction, pairing with \(A\) leaves only an upper
shear. Its parameter satisfies \(Z_{ji}=Z_{ij}^*\) with
diagonals in the trace image by \cref{lin:elementary}.
Thus \(p\nmid[P:J]\). In \(P\) take the group fixing
\(A_0=\{x\in A:x_a=0\}\) pointwise and acting trivially on
\(A/A_0\). Each element raised to \(p\) fixes \(A\) pointwise
and its next \(p\)th power is one. Count fixed translates \(D\)
of \(A\) for this \(p\)-group. For \((x,y)\in D,\ i\ne a\),
apply the difference for \(1+E_{ia}\) in the Levi copy and
then that for \(u(X_{ia}(1))\). This puts \((-y_i e_i,0)\)
in \(D\), so orthogonality gives \(y_i=0\). If any \(y_a\ne0\),
diagonal upper differences force \(z+z^*=0\) identically.
Then \(Q=0\) on \(D\), and orthogonality and the quadratic
condition give \(x_a=0\) throughout. The only other possibility
is \(D=A_0+\langle(0,e_a)\rangle\).

Divisibility of \([G:P]\) by \(p\) would now require \(p=2\)
and this second plane. For maximal singular spaces put
\(d(X,Y)=r+\dim(X\cap Y)\bmod 2\).
To see \(d(X,Z)=d(X,Y)+d(Y,Z)\), take \(D=X\cap(Y+Z)\)
and split \(u=f(u)+(u-f(u))\) linearly in \(Y+Z\). For the
polar form \(B\), the form \(B(f(u),v)\) on \(D\) is alternating
since both parts and their sum are singular. Its radical is
\(R=(X\cap Y)+(X\cap Z)\). Indeed
\(D^\perp=X+(Y\cap Z)\), so \(f(u)\in D^\perp\) precisely
when such a decomposition of \(u\) exists. With
\(a=\dim(X\cap Y\cap Z)\),
\(\dim D=r+a-\dim(Y\cap Z)\) and
\(\dim R=\dim(X\cap Y)+\dim(X\cap Z)-a\).
Even rank gives the identity. Thus \(g\mapsto d(A,gA)\) is a
homomorphism and vanishes by perfection, excluding the second
plane. Averaging from \(J\) proves the assertion for forms.

\paragraph{Independent factors.}
On slots from different factors kill the restriction to one
factor, using a basis of the other slot. Commutation forces all
remaining values to be invariant under the first, hence zero
by the elementary shears. For two slots on a common factor
nonzero invariants are possible. After solving there, every
other restriction is an additive homomorphism and vanishes by
perfection. This also handles trivial slots. Pullback along a
surjection detects coboundaries and direct sums are immediate.
\end{proof}

\subsubsection{Detecting second-order terms in a quotient}
\label{lin:detectsec}
\begin{lemma}[Detection by ordinary tensors]\label{lin:detect}
Take one or two independent signed spaces \(V_i=K_i^{I_i}\oplus K_i^{I_i}\)
as in \eqref{lin:root}, \(|I_i|\ge15\). Each component acts
faithfully on its space by isometries of \(B_0\), contains all
allowed roots, preserves the halves in linear type and fixes the
other space. Suppose the two slots are equivariant images of the
original spaces and \(M\) is an invariant subquotient of their tensor.
Reserve six indices in each factor. On the remaining pairs \(T_i\)
act by the product \(C\) of the coordinate elementary groups.
Put \(W=\bigoplus_i(T_i\oplus T_i)\) and
\begin{equation}\label{lin:detection}
 D=\bigcap_{\theta\in\Hom_{F[C]}(M,\operatorname{Bil}_F(W))}
                  \ker\theta .
\end{equation}
Then \((g-1)(f-1)D=0\) for elements generated on disjoint sets
of remaining indices, including different factors. After marking
two more indices per factor the remaining product has an invariant
flag on \(D\) of length at most \(\dim_F M\), each quotient of
size at most \(\max(p,\max_i |V_i|^2)\).
\end{lemma}
\begin{proof}
We pull \(M\) back to a subquotient of the tensor of the original
spaces. This permits auxiliary operations in the original group,
although the maps to bilinear forms need be equivariant only under
\(C\). Six reserved indices suffice to detect products of differences
on disjoint supports. Two further indices give the required flag
on the common kernel.

\paragraph{Cancellation before descent.}
For pairs of slot operators use
\(C(i,j)=i_1\otimes j_2+j_1\otimes i_2\).
Write \(u,v\) for pairs of actions and \(U,V\) for their tensor
actions. Direct expansion gives
\begin{align}
 C(i,j)U&=C(iu,ju),\nonumber\\
 C(i,j)C(k,l)&=C(ik,jl)+C(il,jk),\label{lin:paired}\\
 (U-1)(V-1)&=C(u-1,v-1)\quad\text{if }(u-1)(v-1)=0 .
 \nonumber
\end{align}
The last operator descends to \(M\), even if neither summand does.
Suppose \(C(i,j)\) descends and
\(iu=i+d,\ ju=j,\ jv=j+e,\ dv=d+h\).
Then
\[
 C(i,j)(U-1)(V-1)=C(d,e)+C(h,j)+C(h,e).
\]
For \(d=d(a),e=e(b)\) additive and \(h=h(a,b)\) biadditive,
the last term may be cubic. Choose moves \(s,t\) fixing \(d,e\)
on the right and satisfying \(ht=h+hs\). Right multiplication
by \(1+S-T\) gives
\begin{equation}\label{lin:cancel}
 P(a,b)=C(d,e)+C(h,j)+C(hs,js)-C(ht,jt).
\end{equation}
Indeed the remaining term is \(C(h+hs-ht,e)=0\). No division
by two occurs. The expression is biadditive, so the required
moves \(u,v\) need only exist on additive spanning sets.

\paragraph{Six indices.}
For one component, label the reserved indices \(0,\ldots,5\).
Take signs \(\delta,\epsilon\) and
\[
 i=e_{\delta,2}\pi_{\delta,0},\qquad
 j=e_{\epsilon,5}\pi_{\epsilon,3}
\]
on both slots. Each is the product of the two consecutive
Levi differences along the corresponding triple. The arrows
on the opposite half compose to zero. Pair the outer differences
of the two chains and then the inner ones. The crossed product
in \eqref{lin:paired} vanishes, so \(C(i,j)\) descends.

Take \(u=U(\delta,0,a)\) and \(v=U(\epsilon,3,b)\) in
\eqref{lin:root} on single entries of the remaining region.
In linear type the entries are on halves \(\bar\delta,\bar\epsilon\)
respectively. With forms use either half. The three new readings are
\[
 dz=e_{\delta,2}(\alpha_a(z)),\quad
 ez=e_{\epsilon,5}(\alpha_b(z)),\quad
 hz=e_{\delta,2}(\alpha_a(b)\tau_{\epsilon,3}(z)).
\]
Indeed the output of \(v-1\) at position \(3\) pairs to zero
with \(a\). Take \(t\) adding row \(4\) to row \(3\) on half
\(\bar\epsilon\), and \(s\) the same operation preceded by
subtracting row \(3\) from row \(4\), with the forced dual moves.
Then \(\tau_{\epsilon,3}t=\tau_{\epsilon,3}+\tau_{\epsilon,4}\)
and \(\tau_{\epsilon,3}s=\tau_{\epsilon,4}\), as required.

For \(g\in C\), \(P(ga,gb)g=P(a,b)\) on the tensor, since
the pairing is preserved and the reserved positions fixed.
Let \(q,r\) be the projections from \(W\) onto the parameter
spaces. For every functional \(\lambda\) on \(M\) we obtain
an equivariant bilinear probe
\[
 m\longmapsto\big[(x,y)\longmapsto
              \lambda(P(qx,ry)m)\big] .
\]
Hence \(P(a,b)D=0\). For disjoint support \(h=0\), so
\(C(d,e)D=0\). Postcompose by paired Levi differences
carrying positions \(2,5\) to distinct remaining indices.
The crossed term again vanishes. This gives all four terms of
the paired difference for two disjoint roots, since
\[
 U(\delta,i,e_{f,k}(c))-1
 = e_{\delta,i}\alpha_{e_{f,k}(c)}
 +e_{f,k}\alpha_{e_{\delta,i}(w_\delta(c\lambda_\delta))}.
\]
With two independent factors a reading on either side is
a matrix unit from a reference row times a root difference
there. Independent lifts give the tensor of the two readings
directly in the action algebra. Apply the same scalar probes.
Two differences on a single slot with disjoint supports have
zero product. To pass to generated subgroups use the pointwise
stabilizer of \((f-1)D\) first and then
\((ff'-1)x=(f-1)f'x+(f'-1)x\) and stability of \(D\).

\paragraph{Two more indices.}
In each \(T_i\) mark two indices \(a,b\). Let \(H\) be the
product of the elementary groups on all unmarked indices.
For either sign \(\delta\) let \(L\) be the two marked lines
on that side together, \(N\) the common kernel of the two
opposite coordinate readings. In the factor take \(P\) strictly
lowering \(0\le L\le N\le T_i\). This is a \(p\)-group and
\(|P|\le |T_i|^2\). Indeed fixing the two opposite unit vectors
forces preservation of the two marked readings by isometry.
On \(N\) a difference lies in \(L\) with zero readings, so is
zero. The two other vectors then finish a base.

Let \(s\) act on the marked side by
\(\left(\begin{smallmatrix}0&1\\-1&1\end{smallmatrix}\right)\)
with the opposite action forced. It centralizes \(H\).
Use the subgroup
\begin{equation}\label{lin:marker}
 P_0=\langle u\in P : us^2u=sus\rangle ,
\end{equation}
normalized by both \(s,H\). For \(\tau(u)=sus^{-1}\) the
generators satisfy \(u\tau^2(u)=\tau(u)\). Thus every
\(\tau\)-invariant additive character vanishes on the generators,
hence everywhere. This requires no assertion about fixed
central elements. The permitted roots \(U(\delta,a,e_{f,k}(x))\)
to an unmarked index \(k\) belong to \(P_0\). Writing \(A=u-1\)
and \(S\) for the signed action of \(s\), the two arrows give
\(AS^2+S^2A=SAS\) since \(S^2+1=S\) on the marked pairs,
and \(AS^2A=0\) since the single remote entry is self-orthogonal.
Expanding gives \eqref{lin:marker}. By \eqref{lin:rootcomm}
the groups for the two signs together generate a group
containing the remaining elementary group.

\paragraph{The action on a single layer.}
By the first part \(H\) fixes \((s-1)D\) pointwise. Take a nonzero
\(H\)-invariant \(E\le D\). If every marked group \(P_0\)
fixes \(E\) pointwise, so does \(H\), and any nonzero coordinate
suffices. Otherwise choose a moving \(P_0\). If \((s-1)E\ne0\)
take a nonzero coordinate of that map. In the remaining case
\(s\) fixes \(E\). The nonzero space
\[
 A=\langle(u-1)x:u\in P_0,\ x\in E\rangle
\]
is \(P_0\)-invariant by \(v(u-1)=(vu-1)-(v-1)\), even if \(E\)
is not. Choose a nonzero fixed vector of \(A^*\) and extend
it to a functional \(\lambda\) on \(D\). Then
\(\chi_x(u)=\lambda((u-1)x)\) is additive in \(u\), using
invariance only on \(A\). Some \(\chi_x\ne0\). Read
\begin{equation}\label{lin:markerdiff}
 x\longmapsto
 \big[u\longmapsto\lambda((s-1)(u-1)x)
                  =\chi_x(\tau(u))-\chi_x(u)\big].
\end{equation}
This is nonzero by \eqref{lin:marker}. For \(h\in H\) its value
on \(hx\) at \(u\) is its value on \(x\) at \(h^{-1}uh\),
since \(H\) fixes \((s-1)D\). The kernel is invariant and has
index at most \(|P_0|\) by reading a character on at most
\(\log_p|P_0|\) generators. Repeat in this proper kernel.
To enumerate \(P\), write \(w_1,w_2\) for the opposite
unit vectors. Try all \(|T_i|^2\) pairs of images \(y_1,y_2\).
First require \(y_j-w_j\in N\). For every basis vector
\(x\) of \(N\) the image must be \(x+l_x\) with \(l_x\in L\).
Solve
\begin{equation}\label{lin:twocolumn}
 B_0(l_x,w_j)=B_0(x,w_j)-B_0(x,y_j),\qquad j=1,2 .
\end{equation}
Indeed \(B_0(L,N)=0\), and the pairing of \(L\) with the
opposite two lines is perfect. Thus these equations give
exactly one candidate on \(N\). Complete it with the guessed
columns, extending by the identity outside this factor.
Check invertibility, all lowering conditions and membership
of the \emph{complete matrix} in \(C\) by sifting.
Sifting two columns alone can return the wrong lift. In
linear type mark positive coordinates \(1,2\) and extend
\(u=1+E_{13}\), \(h=1+E_{34}\) by inverse transpose.
Then \(u\in P\) and \(uh\) has the same opposite columns,
but \((uh-1)e_4=e_3+e_1\notin L\). The remaining operations
are linear equations and enumeration in the listed groups.
\end{proof}

\subsubsection{The algorithm for tensor subquotients}\label{lin:algorithm}
\begin{theorem}[Tensor subquotients]\label{lin:tensor}
Let \(G\) be given by generators with
a faithful action on at most \(p^m\) points and a base of length
at most \(p^m\). Let \(X,Y\) be \(F\)-representations of dimensions
\(a,b\le m\). On any invariant subquotient of \(X\otimes_F Y\)
one can solve an actual cocycle equation \(c(g)=w\) deterministically,
returning its full solution coset, in time \(p^{O(m)}\) times
a fixed polynomial in the explicit input length.
The recursive call count, including the root, is at most
\begin{equation}\label{lin:calls}
             \max(1,m)^2 p^{8m}.
\end{equation}
For a subquotient of a sum of such tensors the time assertion
still holds, with one such budget per summand.
\end{theorem}
\begin{proof}
By \cref{lin:affine} the filtration of a direct sum reduces the
problem to one tensor. We first look for a proper invariant subspace
or a small image in either factor. The remaining case is governed
by the relation between the two classical actions. The bilinear maps
of \cref{lin:detect} then reduce the problem to congruence and small
affine orbits.

All restrictions retain the original \(m\) and faithful base. A
faithful linear action of dimension at most \(m\) supplies the
required data. In general a base of length \(l\) gives
\(|G|\le p^{ml}\), which yields the stronger estimate \(p^{m^2}\)
only for \(l\le m\).

\paragraph{Reduction of the tensor factors.}
A zero slot ends the problem. For a positive-dimensional slot
\(X\) with image \(P\), use the following tests in order. Try the
other slot only if the first remains unresolved.
\begin{enumerate}
\item Find a proper nonzero invariant subspace by the cyclic
closures of \cref{lin:construction}. A success splits \(X\)
for free. For a subspace \(U\) first solve the induced subquotient
of \((X/U)\otimes Y\), then, only upon success, the induced
subquotient of \(U\otimes Y\) on the returned homogeneous
subgroup. This uses exactness over \(F\), with no invariant
complement.
\item Put \(k=\max(40,c_*)m\). Traverse cosets of the slot
kernel up to \(p^k+1\) representatives. If \(|P|\le p^k\),
use all its cosets. On the kernel the slot is trivial, so
its coordinate flag gives \(a\) rows of at most \(p^b\)
positions each. Solve by affine orbits.
\item Otherwise for each \(x\in X\) take the stabilizer in
the full image \(P\). Seek a stable \(U\) satisfying
\begin{equation}\label{lin:balance}
               |X|\le |U|^4\le |X|^3 .
\end{equation}
Try the cyclic closures and successively add those below
the lower threshold. The first sum reaching dimension \(a/4\)
is still below \(a/2\). If no trial succeeds, any putative
balanced subspace would be contained in the final small sum
by considering its vectors, a contradiction. Use only the
first success. Pay at most \(p^a\) cosets and split as above.
\end{enumerate}
All restrictions in one split use cosets of the same subgroup.
Keep the homogeneous generators from the first successful coset
and add one relative representative per other success. Their
homogeneous subgroups coincide by the cocycle law.
A small-slot answer thus needs at most the log order of the
kernel plus \(p^k-1\) generators before further compression.
This shortcut need not hold for unrelated branch subgroups.

\paragraph{Failure for the full image.}
An unresolved \(P\) is primitive. For a permuted direct sum
of \(j\ge2\) blocks, marking \(\lfloor j/2\rfloor\) of them
by nonzero components of \(x\) gives a balanced sum stable
under \(P_x\). We need the following stronger implication for
any \(R\triangleleft P\).
\begin{equation}\label{lin:regularorbit}
       R\text{ is irreducible}\quad\text{or}\quad |R|^4<p^a .
\end{equation}
Put \(A(x)=\Span(Rx)\), \(C_0=\End_R X\), and let \(B(x)\)
be the span under both \(R,C_0\). Each of these spaces is
\(P_x\)-stable by normality. For either construction its dimension
is small (\(<a/4\)) or large (\(>3a/4\)). Vectors giving small
spaces form a \(P\)-submodule since sums have dimension below
\(a/2\) and cannot be balanced.

If \(R\) is reducible, translates of a minimal nonzero \(A(y)\)
are simple and span \(X\). Adding disjoint translates greedily
supplies an invariant complement to any \(R\)-submodule.
Two disjoint translates force \(\dim A(y)\le a/2\), so every
\(A(x)\) is small. A largest \(B(u)\) is \(X\), since for a
nonzero \(z\) in a complement the projection onto \(B(u)\)
belongs to \(C_0\), making \(B(u+z)\) strictly larger.
Thus \(B(x)\) is large whenever \(x\ne0\).

Take a largest \(M=A(x)\) and an invariant complement. For
\(z\) in the complement, \(A(x+z)+A(z)=M+A(z)\). Maximality
gives \(A(x+z)\cap A(z)=0\). If \(g\in R_x\), then \(gz-z\)
lies in this intersection. Hence \((g-1)X\subseteq M\).
For any \(w\), \(C_0(g-1)w\subseteq M\), so
\(B((g-1)w)\subseteq M\) by commutation. This forces \(g=1\).
The regular orbit lies in \(M\), proving \eqref{lin:regularorbit}.

Since \(k\ge c_*a\), \cref{lin:primitive}(ii) applies to the slot
image \(P\). The quasisimple \(R\) has
\(|R|>p^{k-5m}\), so is irreducible and its embedded copy
fills \(X\). Its center acts freely on nonzero vectors, hence
\(|R/Z(R)|>p^{k-6m}\). Two such groups would coincide, since
their intersection has index at most \(p^{10m}\) in \(P\),
too small for a central subgroup in either.

\paragraph{Excluding the deleted module.}
On \(n_0\) letters, \(a=n_0-1\) or \(n_0-2\). If \(n_0<12p\)
then \(n_0\le p^5\) and \(p^{5a}n_0!\le p^{20a}\), impossible.
Otherwise mark \(t=p\lceil n_0/(3p)\rceil\) letters.
Then \(3t\ge n_0\) and \(2t+4\le n_0\) since
\(t<n_0/3+p\) and \(n_0/3\ge4p\ge2p+4\).
The indicator is sum-zero. An element of \(R\) fixing its
image \(x\) preserves the marked set, since a position outside
both sets excludes a nonzero constant shift. The sum-zero
vectors on the marks thus give an \(R_x\)-space of dimension
\(t-1\).

Every \(R_x\)-submodule of dimension below \(t\) is contained
in the image \(V\) of vectors constant off the marks, of
dimension at most \(t+1\). Indeed for unequal unmarked entries
at \(i,j\), take a difference by a three-cycle on \(i,j,k\)
giving a nonzero entry at \(j\). With a fourth unmarked
letter \(l\), take differences of this vector by cycles
sending \(j\) to a varying letter outside \(i,j,k,l\) and
using \(l\) as third letter. Each has its own nonzero pivot
and all have a common zero on the marks, giving \(n_0-t-4\ge t\)
independent images even modulo constants. These cycles are
available by the even-permutation clause. Since \(R_x\)
is normal in \(P_x\), every \(P_x\)-translate of the
\((t-1)\)-space lies in \(V\). Their span is balanced
(\(a/4\le t-1\le t+1\le3a/4\)), contradicting the full-image
scan. No recovery of the letters is needed.

\paragraph{Recovering the classical group.}
We show \(R=P^{(3)}\). Conjugation on the finite field
\(\End_R X\) is cyclic, so \(P'\) commutes with that field.
For each nonzero \(R\)-invariant prime-field bilinear form
\(B\), define \(u_g\) by \(B(u_gx,y)=B(gx,gy)\).
Irreducibility gives nondegeneracy and normality puts \(u_g\)
in the commuting field. On \(P'\), \(u_{gh}=u_hu_g\);
thus \(P''\) preserves \(B\). For an invariant quadratic
function \(q\) with bilinear polarization and \(g\in P''\),
\(q(gx)-q(x)\) is now additive and \(R\)-invariant, hence zero.
These tests include all prime-field components of the actual
pairing and quadratic mark. Thus \(P''\) acts linearly over
the actual field, preserving the requisite data. Its derived
group lies in \(R\) by the special linear or simultaneous
isometry clause. Perfection gives the reverse inclusion.
This last step uses the model, beyond mere normal irreducibility.
Compute each derived group by taking the normal closure in
\(P\) of all pairwise commutators of the current generators.
The closure is contained in the next derived group and makes
the current quotient abelian.

Use \cref{lin:frames}. The strict bound
\(|R|>p^{35m}\) gives natural dimension at least \(36\).
In linear type take all of \(R\) on the natural space with
the dual adjoined. In form type fix the complementary space
of dimension at most four pointwise at index at most \(p^{4m}\).
The retained space is faithful on this subgroup, with at
least fifteen pairs. Each permitted coordinate root is a
commutator of isometries extended by the identity, using a
third index. Test all actions, with at most \(4r^2|K|\) labels
on \(r\) pairs including disabled labels. Checking successful
candidates requires the simultaneous form and root conditions.
The model gives existence of a successful candidate.

\paragraph{The joint image.}
Let \(\pi:G\to J\le P_1\times P_2\) be the two slot projections
together. The kernel acts trivially on every tensor subquotient,
but its translations need not vanish. Pass to \(M/c(\ker\pi)\)
and restore by \cref{lin:affine}. A chain on the two slot bases
followed by the inherited base yields the kernel. Even charging
the whole table uses at most
\((a+b+l)(p^{a+b}+p^m)\le6p^{3m}\) entries.

Put \(q=p^{5m},\ T=J\cap(R_1\times R_2)\). Its index is at
most \(q^2\). Each projection is normal and onto \(R_i\),
since a proper projection would be central with index greater
than \(q^2\). To test independence check \((u,1)\in J\)
for generators of the first active subgroup by sifting on
the two slots. If \(T\) is proper in the product, the
one-sided images are proper normal subgroups of \(R_i\),
hence central. The two opposite elementary shears do not
commute, so this test detects the distinction. If independent,
restrict to the product of the active groups.

Otherwise \(T\) induces a particular isomorphism of the two
simple quotients. Indeed if one coordinate of an element is
central then the commutators of the other with the entire
second group are central. They define a homomorphism to its
center and vanish by perfection. Take
\[
       J_4=J^{(4)}\le T',\qquad J^{(3)}\le T .
\]
Both projections of \(J_4\) remain onto by perfection.
Apply \cref{lin:matching} to this particular isomorphism on
the original modules, since \(|R_i|>p^{35m}\) in both slots.
By \eqref{lin:projective} the
discrepancy is trivial on \(T'\), so on \(J_4\) the second
slot is additively isomorphic to the first or its prime-field
dual. In form type a nonzero prime-field coordinate of the pairing
identifies the module with its dual, by nondegeneracy of each
nonzero row after composition with a nonzero functional.
The two projections of \(J_4\) are therefore injective.
In particular \(J_4\) is the graph of the unique compatible
lift, and \([T:J_4]\le|Z(R_2)|\) by projection to \(R_1\).
This derives a lift on this joint group without assuming a
general lifting algorithm.

Compute \(J_4\) by four derived steps, and solve the two
intertwining systems on its generators, each with \(ab\)
unknowns. A nonzero solution is an isomorphism by irreducibility,
including for the dual by annihilators. Use the first active
group through this graph. A dual linear copy uses the opposite
half, with \(\psi(\sum x_i y_i)\) for \(\psi(1)=1\).
The total index in \(J\) in either case is at most \(p^{18m}\).
An unsuccessful structural test would be a failure of the
reduction and cannot certify nonisomorphism.

Equivalently, one can test the required quotient map on the
active group directly. Quotient a target slot by its entire
fixed space. This only further quotients any permitted target.
The signed vector \(z=e_o^++e_o^-\) generates the signed
space additively under the group, since opposite shears give
each axis away from \(o\) and then recover \(o\). For each
possible image \(y\) close \((z,y)\) in the product as in
\cref{lin:frames}. First projection is onto. Require the
graph size to equal the size of the source and the second
projection to be onto. There are at most \(p^m\) trials in
an ambient set of size at most \(p^{3m}\). Only the map on
the quotient is required to be equivariant.

\paragraph{The order of the two reductions.}
Write \(E_X,E_Y\) for the discarded fixed subspaces in the
two slots. First solve the section of
\((X/E_X)\otimes(Y/E_Y)\). Restore the sections of
\(E_Y\otimes(X/E_X)\) and then \(E_X\otimes Y\) on the
successive actual stabilizers. This counts the intersection
only once, in at most \(2m\) additional rows of orbit size
at most \(p^m\). This is a filtration argument and works even
without invariant complements.

\paragraph{A single space for detection and congruence.}
For the first section, still denoted by \(M\), use precisely
the group \(C\), spaces \(T_i\) and carrier \(W\) of
\cref{lin:detect}. Enumerate the cosets of \(C\) in the active
group. For a summand \(T_i\oplus T_i\) protect the symmetric
pairing
\begin{equation}\label{lin:protect}
 J_i(x,y)=\psi_i(B_0(x_1,y_2))+\psi_i(B_0(y_1,x_2)),
 \qquad \psi_i(1)=1 ,
\end{equation}
where \(\psi_i\) is prime-field linear. Nondegeneracy holds
also in characteristic two since each nonzero argument pairs
onto the field. Use their orthogonal sum \(J_0\) as background.
For two summands protect also the first \(J_i\) extended by
zero, forcing the two radicals and hence the summands to be
preserved. In each protect all prime-field components of
\(B_0(x_1,y_1), B_0(x_1,y_2)\), and in linear type also of
\(B_0(x_1,\pi_+ y_1)\). No extra vector is needed.

The preserving group \(K_0\) acts in each summand by \((u,u)\).
Indeed let \(u(v)=(g(v,0))_1\). For every protected second
argument \(L(y)\), compare \(B_0((gx)_1,L(gy))\) with
\(B_0((gx)_1,u(L(y)))\) by protection of the first form.
Surjectivity in the first slot gives \(L(gy)=u(L(y))\).
Thus \(u\) preserves \(B_0\), which implies field linearity
by nondegeneracy, and in linear type commutes with \(\pi_+\).
The converse follows by evaluation. The action \(\rho\) of
\(C\) on \(W\) is faithful since the omitted positions are fixed.
By \cref{lin:elementary},
\([K_0:\rho(C)]\le\prod_i |T_i|^3\), including the quadratic
correction.

Use \((gB)(x,y)=B(g^{-1}x,g^{-1}y)\) on bilinear forms.
For \(r=\dim_F W,\ d_0=\dim_F M\) and generators \(S\) of
\(C\), solve the following systems on \(S\).
\begin{equation}\label{lin:probes}
 \theta(gx)=g\theta(x),\qquad
       gZ-Z=\Theta c(g).
\end{equation}
Use basis vectors \(x\) in the first system. Its directions
give a list \(\Theta\) of \(d_0r^2\) maps, allowing zero
entries. Their common kernel is precisely \eqref{lin:detection}.
The second system is on the ordered tuple of forms. It is
consistent by \cref{lin:ordinary}, using \(J_0\) to identify
duals. Generator checks extend by equivariance and the cocycle
law. The numbers of unknowns are \(d_0r^2\) and \(d_0r^4\),
respectively, with \(|S|\) times as many scalar equations.
For a row \(f(x)=t\) and current center \(c_0\), select
a direction \(y\) with \(f(y)\ne0\). Add
\((t-f(c_0))y/f(y)\) to the center and replace each direction
\(v\) by \(v-f(v)y/f(y)\). The new directions span the exact
intersection with the row kernel since the map fixes it.
If there is no pivot check the center. With \(R\) stored rows
and \(N\) unknowns this costs \(O((R+1)(N+1)^2)\) field operations.

Apply \cref{lin:forms} to send \(Z\) to \(Z+\Theta w\)
in \(K_0\). The source forms must equal the target forms
pulled back along the unknown transformation. For an answer
\(vJ_1\) take \(J_1\cap v^{-1}\rho(C)\) by a point transporter
on \(K_0/\rho(C)\), then left multiply by \(v\). The index
used is in the actual preserving group. Pull back through
\(\rho\). Given a successful answer \(uJ_2\), solve on
\(J_2\) with target \(u^{-1}(w-c(u))\). Both target and
cocycle now lie in \(D\) of \eqref{lin:detection}.
Intersect \(J_2\) with the group \(H\) of the flag, paying
at most \([C:H]\) cosets. Use the flag restricted to this
intersection, solving the small affine orbits in order.
Empty answers skip all dependent steps.

\paragraph{Complexity.}
Write \(h=8m,\ L=p^{68m}\). Each original signed space has
size at most \(p^{2m}\), so \(r\le h\). There are at most
\(h^2\) protected forms besides the background. Since
\(d_0\le ab\), the two systems have at most \(h^4,h^6\)
unknowns. Only the congruence dimension is bounded by \(h\).
The three restriction indices in the signed calculation are
each at most \(L\) by \cref{lin:elementary}. Per factor use
\(|V_i|^{17}\) for the first restriction (at most
\(|V_i|^3\) for the quadratic condition and \(|V_i|^{14}\)
for six pairs), \(|T_i|^3\) for congruence, and \(|V_i|^6\)
for the final two pairs. There are at most two factors.
These are individual bounds. The coset, sifting and orbit
operations of \cref{lin:ops} and compression cost \(p^{O(m)}\)
per terminal call. The lists for the first traversal from
\(s\) generators have at most \(L\) representatives and
\(2sL\) subgroup generators. In the signed calculation
compression plus merging at the two branching restrictions
needs at most the log order of the input group plus \(2(L-1)\)
generators. These counts by themselves give no bit-time estimate.

For the recursive count give a node weight
\(F(a,b)=\max(1,a)\max(1,b)p^{4(a+b)}\).
In a split \(i+j=a\) into positive dimensions the child
weights, multiplied by the number of cosets, sum to strictly
less than \(F(a,b)\). For a free split both exponents drop.
For a paid split the exponent of each child including cosets
is at most the parent exponent by \eqref{lin:balance}. Equality
for both would require \(4i=4j=3a\). The prefactors add exactly,
so integrality pays for the parent. This proves \eqref{lin:calls}
by induction, also for swapped slots. It counts recursive calls,
including terminal calls once each.

For bit time, store actions and original lifts at the current
generators. Stabilizer chains allow straight-line programs
with shared prefixes, followed by evaluation on the stored
matrices, cocycles and permutations. Compress after each step
before passing lists to another node. Thus word lengths do
not multiply down a branch. Cyclic closures and finite tables
use sets of size \(p^{O(m)}\), the order cutoff is
\((p^m)^{\max(40,c_*)}\), and even the joint faithful action
uses at most \(p^{2m}+p^m\) points. Root lifts use the
corresponding signed unit bases and full matrix verification.
Every operation above outside recursive calls is polynomial
in these explicit sizes and the input, or the congruence
calculation on at most \(8m\) dimensions. Multiplication by
\eqref{lin:calls} proves the stated paper bound. Enumerating
an arbitrary \(p^{ab}\)-point tensor orbit would not give it.
\end{proof}

\begin{corollary}[Intersecting matrix cosets]\label{lin:intersection}
Two matrix cosets in
\(\prod_i\GL_{m_i}(p_i)\) can be intersected in time
\(\sum_i p_i^{O(m_i)}\) times an input polynomial, with
constant work beyond reading the data for an empty product.
\end{corollary}
\begin{proof}
For one coordinate see also \cite[Theorem~7.3]{QiaoZhang26}.
If either coset is empty, stop. Take the product of the two
cosets. At each coordinate use the \emph{current} representative
pair \(A,B\) and the joint projection of the current subgroup.
The condition \(Ax=By\) is
\(xy^{-1}-I=A^{-1}B-I\). Use the action \(T\mapsto xTy^{-1}\)
on matrices with cocycle \(xy^{-1}-I\), the displacement of \(I\).
This is a tensor of two slots of dimension \(m_i\). A disjoint
union of two vector sets costs \(2p_i^{m_i}\) points, or use
the corresponding pair of bases and target tables.
Return to the full preimage, including the kernel, multiply by
the old representative on the left, compress and continue.
If nonempty at the end, project to the first factor. Every
coupling is retained.

Omit zero dimensions and put \(d\ge\sum_i m_i\log p_i\).
The doubled base has length at most \(2d\). In coordinate \(i\)
the product of the vector sets has degree \(p_i^{2m_i}\) and
base length \(2m_i\). Thus parameter \(2m_i\) in \cref{lin:tensor}
gives time \(p_i^{O(m_i)}\) up to input polynomials, while the
actual slots give recursion weight \(F(m_i,m_i)\le p_i^{10m_i}\).
A shared table for the target prefix and the original base
has at most \(4d(2\cdot2^{2d})\) entries, enough for the
kernel list by \cref{lin:sift}. The lifted and compressed
lists each need at most \(2d^2\) entries by the group order.
The final list has at most \(d^2\). Thus for \(d\ge1\) at most
\(2^{11d}\) tensor recursion nodes suffice over all coordinates.
\end{proof}

\subsection{Lifts and supports for the position problem}\label{lin:liftsection}
\Cref{lin:split} realizes compatible blocks for \cref{act:diagonal}.
For a position \(x\), \cref{lin:pullback} needs only a short tuple
\(w_x\) with \(C_{w_x}\le C_x\).
\subsubsection{Simultaneous lifts of special linear factors}
\begin{lemma}[Lifting through a flag]\label{lin:split}
Let \(L=\prod_i\SL_{r_i}(K_i)\), with the \(K_i\) of common
characteristic \(p\), \(r_i\ge9\) and \(p\nmid r_i\).
For any invariant subquotient \(M\) of a sum of tensors of
degree at most two in ordinary slots, \(H^1(L,M)=0\).
Let \(\rho\) be a block diagonal action on a list of such slots.
Suppose a matrix group contains for every \(g\in L\) at least
one block upper triangular matrix with diagonal \(\rho(g)\).
Then it contains \(T\rho(L)T^{-1}\) for a single block
unitriangular \(T\).
\end{lemma}
\begin{proof}
\emph{Mixed subquotients.}
For one \(\SL_r(K)\) only the mixed case remains after
\cref{lin:ordinary}. Write \(E=\End_F(K)\), identify \(a\in K\)
with left multiplication in \(E\), and write \(\End_F(K^r)\)
as matrices over \(E\). For \(A=e_{ij}(a)\), \(i\ne j\),
the conjugation difference is \(\delta_AX=AX-XA-AXA\).
On five distinct indices direct multiplication gives
\begin{equation}\label{lin:entry}
 \delta_{e_{mk}(1)}\delta_{e_{ki}(1)}\delta_{e_{jl}(1)}X
   =-e_{ml}(X_{ij}).
\end{equation}
In an invariant subspace \(U\), all off-diagonal entries can
therefore be inserted separately. Moving a row or column by
a shear difference through a spare index shows that the allowed
entries form one \(K\)-bimodule \(D\le E\).

Average an \(F\)-linear projection onto \(D\) under left and
right \(K^\times\). Applied entrywise this gives an equivariant
map \(T_0\). Write \(c\) for averaging under conjugation by
\(K^\times\) and put
\[
 QX=r^{-1}c\Big(\sum_i X_{ii}\Big)I .
\]
Here \(p\nmid r\) is essential for the formula. The identity
\(c(ax)=c(xa)\) follows by changing variables in the average.
It implies \(Q\delta_A=0\), and \(QX\) is fixed.
Ordinary cyclicity of trace over \(E\) would be unjustified.

For \(d\in D,\ u\in K^\times\) take the difference for
\(e_{ji}(u)\) on \(e_{ij}(du^{-1})\). Removing the off-diagonal
entry gives
\(e_{jj}(udu^{-1})-e_{ii}(d)\in U\), also for \(j=i\)
by passage through another index. Averaging over \(j,u\)
shows \(\im(1-Q)T_0\subseteq U\). For \(X\in U\),
\(X-T_0X\) and all its shear differences have no off-diagonal
entries. Thus it is diagonal with equal entries commuting with
\(K\), first using unit shears, then arbitrary coefficients.
It is fixed by \(Q\), whence \(QX\in U\).
For any linear retraction \(S\) to the fixed points of \(U\),
\((1-Q)T_0+SQ\) is an equivariant retraction onto \(U\).
For a subquotient subtract the retraction to the kernel from
a representative, solve in the whole mixed tensor, retract
the potential to the domain, and take its class.

For a sum, use the induced flag of \cref{lin:affine}, subtracting
a lifted potential for the quotient before solving in the
kernel. Coordinate projections need not descend. For the
product solve one factor at a time. After earlier restrictions
vanish, commutation puts subsequent values in the earlier
common fixed space. This is again a subquotient for the new
factor, so the next correction preserves the earlier zeros.

\paragraph{Simultaneous lift.}
Induct from the tail of the list, retaining the label \(g\)
even when its tail action is unfaithful. In coordinates using
the previously obtained \(T_1\) on the tail, the possible lifts
with corrected tail have the form
\[
 (a,T_1 b)\longmapsto (ga+f_g(gb),T_1 gb).
\]
Rows multiply by \(f_{gh}=f_g+g f_h\), where the action on
rows is conjugation between the two slots. Identity-label rows
form an invariant additive group. Each fiber is a full translate,
as seen by taking differences using a common inverse-label
lift. Modulo the identity rows this gives a cocycle in a
quotient of a sum of ordinary tensors. Choose a potential
\(Z\) lifted to the row space. The row \(gZ-Z\) is available
for every \(g\), so use \(T(a,b)=(a-Zb,T_1 b)\). This includes
the empty list and makes all factors lift simultaneously.
\end{proof}

In groups with a form use the hyperbolic Levi
$\operatorname{diag}(A,A^{-\dagger})$ with $A\in\SL_r(K)$, reducing
$r$ by a bounded amount to enforce $p\nmid r$. A field twist in
unitary type is an $F$-linear change of basis. This retains a
constant fraction of the rank. No small-index claim is needed for
this application.
\subsubsection{Small index forces a large fixed block}
The linear case contains the dimension estimate. Its field may
grow with the input. For a point with orbit size at most $2^d$ we
will apply the estimate to its stabilizer, with $b=d/(t\log|K|)$.
\begin{lemma}[Small-index subgroups of the special linear group]\label{ov:support}
Let \(K\) be a finite field and \(P\le\SL_t(K)\) with
\(\log_{|K|}[\SL_t(K):P]\le bt\). For \(b\ge0,\ t\ge200(1+b)\),
\(P\) contains the special linear group on a subspace of
codimension at most \(168b\), fixing a complement pointwise.
If \(7b<1\), then \(P=\SL_t(K)\).
\end{lemma}
\begin{proof}
\emph{A rank bound.}
Suppose every element of an additive group $\mathcal Y\le\Hom_K(A,D)$
has rank at most $r$. There are $A'\le A$ of codimension at most $2r$
and $D_0\le D$ of dimension at most $2r$ with $\mathcal YA'\subseteq D_0$.
Take \(y\) of maximum rank, say \(r>0\). For \(z\in\mathcal Y\)
let \(s\) be its rank from \(\ker y\) to \(\operatorname{coker}y\).
The intersection of \(\im z,\im(z+y)\) contains \(z(\ker y)\).
Their sum contains both \(z(\ker y)\) and \(\im y\).
Hence
\[
 2s+r\le\rank z+\rank(z+y)\le2r .
\]
Apply induction to the compressed group from $\ker y$ to
$\operatorname{coker}y$ and lift the output space. Each side loses at
most $r+2(r/2)$ dimensions. Rank zero is immediate.

\smallskip\noindent\emph{Three blocks.}
Split the space into $A,B,D$ of dimensions differing by at most one.
Let $X_{AB}$ consist of maps $x:B\to A$ with $1+x\in P$, using zero
on other blocks, and likewise for every ordered pair. For
$f=[K:\F_p]$ each additive group has prime-field codimension at most
$fbt$ by the index bound. Commutators give $X_{AB}X_{BD}\subseteq X_{AD}$.
Use the pairing \(\psi(\operatorname{tr}(yx))\), where
\(\psi:K\to\F_p\) is linear and \(\psi(1)=1\). Rank-one
tests give nondegeneracy, so it gives all additive characters. Every $y\in X_{AD}^\perp$ satisfies
\[
 yX_{AB}\subseteq X_{BD}^\perp,\qquad
 f(\dim_K B)\rank_K y\le\operatorname{codim}_{\F_p} X_{AB}
                       +\dim_{\F_p} X_{BD}^\perp\le 2fbt .
\]
Indeed multiplication by $y$ on the full rectangle has the indicated
rank over \(\F_p\). Since \(2bt<\lfloor t/3\rfloor(\lfloor7b\rfloor+1)\),
the rank of \(y\) is at most \(r=\lfloor7b\rfloor\).
Compressing \(X_{AD}^\perp\) gives \(A',D_0\) with losses at most \(2r\) each. Taking orthogonals again shows that $X_{AD}$ contains
\emph{every} map $D/D_0\to A'$. The trace vanishes since the composite
has image in $D_0$ and kills $D_0$.

Do this for all six ordered pairs. In each block intersect the two good
ranges and take a maximal subspace there disjoint from the sum of the
two spaces to be killed. Its codimension in its block is at most
\(8r\), with a complement containing that sum. The loss over
three blocks is at most \(24r\le168b\). All shears between the retained blocks are in $P$
and fix the complements. Commuting through another block supplies the
within-block elementary matrices. 
\end{proof}

Fixing a basis of the complement and its coordinate projections
forces the remaining special linear transformation into $P$.
We extend this conclusion to the groups preserving forms.

\begin{lemma}[Support]\label{lin:support}
For a split form factor \(C\) on \(r\) hyperbolic pairs and
\(P\le C\), suppose \(b\ge0,\ r\ge27000(1+2b)\) and
\(\log_{|K|}[C:P]\le 2br\). There is a list of at most
\(26880b+8\) vectors whose pointwise stabilizer in \(C\) lies in
\(P\). The stabilizer is the elementary group on a split remainder.
\end{lemma}
\begin{proof}
Write \(E(S)\) for the group of moves with both endpoints
perpendicular to a list \(S\). A list of pure hyperbolic pairs
cuts out a split orthogonal remainder. For another such pair \(a,b'\)
perpendicular to \(S\), and \(r>2(|S|+28)\),
\begin{equation}\label{lin:delete}
 E(S)_{a,b'}=E(S\cup\{a,b'\}).
\end{equation}
Indeed, for two perpendicular pairs \((a,b'),(x,y)\)
the word \(R(a,y)R(x,b')^{-1}R(a,y)\) sends the first to the
second. Via a common spare pair any two pairs in the remainder
can thus be matched in six moves. Schreier generators for the
stabilizer have length at most thirteen. For each word choose
a pair perpendicular to its at most 26 endpoints, \(S\) and
the fixed pair. The word fixes both pairs, so commutes with
their signed swap. Conjugating the word by the swap moves all
its endpoints off the fixed pair without changing the element.
This proves the reverse containment needed for equality.

Put \(\beta=2b\), and choose a coordinate set \(J\) of size
\(\lfloor1344\beta\rfloor+1\). Use \cref{ov:support} first
for the special linear copy on the two halves, then for its
conjugate interchanging the halves on \(J\), with signs chosen
to preserve the pairing. Such a swap is an isometry and
normalizes \(C\). In each copy the log index is at most
\(\beta r\). Identify each dual condition with a vector in the
opposite half. In the original coordinates this gives a total
of at most \(672\beta\) vector constraints. Choose a pure
hyperbolic pair in \(J\) perpendicular to them all.
For pure endpoints outside \(J\) perpendicular to the constraints,
a move to either endpoint of this spare pair is in one of the
two special linear stabilizers, according to which copy puts the
two endpoints in opposite halves. Thus \eqref{lin:join} puts
all allowed pure moves in \(P\).

Add both axes on every coordinate in \(J\), obtaining at most
\(3360\beta+2\) constraints. Complete to mutually perpendicular
pure pairs by processing each half of each vector in turn.
Its projection off previously completed pairs is pure. If it
is nonzero add it and a dual partner from the opposite half
in the remainder. This costs at most four vectors per constraint.
The final list \(S\) has length at most \(13440\beta+8\).
In particular \(2(|S|+28)<r\), so repeated use of
\eqref{lin:delete} identifies its stabilizer with \(E(S)\).
All its pure moves are in \(P\), whence so is \(E(S)\) by
the trace correction in \cref{lin:generate}.

The rank restrictions matter. In dimension four over \(\F_2\)
with the split quadratic form, the move on the two positive
unit axes interchanges three pairs among the six vectors of
quadratic value one, so is outside the derived group. Over
\(|K|>3\) a diagonal square \(c^2\ne1\) on the second positive
axis and its inverse on the partner can fix the first pair in
the elementary group, although the elementary group of one
split orthogonal pair is trivial. Indeed multiply the diagonal
Levi element with entries \(c^{-1},c\) by its conjugate
interchanging the halves of the first pair.
\end{proof}

\begin{corollary}[Pulling colors back to tuples]\label{lin:pullback}
Let \(C=\prod_i C_i\) act on at most \(2^D\) explicit positions.
Let \(t_i\) be the natural dimension over \(K_i\), twice the
number of pairs in form type. Set \(b_i=D/(t_i\log|K_i|)\)
and assume the rank thresholds of \cref{ov:support,lin:support}.
The transporter of two colorings inside \(C\), or any later
subgroup, is preserved by replacing them by complete tables
on prime-field vectors and covectors. A sufficient total arity is
\begin{equation}\label{lin:arity}
 \sum_{i\ {\rm linear}} 2\lfloor168 b_i\rfloor
 +\sum_{i\ {\rm form}}\lfloor26880 b_i+8\rfloor .
\end{equation}
\end{corollary}
\begin{proof}
For each position \(x\), \([C_i:C_i\cap C_x]\le 2^D\).
A field functional \(f\) needs just one prime-field functional
\(\psi\circ f\) with \(\psi(1)=1\). If the difference on \(y\)
is \(c\ne0\), test \(c^{-1}y\), using \(K_i\)-linearity.
Search in each factor by increasing length, testing the
Schreier stabilizer generators on \(x\). For generator list
\(S\) and tuple space \(Y\), each trial uses at most \(|Y|\)
representatives and \(2|S||Y|\) such tests. Store the first
success and pad with zeros if needed. Slots of one sign may also
be shared by taking a tuple of components. Concatenation gives
\(w_x\) with \(C_{w_x}\le C_x\), since the separate stabilizers
multiply. Use the same row for both colors. For color \(c\) put
\(c(gx)\) at \(gw_x\) and a fresh symbol off that orbit. The
inclusion makes the entry independent of the representative.
Evaluation at \(w_x\) recovers the original constraint, and
the exterior is invariant under \(C\). This proves both directions.
A later restriction must still be imposed.

For linear factors alone one can charge a row to the actual
orbit length. Put \(P=C_x\), and project \(P\) intersected with
the first \(i\) and last \(k-i+1\) factors respectively to \(C_i\),
where \(k\) is the number of factors. Let \(Q_i\) be the intersection
of the two projections. Telescoping the two chains of kernels gives
\(\prod_i[C_i:Q_i]\le[C:P]^2\). Commutators of the two lifts
are supported at \(i\), so \(Q_i'\le P\cap C_i\le Q_i\).
Apply \cref{ov:support} to \(Q_i\) with its actual log index.
The retained special linear group is perfect and hence in
\(P\cap C_i\). Thus even without constructing \(Q_i\), shortest
successful lengths give a row of size at most
\(\prod_i[C_i:Q_i]^{336}\le[C:P]^{672}\). The total number
of cells is at most the position count to power \(673\).
With no duplicates, the sizes of all shorter trial spaces sum
to less than that of the final one in each factor. This counts
one cached search per length, separately from bit operations.
\end{proof}

\section{Cocycles on subquotients}\label{sec:cocycle}
The cocycles in \cref{sec:errors} and in the prime-field quotients
of \cref{act:shifts} take values in subquotients of permutation
modules. There is also a matrix representation \(\rho\), and its
kernel can act nontrivially on the positions. Thus a decomposition
of the matrix representation alone does not give a decomposition
of the cocycle equation.

After the restriction in \cref{act:diagonal}, a group \(J\) maps
onto a product \(C\) with soluble kernel \(K_0\). \Cref{act:separate} bounds the number of abelian
sections needed to separate these actions. The decisive condition on the remaining module
is the vanishing of the ordered products in \eqref{act:test}. In
matching characteristic they are formed on disjoint blocks. In other
characteristics the same lift occurs three times. Under this condition
\cref{act:triple} reduces the affine equation to \cref{act:mixed,lin:tensor}
with the entire solution coset preserved.

\subsection{Normal subgroups above large classical quotients}
\label{sec:normal}

In applications to the outer search we put \(d=b_n\) as in
\cref{pre:params}, keeping \(z\) unchanged. Here and in \cref{sec:translations,sec:positions},
let \(G\) be given as a permutation group or a quotient of
such a group, with a specified map
\begin{equation}\label{act:budget}
 \rho:G\longrightarrow H\le\prod_{p\in\mathcal S}\GL_{m_p}(p),
 \quad H=\rho(G),\quad
 \log |G|\le Ad^2,\qquad \sum_p m_p\log p\le Ld.
\end{equation}
We use \(2^{Bd}\) as a bound for explicit degrees, bit lengths and
module dimensions, increasing \(B\) by absolute factors for polynomial
operations. Choose positive integral bounds \(A,B,L\).
Here \(A,B\) may be polynomial in \(z\), whereas \(L=O(1)\). Assume \(\log\prod_{p\in\mathcal S}p=O(z^2)\).
For the matrix kernel $K=\ker\rho$ assume
\begin{equation}\label{act:kernel}
 \Xi(K)\le z^{O(1)} d^{3/2}.
\end{equation}
Monotonicity of \(\Xi\) on sections is proved in \cref{glue:kernels}.
The bound comes from \cref{glue:base,fac:mass} and \eqref{fac:h29}. By \cref{fac:kill} a restriction of
logarithmic cost $z^{O(1)}d^{3/2}$ makes the kernel soluble,
absorbing $\log d$ into a power of $z$. Work inside each coset.
In effective quotients all supplied
actions and cocycles must descend to the quotient. We store subgroups
by their full preimages and charge indices in the quotient.

\paragraph{Uniform dependence on the parameters.}
Take \(\theta=1/z\) outside \cref{sec:tables} and
\(\theta=d^{-\sigma}\), \(\sigma=10^{-8}\), for its separate
internal bound. Fix the polynomial bounds in \(z\) on
\(A,B,\Xi(K)/d^{3/2}\). Collect the finitely many exponents \(C\)
in the resulting comparisons, then choose \(\varepsilon>0\) so small that
\begin{equation}\label{act:uniform}
 z^C(1+\log d)^C\le d^{\sigma/2}
\end{equation}
eventually for each of them. The proof will give explicit recurrences
for any operation repeated a growing number of times.

\begin{proposition}[Separation of the large factors]\label{act:separate}
Let \(\pi:J\twoheadrightarrow C=\prod_{\nu=1}^s C_\nu\)
have soluble kernel \(K_0\), with \(|J|\le2^q\), \(q=Ad^2\).
For the split factors of \cref{lin:cut} write \(r_\nu=4m_\nu\)
for the linear dimension or number of pairs. For \(b\ge0\) suppose
\(r_\nu\ge18,\ q^8<2^{r_\nu-2},\ 10q\le b m_\nu^2\).
Put \(D=J^{(q)},\ N=D\cap K_0\) and \(B_0=b+(b+1)(2b+3)\).
There is a \(J\)-normal series with abelian factors
\begin{equation}\label{act:series}
 \begin{gathered}
 1=N_0\le\cdots\le N_t=N,\qquad
 t\le\lfloor\log\max(1,s B_0)\rfloor+2,\\
 J/N\simeq (K_0/N)\times C .
 \end{gathered}
\end{equation}
The second projection is \(\pi\). The computation needs only
the stable derived group, the kernel and its intersection with
that group. No complement in \(J\) is asserted.
\end{proposition}

The proof depends on controlling the nilpotency class of the groups
\(U_\nu\) in \eqref{act:cover}. We first construct central extensions
from subgroups of \(J\) and lift the linear subgroup of each factor.
A bound on consecutive small abelian layers controls the class of
\(U_\nu\). The inclusion \([N,N]\le\prod_\nu U_\nu\) then gives
\eqref{act:series}. No bound on the order of the center of a covering
group of a form factor is needed.

\subsubsection{The central extension needed for the linear copy}
\begin{lemma}\label{act:closed}
Every central extension of \(\SL_r(k)\), \(r\ge5\), over a finite
field \(k\) has a section. If its source is perfect the kernel
is trivial.
\end{lemma}
\begin{proof}
Use \([x,y]=xyx^{-1}y^{-1}\). Write \(X_{ij}(a)\) for
arbitrary lifts of \(1+aE_{ij}\). Their commutators do not
depend on these choices. If \(i\ne l,\ j\ne k'\), the lifts
\(X_{ij}(a)\) and \(X_{k'l}(b)\) commute. Indeed replace the
second by \([X_{k't}(b),X_{tl}(1)]\) using a fresh index.
The first commutes with each entry modulo the center and hence
with their commutator exactly.

For a chain of four different indices and consecutive root
lifts \(x,y,z\), collection of \(xyz\), moving first \(x\)
or first \(z\), gives \([[x,y],z]=[x,[y,z]]\).
Indeed \(x,z\) commute, the two inner commutators commute,
and both outer commutators commute with the three letters by
the previous observation. Define
\(x_{ij}(a)=[X_{ih}(a),X_{hj}(1)]\). Splitting the first
root through a fresh index and applying the chain identity
changes \(h\) to that index. Splitting a second root of
coefficient \(b\) in the same way gives
\([X_{ih}(a),X_{hj}(b)]=x_{ij}(ab)\).
The commutator product identity now gives additivity.
Conjugation by a lift of a monomial matrix acts on these
chosen roots by the exact weighted permutation formula, by
conjugating both entries of the defining commutator.

\paragraph{The diagonal error.}
Put \(x=x_{ij}\), \(y=x_{ji}\) and
\(w(s)=x(s)y(-1/s)x(s),\ h(s)=w(s)w(-1)\) for \(s\ne0\).
Conjugation gives \(w(s)x(a)w(s)^{-1}=y(-a/s^2)\), hence
\(w(s)=y(-1/s)x(s)y(-1/s)\). For \(s+t=1,\ st\ne0\)
root addition gives
\[
 w(s)x(-1)w(t)=x(s^2)w(st)x(t^2).
\]
Move the outside roots through \(w(s),w(t)\), using
\(y(-1)w(-1)y(-1)=x(-1)\). Equivalently
\(w(st)=w(s)w(-1)w(t)\), giving \(h(st)=h(s)h(t)\)
for these pairs.
For a third index \(k'\), the central commutator
\(\beta(s,t)=[h_{ik'}(s),h_{ij}(t)]\) is bimultiplicative
since the diagonal products are correct modulo the center.
Conjugation scales \(w_{ij}(t)\) to \(w_{ij}(st)\), so
\[
             \beta(s,t)h(t)h(s)=h(st).
\]
Interchanging the complementary parameters gives
\(\beta(s,1-s)=1\). Let \(g\) generate \(k^\times\).
If a prime \(l\) divides the order of \(\beta(g,g)\), it
divides \(|k^\times|\). For \(x\in\langle g^l\rangle\)
write \(1-gx=g^j\). Bimultiplicativity forces \(l\mid j\),
so \(x\mapsto1-gx\) injects this subgroup into itself while
missing one. Thus \(\beta=1\) and \(h\) is multiplicative.

\paragraph{Elimination in the extension.}
On a set of indices fix \(d\) and a partner \(e\). Let
\(B_i\) be generated by roots with source column different
from \(i\), and \(C_i\) by those with column \(i\). A word
in the chosen lifts has the form
\begin{equation}\label{act:pivot}
 c w b h_{de}(s),\qquad c\in C_i,\ b\in B_d,\quad
 w=1\ (i=d)\ \text{or}\ w_{id}(t)\ (i\ne d).
\end{equation}
To check this, a factor in \(B_i\) immediately before \(w\)
passes through to \(B_d\). A new turn \(w_{ji}(u)\) there
changes the pivot to \(j\), by
\[
 w_{ji}(u)w_{id}(t)=w_{jd}(ut)w_{ji}(u)
       \quad(j\ne d),\qquad
 w_{di}(u)w_{id}(t)=h_{di}(ut).
\]
The first is monomial conjugation, the second uses
\(w_{id}(t)=w_{di}(-1/t)\) and multiplicativity.
Changing the partner \(i\) to \(e\) costs an element of \(B_d\)
by conjugating the diagonal by \(w_{ie}(1)\), which belongs
to \(B_d\) when \(i\ne e\) and is normalized into \(B_d\)
by that diagonal.

Under left multiplication a root with target different from
\(i\) either joins \(C_i\) or normalizes it and passes through.
For left multiplication by \(x_{ij}(a)\), write
\(c=A x_{ji}(u)\) with the \(j\) entry removed from \(A\).
If \(u=0\), \(A^{-1}x_{ij}(a)A\in B_i\) by the root relations.
If \(u\ne0\), the identity
\([x_{kj}(b/u),x_{ji}(u)]=x_{ki}(b)\) gives
\(c=D_0x_{ji}(u)D_0^{-1}\) with \(D_0\in C_j\cap B_i\).
Use \(x_{ji}(u)=x_{ij}(1/u)w_{ji}(u)x_{ij}(1/u)\).
The pivot is now \(j\), so the pending operation has target
different from the pivot. Only the old nonzero entry was inverted.
This proves \eqref{act:pivot} by induction on words.

For identity projection, the image of the \(d\)th unit vector
forces \(i=d,\ s=1,\ c=1\), since column parameters add
exactly. In \(B_d\) collect the \(d\)th row and the square
omitting \(d\). Projection detects that row by its coordinate
functional, and the smaller square by induction, starting
with no roots on one index. The original root relations hold
throughout this induction. Thus the lift subgroup maps
isomorphically onto \(\SL_r(k)\) by elementary generation.
The full extension is its product with a central kernel, so
perfection removes that kernel.
\end{proof}

\subsubsection{A test in a different characteristic}
\begin{lemma}[Cross-characteristic actions]\label{act:cross}
Let \(P\) be finite perfect with nilpotent normal subgroup \(R\).
Suppose \(W=P/R\) is normally generated by the image of
\(\SL_n(k)\) under a homomorphism \(f\), with \(k\) a finite
field of characteristic \(p\). On a finite abelian group \(Y\)
of order prime to \(p\), \(P\) acts trivially in either case below.
\begin{enumerate}
 \item \(|Y|\le2^a\) and \(a^8<2^{n-2}\).
 \item Nine nonidentity matrices \(s_i\in\SL_n(k)\) on disjoint
 blocks leave a spare coordinate. There are commuting lifts of
 the \(f(s_i)\) for which every product of three differences
 at distinct indices kills \(Y\).
\end{enumerate}
\end{lemma}
\begin{proof}
\emph{Two centralizer tests.}
Let \(A\) be the kernel on \(Y\), \(L\le\End Y\) the additive
span of the actions of \(R\), and \(B\) the kernel on \(L\)
under conjugation. It suffices to show trivial action on
\[
                 (\End Y)^R,\qquad (\End L)^R .
\]
Indeed \(H\le B\) exactly when \([H,R]\le A\), in which case
the first test gives \([P,H]\le A\). The second test similarly
takes \([H,R]\le B\) to \([P,H]\le B\). It follows in this
last case that \([P,[P,H]]\le A\) by the first test. The
three subgroups lemma modulo \(A\) and perfection give
\([P,H]\le A\), hence \(H\le B\).
Descend the lower central series of \(R\) to get \(R\le B\),
then \([P,R]\le A\) and \(P=[P,P]\le A\).
Both test spaces carry genuine actions of \(W\).

\paragraph{A size bound.}
On an abelian group \(Z\) of order at most \(2^c\), prime to
\(p\), we prove triviality for \(W\) if \(c^2<2^{n-2}\).
Write \(x_{ij}(t)=1+tE_{ij}\). For \(u=x_{ij}(t)\), use
\(a_h=x_{ih}(t),\ b_h=x_{hj}(1)\) for every other index.
They commute with \(u\), with \([a_h,b_l]=u\) for \(h=l\)
and one otherwise. In \(\End Z\) denote by \(U\) the action
of \(u\), and by \(X_\epsilon\) the action of the product of
the \(b_h\) selected by a binary string \(\epsilon\). For
\(T\) left multiplication by \(U-1\), the conjugation
differences \(D_h\) of \(a_h\) commute with \(T\) and satisfy
\(D_h X_\epsilon=\epsilon_h T X_\epsilon\).

If \(U\ne1\), all positive powers of \(U-1\) are nonzero.
Indeed on \((U-1)^2z=0\), use \(U^pz=z+p(U-1)z\)
and cancel \(p\), then iterate. Apply \(D_h\) or \(T-D_h\)
according to the desired bit. Their product kills all other
patterns and gives \(T^{n-2}X_\epsilon\ne0\) on this one.
Thus all \(2^{2^{n-2}}\) subset sums are distinct. Yet
\(|\End Z|\le 2^{c^2}\) since \(Z\) has at most \(c\) generators.
This proves the assertion by normal generation. Apply it to the
two test spaces with \(c=a^2,a^4\), respectively.

\paragraph{Nine blocks.}
For a conjugation difference use
\(gXg^{-1}-X=((g-1)X-X(g-1))g^{-1}\).
With commuting letters, vanishing at length \(k\) on a module
implies vanishing at length \(2k-1\) on endomorphisms, since
each term has at least \(k\) distinct differences on one side.
Thus \(3,5,9\) suffice through the two tests. On either test
space the ninefold product for \(f(s_i)\) vanishes.

In \(A_1(x-1)B_1=0\) we may replace \(x\) by \([x,y]\)
if \(y\) commutes with the prefix and suffix and \(x\) with
the suffix. Multiply the new expression on the right by \(yx\)
to obtain \(A_1(xy-yx)B_1=0\).
Choose \((s_i^{-1}-1)_{a_i b_i}=c_i\ne0\), a spare coordinate
\(o\), and \(v\) in the first block distinct from \(b_1\).
The two successive replacements are
\[
 u_i=[s_i,x_{o a_i}(1)]=1+E_{o a_i}(s_i^{-1}-1),
 \qquad [u_i,x_{b_i v}(c_i^{-1})]=x_{ov}(1).
\]
In the first pass different blocks commute with each other's
shears into \(o\). In the second, each new shear commutes with
the earlier replacements \(x_{ov}(1)\) and every later \(u_j\).
Thus the ninth power of a single shear difference is zero.
Cancel powers as before. A unit shear normally generates
\(\SL_n(k)\) by commutation through a third index, proving
triviality.
\end{proof}

For a \(p\)-group kernel and \(Y\) an abelian \(\ell\)-group,
\(\ell\ne p\), take a prime \(u\in\{2,3,5\}\) outside
\(\{p,\ell\}\). For \(n\ge46\) use a double transposition,
three-cycle or five-cycle, respectively, on each of nine
five-dimensional blocks. Schur--Zassenhaus in the preimage
of the generated image gives simultaneous commuting lifts.
Every triple generates a group of order at most \(5^3\).
This bound applies to a triple, even if the nine elements
together generate a larger group.

\subsubsection{The kernel attached to one factor}
For the proof of \cref{act:separate} let \(P_\nu\) be the
stable derived group of \(\pi^{-1}(C_\nu)\). It is perfect,
normal in \(J\), and maps onto the factor by perfection.
Suppress \(\nu\) and write
\begin{equation}\label{act:cover}
 R=P\cap K_0,\qquad U=[P,R],\qquad
 P\twoheadrightarrow W=P/U\twoheadrightarrow C_\nu .
\end{equation}
The second map is central and \(W\) perfect. The three
subgroups lemma gives
\begin{equation}\label{act:radp}
 [P,K_0]=[P,[P,K_0]]=[P,R]=U=[P,U].
\end{equation}
Indeed \([P,K_0]\le R\), and
\([[P,P],K_0]\le[P,[P,K_0]]\). Similarly for \(R\).

In \(C_\nu\) take \(\SL_{r_\nu}(k)\) on the linear space or
the first half with its forced opposite action. Lift this
copy to \(W\) by pulling back the central extension and using
\cref{act:closed}. It normally generates \(W\). In form type
a normal subgroup containing the linear copy contains all
same-side roots by \eqref{lin:join}, taking one opposite-side
move through a spare pair. Hence its image is all of \(C_\nu\).
The remaining quotient is central and perfect, thus trivial.

We claim \(U\) is a \(p\)-group for the defining prime \(p\).
Keep \(W\) fixed and use induction on the size of the soluble
kernel \(U=[P,U]\). For nontrivial \(U\) take a minimal
nonzero \(P\)-normal subgroup \(M\) therein, elementary abelian
of some characteristic. Induction gives a \(p\)-group \(U/M\).
If \(M\) has different characteristic, apply \cref{act:cross}
to \(P/M\) on \(M\), with \(a=q\). This makes \(M\) central.
A Sylow \(p\)-subgroup \(S\) of \(U\) maps onto \(U/M\), so
\(U=SM\). Thus \(S\) is normal and hence characteristic in
\(U\). Now \(U=[P,U]=[P,S]\le S\), proving the claim.

\paragraph{Generation on pairs of blocks.}
Write \(r_\nu=4m\) and divide the lifted linear coordinates
into \(m\) four-dimensional blocks. On a plane use the
matrix \(A=-I_2\) in odd characteristic, and
\(\left(\begin{smallmatrix}0&-1\\1&-1\end{smallmatrix}\right)\)
in characteristic two. On block \(i\) put \(t_i=A\oplus A^{-1}\)
and use the identity elsewhere. Include the inverse transpose
on the opposite half, which sends \((x,y)\) to
\((-x-y,x)\) for the displayed order-three matrix.
In \(W\) put
\begin{equation}\label{act:twosites}
 D_{ij}=\langle [t_i,y]:\ [t_i t_j,y]=1
                 \ \text{or}\ [t_i^{-1}t_j,y]=1\rangle
 \qquad(i\ne j).
\end{equation}
These groups together generate \(W\).
Indeed on rectangular shears from \(j\) to \(i\) let \(L,T\)
be the commuting parameter actions by \(t_i,t_j^{-1}\).
In odd characteristic \(L=T=-1\). In characteristic two
\(L^2=L+1,\ T^2=T+1\). In either case \(L-1\) is invertible.
Decompose a preimage \(x=y+w\) with \(Ly=Ty,\ LTw=w\).
Use \(w=0\) in odd characteristic and \(w=(L-T)x\) otherwise,
since \((L-T)^2=L-T,\ LT(L-T)=L-T\) there. The commutators
in \eqref{act:twosites} therefore supply all rectangular
shears and hence the linear copy.

For forms take one same-side move on each half using the
two unit axes of one plane. Each commutes downstairs with
all tests, by the two plane formulas (in characteristic two
\(\eta=-1\)). Conjugate the lifted linear copy by any lift
of either move. This preserves the construction of
\eqref{act:twosites}, since replacing a test by another lift
of it leaves every commutator with it unchanged. This argument
uses equality of commutators, without assuming that commuting
images have commuting lifts. Thus the generated group contains
both conjugate copies as well.

Downstairs let the initial move on one half be \(R(a,u)\)
with partners \(b',v\). For a target \(R(x,y)\) on that side
choose spare pure pairs \((c,f),(k',e)\), the first perpendicular
to \(b',v,x,y\) and the second also to the first. Orient and
scale partners to pair to one. Apply \eqref{lin:join} in
succession with \(R(b',c),R(v,k'),R(f,x),R(e,y)\).
This gives \(R(u,c),R(c,k'),R(k',x),R(x,y)\), respectively.
For the first step the conjugate copy and the initial linear
copy suffice even if \(R(a,u)\) itself has not been obtained.
Signs can be absorbed into the free parameters. By
\cref{lin:generate} the image is full. Perfection of \(W\)
and centrality finish the generation claim.

\subsubsection{Counting small layers}
\begin{lemma}[Small abelian layers]\label{act:shortmodule}
Let \(W\) act on an abelian \(p\)-group \(M\) with
\(|M|^2<p^{m^2}\). For \(i\ne j\),
\(M=M^{t_i}+M^{t_j}\).
\end{lemma}
\begin{proof}
Write \(t_i=L_i R_i^{-1}\) for the two plane operators.
For two commuting plane operators \(L,R'\), the difference
\(L-R'\) is injective on its image. Indeed the image is
killed by \(L+R'\) or \(L^2+LR'+(R')^2\) according to
their common period two or three. On the kernel this gives
an invertible multiple of a unit. Finiteness therefore gives
the direct sum of image and kernel.

For odd \(p\) use \(M\) with weights \(1,-1\). For \(p=2\)
use \(M^2\) with weights \(1,\omega,\omega^2\), where
\(\omega(x,y)=(-y,x-y)\). The period polynomial splits and
distinct weights have invertible difference, since \(3\) is
a unit in the latter case. If
\((L_i-R_i)(L_j-R_j)\ne0\), its image contains a nonzero
simultaneous weight vector. For each of the commuting plane
operators apply the linear factors until the next one would
give zero. Previously obtained eigenvalue equations persist.
By injectivity on the images the two weight labels in each
of the indicated pairs differ.

All plane permutations have determinant one. Arrange the
two unequal pairs in two different rows of \(m\) planes each.
Each nonconstant row has at least \(m\) permutations by the
binomial bound on a nonempty proper color class. Thus there
are at least \(m^2\) distinct nonzero weight spaces. Their
sum is direct. In any relation apply a factor killing one
weight and invertible on another, then induct on the number
of weights. Each nonzero space has order at least \(p\), a
contradiction. Decompose by the kernel and image of \(L_j-R_j\).
They are fixed by \(t_j\) and \(t_i\), respectively.
\end{proof}

Let \(\gamma_i=\gamma_i(U)\) and \(L_i=\gamma_i/\gamma_{i+1}\).
The action on \(L_i\) factors through \(W\). Call degree \(i\)
large when \(p^{m^2}\le |L_i|^{10}\), including equality.
Since \(|U|\le2^q\), at most \(10q/m^2\le b\) degrees are
large. Take a run of \(l\) consecutive small nonzero layers
and let \(M\) be their product. Apply \cref{act:shortmodule}
\emph{separately} on the layers. Set \(z_0=4^{-1}\) for
odd \(p\), \(z_0=3^{-1}\) for \(p=2\), modulo \(|M|\), and put
\begin{equation}\label{act:decomp}
 P_i=z_0(2-t_i-t_i^{-1}),\qquad o=1-\sum_iP_i .
\end{equation}
The period relations give \(P_i(t_i-1)=t_i-1\). These are
pairwise orthogonal projections since \((t_i-1)(t_j-1)=0\).
The same formula for \(t_i^{\pm1}t_j\) gives \(P_i+P_j\).
Each \(D_{ij}\) acts only on these two summands. Indeed each
\(y\) in \eqref{act:twosites} commutes with that sum,
and \(t_i\) is the identity on its complement.
Thus \(W\) fixes the \(o\)-summand pointwise.

\paragraph{Identifying the moving summands.}
The elementary block shear \(x=x_{ij}(1)=[s,t]\), with
\(s=x_{ik}(1),\ t=x_{kj}(1)\) for a third block \(k\),
acts with identity diagonal blocks. Here the scalar \(1\)
denotes the identity four-by-four rectangle. Write \(P=P_i\)
and \(Q=P_j\). Since \(xs=t^{-1}st\), \(x\) commutes with
\(s\) and \(t\) fixes \(P\) on both sides,
\begin{equation}\label{act:shear}
 P(x-1)sP=0,\qquad P(x-1)s(1-P-Q)=0 .
\end{equation}
Cancel \(s\), which commutes with \(Q\), to get \(P(x-1)P=0\).
Use \(xt=sts^{-1}\) for the other endpoint, and interchange
the two shears for the inverse.
The signed swaps \(w_{ij}=x_{ij}(1)x_{ji}(-1)x_{ij}(1)\)
have natural action \((a,b')\mapsto(b',-a)\).
With \(w_{ii}=1\), one has \(w_{ij}w_{jk}P_k=w_{ik}P_k\).
For distinct labels this follows from
\(w_{ij}w_{jk}=w_{ik}w_{ij}\) and support, and for a return
from \(w_{ij}^{-1}=w_{ji}\). Thus all moving summands are
identified with a single abelian group. Transport any ordered
pair \(i,j\) to \(u,v\) by moving \(j\) to \(k\ne i,u\),
then \(i\) to \(u\), then \(k\) to \(v\), omitting stationary
moves. Each step uses the positive direction of a swap.

\paragraph{The graded operators.}
Use \(L_j\) for the lower central quotients again. On \(M\)
let \(\mathcal A_j\) be the image of \(L_j\) by the adjoint
action, interpreting targets outside the run as zero. These
are additive groups normalized by \(W\), with
\([\mathcal A_j,\mathcal A_k]\subseteq\mathcal A_{j+k}\)
for the ring commutator. To see this, work modulo
\(\gamma_{i+j+k+1}\) on \(x,y,z\) of degrees \(i,j,k\).
Compare conjugation of \(z\) by \(xy\) and by \([x,y]yx\).
The commutator weight bound cancels the terms of lower degree,
giving \([x,[y,z]]=[y,[x,z]]+[[x,y],z]\) in additive notation.
The product identities for commutators give biadditivity.
Degrees only increase, so truncation preserves the calculation.
Since \(L_{j+1}=[L_1,L_j]\), a nonzero value on the last
layer detects a commutator from the preceding one. Repeating
gives a nonzero word of length \(l-1\) in \(\mathcal A_1\).

\paragraph{Three moving indices suffice.}
Number the fixed summand \(0\), with projection \(o\). Write
\(X_{ij}\) for the block from \(j\) to \(i\). Define
\begin{equation}\label{act:offdiag}
 W_n=\bigcap_{i\ne j,\ i,j>0}
           \{ X_{ij}:X\in\mathcal A_n\}.
\end{equation}
Transport of ordered pairs makes these sets identical.
A cut at \(i\) sends \(X\) to
\(z_0(2X-t_iXt_i^{-1}-t_i^{-1}Xt_i)\).
It preserves entries having exactly one end at \(i\), kills
entries with neither end there and stays in \(\mathcal A_n\).
For small degree \(n\) each element of \(L_n\) is a sum of
elements fixed by one of \(t_i,t_j\) for each pair \(i\ne j\).
Thus \(W_n=0\) by cutting at both ends.

All moving entries of \(\mathcal A_1\), including diagonal
ones, lie in \(W_1\), and \(o\mathcal A_1o=0\).
Indeed let \(s\) be a block shear as in \eqref{act:shear}
or its inverse and write \(a=s_{ij},\ b'=s_{ji}\).
For \(Y=sXs^{-1}\) we have
\(Y_{ii}-X_{ii}=aX_{ji}-Y_{ij}b'\).
Left multiplication by \(a\) preserves \(W_1\). To see this
place an entry at \(jk\) for a spare \(k\), cut at \(j\)
to clear \(ik\), and read \(Y_{ik}\). Place \(Y_{kj}\)
and solve backwards for \(X_{ki}\) for right multiplication
by \(b'\). Hence each diagonal is unchanged modulo \(W_1\)
under products of the shears. By the swaps all moving
diagonals agree modulo \(W_1\). By \eqref{act:radp},
\(L_1=[W,L_1]\), so \(\mathcal A_1\) is generated by
conjugation differences for the generators in
\eqref{act:twosites}. Each fixes the fixed summand and a
spare moving summand, proving the claim.

One has \(W_nW_l\subseteq W_{n+l}\). At a desired pair \(i,j\)
choose a spare \(k\), place the entries at \(ik,kj\) in
\(X,Y\) of the two degrees and cut \(Y\) at \(j\) and \(k\).
Then \([X,Y]_{ij}=X_{ik}Y_{kj}\). Also
\(X_{i0}Y_{0j}\in W_2\) for \(X,Y\in\mathcal A_1\), even for
\(i=j>0\). Move these two entries independently to \(u0,0v\)
for any distinct moving indices \(u,v\). Cut the second
operator at \(v\), killing its \(u0\) entry. The \(uv\)
commutator entry gives the desired product plus products
through moving indices already in \(W_2\). Subtract those.
Inserting \(1=o+\sum P_i\) after one letter, and again after
two if the first insertion uses \(o\), now shows by induction
that every moving entry of every length-\(n\) word in
\(\mathcal A_1\) belongs to \(W_n\).

If \(j,j+1\) are small, words of either length take moving
inputs to the fixed summand. A word of length \(j+1\) thus
kills moving inputs, since the last operation sends the fixed
summand into the moving one. Words of length \(j+2\) vanish
on all inputs. Among the first \(\lfloor b\rfloor+1\) disjoint pairs of
consecutive positive degrees some pair is small in both
degrees. A nonzero word has length at most \(2b+2\), so each
run has length at most \(2b+3\). We have proved
\begin{equation}\label{act:class}
            \cl(U)\le b+(b+1)(2b+3)=B_0 .
\end{equation}
Only one spare moving index was needed at each multiplication.

\begin{proof}[Completion of the proof of \cref{act:separate}]
Every strict derived step halves the order or better, so
\(D=J^{(q)}\) is perfect. It equals \(\prod_\nu P_\nu\).
The product is contained by perfection and maps onto \(C\),
so its quotient in \(J\) is soluble. Thus
\(J=DK_0,\ N=D\cap K_0\), proving the product assertion by
the map \(x\mapsto(xD,\pi x)\) and \(J/D\simeq K_0/N\).
Moreover
\[
 [N,N]\le[D,K_0]\le\prod_\nu U_\nu .
\]
The last product has class at most \(sB_0\). A left-nested
commutator of letters from the various normal subgroups lies
in \(\gamma_j(U_\nu)\) whenever \(j\ge1\) of its letters
are from \(U_\nu\), since intervening letters preserve that
term. Such words generate the corresponding lower central
term by the product identities. Now
\(U^{(i)}\le\gamma_{2^i}(U)\) for any group \(U\), giving
the bound in \eqref{act:series} with one more abelian layer.
Compute \(D,K_0,N\) by \cref{lin:ops}. Follow the derived
series of \(N\) to one and use \(N_i=N^{(t-i)}\) in reverse.
If \(s=0\) the actual length is zero. For the action of
\((1,c)\) lift \(c\) in \(D\). For \(g\in J\) lift \(\pi g\)
to \(y\in D\) and use \(gy^{-1}\) for the first component.
The choices need not be multiplicative. No prime bound on
\(R_\nu/U_\nu\) has been used or obtained.
\end{proof}

\subsection{Separating the matrix projections}\label{act:diagonal}
Use \eqref{act:budget} after making its kernel \(K\) soluble.
The row at \(p\) has faithful image \(H_p\) on the original
space of dimension \(m_p\). Combine equal primes by direct
sum and omit zero-dimensional rows. If one is given only
\(|K|\le 2^{h_0d^2}\), take \(A=h_0+L^2\), since the images
of bases give \([G:K]\le2^{(Ld)^2}\). Round upper bounds up
to integers. Put \(q=Ad^2\). Use \(Z=z\) in the outer application
and \(Z=\lceil d^\sigma\rceil\) for the separate call inside
\cref{sec:tables}. Thus \(\theta/2\le1/Z\le\theta\).

\paragraph{The actual restriction.}
Set \(\ell_0=\lceil d/Z\rceil,\ h=\operatorname{bits}(Ld)\).
For \(L\le d\) it suffices that
\begin{equation}\label{act:cutroom}
 \max(h,35,c_*)L Z^2\le d,\qquad
           (16\operatorname{bits}(q)+43)Z\le d .
\end{equation}
Apply \cref{lin:cut} at \(\ell=\ell_0\) to each original
projection. Use \(H_p^0\) for its \emph{second} restriction
\(H_1\). In particular if all composition factors of that
space have dimension at most \(\ell_0\), take \(O_p(H_p)\).
Write \(H^0=H\cap\prod_p H_p^0,\ J=\rho^{-1}(H^0)\).
Then
\begin{equation}\label{act:cut}
 \log [G:J]\le\sum_p \log[H_p:H_p^0]
 \le (h+\ell_0+6)Ld\le\lfloor2Ld^2/Z\rfloor .
\end{equation}
Indeed \(h\le\operatorname{bits}(q)\) and
\(h+7\le d/Z\). On the \(s\) retained rows let \(k_i\)
be the size of the trimmed natural space over the field
of order \(p_i^{f_i}\). The pre-trim degrees are at least
\(\ell_0\). By \eqref{lin:filtercost},
\begin{equation}\label{act:volume}
 s\le LZ,\qquad \prod_i p_i^{f_i}\le2^{LZ},
 \qquad \prod_i k_i\le 2^{Ld},\qquad 2r_i+10\ge\ell_0 .
\end{equation}
Here \(r_i\) counts pairs in form type. In particular
\(q^8<2^{r_i-2}\). Set \(b=2560AZ^2\). Then
\(m_i=r_i/4\ge\lfloor(\ell_0-10)/8\rfloor\ge\ell_0/16\)
so \(10q\le b m_i^2\).

Denote by \(C_p\) the product retained at \(p\), and by \(K_0\)
the kernel in \(J\) of the joint map to \(C=\prod_p C_p\).
Fix the computed list of representative rows once. On \(J\)
the common kernel of their ordinary pre-trim actions is \(K_0\).
Discarded representatives act trivially and the retained
restriction is faithful on its block. With
\(R_*=\bigcap_p\rho_p^{-1}O_p(H_p)\),
\begin{equation}\label{act:gap}
 K\le R_*\le K_0,\qquad [K_0,K_0]\le R_* .
\end{equation}
Thus \(K_0\) is soluble. More precisely, for \(m_p\le2^u\)
at every prime, \(K_0^{(u+1)}\le K\) by the flag bound in
\cref{lin:cut}. The stronger conclusion there, obtained from
\cref{lin:matching}, gives \(K_0=R_*\). Position transport
uses only the inclusions.
Here and below the second restriction is independent of
any claim that the first, characteristic restriction could
serve in its place.

\paragraph{Simultaneous surjectivity.}
For a fixed \(p\), in \(\rho_p^{-1}(H_p^0)\) choose an
inclusion-minimal subgroup \(Y\) still mapping onto \(C_p\).
It is perfect and its kernel lies in its Frattini subgroup,
since a maximal subgroup missing part of the kernel would
also map onto \(C_p\). Thus the kernel is nilpotent. Indeed
the Frattini argument for a Sylow subgroup of the finite
Frattini subgroup makes its normalizer the whole group.

Every other row space has order at most \(2^{Ld}\) prime to
\(p\). The two centralizer tests of \cref{act:cross} apply to
\(Y\) on it. Each test space has order at most \(2^{(Ld)^4}\),
so every factor of \(C_p\) acts trivially there by the binary
argument, using \((Ld)^8\le q^8<2^{r_i-2}\). Hence \(Y\)
acts trivially on all other rows. These choices are used
only for existence.

Let \(D_p\) be the stable derived group of \(H_p^0\). The
image in \(H_p^0\) of elements trivial at all other primes
is normal there and covers \(C_p\). Its quotient is soluble
by the local kernel bound, so it contains \(D_p\).
Consequently
\begin{equation}\label{act:couple}
        \prod_p D_p\le H^0,\qquad
        J\twoheadrightarrow H^0\twoheadrightarrow C .
\end{equation}
Distinct characteristics alone would fail, as the diagonal
copy of \(A_5\) in the permutation representations of dimension
five in characteristics two and three shows. We have now
established all inputs of \cref{act:separate} for the same
representatives used in the computation.

\paragraph{Traversal costs.}
For the array construction of \cref{lin:construction} impose
also \(\lfloor\ell_0^2/2\rfloor\ge Ld\max(h,c_*,8)\) and
\(4L^2Z^3\le d\), valid in both applications. Its rank cutoff
\(s_j\le4L^2Z^2\), so each list has size
\begin{equation}\label{act:arraywork}
             p^{2a_js_j}\le2^{8L^3d Z^2}
                      \le2^{\lfloor 2Ld^2/Z\rfloor}.
\end{equation}
Compress the input generators of \(G\) to at most \(q\).
Use one traversal for the joint intersection with the local
membership tests. The computation permits repeated projections.
For separation combine equal primes first. With \(r=[G:J]\),
each of at most \(r+1\) passes uses at most \(2qr\) edges and
\(r\) membership tests per edge. For \(stJ=uJ\) the correction
is \(u^{-1}st\). In branch \(tJ\) keep the source and use target
\(x\mapsto e(tx)\). By \cref{pre:merge} the merged nonempty
list has length at most \(r(q+1)-1\) before final compression to
at most \(q\).

By \cref{lin:ops,lin:construction} and \eqref{act:arraywork},
the group operations, actions, coordinates and root tests take
\(O(Ld^2/Z+Ld\log(Ld+2)+Bd)\) logarithmic work up to input
polynomials.

The selected pre-trim rows give a base of length at most \(Ld\)
on at most \(2^{Ld}\) points after omission of zero-dimensional
summands, since the sum of the remaining sizes is bounded by
their product. Use the action kernel and the same base to
compute the intersection in \eqref{act:series}. Each derived
step takes at most \(q^2\) commutator seeds followed by normal
closure, with at most \(2|S|q\) candidate conjugates for an
ambient list \(S\) when only new generators are queued.
Use at most \(q\) strict steps to stabilization. Storing
\(D,K_0\) and all \(t\) nontrivial terms from \(N\) uses
at most \((t+2)q\) generators. The first missing term is
trivial also when \(t=0\).

\paragraph{Simultaneous realization of the linear subgroups.}
By \cref{lin:cut} using \eqref{lin:projective}, the representation
on the original flag factors has only natural, dual and
trivial summands on \(H_p^0/O_p(H_p)\). For a linear subgroup
in each retained factor choose a block of dimension at least
nine prime to \(p\), shortening by one if needed. Apply
\cref{lin:split} to the whole product, using the Levi copy
for forms. A simultaneous conjugate in \(H_p^0\) lies in
\(D_p\) by perfection, hence occurs independently by
\eqref{act:couple}. This stronger realization is separate
from the central lifts in \eqref{act:cover}, which suffice
for the tests below.

\subsection{Soluble actions and tensor factors}\label{act:soluble}
Put \(N=\lceil2^{Bd}\rceil\).
Every element \(g\) on a permutation module of degree at most
\(N\) satisfies
\begin{equation}\label{act:cycle}
                      \prod_{j=1}^N(g^j-1)=0 .
\end{equation}
For each coordinate put its period factor last. The identity
persists on restrictions and subquotients.

\begin{lemma}[Soluble bounds]\label{act:primitive}
For an irreducible soluble group \(D\le\GL(M)\) on a nonzero
prime-field space, \(4|D|\le|M|^4\) and \(16|D|\le|M|^5\).
For a primitive soluble permutation group \(J\) of degree \(l>1\),
\(4|J|\le l^5\) and \(16|J|\le l^6\).
\end{lemma}
\begin{proof}
The first assertion is the soluble case of \cref{fac:ambient}.
For the second, a minimal nontrivial normal subgroup is elementary
abelian and transitive, hence regular of order \(l\). A point
stabilizer acts faithfully on it by conjugation, since a commuting
permutation fixing a point fixes every point. The action is
irreducible since invariant subgroups give blocks. Apply the first
assertion and multiply by \(l\).
\end{proof}

For a soluble group \(D\) on \(M\ne0\) with \(\dim M\le a\),
we now seek a split or a small image, allowing reducible actions.

\paragraph{Common kernels.}
For an abelian normal group \(Z\), consider its commutative
operator algebra. Start with \(M\). If the image algebra on
the current common kernel is not a field, intersect with the
kernel of a lift of a nonzero nonunit there. This strictly
decreases the space, keeping it nonzero. At a field, every
operator restricts either to zero or to an injection. Distinct
conjugates of this final space are in direct sum. To isolate
one summand, for each other choose an operator killing that
other summand and injective on this one. Their product works
since all preserve the common kernels. A proper orbit sum or
a nontrivial decomposition of the whole space gives a split.
Every summand is stable under the full commutant of \(D\).
In the remaining case \(Z\) acts freely away from zero and is
cyclic, as a subgroup of a finite field's multiplicative group.
Under \eqref{act:cycle} it has order at most \(N\) by applying
the identity to a generator.

\paragraph{Centralizers.}
Fix an abelian \(Z\triangleleft D\) acting freely on \(M\setminus\{0\}\)
and put \(Q=D/Z\). Starting from \(R=1\), grow an abelian normal
\(R\le C_D(Z)/Z\) of \(Q\). Write \(B_2\) for its preimage
in \(D\) and \(T=C_Q(R)\). Maintain \([Q:T]\le |R|^4\).
Indeed, if \(A\) is minimal normal in \(Q\), contained in
\(C_D(B_2)/Z\) and disjoint from \(R\), replace \(R\) by \(RA\).
The product is abelian since \(A\) is elementary abelian and
centralizes \(R\). The new centralizer is \(T\cap C_Q(A)\).
By irreducibility of conjugation on \(A\) and \cref{act:primitive},
\([T:T\cap C_Q(A)]\le[Q:C_Q(A)]\le |A|^4\).

\paragraph{Separating the lifts.}
If \(C_D(B_2)=Z\), choose a lift \(x_t\) for each \(t\in T\).
The labels \(\chi_t(b)=[b,x_t]\in Z\) on \(B_2\) are distinct.
Equal labels would put \(x_u^{-1}x_t\) in \(C_D(B_2)=Z\).
The joint spaces
\[
 \{f\in\End M : bfb^{-1}=\chi_t(b)f \text{ for all } b\in B_2\}
\]
contain \(x_t\). To separate two labels subtract left multiplication
by one label from conjugation by a distinguishing \(b\).
This preserves each space since \(B_2\) centralizes \(Z\), kills
one and is injective on the other by freeness. Hence the sum
is direct. As \(R\le T\) and \(\dim\End M\le a^2\), we obtain
\begin{equation}\label{act:weights}
 |R|\le |T|\le a^2,\qquad |D|\le |Z|a^{10}.
\end{equation}
A lift \(x_t\) need not centralize \(Z\).

\paragraph{Permutation recursion.}\label{act:permrec}
On a stable set of \(m>1\) positions take a maximal proper
invariant partition, allowing singletons. Merge pairs and close
under symmetry, transitivity and generators with inverses as long
as the relation remains proper. Both growth loops need at most
\(m^2\) strict steps. The action on the \(l\) blocks is trivial or
primitive. Indeed any invariant coarsening contradicts maximality,
and a nontrivial intransitive action allows such a coarsening.
Enumerate its image by traversal, bounded unconditionally by
\(l^l\). In each kernel coset process the blocks successively,
carrying the full answer to the next block. For local tests
\(P(x,g)\) require
\begin{equation}\label{act:local}
 P(x,c),\quad P(b^{-1}cx,b),\quad P(b^{-1}cx,a)
             \ \Longrightarrow\ P(x,ab^{-1}c).
\end{equation}
This gives coset closure on a stable subproblem. At one position
use the prescribed solver under its current stabilizer.
For soluble image \(J_b\) on the blocks, \cref{act:primitive} gives
\(|J_b|\sum_{B'}|B'|^6\le m^6\), by equal sizes when
the action is nontrivial and by superadditivity otherwise.
Thus there are at most \(m^6\) singleton calls. Since size
decreases strictly, at most \(m^7\) nonempty nodes are visited. The empty list imposes no condition.
Solubility of the kernel is unnecessary.

\begin{lemma}[Splitting a soluble action]\label{act:linearimage}
Let \(J\) act on a nonzero prime-field module \(M\) with soluble
image \(D\) satisfying \eqref{act:cycle}, and let \(\dim M\le a\).
One can find a proper nonzero invariant subspace, a nontrivial
direct sum permuted by \(D\), or enumerate \(D\) with
\begin{equation}\label{act:imagecost}
                        |D|\le Na^{10}.
\end{equation}
The subspace or each summand is stable under every linear map
commuting with \(D\). Work is polynomial in \(N,a\), the
characteristic and the explicit input length.
\end{lemma}
\begin{proof}
Here is a search that avoids a chief series. Work in \(J\)
with image equality by evaluation on an additive basis of \(M\).
Start with \(Z=1,R=1\) and maintain the index bound above.
For the current \(Z\), keep the full preimage of \(C_D(B_2)\), centralizing generators of \(Z\)
at initialization. For \(Z\) itself a list covering it in the
image suffices. When the centralizer equals \(Z\),
\eqref{act:weights} proves \eqref{act:imagecost} directly.
Otherwise use the following steps.
\begin{enumerate}
\item Take the derived series of this preimage and use the
last term with nontrivial image in \(Q\). Adjoin \(Z\) in
the image, giving a normal \(Z<L_1\le C_D(B_2)\) with
\([L_1,L_1]\le Z\le Z(L_1)\). Only the images must decrease.
\item Compute \(Z(L_1)\) by centralizing generators in \(L_1\)
one at a time. Each orbit has at most \(|Z|\le N\) values
by the commutator inclusion. For \(Z(L_1)>Z\) test this
larger abelian normal group by the common-kernel procedure.
\item If \(Z(L_1)=Z\), the label argument inside \(L_1\)
gives \(|L_1/Z|\le a^2\) before enumeration. In this list
compare the projected normal closures of nonidentity elements,
computing normal closures of lifts in \(J\). They stay in
\(L_1/Z\). A smallest nonzero one is minimal normal in \(Q\).
Its preimage \(W_1\) in \(D\) has order at most \(Na^2\).
\item Test \(W_1\) if abelian. Otherwise \(W_1/Z\) meets \(R\)
trivially. Indeed a nontrivial intersection would give
\(W_1\le B_2\) by minimality, yet \(W_1\) centralizes \(B_2\).
Enlarge \(R\)
as before and centralize the generators of \(W_1\) successively.
Each orbit lies in \(W_1\). The centralizer decreases strictly
since \(W_1\) is nonabelian.
\end{enumerate}
Each abelian test gives a split or a strictly larger free \(Z\).
In the latter case restart with \(R=1\). Thus at most
\(\lfloor\log N\rfloor+1\) tests suffice. With \(|J|<2^{j+1}\)
there are at most \(j+1\) iterations per pass. An intersection
of index \(t\) uses at most \(2jt\) generators before compression.
The algebra tests and nonunit lifts use \cref{lin:alglem}.
The common-kernel dimension drops strictly and the conjugate
orbit has at most \(a\) members by directness.
\end{proof}

\begin{lemma}[Commuting actions]\label{act:mixed}
Suppose on an \(\F_\ell\)-space \(M\) of dimension at most
\(N\), \(\ell\le N\), the action of \(J\) is the product of
two given commuting actions through maps \(\lambda:J\to C'\)
and \(\delta:J\to D'\). Assume the ambient actions commute,
the second has soluble image satisfying \eqref{act:cycle},
and a given \(C'\)-flag on \(M\) has factors presented as
subquotients of sums of tensors of at most two modules of
dimension at most \(m\). Give \(C'\) a faithful action and
base, each of size at most \(\ell^m\), and use \(m\ge1\).
An affine equation on \(M\) under
any subgroup has a full-coset solver of cost
\(\ell^{O(m)}\poly(N,\text{input length})\).
For \(a=\dim M\) the number of terminal restrictions plus
requests to the pure matrix solver is at most
\begin{equation}\label{act:mixedprice}
                      B_N(a)=(1+N)a^{10}.
\end{equation}
\end{lemma}
\begin{proof}
Return immediately on zero space. Apply \cref{act:linearimage}
to the image of the current subgroup under \(\delta\)
on the current space.
All splits are stable summand by summand under \(C'\).
For an invariant subspace solve first on the quotient, then
on the subspace by \cref{lin:affine}. In a permuted sum use
\cref{act:permrec} with test \(\pi_{gi}(c(g)-w)=0\) at \(i\),
where \(\pi_i\) is coordinate projection. Indeed
\[
 c(ab^{-1}d')-w=c(a)-w+ab^{-1}
             \big((c(d')-w)-(c(b)-w)\big)
\]
gives \eqref{act:local}. On \(uH\) with \(H\) fixing \(i\)
the test becomes exactly
\(\pi_i c(h)=\pi_i(u^{-1}(w-c(u)))\).
The new equation uses the actual restricted cocycle.
The projected subquotients inherit the flag.

At an enumeration leaf take the preimage of each element of
the current soluble image, normalizing by a representative.
On its kernel only \(\lambda\) remains. For that group \(J'\)
let \(Y\) be the current space, \(K'=\ker(\lambda|_{J'})\).
Use \cref{lin:sift,lin:affine} once to pass to
\(\lambda(J')\) on \(Y/c(K')\). The translation image need
only be invariant under \(\lambda(J')\). Restrict the flag
to this group before taking the quotient. Apply \cref{lin:tensor}
successively, using the same embedding to pull back both
slots and the base. A one-slot term uses a trivial second slot.
A flag of length \(e\) costs at most \(e\) factor calls, with
one recursive budget \eqref{lin:calls} per tensor. Lift with
left corrections, adding the translation kernel. After
compression the generator count is at most
\(\lfloor\log|\lambda(J')|\rfloor+\lfloor\log|K'|\rfloor
\le\lfloor\log|J'|\rfloor\).
There is no assumption of independent choices in the two projections.

At a leaf of dimension \(a>0\) charge once for restriction and
merging. Each representative costs one matrix request for the
whole flag. By \eqref{act:imagecost} the total is at most
\(1+Na^{10}\le B_N(a)\). Subspace and quotient dimensions add,
and \(B_N\) is superadditive. For \(k\) permuted summands of
equal dimension \(b'\), \cref{act:permrec} gives at most
\(k^6 B_N(b')\le B_N(kb')\). This proves \eqref{act:mixedprice}.
Depth and the other polynomial operations are bounded using the
original dimensions, lists and membership tests, with compressed
generators after each return. This gives the stated time.
\end{proof}

\subsection{A triple-difference criterion for affine equations}
\label{act:criterion}
Let \(M\) be an \(\F_\ell\)-subquotient of a permutation
module of degree at most \(N\), with \(\ell\le N\).
We give a list of tests on \(M\) after \eqref{act:cut}.
Their role is to prove the existence of small tensor factors.
Neither the solver nor its verifier has to find the test lifts.

\paragraph{Lifts in the fiber product.}\label{act:fibre}
Use \(J,\pi,K_0,D\) and \(P_i,U_i,W_i\) from
\cref{act:separate,act:diagonal} and \eqref{act:cover}.
Fix the special linear homomorphism into each \(W_i\) constructed
on the given natural coordinates. Form the pullback
\[
        \widetilde J=J\times_C\prod_i W_i .
\]
In it take the stable derived group of each coordinate preimage.
Its projection onto \(J\) maps it onto \(P_i\), since taking
images commutes with taking derived groups. The projection to
\(W_i\) agrees with the map through \(P_i/U_i\). They agree
modulo a central subgroup, hence on commutators and therefore
everywhere by perfection. All other coordinates are trivial by
the same argument. Thus projection to \(P_i\) is an isomorphism.
For any set of rows of common characteristic \(p\), the product
of these normal groups maps onto the product of their \(W_i\)'s
with a \(p\)-group kernel. Indeed the kernel is the product
of their individual kernels by the separate coordinates.

\paragraph{The list.}
Assume \(256(b+1)^3<q\), valid in both parameter ranges.
Let \(v\ge3\) be least with \(2q<v^3\).
Then \(16(b+1)<m_i\) and \(v\le\lfloor m_i/2\rfloor\) by
\(10q\le b m_i^2\), since
\(\lfloor m_i/2\rfloor\ge m_i/3\) and \(m_i>16b\).
Thus \(6v\le4m_i\). Use triples with the requirement
\begin{equation}\label{act:test}
           \Delta M=0,\qquad
           \Delta=(s_1-1)(s_2-1)(s_3-1).
\end{equation}
\begin{itemize}
\item For every ordered triple of rows with \(p_i=\ell\),
allowing repetitions, use slots \(1,2,3\), respectively.
Reserve three disjoint \(2v\)-dimensional slots in each row
in the fixed linear copy. Use a prime-field \(\SL_{2v}\) in
each slot. Test its first plane with \(A\) from
\cref{sec:normal}, namely \(-I_2\) for odd \(\ell\) and
\(\left(\begin{smallmatrix}0&-1\\1&-1\end{smallmatrix}\right)\)
for \(\ell=2\). The opposite action is contragredient.
Take a simultaneous complement over the primary kernel in
the preceding product by Schur--Zassenhaus, then project to
\(J\). Each lift is in its specified coordinate group. Modulo
that normal group it is in the image of the primary kernel
and also has order prime to \(\ell\).
\item For each row \(p_i\ne\ell\), choose a prime
\(u\in\{2,3,5\}\setminus\{p_i,\ell\}\). Use a double
transposition, a three-cycle or a five-cycle, respectively,
on five coordinates of its linear copy. Lift with period
dividing \(u\) over \(U_i\) and use the same lift three times.
\end{itemize}
With \(h_1\) matching and \(h_2\) other rows there are
\(h_1^3+h_2\) labels. Each triple commutes and has common
prime period, generating a group of order at most \(5^3\).
An arbitrary choice of three separate lifts need not commute.
The second test uses repetition both on the module and in the
count of fixed batches. The nine-block assertion in
\cref{act:cross} is a separate sufficient condition.

\begin{lemma}[Small modules at a fixed index]\label{act:small}
Consider a surjection with a \(p\)-group kernel. Let \(Y\)
be an abelian \(\ell\)-group of order at most \(2^a\) acted
on by its source.
\begin{enumerate}
\item For \(p=\ell\), suppose the quotient receives three
commuting images of \(\SL_{2m}(\F_p)\), with \(m\ge3\) and
\(2a<m^3\). Take any three commuting lifts, one per image,
of common period prime to \(p\).
\item For \(p\ne\ell\), restrict to the preimage of an image
of \(\SL_n(\F_p)\), with \(a^8<2^{n-2}\) and \(n\ge3\).
Take one lift in this preimage of period prime to \(p\)
and repeat it three times.
\end{enumerate}
In either case the triple difference kills \(Y\), also for
the triple of inverses.
\end{lemma}
\begin{proof}
In the second case the stable derived group still surjects
onto this image and has a \(p\)-group kernel. It acts trivially
by \cref{act:cross}. The remaining quotient is a \(p\)-group,
so the specified lift belongs to the stable derived group.

In the first case suppose initially that the action factors
through the quotient. In each row take the plane operators
\(T_{ij}\) from the test. Then
\(\prod_{i=1}^3(T_{i1}-T_{i2})=0\).
Otherwise the weight argument of \cref{act:shortmodule}
on \(Y\), doubled in characteristic two, gives a weight
nonconstant in each of three rows. Independent permutations
of the planes give at least \(m^3\) distinct weights, impossible
since \(|Y|^2<p^{m^3}\). For the product \(X\) of the last
two factors the pointwise stabilizer of \(\im X\) is normal
in the first row, which commutes with \(X\). It contains the
ratio of the first two plane elements. This nonidentity matrix
has a spare coordinate, so it normally generates the row by
the two commutators of \cref{act:cross}. Replace the first
factor by the difference of any row element and the identity.
Cycle through the rows. This proves the quotient assertion
for arbitrary elements, one in each row.

For \(Y\ne0\) the fixed subgroup of the primary kernel is
nonzero by the orbit count modulo \(p\). It is invariant and
the preceding argument applies there. Induction on the quotient
by this subgroup gives \(\Delta^2=0\) on \(Y\). For \(s^u=1\)
with \(p\nmid u\),
\((s-1)^2y=0\) implies \(s^uy=y+u(s-1)y\), so \((s-1)y=0\).
The differences commute, allowing one cancellation for each.
Use \(s^{-1}-1=-s^{-1}(s-1)\) for the inverse version.
\end{proof}

In applying the second case to the test list, one may also
apply \cref{act:cross} directly to the full \(P_i\) and its
normally generating linear copy. Thus \cref{act:small}
applies to the list on all coefficient groups of log order
at most \(q\), by pulling actions back to the appropriate
groups of \cref{act:fibre}. This does not bound \(|M|\).

\subsubsection{One distribution for all stabilizers}
\begin{lemma}[Placement for the abelian row equations]\label{act:place}
In the application to \cref{sec:errors} use \(Z=z,\ L=2\)
and \(A=z^8\) for the group order parameter in \eqref{act:budget}.
For each prescribed triple there is a distribution of conjugators
in \(J\) with the following property. For every subgroup \(H\)
of index at most \(2^d\), with probability at least \(2^{-h}\)
the three conjugates belong to \(H\) and their triple difference
vanishes in every action of \(H\) on an abelian \(\ell\)-group
of log order at most \(q=Ad^2\), where
\begin{equation}\label{act:loss}
             h=10812\cdot256z,\qquad 3(2h+1)\le z^2+4 .
\end{equation}
The same conclusion holds for their inverses.
\end{lemma}
\begin{proof}
Write \(p\) for the row characteristic and
\(r=\lfloor d/(256z)\rfloor,\ b_*=256z,\ D_*=12r\)
locally. For \(z\ge20000000,\ z^{15}\le d\),
\[
 r\ge10^6Az^2,\quad d\le512zr,\quad
 2q<r^3,\qquad q^8<2^{6r-2}.
\]
For example \(q\le r^3\) follows from the first two bounds,
and \(r^{24}<2^{6r-2}\) follows from
\(r\le2^{\lfloor r/100\rfloor}\) in this range.
In fact \(2q\le 2\cdot512^2Az^2r^2<r^3\).
By \eqref{act:volume} and \(10q\le b m_i^2\),
\(p\le 2^{2z}\) and \(d\le16zm_i\), hence \(3D_*\le4m_i\).
Extend the three specified planes in a row to disjoint
\(D_*\)-dimensional prime-field blocks, preserving those
planes exactly. Only the indicated supports must be extended.
In the other characteristic extend the single five-coordinate
support once. Use the groups of \cref{act:fibre}, pulling
\(H\) back to the relevant product. Its index does not increase.
Denote this preimage again by \(H\), the projection by
\(\gamma:X\twoheadrightarrow W\), its \(p\)-group kernel
by \(N_0'\), and \(\gamma H\) by \(J_1\).

\paragraph{In the quotient.}
Pull \(J_1\) back to each indicated \(\SL_{D_*}(\F_p)\).
Put \(y=\lfloor\log p\rfloor\). Use \cref{ov:support}
with parameter \(b_*/y\), since \(d\le b_*D_*\) and
\(1000b_*+6r\le D_*\). This leaves a full special linear
group on a summand of codimension \(s\) with \(ys\le168b_*\).
For the support of dimension \(e\le5\) sample the maps in
\eqref{glue:frames} uniformly. Fix a determinant-one transport
to each split pair independently of \(H\), using the identity
on invalid draws. With probability at least \(p^{-e(2s+2e)}\)
the new support lies in that summand and its retraction kills
the complement. Indeed the matrix on a split pair \(Y X=1\)
is \(1+X(g-1)Y\). Both conditions matter. The binary cost is
at most \(20ys+100y\le3460b_*\). Use \(3600b_*\) per draw.

Multiply three independent transports for three commuting
images, or draw just once for a repeated letter. Conditional
on success the projected elements belong to \(J_1\), in
retained blocks of dimension at least \(6r\).
Aligning inside the summand shows that each is in an image
of \(\SL_{6r}(\F_p)\) there. Thus after any simultaneous
lift of the specified period into \(H\), \cref{act:small}
applies with \(a=q\), using \(m=3r\) in the matching case.
In the other case restrict to the preimage inside \(H\)
of the retained image, where the normal generation is available.

\paragraph{The loss in the kernel.}
Lift the chosen transport by any fixed rule and follow it
by a uniform conjugator in \(N_0'\). Once the projections
belong to \(J_1\), the commuting letters generate a group
\(T\) of prime-power order prime to \(p\) acting on
\(N_0'H/H\). The set has size a power of \(p\), so there is a
common fixed coset. We can count after one kernel conjugation
placing \(T\) inside \(H\). The coprime condition is essential,
as a nonidentity central translation of order \(p\) illustrates.

On any abelian \(p\)-group \(Y\) of order at most \(2^d\)
acted on by \(J_1\), each projected letter admits \(r\)
commuting conjugate copies in its \(6r\) coordinates.
Use disjoint supports of dimension at most five and correct
determinants on spare coordinates. For each triple of copies
extend just those three to disjoint blocks of dimension \(2r\).
The other supports may be reused. By the quotient argument
of \cref{act:small}, \(D_iD_jD_k=0\) for distinct indices,
where \(D_i\) is the difference of copy \(i\).
For an initial segment \(S\) set
\[
 B_S=\sum_{j\in S}D_jY,\qquad
 C_S=\bigcap_{j\notin S}\ker D_j .
\]
When adding \(i\), the overlap \(D_iY\cap B_S\) meets \(C_S\)
trivially by coprime period. It lies in \(C_{S\cup\{i\}}\).
For each other unread \(j\), \(D_iD_j\) kills \(B_S\) while
\(D_j\) preserves \(D_iY\), on which \(D_i\) is injective.
Thus \(\prod_{j\in S}|D_jY|\le|B_S||C_S|\) by induction.
Conjugacy gives \(|D_iY|^r\le|Y|^2\).

For successive lower central terms \(L_0,R_0\) of \(N_0'\)
apply this to \(Y=L_0/(R_0(H\cap L_0))\), of order at most
\([N_0':N_0'\cap H]\le2^d\). Conjugation by \(H\) factors
through \(J_1\). Common fixed classes have index at most
\(|Y|^{6/r}\) and each has a fixed representative by the
orbit count on its fibre. The orders \(|Y|\) multiply to
\(I=[N_0':N_0'\cap H]\). For \(C_0=C_{N_0'}(T)\) the same
product along \(C_0\cap L_0\) bounds the product of the numbers
of fixed classes by \([C_0:C_0\cap H]\). Hence
\[
                   I^r\le [C_0:C_0\cap H]^r I^6 .
\]
Every element of \((N_0'\cap H)C_0\) works. The conditional
fraction is at least \(2^{-12b_*}\), since \(6d\le12b_*r\).
Rounding only at the end and including the three draws gives
\eqref{act:loss}. Projecting the conjugators back to \(J\)
preserves this lower bound, with the law fixed before \(H\).
\end{proof}

\subsubsection{A common restriction and its computation}
\begin{lemma}[Triple differences]\label{act:triple}
Assume \eqref{act:budget}--\eqref{act:kernel}.
For nonsoluble matrix kernels first use \cref{fac:kill}.
Suppose \eqref{act:test} holds after the soluble restriction
and \eqref{act:cut}. An actual cocycle equation on \(M\)
has a deterministic full-coset solver with logarithmic work,
apart from a polynomial in the input length, at most
\begin{equation}\label{act:linearbound}
  O(L\theta d^2)+O(Ld\log(Ld+2))
                +z^{O(1)}d^{3/2}+O(Bd).
\end{equation}
Here the ambient faithful action and the module data have
size \(2^{O(Bd)}\). Later subgroups can use the same
restriction on \(M\) and on subquotients already invariant
under the group \(J\) at preparation.
\end{lemma}
\begin{proof}
The order of restriction is important. Each composition factor must
retain both ambient actions when we use the triple differences to
reduce the classical part to small tensors. We therefore choose a
composition flag of \(M\) over \(\F_\ell\) as a \(J\)-module by
\cref{lin:alglem} before deleting any coordinates. On a \(J\)-invariant subquotient intersect the
flag with the numerator and project to the quotient. Every
surviving factor is a whole simple factor of the original flag.
For example, on \(\F_3^n\otimes\F_3^2\)
rotate both first coordinate planes by
\(e_1\mapsto e_2,\ e_2\mapsto-e_1\), likewise for \(f_1,f_2\).
Their simultaneous action fixes \(e_1\otimes f_1+e_2\otimes f_2\).
Neither rotation alone preserves its line. Invariance under a
later subgroup alone would therefore not supply the two ambient
actions of \cref{act:mixed}.

Consider a simple factor \(V\) with action \(\rho_V\).
If \(p_i\ne\ell\), the repeated test gives \((s-1)^3=0\).
Coprime period gives \(s=1\) on \(V\) by two cancellations.
The kernel of the action in \(P_i\) therefore maps onto \(W_i\).
Indeed the five-coordinate element normally generates the
linear copy by \cref{act:cross}, and this copy normally
generates \(W_i\). The remaining image is soluble and perfect,
hence trivial. For \(p_i=\ell\), \(U_i\) acts trivially because
its nonzero fixed space is \(J\)-invariant. In particular
\([D,K_0]\) acts trivially by \eqref{act:radp}. We have made
no assertion that \(D\cap K_0\) acts trivially.

\paragraph{The joint image.}
The images of \(P_i,P_j\) commute for \(i\ne j\) since
\([P_i,P_j]\le P_i\cap K_0\) and
\([P_i,P_j]=[P_i,[P_i,P_j]]\) by perfection and normality.
Thus the central projections and the actions give a joint map
\begin{equation}\label{act:factorization}
 (\nu,\mu):\prod_i W_i\longrightarrow C\times\Aut(V),
 \qquad \im(\nu,\mu)=(\pi,\rho_V)(D).
\end{equation}
Indeed both coordinates factor on each \(P_i\), and products
exhaust \(D\). On the matching rows the triple identity holds
for any three elements in the three prescribed slots. The
normal-stabilizer argument of \cref{act:small} applies
successively since the slots commute and a single nonidentity
plane normally generates its slot. This is why the markers
below can have different periods from the tested planes.

\paragraph{The three lists.}\label{act:panels}
Use just the rows of characteristic \(\ell\) for this step.
In each such row reserve the first pair of indices in each
of its three slots. Write \(H_i\le C_i\) for the elementary
group on the unmarked indices and let \(E_i\le W_i\) be
the derived subgroup of its full preimage. It maps onto
\(H_i\) by \eqref{lin:rootcomm}. For other rows take
\(E_i=W_i,\ H_i=C_i\). Put \(E=\prod_i E_i\).
For each marked row use exactly the special
linear embedding chosen in \cref{act:fibre}. In each slot
use the marker of \eqref{lin:marker} on the reserved pair
with inverse transpose on the dual. For each sign take the
lowering group in the proof of \eqref{lin:marker}, restricted
to the region consisting of that pair and the unmarked indices.
Require it to preserve this region and fix the other marked
coordinates. Call it \(P\) downstairs. These restrictions
preserve normalization by \(H_i\) and its own marker. Using
the full radical would allow a shear to a second marked pair
that is moved by its marker. Each slot separately supplies
the generators of \(H_i\) via \eqref{lin:rootcomm}, using
only opposite signs in linear type.

Write \(\tau x=sxs^{-1}\) for the marker in \(W_i\).
A seed downstairs satisfying \(x\tau^2(x)=\tau(x)\) has
a unique lift satisfying this identity. Indeed it is
equivalent to \(x=[\tau(x),s]\). The right side evaluated
on any lift is independent of the lift by centrality and
projects to the seed. Evaluating again gives the same
answer. Thus any other commuting marker fixing the projected
seed fixes its corrected lift. The marker centralizes
\(E_i\) because it centralizes \(H_i\) downstairs and
central discrepancies disappear from commutators. For
the same reason any subgroup projecting over \(H_i\)
contains \(E_i\).

Let \(P'\) be generated by all these corrected seeds.
The Sylow \(\ell\)-subgroup of the preimage of \(P\)
maps onto \(P\). It is normal since every element differs
from a Sylow element by a central element, hence it is
unique and characteristic. Choosing lifts there shows that
\(P'\) is an \(\ell\)-group, normalized by \(s,E_i\).
Invariant additive characters vanish by the seed relation,
so \(\chi\mapsto\chi\circ\tau-\chi\) on the character
space is bijective. Every character therefore kills the
fixed elements, including \(P'\cap\ker\nu\). Thus
\begin{equation}\label{act:elprice}
   |P'/[P',P'](P')^\ell|\le|\nu(P')|\le |P|\le k_i^4 .
\end{equation}
The last inequality uses the two-column bound preceding
\eqref{lin:marker} on a paired space of size at most \(k_i^2\).
The elementary quotient in \eqref{act:elprice} is a quotient
of the elementary abelianization of \(\nu(P')\), equivariantly
for \(E_i\). The bound persists under further images.
The full lifted group can be larger, even in a central
extension of a group of order four by a group of order two.

In \(\mu(\prod_iW_i)\) use one list per slot, taking both
signs on each matching row. Each list generates a group
containing \(\mu(E)\) since other rows act trivially. Later
markers centralize earlier groups by the support restriction
and lift identity. Apply \cref{lin:filter} with \(H=\mu(E)\),
obtaining slots of dimension at most \(4Ld\).
For each row use \eqref{lin:twocolumn} to enumerate the natural
lowering group. Test the seed relation on verified matrices,
close the seeds under multiplication to obtain \(\nu(P')\)
and compute its elementary abelianization by linear relations
on the table. The action factors through \(H_i\), so we need
no construction of \(W_i\). Without a match the left action on
\(V\) is trivial.

\paragraph{A single lift for all factors.}\label{act:router}
Set \(J_0=\pi^{-1}\nu(E)\) and \(D_0=J_0^{(q)}\).
By \cref{lin:elementary}, with six omitted indices and
the quadratic condition when needed,
\begin{equation}\label{act:once}
 [J:J_0]=[C:\nu(E)]\le\prod_i k_i^{28}\le 2^{28Ld}.
\end{equation}
This charges only the natural index and keeps \(K_0\).
For each \(V\) put
\(L_V=D\cap(\pi,\rho_V)^{-1}((\nu,\mu)(E))\).
By \eqref{act:factorization}, \(L_V\le J_0\) maps onto
both \(\nu(E)\) and \(\mu(E)\) in the specified pairs.
Also \(\pi D_0=\nu(E)\) by perfection. For \(x,y\in D_0\)
replace each, in turn, by an element of \(L_V\) with the
same natural image. At each replacement the other argument
is still in \(D\), and \([D,K_0]\) acts trivially on \(V\).
Hence the commutator has the same joint image. This gives
\([D_0,D_0]\le L_V\) and so \(D_0\le L_V\) for every \(V\)
simultaneously. Pull the flags back along \(D_0\), even
when the original factors have become reducible.

Use two target chains of \cref{lin:sift} on the same natural
base. The first lifts generators of \(\nu(E)\), including
the full other rows. Adjoin the whole kernel to generate
\(J_0\), compute \(D_0\), then build the second table from
\(D_0\) alone. On input \(g\), follow \(\pi g\) along the
second table, returning the identity for any absent choice.
The resulting \(y\in D_0\) passes the test \(\pi y=\pi g\)
on the base exactly when \(g\in J_0\). Only then use
\((y,y^{-1}g)\). The first table alone need not choose \(y\)
in \(D_0\). On a base of length at most \(a_0=Ld\) on at
most \(2^{a_0}\) points, the two tables together use at most
\(2a_0 2^{a_0}\) representatives and \(4qa_0 2^{a_0}\)
Schreier candidates after compression. In a root list,
one choice of each of two signs, two distinct indices and
a field entry suffices per generator. For rank \(t\) and
field order \(Q\), \(t(t-1)Q\le Q^t\) in these ranks.
Thus before compression the kernel and root list uses at
most \(q+4\cdot2^{a_0}\) entries, with no roots for an
empty product.

\paragraph{The solution coset.}
For each generator \(g\) of the current subgroup of \(J_0\)
take the triple \((g,y,y^{-1}g)\) above. Their group projects
onto the subgroup. On \(V\) the last two actions commute and
multiply to the first, an identity that extends to words even
if the elementwise identity fails. Pull back along the first
projection, use \cref{act:mixed} and project the full answer.
The permutation origin gives \eqref{act:cycle} for the soluble
action. Three copies of the faithful domain suffice.
For a quotient use the full preimages of \(D_0,K_0\) in the
presenting group. The pulled-back equation is insensitive to
the choice of lifts.

If necessary list a faithful domain once to get a base,
independently of repetitions in a supplied base. With degree
at most \(2^{H_*d}\) one may use
\(m=\max(4Ld,H_*d,1)\) for the left action in \cref{act:mixed}.
When a matching row exists,
\(\ell^{\lceil d/Z\rceil}\le2^{Ld}\), hence
\(\log\ell\le LZ\). For the \(m\) just given,
\(m\log\ell=O((L+H_*)LdZ)\), which is absorbed by the
first term of \eqref{act:linearbound} for \(H_*=z^{O(1)}\)
and both choices of \(Z\). With no match one uses just
the soluble solver on the current image and a trivial left
action, with no such prime estimate required.

Enumerate the cosets of the intersection with \(J_0\)
once before walking the original flag. Each successful
step uses target \(u^{-1}(w-c(u))\) on the returned subgroup.
A failure stops that branch. There are at most
\([J:J_0]N\) layer queries since \(\dim M\le N\).
Use \cref{lin:filter} to construct the small presentations
on \(D_0\) by generator equations as described there.
The two tables, flags, group operations, \eqref{act:mixedprice}
and the per-tensor bound of \cref{lin:tensor}, together
with \cref{fac:kill} and \eqref{act:cut}, give
\eqref{act:linearbound}. The flags, intertwining equations,
actual subgroup lists, translation spaces and enumerations
can be verified directly. No test of irreducibility of a
claimed abstract cover is part of this verification.
\end{proof}

\section{Colorings under an abelian normal section}\label{sec:translations}
Consider an abelian section \(N_+/N_-\) acting by translations
on each of its orbits. Each homomorphism of an orbit group to a cyclic group induces a
sequence of color multiplicities on its fibers. Translation acts on
each sequence by a cyclic shift. The aperiodic sequences determine
the coloring (\cref{act:layer}). Each has a unique shift to its
normalized form. The obstruction to realizing all these shifts by
one translation is an affine equation of the type in \cref{act:triple}.
This applies both to the shears
in \cref{tab:shears} and to the successive sections in \cref{act:passes}.

\subsection{Compatibility of the shifts}\label{act:shifts}

Let \(A_1\) be abelian, \(\log|A_1|\le q=Ad^2\),
\(R=\mathbb Z/p^e\mathbb Z\), \(p^e\le2^{Bd}\).
Index \(\lambda_r\in\Hom(A_1,R)\) by a \(G\)-set \(\Lambda\)
of size at most \(2^{Bd}\). Require \(B_1\) below to be
\(G\)-stable, as for equivariant rows. For ordered tuples
\(\mathbf r\in\Lambda^8\) with repetitions put
\(\delta_{\mathbf r}v=\sum_{i=1}^4(v_{r_i}-v_{r_{i+4}})\).
Use just the four-against-four equalities
\begin{equation}\label{act:shiftmodule}
\begin{aligned}
 B_1&=\{(\lambda_r(u))_r:u\in A_1\},\\
 D&=\{v\in R^\Lambda:\delta_{\mathbf r}v=0
                \text{ whenever }\delta_{\mathbf r}B_1=0\},
             \qquad M=D/B_1 .
\end{aligned}
\end{equation}

\begin{lemma}[Compatible shifts]\label{act:abelian}
Under \eqref{act:budget}--\eqref{act:uniform},
an actual cocycle equation on \(M\)
under any current subgroup
has a full-coset solver of logarithmic cost \(O(d^2/z)\).
It suffices to supply generator columns for \(B_1\).
\end{lemma}
\begin{proof}
The abelian \(p\)-group \(B_1\) has order at most \(|A_1|\).
No \(p\)-group condition on \(A_1\) or action on it is needed.
Apply \cref{act:small} to \(B_1\) as in \cref{act:criterion},
without an index constraint. For \(a_i=s_i^{-1}\), the
\(r\)-coordinate of \((s_1-1)(s_2-1)(s_3-1)v\) is
\[
 v_{a_3a_2a_1r}+v_{a_1r}+v_{a_2r}+v_{a_3r}
 -v_{a_2a_1r}-v_{a_3a_1r}-v_{a_3a_2r}-v_r .
\]
It vanishes on \(B_1\), hence on \(D\) by definition and on
\(M\) by passage to the quotient. The expansion holds even
without commutation. Use the decreasing flag, with \(X=R^\Lambda\),
\begin{equation}\label{act:digits}
 M_i=((D\cap p^iX)+B_1)/B_1,\qquad 0\le i\le e .
\end{equation}
This uses the ambient filtration, which may differ from \(p^i M\).
In \(p^iX/p^{i+1}X\) multiply arbitrary integer lifts of residue
coordinates by \(p^i\). Changing lifts has zero effect. Thus
\(M_i/M_{i+1}\) is a subquotient of the same prime-field
permutation module, inheriting the tests. Both terms in each
digit quotient are invariant under the entire row action
at preparation, before the equation restricts the subgroup.
Call \cref{act:triple}
once per visited digit, using no bound on \(|M|\).
If \(uH\) is the current solution modulo \(M_i\), then
\(c(uh)-w\in M_i\) for all \(h\in H\). Subtract the case \(h=1\)
to see \(c(H)\subseteq M_i\). The target becomes
\(u^{-1}(w-c(u))\in M_i\). Quotient by \(M_{i+1}\)
only after this reset. Zero exponent gives no call.

\paragraph{Restriction to the source stabilizer.}\label{act:refresh}
Let \(S\) be the source stabilizer of the coarser coloring
at the current layer. We apply \eqref{act:cut} to the actual
images of the original projections restricted to \(S\).
The common kernel restricts by intersection. The same base still
works, whereas primitivity may be lost on a subgroup. Denote
the resulting restricted group by \(H_0\). For an action
\(\tau\) of this group with \(|H_0|\le2^q\), the image is
soluble exactly if \(H_0^{(q)}\le\ker\tau\). This follows from
perfection of the stable term and solubility of its quotient.
Thus test at most \(q\) compressed generators. A soluble action
on the rows permits \cref{act:mixed} with trivial left action.
Otherwise use the tests and the actual retained rows.

For later subgroups \(J'\le S\) of this computation the same
\(H_0\) suffices. Traverse the orbit of \(H_0\) under \(J'\)
by \cref{lin:ops}. There are exactly \([J':J'\cap H_0]\)
left cosets, at most \([S:H_0]\) and nonincreasing under
further restriction. For a representative \(t\) use
\(t^{-1}(w-c(t))\), lift and multiply on the left by \(t\),
then merge by \cref{pre:merge}. No normality is required.
The calls on successive quotients add. There is no index
raised to the number of digits.

List the relations by evaluating on the supplied columns.
Over \(R\) select a nonzero pivot of minimum \(p\)-adic
valuation, scale by a unit and clear its row and column by
divisibility. Keeping the transformations also computes
kernels, preimages, intersections and coordinates on the
elementary sections. All matrices have size polynomial in
\(2^{Bd}\) and entries of \(O(Bd)\) bits. Together with
\eqref{act:linearbound} this proves the claim.
\end{proof}

\paragraph{Application to changes of basis.}
For \cref{act:abelian} in \cref{sec:tables} take the local bit
bound \(d\), \(A=L=1\), \(\theta=d^{-\sigma}\), \(B\le d^{11\sigma}\)
and \(\log P\le d^\sigma\) in place of the outer prime bound.
The initial matrix kernel is trivial, so we omit \cref{fac:kill}.
The local kernels in
\eqref{act:gap} have soluble product. The cut and module estimates
follow with this \(d\) since
\[
 (\theta d)^2\gg d\log(d+2),\qquad
 2^{\Omega(\theta^2d)}\gg d^2,\qquad
 (\theta d)^3\gg d^2 .
\]
The explicit soluble-image and flag operations have logarithmic
cost \(O(Bd)\). The tensor cost has logarithm \(O(Bd\lceil d^\sigma\rceil)\)
by the matching-prime bound in \cref{act:triple}. The cut costs
\(O(d^{2-\sigma})\). Thus the calculation for all shifts
costs \(2^{O(d^{2-\sigma})}\) here, without calling \cref{act:transport}.
Here \(Z=\lceil d^\sigma\rceil\). In the outer search we use \(Z=z\).

\subsection{Recovering a coloring from cyclic counts}
\label{act:counts}

\begin{lemma}[One translation layer]\label{act:layer}
Suppose \(N_-\le N_+\) are normal, \(N_-\) fixes the current
positions pointwise, and \(K=N_+/N_-\) is abelian. Supply
generators of \(N_+\) and distinct prime powers \(p^{e_p}>1\)
with different primes, whose product \(E\) annihilates \(K\).
One can transform the colorings into colorings on which \(N_+\)
acts trivially. Given the full transporter on the new positions,
\cref{act:abelian} and left corrections recover the original
transporter. The implementation is polynomial in the explicit
data and the sum of the prime powers, apart from the affine calls.
\end{lemma}
\begin{proof}
Write \(R_p=\mathbb Z/p^{e_p}\mathbb Z\) and
\(C_E=\mathbb Z/E\mathbb Z=\prod_p R_p\). We use only this
decomposition of the coefficient ring, so a primary decomposition
of \(K\) is unnecessary. An origin \(x_B\) common to both colorings
on each orbit \(B\) identifies \(B\) with \(A=K/K_B\), where
\(K_B=\operatorname{Stab}_K(x_B)\). For conjugation
\(\rho_h\) on \(K\) write
\begin{equation}\label{act:origin}
 h(vx_B)=(\rho_h v+t(h,B))x_{hB},\qquad
 t(gh,B)=\rho_g t(h,B)+t(g,hB)
\end{equation}
in the respective orbit quotients. For \(r=(B,\lambda)\)
with \(\lambda:A\to C_E\) a homomorphism, let
\(v_r(vx_B)=\lambda(v)\), and use the counts
\begin{equation}\label{act:transform}
 F_r(j)=\sum_{x\in B:\,v_r(x)=j} f(x),\qquad j\in C_E ,
\end{equation}
with colors as unit vectors. Count positions once even when
the original translation action is not free. There are
\(|A|=|B|\) such homomorphisms by cyclic decomposition, so
the total number of rows equals the old degree \(m\).
For \(hr=(hB,\lambda\rho_h^{-1})\) set
\(e(h,r)=(\lambda\rho_h^{-1})(t(h,B))\).
It satisfies \(e(gh,r)=e(h,r)+e(g,hr)\).
A transporter gives \(F'_{hr}(j+e(h,r))=F_r(j)\).
Pull back by \(h^{-1}\) and renormalize at the new origin
to compute the new row. Subtracting offsets \(\theta_r\)
from the value functions replaces \(e(h,r)\) by
\(e(h,r)+\theta_r-\theta_{hr}\).

\paragraph{Enumeration of the homomorphisms.}
\label{act:phases}
For each orbit use its chosen point \(x\).
With an ordered generator list of length \(s\), seek increments
\(a_g\in C_E\) with \(v(gy)=a_g+v(y)\) and \(v(x)=0\).
Check the list length and keep repetitions. On the orbit
traverse with \((g,a_g)\), adding the second coordinates along
words. The increments work exactly when all Schreier generators
at \(x\) have second coordinate zero. Necessity follows by
addition. Conversely use the coordinate along a path to \(y\),
independent of path by the test. This is the homomorphism on
the translation quotient, since increments add along words
and kill the stabilizer.

Build the list from the tail. For a new \(g\), let \(O\) be
the previous orbit of \(x\) and find the first \(k>0\) such
that \(g^ky\in O\) for \emph{some} \(y\in O\). For commuting
translations, \(g^kO\) is another orbit of the old subgroup,
so it suffices to test \(y=x\). In the general scan on possibly
noncommuting generators, waiting for \(x\) can be too late.
Take \(x=0\), \(O=\{0,1\}\) and \(g=(0\,2\,1)\).
The sets \(O,gO,\ldots,g^{k-1}O\) are
disjoint, so \(k|O|\le |O'|\) for the enlarged orbit.
Each accepted old assignment gives the necessary equation
\(ka_g=d'\bmod E\), where \(0\le d'<E\) represents
\(v(g^ky)-v(y)\). Try
\(\lfloor(d'+jE)/k\rfloor\bmod E\) for \(0\le j<k\)
and run the stabilizer test. Every solution occurs by
Euclidean division. Starting with the empty assignment,
at most \(|O'|\) trials occur at each step, before
deduplication. Keep distinct accepted assignments.
Across the chosen origins there are at most \(sm\)
trials, with polynomial work per trial in the explicit
degree and \(\log(1+E)\).

\emph{An integer reconstruction formula.}
For $j=(j_p)_p\in C_E$ put
\begin{equation}\label{act:weight}
 w_E(j)=\prod_{p\mid E}\big(p\mathbf1_{j_p=0}-\mathbf1_{pj_p=0}\big).
\end{equation}
This has positive value at zero and sums to zero on each coset of
each nontrivial subgroup. Indeed one can sum along an order-$p$
subgroup. The corresponding factor vanishes throughout the coset
or takes the values $p-1,-1,\ldots,-1$. For $x\in A$ we have
\begin{equation}\label{act:reconstruct}
 \sum_{\lambda:A\to C_E}\ \sum_{j\in C_E}
 w_E(j-\lambda(x)) F_{(B,\lambda)}(j)=|A|w_E(0)f(x\cdot x_B).
\end{equation}
For $v\ne x$ the map $\lambda\mapsto\lambda(v-x)$ has nontrivial
image, since each cyclic factor of $A$ embeds in $C_E$. Its fibers
have equal size, so the coefficient of $f(vx_B)$ vanishes.
The term $v=x$ gives the right side. Empty products cover $E=1$.

Equivalently, for a faithful cyclic character, the weighted
sum of each row by that character gives the corresponding
Fourier coefficient on \(A\). The integer formula avoids any
use of complex arithmetic.

\paragraph{Sparse rotations.}\label{act:sparse}
A row with a nonzero period contributes zero to
\eqref{act:reconstruct}, by summing over cosets of its period
subgroup. Store the multiset of \((v_r(x),f(x))\) for \(x\in B\),
including multiplicities. Try each occupied index \(a\) once,
sorting the pairs after subtracting \(a\) from the first entry
modulo \(E\). Compare these lists lexicographically in one
common order of observed colors. Two distinct minimizing
indices occur exactly when there is a nonzero period. Indeed
their difference is a period, and translation by a period
preserves the occupied indices. Repeated events at one index
cannot create a tie.

Give all periodic rows one special label. The others, called
free, receive their minimal list \(T_r\) as label. For a free
row let \(b_r\) be the unique minimizing index, so the counts
of \(T_r\) at \(j\) are \(F_r(j+b_r)\). The required shift law is
\begin{equation}\label{act:rotation}
                (h*b)_{hr,p}=b_{r,p}+e_p(h,r).
\end{equation}
Every row remains a position. Two periodic rows may have
different periods or counts. No shift is retained for them,
since both terms vanish in the reconstruction. We use no
converse from vanishing of a Fourier coefficient.

Write \(\lambda_{r,p}\) for the projection to \(R_p\) of
the row homomorphism pulled back to all of \(K\).
For each $p$ and $\mathbf r$ with $\delta_{\mathbf r}\lambda_p=0$
add positions of type $p$ with the action
\begin{equation}\label{act:graphs}
 (\mathbf r,y)\longmapsto
 (h\mathbf r,y+\delta_{\mathbf r} e_p(h,\cdot)),\qquad y\in R_p .
\end{equation}
Give this position bit one precisely when the eight free-row
flags hold and \(y=\delta_{\mathbf r} b_p\). Test the relation
only on the generator columns, which generate the full value
image. Use a common dictionary for the row labels on both
sides and two disjoint bit labels, at most \(2m+2\) labels.
Formula \eqref{act:origin} proves the action law. A translation
\(u\) fixes the rows and has \(e_p(u,r)=\lambda_{r,p}(u)\).
Thus \(N_+\) fixes all new positions. For the different moduli
append the graphs \emph{in parallel} on the original rows.
The new degree satisfies
\begin{equation}\label{act:degree}
                m'\le m+m^8\sum_p p^{e_p}.
\end{equation}

\paragraph{Lifting through the abelian section.}
Reject on an empty coarse answer. Otherwise let it be \(uJ\),
so \(N_+\le J\). Take \(b'=u^{-1}*b^{\rm target}\).
The free source rows are now \(J\)-stable and the normalized
labels agree. On them use \eqref{act:shiftmodule} with
\(A_1=K\) and the projected rows separately for each \(p\),
giving \(D_p,B_{1,p},M_p\). The graph bits imply that
\((b'-b)_p\) and \((h*b-b)_p\) for \(h\in J\) belong to \(D_p\).
Indeed at each free tuple they enforce the corresponding
signed sum, both for \(u\) and for any \(uh\).
Put \(\eta(h)=h*b-b\), \(w=b'-b\), and solve
\begin{equation}\label{act:restore}
              [\eta(h)_p]=[w_p]\qquad\text{in } M_p=D_p/B_{1,p}.
\end{equation}
These are genuine cocycle equations since differences of shifts
transform by row permutation. The short relations establish
membership in \(D_p\). No generation of all relations by them
is assumed. Use \cref{act:abelian} successively on the actual
remaining coset. Every homogeneous subgroup here contains \(N_+\)
because its shifts lie in the value images.

If the result is \(vS\), the corrections \(w-\eta(v)\)
are simultaneously attainable. Choose a preimage in \(K\)
for each prime separately. Their sum weighted by the Chinese
remainder idempotents modulo \(E\) is a common preimage.
To find one in \(N_+\), solve on the full free rows one
coordinate at a time, with no need to compute the idempotents.
On a translation \(g\) the value at \(r\) is
\(-v_r(g^{-1}x_B)\), with at most \(|B|\le m\) possibilities,
even if \(E>m\). Keep each zero kernel for the next step
by the orbit and stabilizer procedure in \cref{lin:ops}.

Left multiply \(v\) by a translation with value \(w-\eta(v)\).
For each generator \(s\) of \(S\) use value \(-\eta(s)\).
These are left corrections since translations fix the rows.
Adjoin the common zero kernel in \(N_+\), including \(N_-\),
just once. Every exact solution projects to the computed
classes modulo \(N_+\), and the corrected elements cover
those classes. Thus these generators give the full stabilizer.
For a compressed input this takes \(1+|S_{\rm gen}|\)
corrections and the output length \(l\) can be taken with
\(2^l\le |S|\,|N_+\cap S|\) before final compression.
Restore \(u\) on the left of the representative.
Equality of the original colors follows from
\eqref{act:reconstruct} applied to the source and the
pulled-back target. Every original transporter passes
each preceding step. This proves both directions.
\end{proof}

\proofpart{return}{Change of basis and position actions}
\section{Change of basis for complete tables}\label{sec:tables}

The Boolean function construction in \cref{ov:actions} shows that
linear equivalence of a complete table is already implicit in uncolored
quasigroup isomorphism. Here several tables may share the same change
of basis, and a space may occur both covariantly and contravariantly.
Completeness allows us to deduce structure from the absence of useful
subspaces. A bound on the color patterns of small grids will lead to
a description of the table by quadratic functions and restrictions
to graphs of linear maps.

Let \(V_1,\ldots,V_b\) be spaces over prime fields
\(\F_{p_i}\), with \(\sum_i\log|V_i|\le d\) for a local integer
\(d\). Each space and its dual are separate signed types.
A shape is an ordered list of types with repetitions.
An input table colors every tuple of its shape.
The group \(\prod_i\GL(V_i)\) acts on the two types by
\(g_i\) and \(g_i^{-T}\). Write
\[
 P=\prod_{p\in\{p_i\}}p,\qquad
 P_\flat=\max(2,\lceil\log P\rceil,\lceil\log(d+2)\rceil),
 \qquad \sigma=10^{-8},\quad s=\lceil d^\sigma\rceil .
\]
Each prime contributes just once to \(P\).

\begin{theorem}[Full-table transport]\label{tab:main}
For all sufficiently large \(d\),
suppose \(b,\log P\le d^\sigma\), and in each shape each
signed type occurs at most \(s\) times. For two such families
one can compute the full transporter deterministically in
\(2^{O(d^{2-\sigma})}\poly(L_{\rm in})\) time, where
\(L_{\rm in}\) is the explicit input length.
The same conclusion holds for an explicit action of the
\emph{full} product on at most \(2^{2sd}\) positions.
The search has at most \(2^{23d^{2-\sigma}}\) flag nodes,
and a nonempty answer needs at most \(d^2\) generators
besides the representative.
\end{theorem}

\paragraph{A common domain for the tables.}\label{tab:wire}
For \(r\ge1\) at least the largest signed multiplicity,
use \(r\) copies each of \(V_i\) and \(V_i^*\).
In each shape assign the occurrences of each type injectively
to its copies. Projection onto that shape is onto, by filling
the other coordinates with zero. At each cell retain all
projected colors in input order. Thus an empty family or a
nullary shape causes no exception. There are at most \(2^{2rd}\)
cells, and each comparison pays for all colors read.
Taking \(r\le s\) reduces the first assertion to the second.

We will also apply the local algorithm with separate maps
on the copies. To force the diagonal action retain, for each
\(i\), the following evaluations in the cell color, writing
\(x_j,f_j\) for its vector and covector coordinates.
\begin{equation}\label{tab:marks}
   f_k(x_0)\quad(0\le k<r),\qquad f_0(x_j)\quad(1\le j<r).
\end{equation}
The first marks force every dual map to be the inverse dual
of the first vector map. The rest force all vector maps equal
by separation. Conversely the diagonal copy preserves the
marks. Thus the projection back to the original product
is faithful. Identify a double dual by evaluation.

For the flag recursion, \cref{tab:flagsearch} uses
\cref{act:layer,act:abelian} to remove and restore shears.
Its remaining comparison is the following local problem.

\subsection{Subspace refinement or exact comparison}\label{tab:rigid}
Allow independent changes of basis on at most \(T\) slots.
Each slot has log size at most \(d\), so the cells can have log
count \(Td\). A single source choice must work for all determinant
values in \cref{tab:det}, hence the list of targets.

\begin{proposition}[One common alternative]\label{tab:alternative}
Use at most \(T\) ordered prime-field slots with fixed source
to target correspondence and equal corresponding dimensions.
Take a squarefree \(P\le2^T\) divisible by all slot primes.
Assume
\begin{equation}\label{tab:parameters}
 \begin{gathered}
 d+2\le2^W,\quad p_i\le2^W,\quad W\le T\le d^{10^{-6}},\\
 0<\eta,\zeta\le1,\quad W\min(\eta,\zeta)\ge1,\qquad
              20\eta d\le\log |V_i|\le d .
 \end{gathered}
\end{equation}
Take \(W,T\) integral and the thresholds \(\eta,\zeta\)
rational with polynomially bounded denominators.
Put \(B_*=(2T)^{20}\). Given one source and at most
\(2^{\lfloor B_*/2\rfloor}\) targets, for sufficiently large
\(d\) we can obtain one of the following.
\begin{enumerate}
\item For each target, its full transporter, possibly empty.
\item In one slot or its dual, a subspace of log size at least
\(\eta d/2\) and log index at least \(\eta d\), with at most
\(2^{\zeta d^2/16}\) possible images.
\item In one slot or its dual, an ordered independent list
of \(1\le c\le\eta d\) points with at most \(2^{2\eta dc}\)
possible ordered images.
\end{enumerate}
Each list covers every actual match to every target.
The work is \(2^{O(\zeta d^2)}\) times an input polynomial,
with an additional factor of the number of candidates allowed
for a point-list exit.
\end{proposition}

The main case of the proof is the failure of both forms of
refinement. Then \eqref{tab:colors} excludes a color pattern,
which bounds the prediction error in \cref{tab:prediction}.
The same estimate \eqref{tab:sparse} applies twice, first to
the functions used for prediction and then to the error set.
It is important to restrict the original table to the graphs in
\eqref{tab:graphs}. This gives one list of possible images
\eqref{tab:catalogue} for a change of basis common to the whole
tree, as required in \cref{tab:solve}.

Each source choice comes with its possible images, at most \(2^d\)
for a point. The order used to make auxiliary choices on the two
sides may differ. Only the invariant properties of the resulting
lists are used, and the auxiliary names are discarded once these
properties have been established.

\subsubsection{From energy to agreement}
For a finite set \(S\) in an abelian group let \(E(S)\)
count \(x+y=z+w\) in \(S^4\), equivalently equal differences.

\begin{lemma}[One named point]\label{tab:bsg}
Suppose \(|S|=M>0\) and \(E(S)\ge\epsilon M^3\),
\(0<\epsilon\le1\). With \(\lambda=\epsilon/2\) one can
specify a subset \(C\) by one point of \(S\), equivariantly
given that point, such that
\begin{equation}\label{tab:piece}
       |C|\ge3\lambda M/4,\qquad
       |C-C|\le4096\lambda^{-10}|C| .
\end{equation}
\end{lemma}
\begin{proof}
Join two elements, allowing loops, when their sum has
multiplicity at least \(\lambda M\). There are at most
\(M/\lambda\) such labels, and edge density at least
\(\lambda\), since the other labels contribute at most
\(\lambda M^3\) to the energy. Call a pair bad if it has
fewer than \(\theta=\lambda^2M/32\) common neighbors.
Within each neighborhood delete vertices with more than
\(\lambda M/8\) bad partners there. Summing over neighborhoods
counts at most \(M^2\theta\) ordered bad pairs. Thus on average
at most \(\lambda M/4\) vertices are deleted. Take a center
with at least \(3\lambda M/4\) survivors.

For any center passing this size test, two survivors have at
least \(\lambda M/2\) possible middle vertices good for both.
There are at least \((\lambda M/2)\theta^2\) four-edge walks
between them. For fixed endpoints the four labels recover
the walk, and their alternating sum gives the endpoint
difference. Thus \(|C-C|(\lambda M/2)\theta^2\le(M/\lambda)^4\),
proving the second inequality even for a center accepted
on a spurious target prefix.
\end{proof}

\begin{lemma}[One loss for affine agreement]\label{tab:agreement}
Let \(X,Y\) be finite abelian groups killed by \(m\), with
\(m,L\) positive integers and \(m\le2^L\). For
\(S\subseteq X\times Y\) satisfying \cref{tab:bsg} and
\(n_0\ge\max(1,\log|X\times Y|)\), put
\begin{equation}\label{tab:search}
 R(\epsilon)=\frac8{3\epsilon}
   \left(4096(2/\epsilon)^{10}\right)^{512(L+\log(n_0+2))}.
\end{equation}
Some coset satisfies
\(|S||H|\le R(\epsilon)|S\cap(t+H)|^2\).
If the exponent is squarefree and \(S\) is a partial graph,
an affine map agrees at at least \(|S|/R(\epsilon)\) inputs.
\end{lemma}
\begin{proof}
Apply \cref{ent:complete} to the piece \(C\) with greatest
optimizer \(H\). Write \(h\) for the entropy of its coset
labels and \(m_*\) for a largest fibre. The largest atom
gives \(|C|\le 2^h m_*\). Hence
\(|C||H|\le2^{2h+\log|H|-\log|C|}m_*^2\).
Use \eqref{tab:piece} and the objective bound in
\cref{ent:complete}, with this same fibre for \(S\).

In squarefree exponent every subgroup splits by taking
vector-space complements prime by prime. Split the input
projection of \(H\) and extend on a complement. This gives
an additive \(B:X\to Y\) with \((x,Bx)\in H\) whenever
\((x,y)\in H\). Write \(U=S\cap(t+H)\) and \(z(x,y)=y-Bx\).
The map
\[
 U\times z(U)\longrightarrow H,\qquad
                  (w,b)\longmapsto w-t+(0,b-z(t))
\]
is injective, since the first coordinate determines \(w\).
If \(a\) is the largest multiplicity of an intercept, then
\(|U|^2\le |U||z(U)|a\le |H|a\), proving the claim.
The splitting step would fail for the subgroup of order two
in a cyclic group of order four.
\end{proof}

\begin{lemma}[Listing affine maps]\label{tab:enumerate}
Let \(X,Y\) be finite abelian groups of orders \(m,n\).
For integers \(w\ge0,\ b\ge1\) and \(R(x)\subseteq Y\)
with \(|R(x)|\le w\), one can list all affine maps \(f\) with
\(b|\{x:f(x)\in R(x)\}|\ge m\).
For \(\log m,\log n\le Td\) and \(w\le b=2^{\lfloor d^{0.04}\rfloor}\)
this takes at most \(2^{d^{1.1}}\) bit operations for large \(d\).
\end{lemma}
\begin{proof}
Put \(k=\operatorname{bits}(4b)\).
Intersect up to \(k\) fibres of additive characters
\(X\to\mathbb Z/m\), keeping the resulting sets of size
at most \(m/(4b)\). These give a family \(\mathcal F\)
of at most \((m^2+1)^k\) sets. Every coset of this size or
smaller lies in one of them. While its containing coset
is too large, a character of the quotient by the desired
direction separates some extra point. Each cut at least
halves the size. The characters can be listed by
\cref{act:phases} on the regular action with modulus \(m\),
using additive generators obtained by closure.

Put \(q=\operatorname{bits}(|\mathcal F|)\).
Choose a sample of \(2bq\) points with repetitions, at each
step minimizing the new \(\sum_{S\in\mathcal F}2^{h_S}\),
where \(h_S\) counts hits with multiplicity. The average
multiplier is at most \(1+1/(4b)\), so the final sum is at
most \(2^q|\mathcal F|<2^{2q}\). This also holds for the
empty family. For a qualifying map, some translate of the
sample hits its agreement set at least \(2q\) times by
averaging. The hits cannot lie in a single coset of index
at least \(4b\).

Try every translate, one labeled anchor and at most
\(\lfloor\log m\rfloor\) additional labeled sample points.
For the true hits some such differences generate all hit
differences by doubling. Their subgroup has index less than
\(4b\). Complete the differences to generators of \(X\),
dropping any seed requiring \(k\) or more additions
\emph{before} guessing further images. For the others try
all values on the extra generators. Test the resulting
graph for additivity after subtracting its constant, and
check the agreement threshold including equality.
This proves completeness independently of \(w\).
The final list, unlike the sample, is equivariant.

For an explicit count put
\(D=\operatorname{bits}(\max(m,n))\),
\(H=\max(1,\lceil\log\max(D,b,w)\rceil)\),
\(r=2bw(2Dk+1)\). There are at most \(r\) labeled entries
per translate. Including the optional shortcut of guessing
a constant and images of a generating set of length below
\(k\), the number of candidates and test sets plus one is
bounded by
\[
 (m^2+1)^k+n^k+mr(r+1)^{\lfloor\log m\rfloor}
                       (n^{k-1}+1)+1\le 2^{28DH}.
\]
For example \(k\le H+3,\ q\le2Dk+1\), and
\(\log(r+1)\le 4H+5\) give the bound by substitution.
The sample potentials have \(O(bq+\log(1+|\mathcal F|))\)
bits. Each step uses polynomial work in the explicit lists,
\(m,n,b\), by scanning the addition tables. Every fixed
power of these bounds fits \(2^{d^{1.1}}\) in the stated range.
\end{proof}

\paragraph{An integer criterion for the spectral estimates.}
For squarefree $P$ the same weight \eqref{act:weight} is a test
for correlations. For rational $g$ and maps $q_p$ to $\F_p$ use
\begin{equation}\label{tab:score}
\begin{aligned}
 I_g(q)&=\sum_{u\in\prod_p\F_p^\times}
 \left|\mathbb E_x g(x)\prod_p e_p(-u_p q_p(x))\right|^2\\
 &=\mathbb E_{x,y}g(x)g(y)\,w_P(q(x)-q(y)).
\end{aligned}
\end{equation}
Expand the square and use $\sum_{u\in\F_p^\times}e_p(ut)
=p\mathbf1_{t=0}-1$ in each field.
The second line uses integer arithmetic after clearing denominators.
Clear a rational exponent in a threshold by raising both sides to
its denominator, polynomial in $d$ for the tests below.

A score at least $\tau^2$ catches every correlation of modulus at
least $\tau$, by the term $u=\mathbf1$. We may retain extra candidates.
For a fixed $q$ plus all linear tuples, each $u$ gives an orthonormal
basis. Thus by Parseval the number retained is at most
$P\mathbb E|g|^2/\tau^2$. The same test will handle a unary set,
a difference of a color digit, and a quadratic predictor.

\subsubsection{Excluding intermediate sizes}
We use one elementary estimate here and again to cover sparse errors.
\begin{lemma}[Grid energy]\label{tab:grid}
Let $F$ be a function on a subset of density $\gamma$ of a finite
abelian group $V$, with values in an $\F_p$-space. If the $r^2$ values
$F(x_i+y_j)$ are linearly dependent whenever all are defined, its
graph $G$ satisfies
\begin{equation}\label{tab:gridlower}
 E(G)\ge |V|^3(\gamma/p)^{4r^2}.
\end{equation}
\end{lemma}
\begin{proof}
For independent uniform rows and columns, all sums are in the domain
with probability at least $\gamma^{r^2}$ by Jensen twice, first
conditioning on the rows and then on one column. Some fixed nonzero
relation thus holds with probability at least $(\gamma/p)^{r^2}$.
Choose a cell with nonzero coefficient and fix all variables except
its row $x$ and column $y$ while retaining this probability. The
result is $F(x+y)=u(x)+w(y)$, since every other cell omits $x$ or $y$.
Extend $u,w$ arbitrarily at undefined points and require $F(x+y)$
to be defined. The same Jensen argument on a two-by-two grid gives
the fourth power of the probability. Three corner sums are independent
uniform and both inputs and outputs satisfy the parallelogram identity.
\end{proof}

Combining \eqref{tab:gridlower} with \cref{tab:agreement}
at \(\epsilon=(\gamma/p)^{4r^2}\) gives agreement on at
least \(\gamma |V|/R(\epsilon)\) inputs of the partial
graph in squarefree exponent. Values outside its domain
are never counted.

\subsubsection{Testing a single ordered array}
Let \(f\) denote the input table on the product \(X\) of
the current slots. To bound its color patterns use just
the ordered arrays
\begin{equation}\label{tab:array}
     \big(f(x_i+y_j+z_k)\big)_{i,j,k\le t},\qquad
                    t=\lfloor d^{0.001}\rfloor .
\end{equation}
This is itself a coloring of at most \(j_0=3Tt\) slots.
The positions in it are distinguished by occurrence even for
equal spaces. A slot of this expanded problem points back
to a specified original slot, with the same change of basis.

At any stage let \(\ell\ge1\) give a bound \(2^{d\ell}\)
on the number of possible target prefixes, initially with
one unit to absorb \(2^{B_*}\). Throughout the following
temporary searches \((\ell+1)W^{10}\le d\). Here is a useful
test on any equivariantly specified set \(A\) in one slot
or its dual.
\begin{equation}\label{tab:small}
 p^{W\ell}\le |A|\le 2^{\eta d}
    \quad\Longrightarrow\quad
 \text{a point-list exit of length }c=W\ell .
\end{equation}
Choose \(c\) independent points by elimination. Smaller rank
cannot contain so many points. For each prefix check the
cardinality on the target, then try all ordered images there.
The total is at most \(2^{d\ell+\eta dc}\le2^{2\eta dc}\).
When only \(2^{B_*}\) prefixes are used, any nonzero member
of a nonempty set of size at most \(2^{\eta d}\) suffices
for a one-point exit since \(B_*\le\eta d\).

\paragraph{A violating slice.}
After naming \(i\) preceding inputs of the array, label
each possible next input by the \emph{set} of array colors
in its remaining slice. Put \(\ell=1+i\) and
\(K=2^{1000W^3(\ell+1)}\). If there are at least
\((K+1)^2\) labels, split that many into \(K+1\) bundles
of \(K+1\) each. Some bundle has preimage \(A\) satisfying
\[
                   |A|>K,\qquad K|A|<|V|
\]
in the current slot \(V\), by disjointness. Use exactly
this set of labels on all targets. No target ordering of
the labels is imposed. If all tests pass, taking unions
over distinct slice labels at each step gives
\begin{equation}\label{tab:colors}
 \log \#\{\text{arrays in \eqref{tab:array}}\}
 \le2000 W^3j_0(j_0+2)\le \lceil d^{0.00004}\rceil t^2<t^3 .
\end{equation}
Indeed the log loss at each step is at most
\(2000 W^3(\ell+2)\), and the stated bound follows also
by induction using
\(\ell+2+r(\ell+r+2)\le(r+1)(\ell+r+2)\).
There are at most \(j_0 2^{dj_0}\) prefix tests, each using
the explicit table. Constant arrays exhibit every original
color. We can encode these by \(t^3\) bits and temporarily
read an unknown target color as a fixed known one in the
prediction tests. Every actual match preserves the original
colors. The final verification uses them unchanged.

\paragraph{Thinning the violating set.}\label{tab:thin}
Put \(a=|A|/|V|,\ s_0=-\log a\). First test
\(|A|\le2^{\eta d}\), then \(s_0\ge\eta d/10\).
For \(\eta d=A_0/B_0,\ B_0>0\) the exact tests are
\[
 |A|^{B_0}\le2^{A_0},\qquad
          |A|^{10B_0}2^{A_0}\le |V|^{10B_0}.
\]
The first gives \eqref{tab:small}. The second leads to
the intermediate-size argument below.

If neither holds, take all linear forms in the dual of \(V\)
of score at least \(a^4\) in \eqref{tab:score} for the
unscaled indicator and modulus \(p\). The list \(\Sigma\)
has size at most \(p/a^4\le2^{\eta d}\), using
\(10W\le\eta d\). Every omitted Fourier coefficient has
modulus below \(a^2\), and all have modulus at most \(a\).
For \(Z(h)=|A\cap(A-h)|/|V|\), \(m=a^2,\ R=1+|\Sigma|\),
Fourier expansion and Parseval give
\[
 \mathbb E Z=m,\qquad
 \mathbb E Z^2=\sum_\xi|\widehat{1_A}(\xi)|^4
               \le|\Sigma|a^4+a^4\sum_\xi|\widehat{1_A}(\xi)|^2
               \le Rm^2 .
\]
Some shift satisfies \(m/2\le Z(h)\le4Rm\), since otherwise
\(4RmZ\le2Rm^2+Z^2\) pointwise, contradicting the averages.
Unless \eqref{tab:small} applies to \(\Sigma\), \(R\le p^{W\ell}\).
Name the shift, try every target image, and replace \(A\)
by the intersection. Then
\[
           2s_0-2-W^2\ell\le s_0'\le2s_0+1 .
\]
Since \(s_0>1000W^3(\ell+1)\), the lower bound exceeds
\(3s_0/2\) and the invariant holds for \(\ell+1\).
The upper bound and \(\log|V|\ge20\eta d\) preclude a drop
to a small primal set in this step. At most
\(2\lceil\log_2d\rceil\) shifts suffice, and all names so
far use at most \(\lfloor d^{0.05}\rfloor\) units.

\subsubsection{The intermediate-size argument}
We now have \(M=|A|\), \(N=|V|\) with
\(M\ge2^{\eta d}\), \(N/M\ge2^{\eta d/10}\).
Set
\[
 g=\lfloor d/W^{16}\rfloor,\quad U_i=W^i g,\quad K=2^g,
 \quad \beta=K^{-1},\quad \rho=2^{-U_2},\quad \tau_1=2^{-U_4}.
\]
Uniformly in \eqref{tab:parameters}, for sufficiently large
\(d\), \(W\ge2^{20}\), \(U_{15}\le\min(\eta,\zeta)d\)
and \(2^{U_{13}}M<N\). In this argument let \(t\) be least
with \(2^{U_6}M^t\ge N\), so \(2\le t\le W\).
Starting with \(B_0=\{0\}\), compute for \(0\le i<t\)
\begin{equation}\label{tab:rare}
\begin{aligned}
 I_w&=\{a\in A:w-a\in B_i\},&
 B_{i+1}&=\{w:0<|I_w|<K\},\\
 T_i&=\{w:|I_w|\ge K\},&
 J_b&=\{a\in A:b+a\in T_i\}.
\end{aligned}
\end{equation}
If either kind of fibre has size \(m\) with \(K\le m\)
and \(Km<M\), name \(w\) or \(b\), replace \(A\) by that
fibre and restart, first checking \eqref{tab:small}. Even
\(b\notin B_i\) is allowed. Recompute \(t\). With \(j\)
restarts left maintain
\[
              M\le K^j,\qquad (\ell+j+2)W^{10}\le g .
\]
Initially \(j=2W^{16}\) works by the given upper bounds on
\(W,\ell\). Each restart increases \(\ell\) by one and
decreases \(j\) by one. The lower bound \(K\) pays
\(p^{W(\ell+1)}\), and taking subsets preserves the upper
size margin.

\paragraph{The high-energy case.}\label{tab:energy}
Test \(2^k E(S)\ge |S|^3\) for \(S=A,\ k=U_{11}\),
and for \(S=B_i,\ 1\le i<t,\ |B_i|\ge M,\ k=U_4\).
In both cases \(P_k=65536Wk\) satisfies
\[
      2^{g+P_k}|S|\le N,\qquad 2P_k\le\eta d .
\]
For the second use \(|B_i|\le M^i\) and the strict
inequality at \(t-1\). There is no such test on \(B_t\).

On success use \cref{tab:bsg} with \(\lambda=2^{-k-1}\).
Try the image of the one named center under each prefix,
checking nonemptiness of the target \(S\) and
\(4|C|\ge3\lambda |S|\) first. For every accepted piece
\(\log(|C-C|/|C|)\le22+10k\).
The greatest optimizer \(U\) in \cref{ent:complete}
has objective at most \(1024W(22+10k)\), since the
ambient slot has prime exponent and log size at most \(d\).
This bound plus \(k+2\) is at most \(P_k\). Thus
\[
         2^{-P_k}|S|\le |U|\le2^{P_k}|S| .
\]
On the source the two size margins on \(S\) now give
\(\log |U|\ge\eta d/2,\ [V:U]\ge K\). The acceptance test
alone allows a singleton target and \(U=0\).
Keep the source subspace if its index is at least \(2^{\eta d}\).
Otherwise its annihilator has \([V:U]\) elements, so use
\eqref{tab:small} in the dual. Use this same choice on the target
and keep only candidates of matching size. Uniqueness transports
the selected subgroup under any true match.

The full-group search following \eqref{ent:trial} takes
at most \(5d+1\) steps here. There are at most \(d\)
strict enlargements, and the integer trial parameter doubles
from one to at most \(1+4d\) since the zero subgroup has
objective at most \(d\). At most \(1+4P_k+W\) added
generators per trial give in total at most
\[
       2^{d(\ell+1)}(5d+1)2^{d(1+4P_k+W)}
                       \le2^{\zeta d^2/16}
\]
target trials, using \(U_{15}\le\zeta d\) and the restart
reserve. Computing the subgroups and comparing
\eqref{ent:score} uses polynomial work in \(2^d\) per trial.

\paragraph{A return estimate at the prescribed length.}
Suppose all the preceding tests fail. Record a word of
length \(i\) over \(A\) if every suffix of length \(j\)
sums into \(B_j\). Each sum has at most \(D=K^t\) recorded
representations through length \(t\), by removing one
first letter at a time. Put \(\alpha_i=(\beta/2)^{2i}\).
The definitions and \(t\le W\) give
\begin{equation}\label{tab:frequent}
  2D\le M,\quad 2K\le\rho M,\quad
  4D^2\tau_1<\alpha_t\rho,\quad 4tD\rho\le\alpha_t .
\end{equation}
For the last two compare \(U_4\) with \(U_2+4W(g+1)+2\)
and \(U_2\) with \(3W(g+1)+\log(4W)\), respectively.

Inductively at most \(iD\rho M^i\) words are missing.
At length one all are recorded. Assuming the bound at
\(1\le i<t\), \(B=B_i\) has size at least \(M^i/(2D)\)
and hence at least \(M\) if \(i\ge2\), with \(B_1=A\).
Thus the test on \(B\) applies before the induction step.
Suppose \(H\ge\rho M|B|\) pairs of \(A\times B\) sum
into \(T_i\). Keep \(C=\{b\in B:|J_b|\ge K\}\).
At most \(K|B|\le H/2\) pairs are lost. Thus
\(2|C|\ge\rho|B|\). Absence of a restart gives
\(|C|\beta M, |T_i|\beta M\le H\).
For \(Lf(x)=\sum_{a\in A}f(x-a)\) on the counting
inner-product space, Cauchy--Schwarz gives
\[
 |T_i|\|L1_C\|_2^2\ge H^2/4\ge |T_i||C|(\beta M/2)^2 .
\]
Since \(L\) commutes with its adjoint,
\(R_j=\|L^j1_C\|_2^2\) satisfies
\(R_j^2\le R_{j-1}R_{j+1}\). Indeed use
\(\langle L^{j-1}1_C,L^*L^j1_C\rangle\) and normality.
Hence \(R_i\ge\alpha_i M^{2i}|C|\).
Convolve \(1_C\) with the full and recorded word counts
to obtain \(F,G\), respectively. Then \(0\le G\le F\le M^i\),
\(G\le D(1_B*1_B)\), and \(F^2-G^2\le2M^i(F-G)\).
Consequently
\begin{equation}\label{tab:return}
 R_i\le D^2 E(B)+2M^i|C|\,iD\rho M^i
                  <\alpha_i M^{2i}|C|.
\end{equation}
For the strict inequality use \(E(B)<\tau_1 |B|^3\),
\(|B|\le M^i\), \(\rho|B|\le2|C|\) and
\eqref{tab:frequent}. This contradiction shows
\(H<\rho M|B|\). At most \(DH\) further words are
lost on prepending a letter to recorded words, proving
the induction. In particular \(M^t\le2D|B_t|\).

\paragraph{A partial grid of independent first summands.}
Now \(N\le2^{2U_6}|B_t|\). While a set has density at
most one half, union with a suitable translate increases
its size by at least \(3/2\), by averaging the overlap.
Choose \(h=4U_6\) translations this way, padding if needed.
Their subset sums \(Q\) have size at most \(2^h\), in every
characteristic, and \(B_t+Q\) has density at least one half.
On it choose any permitted first summand \(F(x)\in A\)
with \(x-F(x)\in B_{t-1}+Q\) from \eqref{tab:rare}.
A graph parallelogram gives an energy quadruple in \(A\)
and three residuals determine the fourth. Thus with
\(r=\lfloor\sqrt{U_9}\rfloor\),
\begin{equation}\label{tab:subsums}
 E(\operatorname{graph} F)
 \le E(A)(M^{t-1}2^h)^3
 \le 2^{-U_{11}}(2D2^h)^3 N^3
 < (1/(2p))^{4r^2} N^3 ,
\end{equation}
since \(U_{11}>3(1+Wg+h)+4U_9(1+W)\).
By \cref{tab:grid}, some occupied grid has all \(c=r^2\)
values independent. Find one by trying rows and columns.
Name the translations and these rows and columns. On a
target cell list the possible first summands using only
representations with remainder before translation in
\(B_{t-1}\) and sum in \(B_t\). Check the bound \(2^hK\)
\emph{per cell} before taking the product. Every true
ordered image occurs. The count is at most
\[
            2^{d(\ell+h+2r)}(2^hK)^c\le2^{2\eta dc}.
\]
Indeed \(U_9/4\le c\le U_9\le\eta d\),
\(\ell+h+2r\le\eta c\) and \(h+g\le\eta d\) by
the restart reserve and \(U_{15}\le\eta d\).
Thus every violating slice leads to an actual exit.
If none occurs, we may use \eqref{tab:colors}.

\subsection{From prediction to exact reconstruction}\label{tab:predict}

We cover two relations by the same construction, first the
large frequencies of differences, then the prediction errors.
In each case \(X\) is a product of at most \(T\) slots and \(Y\)
one slot or dual over \(\F_p\). Here \(b=2^s\) bounds fiber size.
\begin{equation}\label{tab:relations}
 R(x)\subseteq Y,\qquad |R(x)|\le b=2^s,\qquad
 s=\lfloor d^{0.04}\rfloor,\quad
 \rho=2^{-u},\quad u=\lfloor d^{0.01}\rfloor .
\end{equation}

\subsubsection{From affine agreement to canonical graphs}\label{tab:centers}
Unless a point-list exit occurs we will find at most \(2^{16T^5}\)
additive maps \(X\to Y\) such that
\begin{equation}\label{tab:sparse}
 \Pr_{x\in X}\big[\exists y\in R(x)
            \ \forall\text{ listed }B,\ y\ne Bx\big]<\rho .
\end{equation}
The set of maps depends equivariantly on the relation.
All searches here start with at most \(2^{B_*}\) live prefixes.

\paragraph{Two observations.}\label{tab:boxes}
Put \(r=16T^4,\ t_0=\lfloor d^{1/8}\rfloor,\ 
h=\lceil\sqrt d\rceil,\ g_0=\lfloor d^{1/256}\rfloor\).
Observe the union \(S\) of \emph{all} values of \(R\)
on either of the following sets of inputs, trying all names.
\[
\begin{array}{lll}
 a_i+\sum_{j=1}^{t_0}[w_j]x_j
   &(i\le r,\ w\in\F_p^{t_0}) &\ell=1+T(t_0+r),\\
 x_i+y_j &(i,j\le g_0)&\ell=1+2Tg_0 .
\end{array}
\]
Here \([w_j]\) is a least nonnegative integer, acting by
repetition in \(X\). We have \(|S|\le b\max(rp^{t_0},g_0^2)\),
so \(|S|^T<2^d\), and \((\ell+1)W^{10}\le d\).
If the span of \(S\) has dimension greater than \(4W(\ell+1)\),
choose \(c=W\ell\) independent members. Check sizes first on
the targets. Their lists together have size at most
\(2^{d\ell}|S|^c\le2^{2d\ell}\le2^{2\eta dc}\).
This gives the third exit. Each observation search takes at
most \(2^{d^{1.5}}\) operations on listed data, including the
independence tests by elimination. Indeed names and entries
use \(O(dT(t_0+r)+s+Tt_0)\) bits of indices, and the
output lists use at most \(2d\ell\) bits of indices.

\paragraph{Packing the slopes.}
List the slopes of all affine maps with agreement at least
\(1/b\) by \cref{tab:enumerate}. Write
\(v(L)=|\im L|\). Suppose that for some \(r\) listed slopes
\(L_i\), every combination with nonzero coefficient vector
has image size \(>p^h\). Choose inputs \(x_j\) so that all
\(rt_0\) values \(L_i x_j\) are independent. Indeed for each
nonzero coefficient array a nonzero row alone gives image
size \(>p^h\) for the sum as a function of the tuple. Its
kernel has density \(<p^{-h}\), and \(rt_0\le h\).

Fix a qualifying intercept for each \(L_i\). By averaging
choose a separate \(a_i\) with at least \(p^{t_0}/b\)
hits in the first observation, counting coefficient vectors.
Sum one hit from each row. This is injective on the product
of the hit sets, since subtraction cancels the translations
and intercepts and leaves a relation among the independent
outputs. All field coefficients here act in \(Y\). Thus
\[
 \dim\Span S\ge rt_0-rs>4WT(\ell+1),
\]
contradicting the observation. The last inequality follows
from \(W\le T,\ s=o(t_0),\ r=o(t_0)\) and \(r=16T^4\).

A maximal family as above therefore has size \(m<r\).
Its span supplies \(p^m\) possible centers of balls
\(v(L-L_0)\le p^h\) covering the slopes, by normalizing
the coefficient of any new slope. Join slopes at
\(v(L-M)\le p^{2h}\). Each ball is a clique, so there are
at most \(p^m\) components. Along a path the successive
ball centers differ by maps of image size at most \(p^{4h}\).
At most \(m\) such differences span all of them. Adding
the two endpoint errors gives a diameter bound
\[
      v(L-M)\le p^{(4m+2)h}\le K=p^{4rh}.
\]
Only the actual components are used in the algorithm.

\paragraph{An integer objective.}\label{tab:median}
For subgroups of \(G=X\times Y\) put
\(q(U,V)=[U:U\cap V]\) and \(a(U,V)=q(U,V)q(V,U)\).
In each nonempty component \(F\) with graphs \(S_L\),
take the greatest minimizer \(Z\) of
\[
                Q(U)=\prod_{L\in F}a(U,S_L).
\]
The subgroup order identity and
\((U\cap S)+(V\cap S)\subseteq(U+V)\cap S\) give
\(Q(U\cap V)Q(U+V)\le Q(U)Q(V)\), so the greatest
minimizer exists. Also \(q(U,V)\le q(U,H)q(H,V)\) by
intersecting first with \(H\) and then with \(V\).
For \(V\) any graph in the component, the resulting triangle
inequality and \(a(S_L,S_M)=v(L-M)^2\) give
\begin{equation}\label{tab:center}
 a(Z,V)^{|F|}\le Q(Z)Q(V)\le Q(V)^2\le K^{4|F|}.
\end{equation}

Start from one such \(V\). Try up to \(k_0=\operatorname{bits}(K^4)\)
character kernels in \(G\), followed by up to \(k_0\) added
generators. This reaches every minimizer. Cut down to its
intersection with \(V\) by characters of the quotient by
the minimizer separating the remaining points, then extend
by doubling. Both indices are at most \(K^4\). The greatest
winner is therefore among the trials and is recovered by
summing the tied winners. There are at most
\((|G|+1)^{3k_0}\) descriptions even allowing other character
fibres in the enumeration. The log count is at most
\(3(2dT+1)(16Trh+1)\le4617d^{1.500006}\).
A fixed power of this count and of the list bounds in
\cref{tab:enumerate} fits \(2^{d^{1.65}}\). Scores have
\(O(|F|\log|G|)\) bits.

Test both \(Z\cap Y\) and the characters of \(X\) modulo
\(|X|\) annihilating \(\operatorname{pr}_X Z\). Their sizes
are at most \(q(Z,V)\) and \(q(V,Z)\), respectively, by
projection and character duality. On an input slot of
characteristic \(q\), encode a character value \(j\)
by \(qj/|X|\bmod q\), using exact division. Direct reduction
would lose \(j=2\) for \(|X|=4,\ q=2\). Slot restrictions
detect every nonzero character. A nonzero defect gives a
one-point exit in the corresponding slot or dual. The union
per slot has size at most \(p^rK^4\). Ties matter. For the
zero and identity slopes on \(\F_2\), the whole product
minimizes with score four and has vertical defect.

If both defects vanish, \(Z\) is the graph of an additive
map \(B\), our canonical center. By \eqref{tab:center}
\begin{equation}\label{tab:rank}
                  v(L-B)\le K^2\qquad(L\in F).
\end{equation}
There are at most \(p^r\le2^{16T^5}\) centers. For each
count the values \(y-Bx\) occurring on at least
\(\tau |X|\) pairs of the \emph{original} relation, where
\(\tau=2^{-\eta d/2}\). A nonzero value gives another
one-point exit. Indeed even over \(2^{(2T)^5}\) relations
and \(T\) projections per relation, the defect or offset
lists have total size bounded by
\[
 2^{(2T)^5}T p^r(K^4+b/\tau)<2^{\eta d}
\]
using the largest \(p,K\) in the batch. In each exit fix
the failing test and slot on the source, check cardinalities
first, and take all nonzero possibilities across the prefixes.

\paragraph{Sparsity of the remainder.}
Otherwise keep every center. If \eqref{tab:sparse} failed,
select one uncovered value at each occupied input for the
proof only. On every full grid of the second observation
the span has dimension at most \(4WT(2+2Tg_0)<g_0^2\).
By \cref{tab:grid,tab:agreement} there is an affine map
hitting this partial graph on a fraction at least
\(\rho/R(2^{-e_0})\), where \(e_0=4g_0^2(u+T)\).
For \(n_0=\max(1,\lceil\log|G|\rceil)\le4d^2,\ L=T\)
the exponent in \eqref{tab:search} is at most \(2048T\).
Thus
\[
 u+e_0+3+(22+10e_0)2048T
       \le210000d^{0.018001}<d^{0.02}<s .
\]
The slope was listed. By \eqref{tab:rank} the hits have
at most \(K^2\) offsets from its center. All have original
frequency below \(\tau\), since a zero offset was covered.
But \(K^2\tau<1/b\), a contradiction. This proves
\eqref{tab:sparse}, including the case of an empty list.

\subsubsection{One basis for each ordered pair of slots}\label{tab:number}
We need a common way to name many matrices. Set
\[
 G_*=\lceil d^{0.52}\rceil,\quad R_*=p^{G_*}-1,\quad
 r_*=\lceil2/\eta\rceil,\qquad H_*=(2T)^{10}.
\]
For one ordered pair of slots or duals over \(\F_p\),
suppose each listed source block has, for each target,
at most \(2^{H_*}\) proposed images including every true
one. The lists may differ from block to block. Maintain a
tuple \(B\) such that each combination with nonzero
coefficient vector has image size \(>R_*\). Take the first
block \(L\) outside its span and inspect \(L-Bc\) for
each current coefficient vector \(c\).
\begin{itemize}
\item If a difference has image size at most \(R_*\),
choose a nonzero value. Use the same coefficients on each
target, trying all proposed images of the at most \(r_*\)
blocks involved. Discard differences with too large an
image before listing nonzero values. There are at most
\(2^{B_*+H_*r_*}R_*<2^{\eta d}\) candidates in total.
\item Otherwise adjoin \(L\). Normalizing its coefficient
proves the invariant. At length \(r_*\), find a single
input giving independent values by scanning. The union
of nontrivial kernels has density at most
\((p^{r_*}-1)/(R_*+1)<1\). Trying one input and the
proposed block images on every target gives at most
\(2^{B_*+H_*r_*+d}<2^{2\eta dr_*}\) lists, filtered for
independence.
\item If no such \(L\) remains, the tuple is a basis of
length less than \(r_*\). Propose its images and recover
all block images using their source coefficients.
\end{itemize}
Here \(r_*\le2T\le G_*,\ r_*\le\eta d,\ \eta r_*\ge2\)
and \(2B_*+TG_*<\eta d\). The integer cutoff includes
rank \(G_*\) on the large side.

In the application to centers, take the union of the blocks
of all centers and their transposes for the given pair.
Even \((2T+1)^{T+3}\) shapes with \(T\) projections each,
\(2^{16T^5}\) centers per projection and \(2T^2\) blocks
per center give fewer than \(2^{H_*}\) entries.
Check the cardinalities first. For a proposed basis check
the image bound on its combinations, spanning on the target,
and equality of the sets of \emph{whole coefficient arrays}
in every relation. Marginal checks would identify
\(\{00,11\}\) with \(\{01,10\}\). These tests characterize
preservation of the lists by a map realizing the basis images.
Realizability still has to be solved. For at most \(2T\)
signed types the number of proposals per prefix is at most
\(((2^{H_*})^{r_*})^{4T^2}\). Even \(T(T+1)\) such batches
cost at most \(B_*\) bits of choices starting from one prefix.
Below we avoid accumulating such choices along paths by
compiling a single list for the entire tree.

\subsubsection{Using the same graphs to predict colors}\label{tab:prediction}
We give the quantitative argument, so that no general inverse
theorem for a uniformity norm is needed. Put
\[
 k=\lceil d^{0.00004}\rceil,\quad
 e_*=\lceil d^{0.006}\rceil,\quad q_*=\lceil d^{0.002}\rceil,
 \qquad m_*=\lceil d^{0.0008}\rceil .
\]
We will find a key of at most \(k+1\) quadratic functions to
\(\mathbb Z/P\), with error at most \(2^{-m_*}\), or a paid
exit. An empty shape is handled by reading the one color.

\paragraph{All large frequencies at once.}
Write \(e(a)=e_P(a)\). Use \(\chi_\xi(x)=e(\xi(x))\)
to identify additive maps to \(\mathbb Z/P\) with characters
of \(X\). By the Chinese remainder theorem the unit sum
in \eqref{tab:score} gives the same score in this convention.
For an integer signal \(v\) one may sum the signed histogram
\(n_a=\sum_{\xi(x)=a}v(x)\) first, and use
\(\sum_{a,b}n_an_bw_P(b-a)\) for the numerator. Each input
occurs once. Compare with \(|X|^2\rho^2\), keeping equality.

Take the Boolean digits \(f_c\) of the encoding after
\eqref{tab:colors}, with \(c\) ranging over a set of size
\(c_0=t^3\le 2^k\). For \(v_h(x)=v(x+h)\overline{v(x)}\)
and \(\widehat v(\xi)=\mathbb E_x v(x)\overline{\chi_\xi(x)}\)
form the relation
\[
 R(h)=\bigcup_c\{\xi:I_{(f_c)_h}(\xi)\ge\rho^2\}.
\]
It has width at most \(c_0P\rho^{-2}<b\).
Project this union separately onto each of the \(j\le T\)
dual slots, using \(p_i a/P\bmod p_i\) for the restriction
value \(a\). Apply \eqref{tab:sparse} to each projection,
and \cref{tab:number} to the blocks of the centers and
transposes. Only the source scan is needed for the rank
bound. A true change of basis carries every listed center
to a listed one.

Lift a center \(L\) for slot \(i\) to
\(B_{i,L}(x,y)=(P/p_i)L(x)(y_i)\bmod P\).
It is zero in every other output slot. Generate an additive
group \(\mathcal B\) of forms from these lifts and their
transposes. Write \(Bh=B(h,-)\). The slot lifts can be
added independently, so outside a fraction at most \(j\rho\)
of all directions,
\begin{equation}\label{tab:directions}
 \xi\notin\mathcal B h\quad\Longrightarrow\quad
 |\widehat{(f_c)_h}(\xi)|<\rho\quad\text{for every }c.
\end{equation}
The union over digits precedes projection, hence there is
no factor \(c_0\) in the exceptional fraction. All blocks
remain in their respective spans. Their coefficient arrays
give
\begin{equation}\label{tab:forms}
 N=|\mathcal B|\le2^{T^3r_*}\le2^k,\qquad
 \frac{|\ker B|}{|X|}\le 2^{-G_*}\quad(0\ne B\in\mathcal B).
\end{equation}
For the latter inequality project onto a nonzero block.
It applies in particular to a nonzero \(B-B^\top\).

On both sides cap the closure at \(2^k\) elements.
Start with the seeds and zero and iterate addition and
negation, checking the size at initialization and after
each step. With \(a\) current elements there are at most
\(a^2+2a\) trials per step. A stationary set is the
generated subgroup. After \(2^k\) strict increases the cap
would already have failed. Thus a false target cannot require
traversal of an arbitrarily large subgroup.

\paragraph{Lifting a polarization.}\label{tab:lift}
For symmetric \(B\in\mathcal B\), a function \(Q:X\to
\mathbb Z/P\) with \(Q(x+y)=Q(x)+Q(y)+B(x,y)\) exists exactly
when
\[
                  d_B(x)=\binom P2 B(x,x)=0
                  \quad\text{for every }x.
\]
Indeed on \(X\times\mathbb Z/P\) use addition with last
coordinate \(a+b-B(x,y)\). This is an abelian extension,
and \(P(x,a)=(0,-d_B(x))\). The required retraction
\((x,a)\mapsto Q(x)+a\) forces vanishing. Conversely the
character \(e\) of the central coordinate extends, and under
vanishing the whole extension is killed by \(P\), so the
character gives the retraction. Character extension follows
by summing \(\chi(z)\overline{\xi(z)}\) over all ambient
characters and all elements of the subgroup. The sum is
the ambient order, so some character restricts to \(\xi\).
Without vanishing we still obtain a complex phase. For
\(B(x,y)=xy\) on \(\F_2\) its value at one can be \(i\),
whereas no scalar lift modulo two exists.

Construct the retraction by successively assigning residues
to new generators and keeping the first assignment with
trivial vertical kernel in the enlarged graph. Every partial
map so obtained extends by the same character argument.
Each trial uses at most \(P\) translates of the old graph.
There are at most \(\lfloor\log|X|\rfloor\) strict
enlargements after the central coordinate. The obstruction
\(d_B\) is additive and killed by two. If nonzero it gives
a one-point exit by dual projection.

\paragraph{Compatibility of the relations.}\label{tab:pool}
Try all \(|X|\) additive shifts of one lift for each symmetric
form. Retain a pair \((Q,B)\) if \(I_{f_c}(Q)\ge\rho^2\)
for some digit. The pool \(\Gamma\) has size at most
\(Nc_0P\rho^{-2}\). Test all combinations of at most
\(l=\operatorname{bits}(N)\) pairs with coefficients modulo
\(P\). If the form vanishes and the function is nonzero,
that function is additive. Its projection to some slot
gives another one-point exit. The two obstruction tests have
at most \(N\) and \((1+P|\Gamma|)^l\) possible values per
slot, both below \(2^{\eta d/2}\). This pays also for
testing all words on the targets after the closure cutoff.

Passing is equivalent to injectivity of polarization on
the subgroup generated by the pairs. Indeed choose a new
pair outside the subgroup so far until they generate or
\(l\) choices have been made. In the latter case the order
is at least \(2^l>N\), giving a nonzero kernel element.
In either case any kernel element of the chosen subgroup
is among the tested combinations. On success let
\(\mathcal Q\) be the resulting group of functions. It has
order at most \(N\). Values on the chosen generators form
the key. Its fibres are independent of the choice of
generators and of the initial lifts.

\paragraph{Subtracting the prediction.}
For this calculation write $f=f_c$ for a single digit and use
$u$ for the residual. Take $g$ to be the conditional mean of
$f$ on the key fibres and put $u=f-g$. The evaluation
$Q\mapsto e(Q(x))$ is a character of $\mathcal Q$. Extend the
conditional mean by zero at unused characters. Fourier expansion
on $\widehat{\mathcal Q}$ gives
$g=\sum_{Q\in\mathcal Q}c_Q e(Q)$ with $|c_Q|\le1$.
For $Q'$ with zero constant terms and polarization in $\mathcal B$,
\begin{equation}\label{tab:correlations}
 |\langle u,e(Q')\rangle|\le2\rho .
\end{equation}
Indeed it is zero on $\mathcal Q$. Outside, $f$ has correlation below
$\rho$. Against any term of $g$ the difference is either nonzero linear
or has nonzero polarization in $\mathcal B$.
In the latter case the squared correlation is at most $2^{-G_*}$
by \eqref{tab:forms}, since expanding in differences leaves only
the kernel of the polarization. Sum over $|\mathcal Q|\le N$
terms and use $N2^{-G_*/2}\le\rho$.

For $h,\xi$ as in \eqref{tab:directions} expand
\[
 u_h(x)=f_h(x)-g(x+h)\overline{f(x)}-u(x+h)\overline{g(x)} .
\]
For a term $e(Q)$ of $g$ with polarization $B$, the two mixed
coefficients at $\xi$ have moduli
$|\widehat{f\overline{e(Q)}}(Bh-\xi)|$ and
$|\widehat{u\overline{e(Q)}}(\xi-Bh)|$ before weighting.
This follows by the polarization identity, shifting $x$ by $h$
in the second term. The first is below $\rho$ since adding a
nonzero linear term takes $Q$ outside $\mathcal Q$ by injectivity.
The second is at most $2\rho$ by \eqref{tab:correlations}.
Hence $|\widehat{u_h}(\xi)|\le(1+3|\mathcal Q|)\rho$.

\paragraph{On the graphs.}
For $B\in\mathcal B$ put $\beta_B=\mathbb E_h|\widehat{u_h}(Bh)|^2$.
If $B$ is symmetric choose $Q$ of polarization $B$ and put
$v=u\overline{e(Q)}$. By \eqref{tab:correlations} for all linear shifts,
\[
 \beta_B=\mathbb E_h|\mathbb E_x v(x+h)\overline{v(x)}|^2
 =\sum_\lambda|\widehat v(\lambda)|^4\le4\rho^2 .
\]
Otherwise put $b(x,y)=\chi_{Bx}(y)$, $U(x)=\overline{\widehat{u_x}(Bx)}$.
Then $\beta_B=\mathbb E_{x,y}U(x)\overline{u(y)}u(x+y)\overline{b(x,y)}$.
Apply Cauchy--Schwarz conditional on $x+y$. The pairs in the square
are $(x,y),(y+a,x-a)$ for independent uniform $x,y,a$. The phase is
\[
 \overline{b(x,y)}b(y+a,x-a)=
 \frac{b(y,x)}{b(x,y)}\,b(a,x)\overline{b(y,a)b(a,a)} .
\]
Fix a suitable $a$ and absorb the one-variable factors. Then
$|\mathbb E_{x,y}V(x)W(y)b(y,x)/b(x,y)|\ge\beta_B^2$
with $|V|,|W|\le1$. Squaring by Cauchy--Schwarz in $x$ leaves only
$y-y'\in\ker(B-B^\top)$ by orthogonality. Since $B-B^\top$
is nonzero in $\mathcal B$, $\beta_B^4\le2^{-G_*}\le(4\rho^2)^4$.

Bound exceptional directions by one. Elsewhere use Parseval off
the graphs and bound fourth powers by squares on them. Thus
\begin{equation}\label{tab:uniform}
\begin{aligned}
 \mathbb E_h\sum_\xi|\widehat{u_h}(\xi)|^4
 &\le j\rho+(1+3N)^2\rho^2+\sum_{B\in\mathcal B}\beta_B\\
 &\le 32\cdot 2^{2k}\rho\le 2^{-8e_*} .
\end{aligned}
\end{equation}
By orthogonality the left side averages the product of $u$ on the
eight vertices $x+\sum_{i\in I}h_i$, $I\subseteq\{1,2,3\}$,
for independent uniform $x,h_1,h_2,h_3$. Here $u$ is real.

\paragraph{A missing pattern.}
Put $t=\lfloor d^{0.001}\rfloor$.
Choose three arrays of independent uniform points $x_i,y_j,z_k$ in $X$, with indices
from $1$ to $t$. The Boolean array $X_{ijk}=f(x_i+y_j+z_k)$ depends on at most $3Tt$
typed inputs. By \eqref{tab:colors} fewer than $2^{t^3}$ arrays occur,
so some array is missing. On the same inputs take conditionally independent bits
$Y_{ijk}$ of means $g(x_i+y_j+z_k)$. For any specified array the probabilities in
the two models differ by at most $t^3 2^{-e_*}$.
Indeed telescope the products of $f,1-f$ against $g,1-g$.
In the cell being replaced leave $x,y,z$ free and fix all other variables.
Each other factor omits at least one of these three. Group them accordingly and use
\[
 \left|\mathbb E_{x,y,z}u(x+y+z)A(y,z)B(x,z)C(x,y)\right|^8\le\mathbb E_h\sum_\xi |\widehat{u_h}(\xi)|^4
\]
for bounded-by-one factors and $u=f-g$. Cauchy--Schwarz successively removes the
factors omitting $x,y,z$, duplicating the missing variable each time.
The eight sums are a cube with independent uniform base point and increments.
This proves the estimate by \eqref{tab:uniform}.

Write $a(v)=\min(g(v),1-g(v))$. The probability of any array under the second model
is at least
\[
 \mathbb E\prod_{i,j,k}a(x_i+y_j+z_k)\ge(\mathbb Ea)^{t^3}.
\]
To see the second inequality, fix the two arrays of $y,z$ and average the
independent rows. Jensen moves the $t$th power outside the expectation over $y,z$.
Repeat for the two remaining arrays in turn.
Apply this to the missing array. Since
\((q_*+1)t^3\le e_*\), we get
\(\mathbb Ea\le(t^3 2^{-e_*})^{1/t^3}\le2^{-q_*}\).
Majority on each fibre has precisely this binary error.
Use one for a tie on a nonempty fibre and zero for an empty
fibre. An unrecognized word returns the original color at
zero. Since \(k+m_*\le q_*\), the predicted color has error
at most \(c_0 2^{-q_*}\le2^{-m_*}\). All arithmetic for
the algorithm uses integer scores and votes. It never
searches for a missing array.

\subsubsection{Recovering the error set without choosing target phases}\label{tab:correct}
To test even a false target, use just its table and \(K_0=k+1\),
without transporting the partition of \cref{tab:pool}.

First, every nonempty joint fibre of \(l\) quadratic functions
to \(\mathbb Z/P\), allowing constants, has density at least
\(P^{-2l}\). Over \(\F_p\), a nonzero function of additive
degree at most \(a(p-1)\) has support density at least
\(p^{-a}\). For \(a=0\) it is constant. Otherwise sum its
translates along a direction \(h\). This is the
\((p-1)\)-st difference in that direction, by the binomial
identity modulo \(p\). If any such sum is nonzero, induction
applies and its support is covered by \(p\) translates of
the original support. If all sums vanish, for a support point
\(x\) and each \(h\), some \(x+jh\), \(1\le j<p\), lies in
the support. Each such \(j\) gives a bijection as \(h\)
varies, proving the bound again. Apply this to the product
of the \(l\) Fermat indicators \(1-(Q_i-v_i)^{p-1}\),
of degree at most \(2l(p-1)\) by the difference product rule.
For distinct primes the components separate. A polynomial
to \(\F_p\) is invariant under a translation of order coprime
to \(p\), by induction on degree applied to its first
difference in that direction and telescoping around the
cycle. Multiply the bounds on the primary summands.
Consequently distinct predictions on at most \(K_0\) phases
each differ on a fraction at least \(P^{-4K_0}\).

For each \(x\) try every frame \(B\in X^r\), where
\(r=T(4K_0+1)+1\). Use addresses \(a\in(\mathbb Z/P)^r\)
admitting a vector \(b\) with \(a\cdot b=1\). A nonzero
address need not suffice, as \(2\bmod 6\) shows. The
excluded fraction is at most \(\sum_{p\mid P}p^{-r}
\le P2^{-r}<P^{-4K_0}\).
A frame votes for a color if it occurs at \(x+a\cdot B\)
for every usable address in the joint origin fibre of some
\(K_0\) quadratics on addresses. Two proposed origin fibres
meet at a usable address by the density bound, so the vote
is unique. For a usable address \(a\), the sample point
is uniform as \(B\) varies. Since \(2P^r 2^{-m_*}<1\),
a strict majority of frames have no errors at any usable
address. The restrictions of the actual phases give the
right vote there. Return the strict majority, falling back
to the observed color if none exists. This rule is
equivariant even on a table with no accurate key.

For implementation subtract each constant. Store the \(r\)
affine first differences by \(r+r^2\) coefficients. Integrate
along coordinate paths, checking every axis edge including
wraparound. These checks suffice, since summing affine
increments gives affine differences in every direction.
There are at most
\[
 |X|^{r+2}P^{(r+r^2)K_0+2r}
\]
comparison indices for all cells, frames, coefficients and
addresses, allowing an extra cell for a proposed color.
Every fixed power is at most \(2^{d^{1.02}}\) for large
\(d\). This recovers colors only. The particular phase
functions chosen on the source must still be transported.

\subsubsection{One residual relation and all restrictions}\label{tab:restrictions}
Take the actual error set of the prediction. On a relation
in \(j\) coordinates, inspect all last-coordinate fibres.
With \(L=2^{1000W^3(T+2)}\), each has length at most \(L\)
or density at least \(1/L\), unless we get an exit.
Indeed any violation gives the very set used at
\cref{tab:thin}, with \(\ell\le T+1\) after naming the
prefix. Try the corresponding prefix images together with
their target tables.

Set fibres longer than \(L\) to empty temporarily and apply
\eqref{tab:sparse}, which is possible since \(L\le b\).
Keep all centers, including those without a frequent offset.
On the \emph{original} relation retain a prefix exactly
when some output is missed by every center. This gives one
relation of arity \(j-1\). Large fibres have prefix density
at most \(L\) times the previous density \(p_j\), so
\[
 p_{j-1}\le Lp_j+\rho,\qquad
 L^T(2^{-m_*}+T\rho)\le2^{-\lceil d^{0.0007}\rceil}<1 .
\]
The last step uses the one-point nullary product, on which
strict inequality forces emptiness. Extend each graph to
ignore the suffix removed in previous steps. Thus at a node
of arity \(s_0\le T\) all errors are covered by at most
\(w=T2^{16T^5}\) graphs of the form
\begin{equation}\label{tab:graphs}
          x_i=A_i(x_1,\ldots,x_{i-1},x_{i+1},\ldots,x_{s_0}).
\end{equation}
A genuine transport preserves the graph sets with their
deletion indices, up to permutation. Indeed it preserves
the prediction, the small fibres, the graph centers and
the single residual at every step.

For each graph, substitute its value in the \emph{original
table at this node} and recurse on all the other coordinates.
For a target table take all restrictions of the right
shape at the corresponding deletion index. Cap the target
graph list at \(w\), since true lists have equal lengths.
Allow duplicates or merge identical tables. Projection of
a genuine match gives one of the admissible child matches.
This direction suffices to lift an exit at a surviving slot.
The reverse implication for an individual child is not needed.
If a node has \(h\) target candidates and \(j\) remaining
coordinates, maintain
\begin{equation}\label{tab:prefix}
                  h(w+1)^j\le 2^{B_*}.
\end{equation}
It holds initially by \cref{tab:alternative} and
\(T\log(w+1)\le B_*/2\). Each child has at most \(hw\)
candidates. Without any sharing the source tree has at
most \((w+1)^T\le 2^{17T^6}\) nodes. Counting a graph,
a phase or a dictionary entry as one item gives at most
\[
 (1+w+K_0+P^{K_0})(w+1)^T
         \le2^{D_*'},\qquad D_*'=\lfloor d^{0.00005}\rfloor .
\]

\paragraph{Order on the restrictions.}\label{tab:first}
At a constant leaf the value is its unique color. Elsewhere the
value is given by the first applicable graph in source order and
its child, or by the prediction if no graph applies. Induction on
the tree gives exact evaluation in this order. The transported
formula must use the same order, since agreement of the ordered
formula with every cell imposes no condition on unused branches.
For example, on \(\F_2^2\) let \(f=x+y\). Consider the proposed
formula returning zero on the diagonal, then one on \(x=0\) and
one by default.
The formula is correct, but reversing the order changes the value
at the origin. Arbitrary reordering would require agreement on the
whole of each restriction, including all intersections, as well as
off the graphs.

\subsubsection{Simultaneous images across the restriction tree}\label{tab:catalog}
The path bound \eqref{tab:prefix} would not suffice for independent
choices at all siblings. We describe a list
for each matrix used in the tree and then choose images
of shared bases only once.

For a graph, ask for the image of the idempotent reading
the free variables and reinserting the graph coordinate.
The tagged position and idempotent determine the graph.
Use the target graphs for its list. For each chosen phase,
ask for the image of its polarization. Use all forms in
the corresponding target group after the closure cutoff
and the size check \(|\mathcal B'|\le 2^{T^3r_*}\).
A genuine match sends each chosen pair into the score pool of
the corresponding target restriction. After the diagonal and short
relation tests, polarization is injective on that pool by \cref{tab:pool}.
A zero register used for padding needs no question. These operations use the source color encoding.

For a child whose coordinate deletion is \(\pi\), let
\(\iota\) reinsert \emph{zero}. Pass an ordinary child
question \(M\) up as \(\iota M\pi\), and a form \(B\)
as \(B(\pi x,\pi y)\). Both operations commute with
component maps and have left inverses by \(\pi\iota=1\).
They require no candidate image for the parent graph.
Merge answers over at most \(w\) restrictions of each
parent target. Every genuine image remains, including
when two branches ask the same question and we keep only
one of their lists. Thus each list uses at most
\(k'=17T^5(s_0+1)\le34T^6\) bits of choice. Indeed the
initial lists and the factor \(w\) per level each require
at most \(17T^5\) bits.

Extract ordinary and dual blocks for each ordered pair of
slots. Run \cref{tab:number} once per pair and kind on all
questions, taking the answer list from any one occurrence
of a repeated block. Either an exit occurs or fewer than
\(r_*\) basis images determine all answers for each kind
and pair. Find the coefficients before enumerating images.
For each proposal check every reconstructed matrix against
its full list. Descend from the root. Each proposed graph idempotent
and deletion index determine the target restriction for that child.
Recover the scalar only from that restriction's score pool, rejecting
a missing or ambiguous lift. Evaluate the resulting ordered formula
on every target cell. With \(A\) the source formula,
the retained list for a target \(F'\) satisfies
\begin{equation}\label{tab:catalogue}
     eA\text{ is listed}\quad\Longleftrightarrow\quad
              F'(ex)=F(x)\quad\text{for all }x
\end{equation}
for every slotwise change \(e\). The forward implication
uses evaluation, and the reverse uses simultaneous coverage
of each requested block and the uniqueness of the scalar
readout. A listed formula by itself need not be realizable.
The number of trials before filtering, including repeats,
is at most \(2^{2k'r_*s_0^2}\le2^{136T^9}\) per target
and \(2^{B_*}\) in total.

\subsubsection{Solving for the common basis change}\label{tab:solve}
For each surviving formula \(A'\) solve \(eA=A'\).
Compare constants, moduli, lengths, dictionaries, deletion
indices and child counts literally. Reject a mismatch even
if there are no primes. Record the intertwining equations
for graph idempotents and the scalar equalities
\(q(x)=q'(ex)\). Pull child functions up by ignoring
deleted variables, and matrices by zero extension as above.
Restricting to the zero slices proves the converse. Induction
therefore gives an exact conjunction for arbitrary proposed
formulas, all conditions using the same \(e\).

Write \(e=ua\) for a fixed initial slot alignment \(u\).
Pull the target data back by \(u\). First compare just the
polarizations of the scalar functions. Add commutation of
\(a\) with each individual coordinate projector. This forces
a separate invertible map on each slot, even among repeated
spaces. Decompose \(X=\bigoplus_{p\mid P}V_p\), \(V_p=X[p]\),
by the Chinese remainder theorem. Endomorphisms preserve
the summands and mixed biadditive entries vanish, being
killed by coprime primes. A value \(z\in\mathbb Z/m\) killed
by \(p\) has faithful additive encoding
\(p\widetilde z/m\bmod p\) for its least representative
\(\widetilde z\), even if \(p^2\mid m\).

For each prime use \cref{lin:forms} once on \(D_p=V_p\oplus
V_p^*\), with
\[
 E((x,\chi),(y,\psi))=\psi(x),\qquad J=E+E^\top.
\]
Use \(J\) as nondegenerate symmetric form and include the
\emph{ordered} form \(E\) first on both lists. Its left
and right radicals distinguish the two summands, so the
remaining maps are exactly \(\operatorname{diag}(a,a^{-T})\).
For \(aL=Ma\) include \(\psi(Lx)\) against \(\psi(Mx)\),
and for polarizations include their primal forms. This
works in characteristic two. Recover representatives and
generators by the faithful embeddings, extending each
prime generator by identity on other primes.

For each phase in turn, if \(vH\) is the surviving coset
and \((h q)(x)=q(h^{-1}x)\), solve
\begin{equation}\label{tab:quadraticlift}
                 hq-q=v^{-1}q'-q,\qquad h\in H.
\end{equation}
Since \(H\) preserves the polarization, each difference
is additive and injects, by a faithful cyclic character,
into \(\widehat X\). A Schreier search on scalar tables
thus has orbit size at most \(|X|\). Restrict to the full
solution coset before continuing. Omitting this test would
equate \(xy\) and \(xy+x+y\) over \(\F_2\), which have
different zero counts. For each target the union over
surviving systems is exactly its transporter by
\eqref{tab:catalogue}. This justifies combining their
generators and relative representatives.

\begin{proof}[Cost and conclusion of \cref{tab:alternative}]
Including failed systems there are at most \(2^{B_*+D_*'}\)
scalar tests and \(T(2^{B_*+D_*'}+2^{B_*}(T+1))\) ordered
forms. Per system
\[
 \prod_p |D_p|=|X|^2,\qquad
 \sum_p\dim_{\F_p}D_p\le2dT .
\]
Thus \cref{lin:forms} and all orbit searches cost
\(2^{O(dT)}\) times a polynomial in the listed data.
At most \((dT)^2\) generators suffice by the product
order bound. This step uses independent slots.
Coupled subgroups will be treated separately.

For the bit bound, check at every target occurrence the fibre sizes
before affine enumeration, component counts and diameters
before graph minimization, and list sizes before trying
images. Impose the closure cutoff before computing phase
pools. Each bound is necessary on a true image of the
corresponding source object. A failed check removes only
the proposed correspondence. In intermediate-size branching
use the specific source witnesses, so only the violating
configuration requires full target replay.

Outside that branching, the searches in \cref{tab:centers}
cost at most \(2^{d^{1.65}}\) per relation. The remaining
array, score, short-word, restriction and correction scans
have a number of indices bounded by a fixed power of
\[
  2^{O(dTt)}+2^{O((k+1)(k+T+\log c_0+\log(1/\rho)))}+2^{d^{1.02}} .
\] Store functions as tables on
at most \(2^{dT}\) inputs, forms by their blocks, and
integers in binary. Each addition, substitution, search
for a coefficient or evaluation outside the charged scans
takes polynomial work in these explicit tables and lists.
The tree, prefixes and answer lists above thus fit
\(2^{d^{1.76}}\) times an input polynomial. For the
intermediate-size scans, enumeration of the named inputs
costs \(2^{o(\zeta d^2)}\) by
\(\ell+h+2r\le\eta c,\ c\le U_9,\ U_{15}\le\zeta d\).
Use the separate trial bound in \cref{tab:energy} and
charge possible tuple images as in \eqref{tab:subsums}.
This yields the asserted time and all three alternatives.
\end{proof}

\subsection{Recursion on flags}\label{tab:flagsearch}
\begin{proof}[Proof of \cref{tab:main}]
We apply \cref{tab:alternative} simultaneously to all determinant
choices after factoring out the shears. Given a terminal transporter, we solve
the shear constraints to recover exactly its lifts, possibly none.
In the other two cases the common list
refines a flag. The same potential bounds the cost of both kinds of
refinement.

As before, \(b\) counts the spaces and \(s=\lceil d^\sigma\rceil\).
Each node \(uJ\) concerns the \emph{original} action on the at most
\(2^{2sd}\) positions of the \hyperref[tab:wire]{common domain}.
For input colors \(c_{\rm in},e_{\rm in}\) we set \(c(x)=c_{\rm in}(x)\)
and \(e(x)=e_{\rm in}(ux)\) before removing the shears. A match
\(g\in J\) therefore gives \(ug\) on the original input, with the
left factor restored exactly once. In each space the group \(J\)
preserves a flag whose successive quotients are either active or
fixed. It acts trivially on every fixed quotient. The element \(u\)
incorporates the prescribed images and maps. Initially each
positive-dimensional space is a single active quotient and the
flag in dimension zero is empty.
Put \(\eta=1/s,\ \zeta=\eta^2,\ \tau=d/s\).
We compare log sizes with rational thresholds by clearing
denominators and comparing integer powers.

\paragraph{Normalizing the flags.}
Before a diagonal computation freeze any active block of
log size \(x<20\tau\) by enumerating its linear automorphisms.
A space of dimension \(j\) over \(\F_p\) has at most
\(p^{j^2}\le2^{x^2}\) such choices. Merge any adjacent fixed
blocks in the same flag of combined log size \(x+y\le2\tau\).
In adapted coordinates their joint action is precisely
\(\left(\begin{smallmatrix}1&A\\0&1\end{smallmatrix}\right)\).
Enumerate the map \(A\) from the upper quotient to the lower,
at log cost \(xy/\log p\). After correcting it, require the
identity on the joint interval. This still enforces the
deleted boundary and the maps on both original quotients.
Repeat until neither operation applies. Pair successive blocks
from the bottom in each flag. Every full pair now has log
size greater than \(2\tau\). With \(h\) the total number
of successive quotients this gives
\begin{equation}\label{tab:flag}
        h\tau\le d+b\tau,\qquad h\le2s,\qquad
        \log|E|\ge20\tau\quad\text{on active quotients }E .
\end{equation}

\subsubsection{Removing all shears of a flag}\label{tab:shears}
In adapted bases the diagonal projection from \(J\) is onto
\(G_0=\prod_E\GL(E)\) over the active intervals.
For \(U<V\) take a quotient reading \(r\) with
\(\ker(r|_V)=U\) and section \(w\) in \(V\), \(rw=1\).
Extend \(r\) by zero on the complementary coordinates.
Then \(x\mapsto x+w(arx-rx)\) realizes the required
\(a\) on the quotient and the identity on other intervals.
Thus different occurrences of isomorphic spaces are independent
at this point. The product of the active sizes is at most \(2^d\).

For \(j\ge1\) let \(U_j\) consist of identity plus maps
lowering each flag at least \(j\) steps. The diagonal kernel
is \(U_1\), and \(U_j/U_{2j}\) is additive on blocks at
distances \(j,\ldots,2j-1\). Products of two strict parts
lower at least \(2j\) steps. The section is killed by \(P\)
and has log order at most \(d^2\). With
\(k=\lceil\log_2\max(1,h)\rceil\) use
\[
            1=U_{2^k}\le U_{2^{k-1}}\le\cdots\le U_1 .
\]
For \(h=0,1\) this has no layers. Begin with the original
positions and apply \cref{act:layer} up the series, using
one digit for each \(p\mid P\) per layer. Use matrix units
as generators on the additive blocks, with lifts and the
denominator generators in each numerator.

\paragraph{Position and support counts.}
For \(M\) positions put \(E(M)=(P+1)(M+1)\).
Since \(\sum_{p\mid P}p\le P\), \eqref{act:degree} gives
\(E(M')\le E(M)^8\). Initially \(E(M)\le2^{4sd}\).
At every intermediate board, including the last,
\begin{equation}\label{tab:positions}
 \log E(M)\le 4sd\cdot8^k\le4sd(2(h+1))^3
               \le864s^4d\le\lceil d^{2-\sigma}\rceil .
\end{equation}
For the final inequality multiply by \(s\) and use
\(s\ge34000,\ s^{10}\le d,\ d^2\le s\lceil d^{2-\sigma}\rceil\).
Choose
\begin{equation}\label{tab:support}
 W=s^2,\qquad T=34000s^6,\qquad
 \xi=50s^5,\qquad r=8400s^5+1 .
\end{equation}
For all sufficiently large \(d\), \(d+2\le2^s,\ T\le d^{10^{-6}}\),
\(2hr\le T\), \(200(1+\xi)W\le20\tau\), and
\(864s^4d\le20\xi\tau\).
All thresholds are uniform over the input spaces.

\paragraph{All determinants in one call.}\label{tab:det}
The terminal action factors through \(G_0\).
Let \(\delta\) be the joint determinant and
\(K=\ker\delta=\prod_E\SL(E)\). Use the same bases for
the determinant, the support and the dual action.
By \cref{ov:support,lin:pullback}, for each terminal position
\(x\) choose one tuple \(y_x\) with \(K_{y_x}\le K_x\).
We may take \(r\) slots of each sign in each space, by
\eqref{tab:support} with small-index parameter \(\xi\).
Try tuples using the elementary generator lists of size
at most \(\sum_E p_E(\dim E)^2\), including redundant
identities. Use the first successful tuple at each position
for all colors. For \(v=ky_x,\ k\in K\), set
\(F_c(v)_x=c(kx)\), using a fresh symbol outside that orbit.
For \(g\in K\), \(F_e(gv)=F_c(v)\) at every cell exactly
when \(e(gx)=c(x)\) at every position.

For each determinant tuple \(\lambda\) let \(u_\lambda\)
scale the first basis vector in each active space accordingly.
Use source \(F_c\) and all targets \(F_{e\circ u_\lambda}\)
in a single application of \cref{tab:alternative}, retaining
\eqref{tab:marks} on both sides. The number of targets is at
most \(2^{Wh}\). If there are no active spaces simply compare
the terminal colors. For a complete return first restrict each
answer to \(K\) by the determinant action, then left multiply
by \(u_\lambda\). The equivalence for the support tables holds
on \(K\). Only after this restriction does the union give
exactly the terminal transporter. Merge by \cref{pre:merge}.

Take its full preimage, including \(U_1\). Reverse the layers
one by one using \eqref{act:restore}, including the common zero
kernel at each return. A terminal match need not survive these
equations. This calculation uses \cref{act:abelian} in its
separate matrix regime. Combine spaces at each prime by direct
sum for the projections, with the original intervals still
specified. The common kernel on the original spaces is trivial.
The base has length at most \(2d\) on at most \(2^d\) points
after omitting zero dimensions. The log position bound in
\eqref{tab:positions} fits \(Bd\) with \(B\le d^{11\sigma}\)
eventually. All strict-block recoveries at this node cost
\(2^{O(d^{2-\sigma})}\) times an input polynomial.

\subsubsection{Refinement and the number of nodes}
A refinement from the common call names \emph{one} signed
type \(E\) over \(\F_p\). Every true solution projects to
a terminal match, and its determinant-normalized image is
covered by the common list. Undo normalization on the named
type only, trying at most \(p-1\) scalings, inverse dual on
a negative type. Remove images of the wrong dimension or
rank. The resulting bounds are
\begin{equation}\label{tab:detcost}
   p\,2^{\tau^2/16}\quad\text{for a subspace},\qquad
   p\,2^{2\tau c}\quad\text{for \(c\) independent points}.
\end{equation}
The common choice of type matters. Separate exits for each
determinant would not justify this calculation.

Each candidate has a lift \(a\in J\) by basis extension and
diagonal surjectivity. A balanced space and its image split
the quotient into two active intervals of log size at least
\(\tau/2\) each. Take annihilators first in the dual case.
For \(c\) independent vectors freeze their span of log size
\(x=c\log p\) as a lower interval, leaving any nonzero
remainder active. For covectors freeze the upper quotient
by their common annihilator. Indeed fixing a dual space \(Y\)
pointwise is equivalent to \((g-1)V\subseteq Y^\perp\).
When the vectors span, freeze the whole interval.

For every edit above, including normalization, let \(J'\)
be the resulting subgroup and \(\mathcal S\) the original
transporter. Recurse on the original colors in \(uaJ'\),
without adding any determinant constraint. If \(ug\) is a
parent solution and \(a\) represents its chosen image, then
\(a^{-1}g\in J'\). In particular
\begin{equation}\label{tab:edit}
      \mathcal S\cap uJ=\bigcup_a(\mathcal S\cap uaJ') .
\end{equation}
The reverse inclusion holds because the original tests are
retained. Right correction could fail even for one named
vector. Spurious candidates are harmless here. An empty list
rejects immediately.

\paragraph{One potential.}\label{tab:potential}
For an interval of log size \(x>0\) give active and fixed
intervals respectively the weights
\[
   A(x)=22\tau x+\tau(x-\tau/2)_+,\qquad
   F(x)=1+\tfrac12\big(x(2\tau-x)\big)_+ .
\]
Write \(\Phi\) for the sum and \(A(0)=0\).
Initially \(\Phi\le23\tau d\). Each edit pays its log
branching cost and at least one additional bit. Indeed
\(F(x)+F(y)-F(x+y)=1+xy\) in a permitted merge.
For a small freeze \(22\tau x-F(x)\ge x^2+1\) for
\(1\le x\le20\tau,\ \tau\ge4\). Naming a span releases
at least \(22\tau x-F(x)\ge x+2\tau x+1\), covering
\(\log p+2\tau c\). A balanced split releases
\(\tau^2/2\ge1+\tau+\tau^2/16\), using \(\log p\le W\le\tau\).
Thus with \(l>0\) children the bound is
\(1+l\,2^{\Phi-1}/l\le2^\Phi\), counting the parent too.
Independently, weights \(3x-1\) on active intervals and
one on fixed intervals decrease in total by at least one
at each edit, so \(3d+1\) levels suffice.

Each successful leaf yields at most \(d^2\) generators after
compression. Before final compression the merged list plus its
representative has length at most \((d^2+1)2^{23\tau d}\).
This follows from \eqref{tab:edit} and \cref{pre:merge}.
The node bound uses no bound on the time for producing the
alternative. For time, reconstruct the tables at each node
from the original data. The position and support counts,
\cref{tab:alternative}, and the reverse costs above are
\(2^{O(d^{2-\sigma})}\) times an input polynomial per node
and per outgoing choice. Multiplying by the node bound
preserves the asserted time. This completes the proof.
\end{proof}

\section{Transport on arbitrary positions}\label{sec:positions}
A position in a permutation representation need not be a tuple of
vectors. To use \cref{tab:main}, it suffices that its stabilizer
contain the stabilizer of such a tuple. This inclusion provides an
equivariant surjection onto the position orbit and a pullback of
its coloring. For groups satisfying \eqref{act:budget}--\eqref{act:kernel}, we
obtain this inclusion for the natural factors of the terminal
action after restriction to cosets and removal of abelian sections.
We treat the commuting soluble action separately and recover the
original constraints in reverse order by \cref{act:layer}.
\Cref{act:rooted} extends the argument to sets of records.

\subsection{Pullback for a product of natural actions}
\label{act:positions}
Let \(C=\prod_i C_i\) be the natural product of \eqref{act:cut},
\(x=Ld,\ S=\lceil x^\sigma\rceil,\ U=\lceil x^{2-\sigma}\rceil\).
Suppose the positions have log count at most \(D_{\rm pos}\),
and the thresholds of \cref{lin:pullback} hold. For a natural
space of dimension \(t_i\) over \(K_i\) put
\(b_i=D_{\rm pos}/(t_i\log|K_i|)\). Use a separate type for
each prime-field space and its dual. When \(b_i\le k\) a
sufficient number of copies \emph{per signed type} is
\begin{equation}\label{act:list}
                       a=26880k+8
\end{equation}
for integral \(k\). It suffices that \(a+1\le S\).
For the linear factors alone one may take
\(\max_i\lfloor168b_i\rfloor\) copies of each sign.
The product of the sizes of the natural spaces is at most
\(2^x\). The modulus for this table is the product of the
\emph{distinct} defining primes, so its log is at most \(Lz\)
by \eqref{act:volume}. It is independent of the primes used
for translation layers.

For a request in \(rH\subseteq C\), use the same support
tuple \(w_y\) at each position \(y\) for both colors.
At \(hw_y\), \(h\in H\), enter \(f(hy), e(rhy)\),
respectively. Use a separate symbol for tuples outside the
orbit. Only the inclusion \(C_{w_y}\le C_y\) is needed.
By \cref{lin:pullback} this tests the original request after
restriction to \(H\). Obtain the unrestricted answer by
\cref{tab:main}, intersect once with \(H\) by
\cref{lin:intersection}, then lift through the faithful
coordinate representation and restore \(r\). The table
has at most \(2^{D_{\rm pos}+2Sx}\) cells counting all rows.
When the number of spaces and the log modulus are at most
\(x^\sigma\), the flag and intersection bounds are
\(2^{23x^{2-\sigma}}\) nodes and \(2^{11x}\) tensor calls,
at most \(2^{24x^{2-\sigma}}\) together for large \(x\).
The time estimate uses also the work at a node. It is
\(2^{O(x^{2-\sigma}+D_{\rm pos}+Sx)}\) times an
input polynomial, including the search for supports.

\subsection{Removing and restoring the layers}\label{act:passes}
\begin{theorem}[Transport on explicit positions]\label{act:transport}
Under \eqref{act:budget}--\eqref{act:uniform}, take \(\varepsilon>0\) sufficiently small.
On an explicit \(G\)-set of at most \(2^{Bd}\) positions, the full transporter
of two colorings can be computed and checked by replay in deterministic
time \(2^{O(d^2/z)}\).
\end{theorem}
\begin{proof}
After \cref{fac:kill} work in each coset with soluble matrix
kernel. Use \eqref{act:cut} and keep the true number of left
cosets. In one branch let \(D=J^{(q)},\ N=D\cap K_0\)
as in \cref{act:separate}. Use \(D_i=N^{(i)}\) for
\(0\le i\le t,\ D_t=1\). We describe operations in \(J\).
For actions supplied on effective quotients we use preimages
and section orders throughout.

\paragraph{Annihilators of the abelian sections.}\label{act:clip}
Fix \(m_0\ge1\) bounding the original faithful permutation
degree, independent of the size of later position sets.
For quotient groups use the degree of the presenting group.
Let \(\mathcal P\) contain the primes dividing \(|N|\).
One can use all prime divisors of \(|G|\), at most \(q\)
of them. Obtain group orders as products of orbit sizes,
factoring each size separately. For a quotient subtract the
multiplicities in the denominator. Put
\begin{equation}\label{act:moduli}
\begin{aligned}
 q_i&=[D_i:D_{i+1}],\qquad u_p=p^{\lfloor\log_p m_0\rfloor},\\
 a_{i,p}&=\gcd(q_i,u_p),\qquad
 E_i=\prod_p a_{i,p}=\gcd\Big(q_i,\prod_p u_p\Big).
\end{aligned}
\end{equation}
Every \(p\)-part of an element order divides \(u_p\)
by looking at a cycle of a lift. Thus \(D_i/D_{i+1}\)
is killed by \(E_i\), using also Lagrange's theorem in the
quotient. We do not claim that \(g^{q_i}=1\) in \(D_i\).
Discard the factors one. Their remaining sum is bounded
both by \(m_0|\mathcal P|\) and by \(E_i\le q_i\), since
each retained term is at least two. If
\(b_i'=\sum_p\log_p a_{i,p}\), then
\begin{equation}\label{act:bitcount}
  2^{\sum_{i<j} b_i'} |D_j|\le |N|,
  \qquad \sum_{i<t} b_i'\le\lfloor\log|N|\rfloor .
\end{equation}
In particular a prime exceeding \(m_0\) produces no digit.
An order bound on a central fibre by its defining prime
is unnecessary.

\paragraph{Passage to the quotient.}\label{act:forward}
Process \(i=t-1,\ldots,0\) by \cref{act:layer}.
The input to step \(i\) is fixed by \(D_{i+1}\) and the
output by \(D_i\). Skip the step if the generators of \(D_i\)
already fix the current positions. There is an optional
compression when another step remains and \([J:D_i]\) is
smaller than the new degree. Write \(R(f,e;g)\) for
\(f(y)=e(gy)\) at every new position. On \(uD_i\) store the
two bits \(R(f,f;u)\) and \(R(f,e;u)\) as the two colors.
A true \(g\) sends the first coloring to the second, and
evaluation at \(u=1\) proves the converse. The bits are
well defined, and normality makes \(D_i\) fix the coset
space. The uncompressed construction must still be paid for.

Take \(H_*\) with both the original degree and the initial
position count at most \(2^{H_*d}\), and \(W=H_*+L+2\).
Use \(W=z^{O(1)}\), \(A\ge L^2\), increasing bounds if needed.
For \(e_0=m_0|\mathcal P|\), \eqref{act:degree} gives
\(1+m'+e_0\le(1+m+e_0)^9\).
Initially \(1+m+e_0\le2^{Wd}\) since \(q<2^d\).
From \eqref{act:series}, with \(b=2560Az^2\), put
\begin{equation}\label{act:height}
 \begin{aligned}
 9^t&\le R_0=81(3Lz(b+1)^2+1)^4,\\
 D_{\rm pos}&=WdR_0,\qquad k=4WzR_0 .
 \end{aligned}
\end{equation}
Indeed \(B_0\le3(b+1)^2\), \(s\le Lz\) and \(9\le2^4\).
Thus \(D_{\rm pos}\) bounds log degree at every step. The
pre-trim threshold and \(2r_i+10\ge\lceil d/z\rceil\)
give \(b_i\le k\) in \eqref{act:list}.

\paragraph{Uniformity.}\label{act:window}
Take \(\tau_0=10^{-10}\), \(u=\lfloor d^{\tau_0}\rfloor\).
For sufficiently large \(d\) impose
\begin{equation}\label{act:reserve}
        \max(43,c_*,L,A,W,z,\operatorname{bits}(d))\le u .
\end{equation}
In \eqref{act:cutroom} already \(A\le d\) and a common
upper bound \(u\) on the other displayed parameters with
\(u^5\le d\) suffice by direct substitution. Here
\(u^{68}\le d^\sigma\), so the additional traversal and
triple-test inequalities hold as well. Since \(b+1\le u^6\),
\(R_0\le u^{62}\), \(26880k+9\le u^{68}\le S\).
Also \(Lz\le x^\sigma\) and
\(2\cdot27000(1+2k)+10\le\lceil d/z\rceil\), using the
same powers of \(u\). These are uniform rank and slot
conditions for every row. No fixed-parameter estimate is
being applied with a growing parameter.

\paragraph{The terminal action.}\label{act:terminal}
The positions are fixed by \(N\). From the generators of \(D\)
build the target chain of \cref{lin:sift} on the natural base of
\(C\), once outside the loop over coset representatives.
Sifting evaluates a set-theoretic lift \(\lambda:C\to D\)
on demand.
The action of \((gD,c)\in J/D\times C\) is given by
\begin{equation}\label{act:section}
                     g\,\lambda(\pi(g)^{-1}c).
\end{equation}
The two projections characterize this element modulo \(N\),
so the formula gives a group action independent of the choices.
Write \(F=J/D\), soluble, and distinguish the commuting
\(F,C\) actions from the possibly coupled current subgroup.
Name each \(C\)-orbit by its first listed point. Its entire
color comparison obeys \eqref{act:local}. The action on names
factors through a subgroup of \(F\), so use \cref{act:permrec}.

At a single orbit \(B'\) let the current coset be \(rH\),
where \(H\) preserves \(B'\). The first component of \(H\)
preserves \(B'\) and centralizes its transitive \(C\)-action.
Branch on the image of one point under this component.
Its stabilizer \(T\) in \(H\) fixes \(B'\) pointwise in that
component. At most \(|B'|\) representatives and
\(2|S_H||B'|\) Schreier candidates suffice from a generating
list \(S_H\). Construct this table and the projection and
lift tables for \(T\) once per leaf. In \(rtT\) allow just
\(\pi(T)\) on the right. Use source \(f\) on \(B'\), target
\(y\mapsto e(rty)\) there, and a common fresh color outside.
A tuple encoding no position needs a distinct symbol.
Use the terminal algorithm above on this masked input, take
the full preimage in \(T\), and multiply on the left by \(rt\).
This accounts for both actions of each representative.
Merge by \cref{pre:merge}. A singleton leaf may require many
masks, including unsuccessful ones.

\paragraph{Recovery of the translation constraints.}\label{act:reverse}
Process \(i=0,\ldots,t-1\), applying \eqref{act:restore}
to the actual coarse answers and repairing at each layer
before returning to its predecessor. A skipped layer passes
the answer unchanged. On failure preserve the cost of the
failed request and make no further dependent calls. An empty
terminal answer therefore costs no reverse calls. For \(r_0\)
cosets of \(J\), \eqref{act:bitcount} bounds the total number
of outer digit requests by \(r_0\lfloor\log|N|\rfloor\).
Left multiply the resulting cosets by their original
representatives, then merge and compress as in \cref{act:diagonal}.

\paragraph{Running time.}
The list and group operations on a branch, including construction
of the successive colorings and the final soluble recursion,
take \(2^{z^{O(1)}d}\) time apart from their subcalls.
The moduli themselves need only polynomially many bits in these
bounds. The terminal pullback costs
\(2^{O(x^{2-\sigma}+D_{\rm pos}+Sx)}\) per mask.
The reverse calls use \cref{act:refresh,act:abelian} with the
original matrix volume and an enlarged explicit degree bound.
They are successive. Their costs add, even when they follow
a nontrivial terminal calculation. By \eqref{act:uniform},
\eqref{act:cut} and \cref{fac:kill}, the total is
\(2^{O(d^2/z)}\) including the initial coset enumeration.
Every step can be replayed with the same bounds.
\end{proof}

\subsection{Transporting a family of records}\label{act:rooted}

\begin{lemma}[Record classes]\label{act:records}
Under \cref{act:transport}, consider two sets of at most $2^{Bd}$
distinct record classes for an invariant equivalence. Suppose one can
compute the entire transporter between specified records, including
same-side comparisons and known translates, in any current subgroup
coset in time $2^{O(d^2/z)}$. Then the same bound holds for transporting
one set onto the other, with constant nesting allowed.
In particular, attaching the root $x$ to its record $R_x$ imposes
$g(x,R_x)\sim(gx,R'_{gx})$ at all roots simultaneously.
\end{lemma}
\begin{proof}
Allow repeated input rows, comparing the two sets of classes.
Reject if their distinct cardinalities differ. In each current
coset \(rJ\) pull the target back by \(r\). Choose an integer
\(k\ge100(A+1)(B+1)z\) of this order, and put
\(L'=2^{kd}\), \(h=\lfloor Ad/k\rfloor\). For each source
class traverse its \(J\)-orbit, stopping as soon as \(L'+1\)
different positions have been found.

If this happens, branch over all target rows by the prescribed
single-record comparisons in \(rJ\). Retain all rows in every
call. The current coset already enforces the chosen matches.
Each successful pivot divides the group order by at least
\(L'+1\). Merge successful answers by \cref{pre:merge}.
Since \(2^{Ad^2}<(L'+1)^{h+1}\), the depth is at most \(h\).
If all traversals close, the union of just the source orbits
is stable and has size at most \(2^{(B+k)d}\).
On it compare the source and pulled-back target indicators
by \cref{act:transport}. An injection into the target set
already gives equality by the initial size check. There is
no need to expand a target orbit.

For target list length \(m\le2^{Bd}\) the number of nodes
plus attempted pivot comparisons is at most \((m+1)^{h+1}\).
The number of two-color calls is at most \(\max(1,m)^h\).
Both follow by induction, with one comparison and no child
on a failed match. For \(2(B+1)z\le d\),
\[
 (Bd+1)(h+1)\le\lfloor d^2/z\rfloor,\qquad
 Bdh\le\lfloor d^2/(100z)\rfloor
\]
by the choice of \(k\). These count calls. Equality checks
in the truncated traversals and construction of the lists
use a further \(2^{O((B+k)d)}\) operations per node, including
single-record equality tests. A constant nesting depth
keeps all position exponents polynomial in \(z\).

The single-record relations need only contain identities and
be closed under composition and inverses with their specified
endpoints. For formal translates \((u,x),(v,y)\), a match
by \(g\in rJ\) means that \(v^{-1}gu\) matches \(x\) to \(y\).
Use the coset \(v^{-1}rJu\), restoring \(v\) and \(u^{-1}\)
on the two sides of the answer. This conjugates its homogeneous
group by \(u\). At \(g=1\) this defines the required invariant
equivalence. Store each occurrence with its translation
and retain the root in a rooted record.
\end{proof}

\begin{lemma}[Rectangular comparisons]\label{act:rectangle}
Suppose the edge sets \(R_{ij}\subseteq G\) between two finite
lists satisfy
\begin{equation}\label{act:rectlaw}
     R_{k\ell}R_{kj}^{-1}R_{ij}\subseteq R_{i\ell}.
\end{equation}
Suppose their full intersections with requested subgroup cosets
can be computed within the single-record budget of \cref{act:records}.
With the same size bounds one can compute all \(g\) for which the
edges containing \(g\) meet every row and column.
\end{lemma}
\begin{proof}
An isolated row or column gives immediate rejection. If both
lists are empty the answer is \(G\). Otherwise choose
\(u_i\in R_{i,c_i}\) and \(v_j\in R_{r_j,j}\). Define source
arrows \(g:i\to k\) by \(u_kg\in R_{i,c_k}\). They include
identities and are closed under inverses and composition by
\eqref{act:rectlaw}. Use \(v_j\cdot r_j\) as target record \(j\).
Twice applying the rectangular law gives
\[
   g:i\to j\iff u_{r_j}v_j^{-1}g\in R_{i,c_{r_j}}
               \iff g\in R_{ij}.
\]
Thus \cref{act:records} on the sets of classes gives exactly
two-sided coverage. Repeated classes impose no multiplicity
condition. For translated inputs \(x=p_x\cdot a_x\),
\(y=p_y\cdot a_y\), the equality test is
\[
  [g,x]=[h,y]\iff
     u_{a_y}p_y^{-1}h^{-1}gp_x\in R_{a_x,c_{a_y}} .
\]
Store the \(|I||J|\) pair comparisons for row and column lists
\(I,J\). A restricted pivot uses an actual occurrence from each
original list. It is charged separately.
\end{proof}

\section{Proof of the local theorem}\label{sec:budget}
It remains to prove that the constructions of the preceding sections
satisfy the bounds of \cref{out:step} simultaneously. The distinction
between two kinds of data is essential. A linear action retained
after an extension contributes to the cost of every subsequent
extension. In contrast, the kernels of \cref{glue:base} and the
sets of positions in a comparison occur only within that comparison.
We bound the former along an entire path and the latter for a
single invocation. All bounds concern the source groups, so they
also apply when a transporter is empty. Throughout \(d=\log n\).
The group algorithms use the integer parameter \(b_n\) with the
original value of \(z\).

\subsection{Parameters for an entire path}\label{budget:path}
\paragraph{The choice of exponent.}
Take the parameters of \cref{pre:params}.
We will encounter finitely many polynomial upper bounds in \(z\) and \(1+\log d\)
with absolute coefficients and exponents.
These include the bounds obtained after substitution in \cref{act:uniform}.
If \(D_*\ge 1\) dominates their degrees, choose a positive integer $h_*$ with
\[
 \varepsilon=\varepsilon_{\rm bit}=1/h_*<\frac{\tau_0}{2(D_*+1)},\qquad
 \tau_0=10^{-10}.
\]
Every such polynomial, even with a fixed multiplicative
constant specified afterwards, is eventually at most
\(\lfloor b_n^{\tau_0}\rfloor\). This gives \eqref{act:reserve}
and \eqref{act:uniform}. Indeed \(z^{D_*}\le d^{\tau_0/2}\)
and fixed powers of \(1+\log d\) are \(o(d^{\tau_0/2})\).
The threshold may depend on the constants.
In counting these degrees we use the recurrences already proved for the iterations
inside the transport algorithms. We check below that successive calls in the outer
search do not entail iterating a polynomial substitution a growing number of times.

\paragraph{The geometric parameters.}
From \cref{geo:sizes,geo:slack} we obtain
\[
 k=O(z),\qquad h,h',a,K=O(z^2),\qquad
 b,p_0=\Theta(z^3),\qquad s_\oplus=\Theta(z^9).
\]
Indeed \(s\ge10^6p_0^3\) and \(d/(4z)\ge100s\log(Cs)\) eventually.
In the no-gap case the field has size \(q<2C^3\) and \(\kappa=O(a(b+a)\log
C)=O(z^6)\). Switching to the notation of \eqref{ent:constants}, \(G=O(z)\) and
\(B,r=O(z^7)\). Thus \(s_\oplus\ge 2^{60}B\), even with the absolute constant in
this inequality. The selector and all geometric tests cost at most
\(2^{O(dz^{12})}\). Their internal values can be discarded after the two direction
tables are built. Only \(O(dz^3)\) bits are spent on the images in
\cref{geo:coordinates}. In particular the search for an entropy minimizer never
branches in the outer tree. We also have \(c\ge (b+3)\log C\) as required for
batching.

\paragraph{Accumulated dimension.}
Write \(j\) for the number of joint extensions retained and \(g\) for the
logarithmic growth of the latest one. By \cref{geo:gain,glue:table},
\begin{equation}\label{budget:growth}
 g\ge\log m-O(z^7)\ge d/(2z),\qquad
 \log |H|\le\log m+O(z^7)\le 2g .
\end{equation}
Hence \(j\le2z\). The growth intervals are disjoint, so for the
retained spaces \(V_i\) over \(\F_{p_i}\) of dimensions \(m_i\),
\begin{equation}\label{budget:persistent}
 \begin{aligned}
 \sum_i m_i\le\sum_i m_i\log p_i&\le2d,&
 \sum_{p\in\{p_i\}}\log p&\le50z^2,\\
 1+\sum_i |V_i|&\le n^2+j,&
 \log |G|&\le 5d^2+d .
 \end{aligned}
\end{equation}
Indeed \(\log p_i\le\log q<1+24z\).
For the position bound use \(1+\sum_i(|V_i|-1)\le\prod_i|V_i|\).
The joint group \(G\) embeds in the product of the automorphism
group of the current subtable and the matrix groups. The former
costs \(d(d+1)\) log units by \cref{pre:output}, the latter at most
\((\sum m_i\log p_i)^2\). This estimate applies even to a nonempty
record admitting no full solution. Combine equal characteristics
by direct sum with the blocks specified. A temporary position never
becomes a new matrix coordinate.

\paragraph{The action on the source.}\label{budget:stored}
For each retained coordinate store a set \(I\) of known points, a
flag \(f(v)\), a binary relation \(e(v,w)\) and the incidence
\(R(x,v)\) of \(v\) in the position set attached to \(x\in I\).
For a point permutation \(g\) the comparison on a pair \(v,w\)
uses the color
\begin{equation}\label{budget:profile}
       (f(v),e(v,w),\{x\in I:R(gx,v)\}).
\end{equation}
On the source take \(g=1\). Equality under a matrix recovers
the incidence for each \(x\). Column counts would lose these identities.
All currently allowed maps take \(I\) to the same set, so the source
group preserves \(I\). Enlarging the known set keeps the action of
each old map on \(I\). Hence every branch reuses the same old tables.
Only a joint extension appends a table.

Let \(\Gamma=\prod_i\GL(V_i)\) and \(X=\prod_i V_i\).
Combine all the colors on \(X^2\), with one point for an empty
product. Every factor is nonempty, so agreement on the product
is equivalent to agreement in each coordinate. The joint dictionary
has at most \(2|X|^2\) colors. For each compressed point generator
solve one such comparison under \(\Gamma\) using \cref{act:transport}
with trivial matrix kernel. This call needs no point lift.
The projection of \(G\) onto the point group is onto by the defining
witness invariant. Choose any successful lift of each generator.
The resulting subgroup \(G'\le G\) still projects onto the point group.
It can be proper. For tests depending only on points, restriction to
\(G'\) preserves the projected answer, including its whole stabilizer.
One must use the full witnesses again for tests on auxiliary data.
Under a further point restriction take the corresponding preimage.
Both the joint group and its matrix kernel embed in their old
counterparts for that restriction.

\subsection{Bounds inside a single invocation}\label{budget:inside}
\paragraph{The matrix kernel.}
The kernel of the matrix action on a persistent state acts faithfully by
automorphisms on its generated subtable.
By \cref{fac:mass} its $\Omega$ is at most $C_{\rm tab}d$.
Every nonabelian simple section has order at most $n^c$. Indeed the initial action is trivial.
A one-root kernel has order at most $n$. A joint extension with the
new matrix fixed adds a subgroup of the product of batch groups of
order at most $n^c$ each. Filter by the kernels of successive
projections. Each new factor is a section of a single coordinate
group. Thus \eqref{fac:h29} gives $\Xi\le5C_{\rm tab}z^3d^{3/2}$.
In particular for ordinary comparisons take \(z\ge16\) large enough
that \(5C_{\rm tab},\log d\le z\) and \(z^{15}\le d\).
Then \(x=\Xi\le z^4d^{3/2}\le d^2\), so the log index in
\eqref{fac:index} is at most \(4z^5d^{3/2}\le d^2/z^2\).
This uses \(4z^7\le\sqrt d\).

Now $\Xi$ is additive on extensions and monotone on sections.
An intermediate base adds at most $2cd$ by \eqref{fac:z12b}.
One saved coordinate and three on a row add at most \(4cd\)
by their log orders. A quotient for a root in \cref{sec:errors}
adds an abelian kernel. An intersection in \cref{glue:walks}
doubles the two bounds for the current base and uses two matrix
lists. This proves \eqref{act:kernel} throughout. The independent
product before imposing the row conditions is used only for
elementary permutation operations.

\paragraph{Dual relations and their supports.}
For the residual base group in \cref{sec:errors} take
the integer dimension parameter \(b_n\) in place of \(d\).
By \eqref{budget:persistent} and \eqref{glue:reserve} the log order is
at most \(5d^2+d+cd^2\le z^8 b_n^2\), and the matrix
volume bound uses \(L=2\). Each abelian coefficient group
has log order at most \(cd\). This choice of \(A=z^8\)
is independent of the larger lists of scalar positions.
The eventual assumptions \(z\ge10^{36}\) and \(z^{15}\le b_n\)
also give the integer inequalities in \cref{act:place}.
For instance \(\operatorname{bits}(z^8b_n^2)\le1+10(1+z)\)
once \(\log_2 d\le z\). Each batch index has orbit size at most \(n\). By
\cref{act:place} one can use
\(h=10812\cdot256z\) for the three letters, even with a
nontrivial kernel. Hence \(3(2h+1)\le a_K\) for large \(z\).
These parameters are set before the first comparison. The
good set is allowed to depend on the test.

There are at most \(n^6\) ternary rows. Pad a word to
\(8(1+a_K)\) places with a blank and use at most
\(1+n^{6+3c}\) letters. Pad a root to \(8a_K\) indices.
For \(z\ge 2\), allowing a length index if needed, the following
bounds follow by taking logarithms.
\begin{equation}\label{budget:lists}
\begin{aligned}
 \#\text{words before identification}&\le n^{480z^8},&
 \#\text{roots}&\le n^{80z^2},\\
 \#\text{scalar positions per root}&\le n^{481z^8},&
 |U_0|&\le n^{8ca_K}.
\end{aligned}
\end{equation}
Here \(\ell\le n^c\) on a nontrivial elementary layer.
By \eqref{glue:dual}, nullspace projection uses at most
\(n^{560z^8}\) equations and at most that many directions.
Indeed each root uses at most the word count in equations.
There are at most \(n^{6+3c}\) shared scalar coordinates and
\(n^{1+c}\) private coordinates per root. The single-row probes
number at most \(1+n^{6+3c}\le S_*^{10}\). There is no sparsity
claim for arbitrary members of a linear span.

\paragraph{Cost per node.}
Each local enumeration on a row and two endpoints uses at most
\(n^{5c}\) choices before evaluating its predicates.
Intersecting two transports uses two effective groups and their actions on common
data. This multiplies the constant in the bound on matrix bits by at most two.
Strict restrictions in the actual permutation group have number at most the
logarithm of the factorial of its degree.
This is polynomial in that degree even if the group itself has no useful order
bound. Layer refinements, pair consistency and closure use polynomially many steps in
the explicit data. Naming compares sets of positions, projecting a list compares its
records, and a fixed dual subspace requires one graph comparison.
The unary projection uses two nested comparisons. Each iteration of
\eqref{glue:consistency} reads stored cosets, and the final diagonal
projection uses a single comparison over the positions.
Thus the number of nested invocations of \cref{act:records} is bounded by an
absolute constant. In \cref{act:records} use \(b_n\) as local dimension
parameter and choose \(k=\lceil100(A+1)(B+1)z\rceil\).
The union of closed orbits has size at most \(2^{(B+k)b_n}\).
By \eqref{glue:order} the intermediate kernel adds at most \(cd^2\)
log units. A root adds at most \(8ca_Kd\) by \eqref{budget:lists}.
Even after doubling for an intersection we may take \(A=O(z^8)\).
Thus \(B=O(z^b)\), \(b\ge0\), gives \(B+k=O(z^{b+9})\). An absolute
polynomial in the explicit list size changes only the constant here.
Successive layers return to the parent lists. Other computations pass
compressed generators or restrictions of the original tables.
Their number is at most \(2^{z^{O(1)}d}\), independently of the
search trees internal to the calls.
By \cref{act:transport} and Lemmas~\labelcref{act:triple} and~\labelcref{act:records} the logarithm of the work at a node
is at most
\[
 O(d^2/z)+z^{O(1)}d=O(d^2/z).
\]
For mismatched targets, check sizes and the data required for each comparison on
entry. A successful transporter identifies the two already imposed structures, and
pulling back by a representative leaves the next calculation in a source stabilizer.
Thus the bounds need only hold for the source and its restrictions.
Large orbits of target records are handled explicitly in \cref{act:records}.

\subsection{Ordinary extension}\label{budget:ordinary}
Suppose the images of \(r\) old orbits have been specified as sets,
including possible repetitions. We need at most \(rn\) point-image
trials and \(rn(n+2)+2\) comparisons, each on at most
\((n+n^2)^2\) positions per side. This count excludes the choice of
the orbit images. First check the old colors. For each orbit take one
point and try its possible images. An orbit already inside the known
set requires just its image and color checks. Any point generates
the whole orbit over the old table, since the translations and
their inverses stay in the generated table.

For a fixed trial start with the current set \(A\) including this
point and the corresponding target set. If the prescribed assignment
is inconsistent, reject. Otherwise the allowed maps act on the
letters \(A\sqcup A^2\), evaluated as points and products.
Compare the Boolean relation of equal values on ordered pairs of
letters by \cref{act:transport} using \eqref{budget:profile} for
the lift. It induces exactly the desired maps of the enlarged
sets. Indeed a solution descends to a bijection on the equality
classes, and a bijection preserving the old assignments and all
products of old points has this action on classes. Composition
descends because equivalent representatives have equivalent images
also under the inverse. Materialize the new representative and
generators on the classes before the next comparison. During a
fixed trial every residual point action embeds in the action before
the trial, since the root image was fixed.

After at most \(n+1\) rounds, including a round at equality, all
products of the last points added have been tested. Check the
target set and the unary colors again. For a rectangular relation
\(R\) as in \cref{sec:outer}, compare the row and column colors
\begin{equation}\label{budget:rect}
 \{x\}\cup\{w:\exists v,\ R(x,v)\land R(w,v)\},
 \qquad \{w:R(w,y)\}.
\end{equation}
Equality implies \(R(x,y)\) by the self-entry and the reverse
implication follows by rectangularity. Without the self-entry
an empty row could match an empty column. Merge all trials for the
current orbit by \cref{pre:merge}, translating a projected answer
on the left by the prescribed representative. The union is exact
because any successful map takes each generated prefix onto its
prescribed target. The new record may use different generators for
the same maps. The empty list still checks the initial colors and
the final target. A bound on these comparisons alone would give
no bound on the bit cost of one comparison.

\subsection{Proof of the local reduction}\label{budget:outcomes}
\begin{proof}[Proof of \cref{out:step}]
For absorption apply \cref{budget:ordinary}. A trial with a fixed
point image has no new kernel on points. Merging the answers gives
a kernel of order at most \(n\). Extra bounded-arity colors can be
imposed on the resulting coset with the same bound on the logarithm
of the degree, allowing a constant factor depending on the arity.

Assume henceforth that the mark is large and the rapid-growth test
fails. The source determines the tests, their parameters and the
order of absorption. By \cref{geo:closure}, evaluating the same tests
at the proposed parameter images preserves every solution. A single
orbit has size at most \(2^{2z}M\). Two orbits in any slots of a
product triple have at most \(2^{3z}\le C\) completions, since these
lie in their joint closure and each has size at least \(M\).
Moreover \(m>2^{d/z}\ge n^\alpha\). Thus the hypotheses of
\cref{sec:geometry} hold in the current generated table.

If a test produces an intermediate set, removing the zero orbit
in \eqref{out:gap} leaves at least \(C^{t+1}\) indices by integrality.
The same parameters determine the target mark, giving the first
alternative. Otherwise \cref{geo:coordinates} yields two direction
tables at a cost of \(O(dz^3)\) bits of choices.
By \cref{geo:cycle,ent:canonical}, every solution on this branch
induces one of these choices. The prime and all numerical parameters
of the construction are the same on the two sides. In particular,
the rank bound is independent of the current subtable size.
The parameters fix the contraction, frame, origin and extension set.
The greatest minimizer in \cref{ent:canonical} is natural under
the induced additive identification, even when its presentations
differ. Thus one construction per parameter choice suffices for both
direction tables and the point sets. The comparison in \cref{sec:batch}
still ranges over \emph{all} compatible additive maps. An unsuccessful
construction contributes to the cost of its own branch.

We now apply \cref{glue:main}. If it yields two batches, the refinement
defining the pair on the source determines the corresponding target
partition. Locating their images costs at most \(2d\) additional bits.
A batch may meet only part of an old orbit. Adjoining all old orbits
that it meets preserves the generated subtable by closure under
translations. Both original point sets remain marked. In the source
list we omit any orbit contained in the closure of its predecessors
and assign each remaining orbit to the first batch it meets.
The resulting length \(r\) satisfies \(r\le g\) by doubling.
Before branching on the \(r\) images we require each of the two
proposed target batches to meet at most \(2^c\) old orbits. Indeed
each of the two selected source batches generates at most \(2^cM\)
points over \(S\). The encoding of
\cref{geo:coordinates} therefore gives at most
\(n^{a_0z^3}n^2(2^c)^r\) possibilities, where \(a_0=8\cdot10^{15}\).
This is the second alternative, with joint gain \(g>c\).

In the remaining case \cref{glue:main} yields the exact coset of
extensions. Equation~\eqref{budget:growth} gives both the required
gain and the bound on the new space. A failed image eliminates only
its own branch.

These bounds apply inductively. The initial point and its closure have
trivial kernel once the point image is fixed. The two kinds of enlargement
preserve \eqref{budget:persistent}, and changing the mark adds no matrix
space. This proves the assertion for all reachable states.
\end{proof}

The group results of \cref{fac:inputs} and
\cref{lin:primitive,lin:matching} apply throughout with
\(c_*=40\). Together with \cref{sec:mainproof}, this
completes the proof of \cref{thm:main,cor:latin}.

\section{Linear equivalence and open problems}\label{sec:open}

The construction in \cref{ov:actions} reduces linear equivalence
of Boolean truth tables to isomorphism of quasigroups. An isotopy
of the associated Latin squares need not preserve the common labeling
of the three coordinates. A constant enlargement of the underlying
space suffices to overcome this difficulty.

\begin{proposition}\label{open:equivalence}
For Boolean functions on \(V=\F_2^m\) given by their truth tables,
the transporter under \(\GL(V)\) is polynomial-time reducible to
the transporter for Latin square isotopy, and also to that for
main-class equivalence. The constructed squares have order \(8|V|\).
\end{proposition}
\newpage
\begin{proof}
Constant functions and disagreement at zero are settled directly.
Complementing both functions if necessary, we may assume
\(f(0)=g(0)=1\). Let
$W=V\oplus U$ with $U=\F_2^2$ and projection $\pi$ to $V$.
Apply the construction of \cref{ov:actions} to
\(F=f\circ\pi+\mathbf1_{\{0\}}\) and likewise to \(G\).
Put \(N=|W|\).
The support of $F$ is a union of four-point fibers with the origin
removed. Its vector sum is zero, and its size $w$ is $3\bmod 4$,
with $3\le w\le N-5$. In particular $F$ has no nonzero period.

Each label $a$ in one role determines a bijection $L_a$ between
the other two roles. Join $a,b$ when $(L_bL_a^{-1})^2\ne1$.
Relabeling conjugates the permutation, and reversing the direction conjugates its inverse.
For rows $(x,i),(x',i')$ the square flips the bit at symbol vectors
$0,x+x'$ exactly when $F(x)\ne F(x')$, fixing all other points.
Thus rows and columns give $K_{2w,2(N-w)}$. A symbol $(z,k)$ sends
row $(x,i)$ to column $(x+z,i+k+\mathbf1_{z=0}F(x))$.
Two symbols are adjacent exactly when one vector is zero and the
other is some $h\ne0$, since then the square adds $F(x)+F(x+h)$.
Thus symbols give $K_{2,2N-2}$. Only rows and columns can interchange,
and the table is symmetric.

For the two symbols over zero the matchings $L,L'$ give bit flips
$L^{-1}L'$ on rows and $L'L^{-1}$ on columns. Their orbits recover
the pairs, whose products recover symbol pairs. The induced isotopy of
addition fixes zero in the symbol set. Hence its form is
$(Ax+r,Ay+r,Az)$ with $A$ linear and invertible, by setting each
input to zero in turn. The support part of the row graph has size
$6\bmod 8$, the other $2\bmod 8$. Summing support vectors once per row pair gives $wr=0$, so $r=0$.
Thus $F=G\circ A$ and $f\circ\pi=g\circ\pi A$.
On a common complement of $U$ and $A^{-1}U$ both projections are
isomorphisms, giving the required change of basis on $V$.
Such a complement is obtained by pairing and adding basis vectors
outside the intersection, then adjoining a complement of the sum.
Conversely any such change of basis extends by the identity on
\(U\) and the last bit. To obtain the full transporter, restrict
the action on symbol pairs to maps fixing an ordered basis of \(U\).
The orbit of this pair of vectors has size at most \(N^2\).
Projection to \(W/U\) now gives exactly the required transporter,
since every linear equivalence of \(f,g\) has the indicated extension.
\end{proof}

\paragraph{Running time.}
Can isomorphism of quasigroups be decided in \(2^{O(d)}\) time?
Increasing \(C\) reduces the cost of branching but increases that of
constructing the coordinates. A polynomial-time algorithm for any
of the three table problems would in particular decide linear
equivalence of Boolean truth tables in polynomial time.

\paragraph{Certificates.}
Is quasigroup isomorphism in \(\mathrm{coNP}\)? The transcript in
\cref{sec:mainproof} records each failed branch. One possibility is
to group the choices of parameter images by a common obstruction in
the space of dual relations. Both the obstruction and coverage of
all choices would have to admit polynomial-time verification.

\par\bigskip
\noindent\textbf{Supplementary material.}
The Lean~4 files for the conditional operation bound in \cref{formal:thm}
are available on GitHub at \url{https://github.com/Minkow/QuasiGI}.

\par\bigskip
\pdfbookmark[0]{AI Disclosure}{nav.disclosure}
\phantomsection\label{back:disclosure}
\noindent\textbf{AI Disclosure.}
Our designed agent framework including GPT-Astra and Gemini-Neon, assisted with writing and revising the paper from the authors' mathematical manuscripts, developing and checking proofs including the short-sum construction, the comparison of representations and the lifting argument, checking references, preparing the Lean supplement and typesetting the paper.
\clearpage
\appendix
\makeatletter
\renewcommand*{\toclevel@section}{0}
\renewcommand*{\toclevel@subsection}{1}
\makeatother
\section{Operation counts for the search}\label{sec:formal}

The branching argument in \cref{out:price} bounds the number of leaves.
Even a node with no children can require many comparisons. We bound
the total number of calls and scans, including those spent on
candidates that fail before producing a child.

\subsection{An explicit bound for uncolored tables}\label{formal:statement}

\paragraph{Group-theoretic hypotheses.}\label{formal:laws}
For fixed \(c_*\ge0\), let \(\mathcal L(c_*)\) comprise the
primitive permutation trichotomy of \cref{fac:inputs}, two-generation
of finite nonabelian simple groups, solubility of their outer
automorphism groups and both laws of \cref{lin:inputs}. For the
primitive law we require only index at most \(|W|^5\) when
\(|P|>|W|^{c_*}\). The middle two assertions follow from
\cite[Theorem 1]{BGH21} (all proper quotients are cyclic) and
\cite[Proposition 2.3]{HuaFeng}. In particular, two generator images
determine an automorphism and the outer term in \cref{sec:factors}
vanishes. Together with \cref{fac:inputs,lin:primitive,lin:matching}
this gives \(\mathcal L(40)\).
The batch threshold \(c=z^6\) varies independently.

\begin{theorem}[Search operations]\label{formal:thm}
Assume \(\mathcal L(c_*)\). Put \(a_0=8\cdot10^{15}\),
\(F(c_*)=5569+32\max\{c_*,6\}\) and \(E=d^{2-\varepsilon}\).
For \(0<16\varepsilon<2.5\cdot10^{-11}\), in particular for
\(\varepsilon=10^{-12}\), the following holds for every sufficiently
large \(n\) and every pair of quasigroup tables on \(\{0,\ldots,n-1\}\).
The search returns exactly the isomorphism coset with the generator
bound of \cref{pre:output}. Its answer is empty if and only if its
tree has no successful leaf, equivalently if and only if there is no
isomorphism. The two tagged problems of \cref{cor:latin} have the
corresponding answer specifications for every fixed source origin.
For each problem separately the count defined below is at most
\begin{equation}\label{formal:bound}
           2^{(6a_0+68+F(c_*))E}.
\end{equation}
\end{theorem}

\paragraph{The counting function.}\label{formal:count}
For one ordinary query the count is
\begin{equation}\label{formal:total}
 S_{\rm src}+U_{\rm tree}+S_{\rm sift}+I_{\rm ord}+I_{\rm name}.
\end{equation}
Here \(S_{\rm src}\) counts the entire source schedule, including
reserved scan positions. Each visit contributes to \(U_{\rm tree}\)
one unit, the setup count and, for every candidate before filtering,
one unit plus its root trials, ordinary comparisons and internal
joint-search nodes. This charges duplicates and failed attempts.
There is one log entry per visit. \(S_{\rm sift}\) counts generator
sifts after merging. \(I_{\rm ord}\) and \(I_{\rm name}\) sum the
internal charges of ordinary comparisons and of batch naming,
initial comparison and recovery, including the specified searches
on the layers. A tagged query sums \eqref{formal:total} over the
actual menu of \cref{pre:lifts} and adds the final compression sifts.

\paragraph{Cost model.}\label{formal:scope}
The exponent \(\varepsilon\) applies only to \eqref{formal:bound}.
This count assigns no bit cost to finding
existential witnesses, testing ranks or performing group operations.
The time bound of \cref{thm:main} uses the quotient algorithms of
Kantor and Luks in \cref{lin:ops} and a separate
\(\varepsilon_{\rm bit}\) in \cref{budget:path}. The main text covers
extra colors and the length and verification time of rejection
transcripts (\cref{sec:mainproof}).

The Lean~4 proof under \(\mathcal L(c_*)\) verifies the coset
specification and \eqref{formal:bound} with pair marks.
It uses \(4(m-1)\) for permutations, \(40(\max(c_*,6)+4)+80\)
for the table coefficient and the larger allowance following
\eqref{act:meters}. The representation laws and bit costs are proved on paper.
Replay trusts the kernel and imported libraries and uses classical
choice, propositional extensionality and quotient soundness.

\paragraph{Length of a refutation.}
A separate executable generator search issues, on each negative
instance, a checked refutation with at most \(q(n+1)n^{b_n}\)
instructions for \(q=1,n^2,6n^2\). Each issued instruction is
below \(2^{2b_n}\). This length bound concerns the output of
that search. The verifier allows other orders of splitting.
For example, to separate the tables of \(C_8\) and \(C_2^3\)
it accepts a split at each fresh source point, with a clash
only at each full bijection. This gives \(8!>9\cdot8^4\) leaves.
Conflict leaves close incompatible partial maps.
A forced product step has either a unique image or a collision.
A free step checks all unused images. The verifier accepts a complete
stream only with the correct number of queries and no trailing input.
Rejection of a particular stream implies nothing about the instance.
The length estimate for this generator search does not bound
the transcripts of \cref{sec:mainproof}.

\subsection{The cost of a position comparison}\label{act:receipts}
We count the operations in \cref{act:passes} once the matrix kernel
is soluble, using \(Z=z\) as in the outer search.
The data consist of an explicit faithful base, generators
and coordinates, with spaces in the same characteristic combined by
direct sum. For the integer \(d\) of \eqref{act:budget}, if the kernel
has log order at most \(h_0d^2\), we may take \(A=h_0+L^2\).
The primitive group bound in \cref{fac:inputs} and
\cref{lin:primitive,lin:matching} apply in the range \eqref{act:reserve}.
This count excludes the preliminary computation of \cref{fac:kill}.

\paragraph{Reads in the joint traversal.}
In \cref{act:diagonal} let \(q=Ad^2\) and \(r=[G:J]\) as in
\eqref{act:cut}. After obtaining the local generators, count each
projection once. Use \(a=Ld,\ B_1=a2^a\), local list bound \(s_1\), ambient
base length \(v\), degree bound \(M\), input length in generators
\(j\). For a chain with base length \(x\) and at most \(y\)
slots use the local function
\[
 F(x,y,k)=[k+(q+1)y(q+2y(y+1))]x(2y+1).
\]
There are at most \(q\) accepted generators by doubling, hence
at most \(q+1\) builds including the initial empty table.
Each construction can fill at most \(y\) slots, allowing a
scan of \(q\) generators and the two directions of at most
\(y(y+1)\) Schreier tests per slot. One sift reads at most
\(x(2y+1)\) entries. The local slots sum to at most \(B_1\)
on the disjoint union of the local vector sets. The resulting
bound is
\begin{equation}\label{act:read}
 \begin{aligned}
 F(a,B_1,s_1)+F(v,vM,j)
 &+2qr^2(r+1)a(2B_1+1)\\
 &+F(v,vM,2qr).
 \end{aligned}
\end{equation}
The middle traversal restarts after each insertion.
Allow up to \(r\) passes and one final lookup pass, each
trying at most \(2qr\) edges and \(r\) representatives per
edge. The first and last ambient terms are the two
compressions. For \(x\ge1\) and
\(2^a,q,s_1,v,M,j,r\le2^x\) the sum is at most \(2^{15x}\)
by substitution. This counts table reads.

\paragraph{Terminals and digits.}
Use \(x,S,U\) from \cref{act:positions}, \(q\) as above, and
\(H_*,W,D_{\rm pos},R_0,k\) from
\cref{act:forward} and \eqref{act:height}. Put
\[
 I=\lfloor 2Ld^2/z\rfloor,\qquad
 \beta=\max(c_*,6)+5,\qquad
 R_1=1+\lfloor 2^{24x^{2-\sigma}}\rfloor .
\]
Here \(\beta\ge 10\) is a convenient common upper exponent.
For terminal degree at most \(M_0=2^{D_{\rm pos}}\) the
number of left nodes plus the charges for all right requests
on one branch is at most
\begin{equation}\label{act:masks}
         M_0^{\beta+2}+(M_0+1)R_1M_0^{\beta+1}.
\end{equation}
This uses \cref{act:permrec}. The factor \(M_0+1\) counts
masks per visited leaf including a starting representative.
Each request costs one plus the flag nodes and the tensor
recursion count for the final intersection on that same
request. From \(4zD_{\rm pos}=kd\le Sd\le2U\)
one gets \(M_0\le2^U\). Also \(q\le2^U\).
Thus for the total terminal charge \(t_0\) over the branches
and outer digit count \(k_o\), \eqref{act:bitcount} gives
\begin{equation}\label{act:charges}
         t_0+k_o\le 2^{E_0},\qquad E_0=I+(\beta+30)U .
\end{equation}
Indeed \(R_1\le2^{25U}\) and there are at most \(2^I\) branches.
Reserving up to \(2^I\) restricted calls for each outer digit
costs at most \(t_0+k_o+2^I k_o\), by \cref{act:refresh}.

In addition, charge digits for the strict upper blocks inside
the flag search. Use the layer schedule of \cref{tab:shears}
with one digit per prime of the squarefree modulus per layer.
For this count, run each restricted digit with the outer
parameters \(d,z,L,A\), hence with \(Z=z\) in \cref{act:diagonal}.
The separate time proof within \cref{sec:tables} uses the cut
\(Z=S\) at volume \(x\). The schedule agrees, but bounds for
the two restrictions must be derived at their respective cuts.
The number \(k_s\) visited is at most \(2S^2 t_0\), since the
height is at most \(2S\) and there are at most \(S\) primes.
Only nodes returning a diagonal answer invoke this recovery.
Its data satisfy the same digit bounds. Equal primes are
grouped before projection, with trivial common kernel,
order at most \(2^{x^2}\), faithful degree at most \(2^x\)
and base length at most \(2x\). The bound on all intermediate
position counts is \(2^U\) by \eqref{tab:positions} and
\(S(864S^4x)\le S^6x\le x^2\le SU\).
This is a bound for the specified procedure, with no claim
for an arbitrary extensionally correct exhaustive solver.

\paragraph{Parameters for a single digit.}
For each digit keep its mixed charge \(f_i\), the number of
matrix requests and their internal count. Use execution order,
including the failing call and no later call on its path.
In each branch record the internal recovery first.
Now \(k=k_s+k_o\) is the list length, replacing the slot parameter
of \eqref{act:height}. Write \(F=\sum_i f_i\) and let \(r_m,w_m\)
be the two matrix totals. We claim
\begin{equation}\label{act:meters}
 f_i\le2^{I+112U},\qquad r_m\le\min\{F,k2^{I+39U}\},\qquad
 w_m\le2^{22U}r_m .
\end{equation}

For the mixed charge allow the larger reserve
\(a^{11}(1+N(a+1)^{20})\), with \(a=w(V)=\lfloor\log|V|\rfloor\),
in place of \eqref{act:mixedprice}. Both are superadditive.
Along a flag the layer dimensions sum to \(\dim V\), and the
floors of the layer log orders sum to at most \(a\). Thus one
reserve per representative covers the whole flag, even after
restriction. As \(N,p\le2^U\), \(a\le NU\le2^{2U}\)
and the reserve is at most \(2^{84U}\).

An enumeration leaf of dimension \(b>0\) uses at most
\(Nb^{10}\) requests by \eqref{act:imagecost}. This excludes the
charge for merging. The same induction as in \eqref{act:mixedprice}
bounds requests over the flag by \(N(\dim V)^{10}\le N^{11}\).
A quotient failure skips the subspace. Each visited block leaf has its
own reserve. Thus \(r_m\le F\). The first restriction and \eqref{act:once}
give at most \(2^I2^{28x}\le2^{I+28U}\) representatives in all
per digit. This proves the first two bounds.

For an active digit use \(m=\max(4Ld,H_*d,1)\). The internal
digits need only \(\max(4Ld,d,1)\le m\). Repeating a
point in a faithful base never forces an increase of \(m\).
A faithful degree \(p^m\) alone does not imply order \(p^{m^2}\),
as \(\Sym(8)\) with \(p=2,m=3\) illustrates. The matching row
gives the stronger prime bound \(p\le2^{Lz}\), so
\begin{equation}\label{act:capacity}
 Lzm\le4Wzx\le k' x\le Sx\le2U,\qquad k'=4WzR_0 .
\end{equation}
It follows that \(p^m\le2^{2U}\) and
\(\max(1,m)^2p^{8m}\le2^{20U}\).
The weaker input bound \(p\le2^{H_*d}\) would not suffice
here. Each matrix request visits at most \(w(V)\) strict
factors. Charge one for a short orbit and the actual tensor
recursion count for a two-slot word. For a soluble image
with trivial left action, charge each issued matrix request
for the entire prescribed coordinate flag, even if its internal
scan stops early. Its length is \(\dim_{\F_p} V\le w(V)\).
No matching prime bound is needed in this case.
This proves the last inequality of \eqref{act:meters}.

For large \(x\), \(1+2S^2\le x+2\le2^S\), so \eqref{act:charges}
gives \(t_0+k\le2^{E_0+S}\).
By \eqref{act:meters}, \(r_m+w_m\le k2^{I+62U}\).
Since \(1+2^{62U}\le2^{112U}\), adding the charges gives
\begin{equation}\label{act:meterfinal}
     t_0+k+F+r_m+w_m\le 2^{E_0+I+1+S+112U}.
\end{equation}
Set \(y=\log_2 n,\ T=y^{2-\varepsilon}\) for \(0<\varepsilon\le\sigma\).
With \(d=b_n,\ z=\lfloor y^\varepsilon\rfloor\) we have
\(I\le16LT\). In the range \eqref{act:reserve}, \(y\ge40\)
and \(d\le(41/40)y\), hence
\(U+1\le(41/40)^2L^2T+2\le(9/8)L^2T\).
Using \(S\le U\), the exponent in \eqref{act:meterfinal}
is at most \((32L+\tfrac98 L^2(\beta+143))T\).
These counts can overlap. The traversal reads in \eqref{act:read}
are bounded separately from the calls in \eqref{act:meterfinal}.
For bit costs, see \cref{sec:geometry,sec:selector,budget:path}
for the geometry and \cref{sec:linear,sec:cocycle,sec:translations,sec:tables,sec:positions}
for constructing flags and tables, group and field operations
and data encoding.

\subsection{The contribution of a joint extension}\label{formal:layers}
Return to \(d=\log n\) and \(b_n=1+\lfloor d\rfloor\).
We detail the allowance in \(I_{\rm name}\), since this step uses
both growing group orders and growing degrees. Write
\(R=2^E,\ c_*'=\max(c_*,6)+1,\ F=F(c_*),\
F'=F(c_*')\). For a coloring call on a layer use the numerical
scale \(N=n^{z^7}\), with \(\eta=16\varepsilon\). No table of this
order is built. For \(d'=\log N=z^7d\) we have
\begin{equation}\label{formal:scale}
 \lfloor(d')^\eta\rfloor\ge z^{16},\qquad
 2(d')^{2-\eta}\le 2d^{2-2\varepsilon-112\varepsilon^2}\le E
\end{equation}
eventually. The single-call count at this scale uses the original
group laws. For example, a pair of copies in a diagonal comparison
uses matrix volume at most \(4d\le 2d'\). Its two kernel charges
add. No subsequent intersection retains these two copies.

\emph{Record comparisons.}
In naming, the two deduplicated lists have at most \(2^{2b_n}\)
entries each. Orbits at the small-orbit leaf of \cref{act:records}
can require \(2^{(2+2100z)b_n}\) positions. Use the bound
\(2^{(6+2100z)b_n}\) for coloring, keeping the log order at
\(6b_n^2\) and matrix volume at most \(2d\). Indeed
\(6+2100z+4\le5000z(1+\lfloor\log b_n\rfloor)\).
Retain a charge for each comparison including failure.
For singleton rows, a table of at most \(4n^2\) entries
in \eqref{glue:memo} has lists of at most \(6b_n^2\) generators
per entry. Its construction costs at most \(R^{16}R^{F'}\) in the
count. The restricted search adds at most \(R^{16}(1+R^{F'})\).
Their sum is at most \(R^{F'+17}\) per search.

At an interior projection, \eqref{glue:reserve} gives a log
order bound of \((6+c)b_n^2\). Each list has at most \(2^{6b_n}\)
entries. With the cut of \cref{act:records}, the number of color
positions and the two search bounds are respectively
\begin{equation}\label{formal:project}
 2^{(6+700(7+c)z)b_n},\quad
 2^{\lfloor b_n^2/z\rfloor},\quad
 2^{\lfloor b_n^2/(100z)\rfloor}.
\end{equation}
The middle bound counts recursive visits and comparisons beyond
the initial rectangle. The last counts coloring leaves.
An inner comparison saving one coordinate can use \(6+2c\)
in place of \(6+c\) in the order coefficient. After adding
\(t\le4\) coordinates the kernel over the original group has
log order at most \(cb_n^2+tcb_n\) and mass \(\Xi\) at most
\((2+t)cb_n\). The enlarged scale pays for the inner search
and up to \(N+4\) comparisons on a prescribed row. In
\eqref{glue:gridprice} use \(S_*^{100}\le N\le R\).
For the root table in \eqref{glue:dual} the list exponent is
\(a'=80z^2\) in place of \(6\). The entire ordered-pair table
fits \(2^{\lfloor b_n^2/z\rfloor}\) since
\(2(a'+1)z\le b_n\). The graph positions in \eqref{budget:lists}
are paid separately using \eqref{formal:scale}.

\emph{Recovering the layer answers.}
Write \(e_0=6b_n^2+b_n n\), bounding the initial log orders by
the original base and \(n!\). The larger of the two orders does
not increase. A terminal list contains at most \(e_0+nn^c\)
entries after removing duplicate kernel changes, by the basis
and component bounds of \cref{sec:errors,glue:walks}.
A prepared trivial product can keep its input list. Both children
of a proper split have nontrivial product, so the finer input
length is at most \(e_0+2nn^c\).
For a successful unary projection use a scan for the representative,
one per projected generator and one more for the kernel. The
total reserve for these scans is at most
\begin{equation}\label{formal:recover}
 (2+6b_ncn)(e_0+2)n^{6+3c}(n+1)(1+n^2)\le S_*^{21}.
\end{equation}
The lifting tables have degree at most \(2M_0\), with
\(M_0=n+n^2+(b_ncn+1)n^c\le S_*^5\), by \eqref{glue:detect}
and the decreasing degree bound there. For \(b\) labels and
\(q\) generators charge \(b^2((b+1)2qb^2+b)\) comparisons for
building the orbit index. A projection builds one lifting table.
A split builds one lifting table and one orbit index. A simple
terminal needs at most \(S_*^3\) indices with \(b=|Y|\le S_*\),
\(q\le\sum_i|T_i|\le S_*^2\), costing at most \(S_*^{12}\) in all.
Alternatively, under two-generation mark each \(i\) by a pair
in \(T_i\) with trivial common centralizer, found by scanning pairs.
This gives the same test for inner corrections on at most
\(\sum_i|T_i|^2\le S_*^4\) labels. The construction counts are
bounded by \(S_*^{57}\) per node,
\(S_*^{66}\) in total and \(S_*^{67}\) including recovery.
The projection count for at most \(R\) initial entries and
\(R^8\) search units is at most
\((R+R^8)(1+R^{F'})\le R^{10+F'}\). There are at most \(R\)
layer visits, so the combined allowance \(R+R^{11+F'}\) fits
\(R^{17+F'}\).

\emph{Residual equation.}
An empty root coset ends the search. Otherwise we must solve
the remaining equation on the whole residual group. Put
\(Q=2^{\lfloor4b_n^2/z\rfloor}\) and \(j=8z^8 b_n\).
For the first restriction keep its actual index \(i\le R\).
The lifting and restriction charges together are at most
\(2^{(F+3)(d')^{2-\eta}}\le R^{F-1}\).
Scan the quotient on the returned generators. This costs at
most \(Q^{15}\) reads. The mixed calls, matrix requests and
matrix work sum to at most \(3iQ^2\), using \(2^{134j}\le Q\).
Since \(Q\le R^{32}\) and \(F\ge501\),
\begin{equation}\label{formal:return}
 R^{F-1}+1+Q^{15}+3iQ^2\le R^{F-1}+R^{500}\le R^F .
\end{equation}
The startup unit, the common equations and the projected
directions of \cref{sec:errors} fit with this count in \(R^{F'}\).
This accounts for the second part of a root search even when the
residual answer is empty.

\subsection{Summing over the search}\label{formal:sum}
\begin{proof}[Proof of \cref{formal:thm}]
The source determines the order of the search. For a geometric
completion the construction fixes the frame, takes the least prime
divisor of the field order and performs the word and minimization
tests of \cref{ent:scan}. An ordinary extension updates the current
actions. A joint extension compares the entire residual quotient.
By \cref{budget:ordinary,glue:main} the new cosets represent exactly
the required maps, independently of the choice of generators.
Counting candidate images with multiplicity through the length
test gives the coverage argument of \cref{sec:mainproof}.

\emph{Depth and branching.}
A potential gives a local form of \eqref{out:level}. Put \(x=\log M\).
For each active call let \(b_i=\log M_{{\rm in},i}\), \(v_i\) be its
frozen radius, \(u_i\) its current log mark size (zero for an empty
mark), and \(p_i\) its parent's radius, with \(p_i=d\) at the root.
The potential is
\begin{equation}\label{formal:potential}
 \Phi=\frac{10d^2+(16a_0+57)d(d-x)-
           \sum_i p_i(2v_i-u_i-5(x-b_i))}{8z}.
\end{equation}
The geometric decrease of the radii gives
\(\sum p_i+4v_{\rm top}\le5d\), taking \(v_{\rm top}=d\) for an
empty stack. Hence \(\Phi\ge0\). For a launch or replacement the
numerator drops by at least \(8z(t+1)v\), against price \(tv\).
For a return the term removed is at most \(-p_i v_i/2\). For a
nonroot frame \(v_i\ge8z\), and at the root \(p_i=d\).
On growth by \(g\), refreshing all frames costs at most \(25dg\)
in the numerator. The remaining decrease pays for the guesses of
\cref{out:price}, including a joint extension with \(g\ge d/(2z)\).
Starting a root call decreases the numerator by at least \(d\).
Consequently a step offering \(k\ge1\) children spends at least
\(1+\log k\) units of potential. The extra unit pays for the parent.
Including the first point guess gives at most
\((2a_0+9)d^2/z\) units. The integer depth limit
\((2a_0+9)b_n^2+1\) therefore suffices even on a failing path.

\emph{Scans and sifts.}
Write \(s=z^{12}\). One event of the source schedule reserves at most
\(1+2n^2+n^{9s}+n^{2s}\) entries. The last term is for the frame
and short-word calculation of \cref{ent:scan}. For alphabet size
\(N\), radius \(r\) and prime \(p\), a round offers at most
\((N^2)^r (N+1)^r p^r\) translations before duplicates are removed.
The two word lists have lengths \((N+1)^r,(N+1)^{8r}\). The bounds
\(N\le n^5,\ p\le n^4,\ 750(r+1)\le s\) give a reserve of at most
\(n^s\) for these scans and their specified comparisons. Scanning
the four directions and the mark costs at most five times the number
of pair directions, also at most \(n^s\). The source schedule including
its endpoint has at most \(n^4\) entries, so \(S_{\rm src}\le n^{10s}\).

Even for a target that fails, put
\(B_*=n^{a_0 z^3+2+z^6+s}\) and
\(L_*=1+n^2+n^2(n+2)+2+3+6(n+1)z^6n\).
Preparation and candidates at a visit cost at most \(2B_*\) and
\(B_* L_*\), respectively. In particular the short list of orbit
guesses has length \(j\) with \(2^j\le n\). For generator compression
of \(h\) entries to at most \(l\) entries, let \(m_0\) be base length
times action degree. Reuse the same stabilizer table. Each of at most
\(m_0\) insertions improves a table entry, and at most \(l\) passes
finish without an insertion. A full pass sifts at most
\(l+2m_0(m_0+1)\) elements, giving at most
\(h+(m_0+l)(l+2m_0(m_0+1))\) sifts. The first input length is
bounded by the number of visits times \(1+b_n(b_n+1)\), allowing
one difference of representatives per successful leaf. For the
last tagged merge replace the number of visits by \(kn^2\) and
use \(m_0=(3n)^2\).
Charging the source schedule even at every vertex, and allowing
\(6n^2\) queries, the resulting weight per vertex is at most
\(n^{16s}\le 2^{a_0d^2/z}\). Multiplying by the tree bound and using
\(d^\varepsilon\le2z\) gives \(2^{(6a_0+18)E}\).

\emph{Internal charges.}
Write \(q_o\) for the number of ordinary calls. The two
contributions to the internal count satisfy
\begin{equation}\label{formal:components}
 I_{\rm ord}\le q_o R^{F+3},\qquad
 I_{\rm name}\le U_{\rm tree}(n+2)R^{F'+17}.
\end{equation}
We have \(q_o\le U_{\rm tree}\). A call on an empty input
is logged with zero internal charge. For a live input charge
the lifts of at most \(6d^2\) generators, the test \eqref{fac:test}
and the comparisons in all cosets, including those returning no
solution. The test includes sifting, normal closures
and the derived series. In the count its table reads are bounded by
\(t^{32}\) when \(t\ge2\) bounds the two degrees, base lengths,
generator count and index. Take \(t=\lfloor2^{2E}\rfloor\) using
\cref{budget:inside}. The points used in the faithful action for
sifting need not be the positions being colored.
Use \cref{formal:layers} for the second bound. The group
hypotheses still use \(c_*\). Since \(F'=F+32\), one plus
the two allowances per unit of \(U_{\rm tree}\) is at most
\(2^{(F(c_*)+50)E}\) for sufficiently large \(n\).
Summing over the normalized tables, with their individual costs,
now gives \eqref{formal:bound}.
\end{proof}

\clearpage
\section{Large linear groups and their natural modules}\label{app:linear}

We prove \cref{lin:primitive,lin:matching}. In the proof of
\cref{lin:primitive}(i) we write \(S\) for the simple quotient
\(R/Z(R)\), reserving \(T\) for a matrix group.

\subsection{Classical matrix groups}\label{lin:matrix-models}
Let \(t>35\), let \(q\) be a power of \(p\), and let \(J\) be the
full linear isometry group over \(K\). The first row imposes no
form. We show that the group \(T\) in the last column is \(J'\).
Here \(O\) denotes isometries with multiplier one.
\begin{center}
\begin{tabular}{@{}llll@{}}
\toprule
Data & \(K\) & \(J\) & \(T\)\\
\midrule
None & \(\F_q\) & \(\GL_t(q)\) & \(\SL_t(q)\)\\
Hermitian & \(\F_{q^2}\) & \(\mathrm{GU}_t(q)\) & \(\mathrm{SU}_t(q)\)\\
Alternating, \(t\) even & \(\F_q\) & \(\mathrm{Sp}_t(q)\) & \(\mathrm{Sp}_t(q)\)\\
Quadratic, \(tq\) odd & \(\F_q\) & \(O_t(q)\) & \(\Omega_t(q)\)\\
Quadratic, \(t\) even & \(\F_q\) & \(O_t^\pm(q)\) & \(\Omega_t^\pm(q)\)\\
\bottomrule
\end{tabular}
\end{center}
We use the group notation of Bray, Holt and Roney-Dougal
\cite[Definitions 1.6.5--1.6.6 and 1.6.13, Table 1.2]{BHR13},
writing \(O\) for their general orthogonal group. We act on
columns. For the right action on rows, send \(A\) to \(A^{-T}\)
and use \(B(x,y)=\beta(y^\top,x^\top)\) for their Hermitian
form \(\beta\), linear in its first argument. Thus \(A^{-T}\)
acts on \(x^\top\) by \((A^{-1}x)^\top\). This convention
transports the isometry groups and semilinear conjugations,
and commutes with inverse transpose.

First \(J'\le T\). Use the determinant in the first two rows
and \(J=T\) in the third. For orthogonal groups use determinant
and spinor norm together in odd characteristic, and parity of
the number of reflections in nonsingular vectors in even
characteristic. These homomorphisms have joint kernel \(T\)
in the respective cases
\cite[Proposition 1.6.9 and Definitions 1.6.10, 1.6.13]{BHR13}.
The exceptional space of plus type in dimension four over
\(\F_2\) does not occur.

In each row \(J'\) contains a copy of \(\SL_3(K)\).
In the linear row take three coordinates. In the other rows take
three hyperbolic pairs. These exist for alternating and quadratic
forms by \cite[Propositions 1.5.26 and 1.5.42(i), Theorem 1.5.31]{BHR13}
(in odd orthogonal dimension use the split pairs and one line).
A Hermitian form has an orthonormal basis by
\cite[Propositions 1.5.28--1.5.29]{BHR13}, and each orthonormal
plane is also a hyperbolic plane since nondegenerate Hermitian
planes are isometric. For \(A\in\SL_3(K)\) act on
the two halves by \(A\) and \((A^\sigma)^{-T}\), fixing the
complement, with
\(\sigma\) the involution for the unitary row and the identity
otherwise. This preserves the pairing and, in the orthogonal
rows, the quadratic form \(\sum_i x_i y_i\) on those pairs.
For distinct indices let \(g_{ij}(a)\) denote the image of
\(I+aE_{ij}\). The elementary matrices generate \(\SL_3(K)\),
and \(g_{ij}(a)=[g_{ik}(a),g_{kj}(1)]\) for a third index \(k\).

This perfect subgroup acts faithfully even modulo scalars, since
it fixes a nonzero complement. Thus the projective image
\(\overline T\) of \(T\) is nonsoluble. By
\cite[Propositions 1.10.1 and 1.10.3(ii),(iii)]{BHR13} the only nonsimple,
nonsoluble possibilities in these families are the projective
orthogonal group of plus type in dimension four over \(q\ge4\)
and \(\mathrm{Sp}_4(2)\). Neither is isomorphic to a projective
image \(\overline T\) from the table for \(t>35\).
It follows that \(\overline T\) is nonabelian simple and \(T\)
is quasisimple. In particular \(T=T'\le J'\) and \(Z(T)\)
consists exactly of the scalars in \(T\).

\subsection{A normal quasisimple subgroup and a faithful copy}\label{app:primitive}
\begin{proof}[Proof of \cref{lin:primitive}]
\phantomsection\label{lin:index}\emph{(i) A normal subgroup of small index.}
Assume \(4|P|>|W|^4\).
For comparison, \cite[Theorem 3.1(ii),(iv)]{HMPQ19} gives index
at most \(|W|^5\) above an unspecified absolute power of \(|W|\).

Put \(M=|W|\). Choose a field \(E\subseteq\End_{\F_p}W\)
containing \(\F_p I\), normalized by \(P\) and of maximal order
subject to these conditions. Write \(Q=|E|=p^f\), \(d_E=\dim_E W\),
so \(M=Q^{d_E}\). Conjugation on \(E\) makes \(P\) semilinear,
with \(H=P\cap\GL_E(W)\) normal of index at most \(f\).
Since \(f\le Q-1\), we have \(4f\le Q^2\).
Thus \(Q^{4d_E}<4|P|\le Q^{2+d_E^2}\), whence \(d_E\ge4\).

Every unital \(E\)-subalgebra \(A\) of \(\End_E W\) normalized
by \(P\) is a full matrix algebra over \(E\). Indeed the translates
of a simple \(A\)-submodule span \(W\) by irreducibility.
They are simple, and conjugating a module isomorphism by a
semilinear map preserves isomorphism of the translates.
Hence \(W\) is semisimple and the isotypic summands are permuted.
Irreducibility makes the permutation transitive and primitivity
leaves just one summand. The radical of \(A\) annihilates \(W\),
hence vanishes. By Artin--Wedderburn and the finite division ring
theorem, faithfulness and homogeneity give a single matrix algebra
over a finite field. Its center contains \(E\) and is normalized
by \(P\), so it is \(E\).

Split \(\End_E W\) into a tensor product over \(E\) of
\(P\)-invariant matrix algebras \(A_i=M_{m_i}(E)\), none of
which contains a proper nonscalar \(P\)-invariant unital
\(E\)-subalgebra. To split a factor at such a subalgebra, take
its tensor product with its centralizer in the factor.
Indeed the column module is a sum of copies of the simple
column module for the subalgebra, and the centralizer is the
full matrix algebra on the multiplicity space. Both factors
are invariant, of strictly smaller degree. Thus \(d_E=\prod_i m_i\)
with \(m_i\ge2\).

Conjugation gives \(H\) an image \(H_i\le\mathrm{PGL}_{m_i}(E)\)
on \(A_i\). Every \(E\)-algebra automorphism of a full matrix
algebra is inner, by uniqueness of the simple column module
up to isomorphism. The joint kernel is scalar, since the
\(A_i\) generate \(\End_E W\). The action of \(P\) by ring
automorphisms on each \(A_i\) normalizes \(H_i\) since
\(H\triangleleft P\). For such a ring automorphism \(\tau\),
conjugating the inner action of \(g\) gives that of \(\tau(g)\).
Choose a largest degree \(m=m_1\) and put \(u=\sum_{i>1}m_i^2\).
As the sum of a nonempty list of integers at least two is at most
their product, \(u\le m\sum_{i>1}m_i\le d_E\). Thus
\[
  Q^{4d_E}<4|P|\le 4f(Q-1)|H_1|\prod_{i>1}|H_i|
       \le Q^{3+u}|H_1|.
\]
Consequently \(|H_1|>\max\{M^2,Q^{3m}\}\).
Indeed \(3+u\le2d_E\), and \(3+u+3m\le4d_E\)
since either \(u=0\) or \(2m\le d_E\).

\emph{The large projective image.}
In \(H_1\) take a minimal nontrivial \(P\)-invariant subgroup \(N\).
It is normal in \(H_1\), since \(H\) induces all inner actions
of \(H_1\). Its full preimage in \(\GL_m(E)\) spans \(A_1\) over
\(E\), as this span is a nonscalar invariant subalgebra.
The \(P\)-conjugates of a minimal nontrivial normal subgroup
of \(N\) generate \(N\), and distinct ones commute. Thus \(N\)
is elementary abelian or a direct product of isomorphic nonabelian
simple groups. Indeed in the abelian case, for a prime dividing \(|N|\)
the subgroup killed by that prime is nontrivial and characteristic,
hence all of \(N\).
In the other case the conjugates are centerless by minimality,
so their product is direct and minimality makes them simple.

If \(N\) is elementary abelian of order \(\ell^r\), choose
matrix lifts of its elements. Under conjugation by the lifts,
these matrices are simultaneous eigenvectors since commutators
are scalar. Their characters are distinct, since a ratio
centralizing every lift commutes with \(A_1\).
Thus the lifts are independent and \(\ell^r=m^2\). This
forces \(Q\ge3\) and \(\ell\ne p\). Indeed a nontrivial character
takes a nonidentity value of order \(\ell\) in \(E^\times\). A matrix normalizing the
preimage fixes the scalars and sends lifts of \(r\) independent
generators to at most \(\ell^{r(r+1)}\) possible tuples.
Indeed for each image there are \(\ell^r\) projective choices,
and fixing its \(\ell\)-th power leaves at most \(\ell\)
scalar choices. The tuple determines the conjugation on
\(A_1\). Since \(\ell^r=m^2\), write \(r=2h\), \(m=\ell^h\). Then
\[
 |H_1|\le \ell^{2h(2h+1)}\le 3^{4\ell^h-3}\le Q^{4m-3}.
\]
For the middle inequality allow all integers \(\ell\ge2\).
At \(\ell=2\) it holds for \(h=1,2\), and for \(h\ge2\)
the successive ratios satisfy
\(2^{8h+6}\le 2^{6\cdot2^h}\le3^{4\cdot2^h}\).
For fixed \(h\), increase \(\ell\) by one. Since
\((\ell+1)^h-\ell^h\ge h\ell^{h-1}\ge h^2\), the left side
grows by at most \(2^{6h^2}\) and the right by at least \(3^{4h^2}\).
This contradicts \(Q^{4d_E}<Q^{3+u}|H_1|\), as \(4m+u\le4d_E\).

Now let \(N=S^k\) with \(S\) nonabelian simple. The matrix
preimages of different factors commute. Their commutators are
scalar and, with one argument fixed, give a homomorphism
on the other simple factor. The algebras spanned by the
preimages therefore commute and generate \(A_1\).
The center of each commutes with \(A_1\), so is exactly \(E\).
For its radical \(I\), the subspace \(I E^m\) is invariant
under all the algebras and nilpotence excludes \(I E^m=E^m\).
Thus \(I E^m=0\) and \(I=0\).
Consequently these algebras are full matrix algebras over \(E\).
Their tensor product over \(E\) is simple and maps onto
\(A_1\), so the map
is an isomorphism. They have the same degree \(s\) by transitivity
of \(P\), giving \(m=s^k\), \(s\ge2\). If \(k\ge2\), permutation
of the simple factors and restriction to their algebras give
\[
 |H_1|\le k!\,Q^{ks^2}\le Q^{3m},
\]
since \(k\le2^{k-1}\le2s^{k-2}\) and
\(\log(k!)\le\sum_{i=1}^k(i-1)<2^k\le m\).
This too is impossible.

Thus \(N=S\). Its centralizer in \(H_1\) is trivial. A lift
of a centralizing element scales each matrix lift of \(S\)
under conjugation, and the scalars give a character of \(S\),
hence are trivial. The lifts span \(A_1\).
By \cite[Lemma 2.6]{JaikinPyber11}, for a finite nonabelian
simple group the outer automorphism group has order at most
the least faithful transitive degree. The action of \(S\) on
lines has a nontrivial orbit, faithful by simplicity, since a
matrix fixing every line is scalar. Hence
\[
 [H_1:S]\le|\operatorname{Out}(S)|\le\mu(S)\le (Q^m-1)/(Q-1)\le M .
\]

\emph{Lifting inside \(P\).}
Let \(K_0\) be the kernel in \(H\) on all factors except \(A_1\),
and \(\pi:H\to H_1\) the first projection. Then
\([H_1:\pi(K_0)]\le[H:K_0]\le M\). Since \(|S|>M\)
and \(\pi(K_0)\) is normal, \(S\le\pi(K_0)\).
Each \(A_i\) is \(P\)-invariant, so \(K_0\) is normal in \(P\)
and \(\pi\) is \(P\)-equivariant. Hence
\(L=K_0\cap\pi^{-1}(S)\) is normal in \(P\) and maps
onto \(S\) with scalar kernel, central in \(L\).
As \(S\) is perfect,
\(L=Z(L)L'\), so \(R=L'\) is perfect, still maps onto \(S\)
and has kernel \(Z(R)\) since \(S\) is centerless.
Hence \(R\) is quasisimple and normal
in \(P\). Since \(f\le Q-1\), the line count gives
\[
 [P:R]\,\mu(S)\le f(Q-1)\,[H_1:S]\,\mu(S)\,Q^u
 \le \frac{f}{Q-1}(Q^m-1)^2 Q^u \le M^2 .
\]
Indeed \(2m+u\le2d_E\), since either \(u=0\) or \(2m\le d_E\)
and \(u\le d_E\).

\leavevmode\phantomsection\label{lin:copy}\emph{(ii) Finding a faithful copy.}
Now assume \(|P|>|W|^{40}\) and choose a simple
\(\F_p R\)-submodule \(V\le W\).
Its \(P\)-translates are simple \(R\)-modules and span \(W\)
by irreducibility. The restriction is therefore semisimple
even when \(p\mid |R|\). Its isotypic components are permuted
by \(P\), so there is only one by primitivity. The kernel on
\(V\) is consequently the kernel on \(W\), hence trivial.

Put \(D=\End_{\F_p R}(V)\), a finite field by Schur's lemma and
the finite division ring theorem. The \(\F_p\)-span of the image
of \(R\) is \(\End_D V\). Indeed its radical annihilates the
faithful simple module \(V\), so the radical vanishes. In the
matrix decomposition only one factor can act on \(V\), and
faithfulness excludes any other factor. On the simple column
module the commuting ring is the scalar field. In particular \(V\)
is absolutely irreducible over \(D\). For \(t=\dim_D V\),
\[
 |V|^{35}\le |W|^{c_*-2}< |R|\le |D|^{t^2}=|V|^t .
\]
Now apply Lee and Liebeck~\cite[Theorem 1]{LeeLiebeck18} to
\(G=R\le\GL_t(D)\). Its layer \(E(G)\), generated by subnormal
quasisimple subgroups, is \(R\) itself. A base of at most six
vectors would give \(|R|\le |V|^6\) by recording their images.
The two remaining conclusions concern the action on \(V\),
and \(t>35\) in both.

\leavevmode\phantomsection\label{lin:classical}\emph{Classical case.}
In conclusion (ii) we use only that over \(\overline{\F}_p\)
the projective matrix image is conjugate to the natural
\(\overline T\) in the table. This is the defining representation
in \cite[Theorem 1(ii), Lemmas 4.5--4.7 and proof of Lemma 4.8]{LeeLiebeck18}
(the weight \(\lambda_1\), up to an automorphism of the group).
Precomposition with an automorphism does not change the image.
Write \(K\) for the field of the natural matrices, of order
\(q^2\) in the unitary row. Adjoining all scalars over the closure
to the two conjugated images gives the same group. Its derived
subgroup recovers each perfect image, so the ordinary images
are conjugate as well.

Transport \(V\) by this conjugacy to an additive subgroup
\(V'\subseteq\overline{\F}_p^t\) stable under \(T\). It spans
the ambient space, so take \(u\in V'\) with \(\delta=u_3\ne0\).
For \(a\in K\) the elementary matrices above give
\[
       (g_{12}(a)-I)(g_{23}(1)-I)=aE_{13}.
\]
Indeed on the second half, when present, \(E_{21}E_{32}=0\)
also in characteristic two. Both differences preserve \(V'\)
additively. Applying the product to \(u\) gives the entire line
\(\delta K e_1\) in \(V'\). Its \(T\)-translates sum to
\(\delta K^t\), since the natural action is absolutely irreducible
by conjugacy. This nonzero prime-field submodule is all of \(V'\)
by simplicity. Thus dividing by \(\delta\) identifies \(V\)
with the natural module, giving the embedding into \(W\).

The scalars carrying \(V'\) into itself are exactly \(K\) by
this description and exactly \(D\) in the original \(D\)-basis.
Thus \(D=K\). For the related statement on traces of
individual group elements see \cite[Proposition 1.12.7]{BHR13}.

For \(\SL\) this is linear type. For the unitary and symplectic
groups use the Hermitian and alternating forms without a marking.
For every orthogonal group take the defining quadratic form and
its polar form, which is nondegenerate in the indicated dimensions
and characteristics. Preserving the quadratic form implies
preserving its polarization, so \(T=J'\) supplies all required
commutators.

For clarity, the odd orthogonal presentation in characteristic
two gives no additional natural irreducible model. Its nonsingular
quadratic form has a polar radical \(Kz\) with \(Q_0(z)=1\)
after scaling \cite[Theorem 1.5.41 and its proof]{BHR13}.
This line is fixed pointwise by the isometry group. It rules
out an absolutely irreducible natural action in that dimension.
On the quotient the image is the full
symplectic group before taking commutators. Indeed, choose a
complement \(V_0\) to the radical. Each symplectic map \(g\)
of \(V_0\) lifts uniquely by sending
\(x+az\) to \(gx+(a+\ell(x))z\), with
\(\ell(x)^2=Q_0(x)-Q_0(gx)\). The right side has zero polar
form and is homogeneous of degree two, so \(\ell\) is linear.

\leavevmode\phantomsection\label{lin:deleted}\emph{Alternating case.}
In conclusion (i) \(R\) is alternating. For \(b\) letters
write \(A_k=\{x\in k^b:\sum_i x_i=0\}\)
and \(\mathcal D(k)=A_k/(A_k\cap k\mathbf1)\).
Here \(b\ge5\) and the natural module is \(\mathcal D(D)\), the
nontrivial irreducible constituent of the permutation module
\cite[p.~1538, Theorem 1(i) and the preceding convention]{LeeLiebeck18}.
To check the model over any field \(k\) of characteristic \(p\),
a submodule of \(A_k\) containing a nonconstant vector contains
a nonzero difference with a three-cycle translate. This difference
is supported on at most three letters. Move one nonzero entry
by a three-cycle through two letters outside its support and
subtract again. The resulting multiple of a coordinate difference
generates \(A_k\) by double transitivity. Thus \(\mathcal D(k)\) is simple.
A permutation acting as a scalar on \(\mathcal D(k)\) fixes every unordered
pair. Indeed the difference of a permuted coordinate difference
and its proposed multiple is constant and supported on at most
four letters, hence zero. A letter is the intersection of two
such pairs. This proves faithfulness even projectively. On \(U=\mathcal D(\F_p)\) the quotient map has kernel
zero for \(p\nmid b\) and exactly \(\F_p\mathbf1\) otherwise.
Every action comes from a permutation and all even permutations
occur. Scalar extension commutes with the sum-zero kernel
and its intersection with the constant line. Thus the map
\(u\mapsto1\otimes u\) embeds \(U\) additively and
\(R\)-equivariantly in \(D\otimes_{\F_p}U=\mathcal D(D)\simeq V\),
hence in \(W\). In fact it is onto \(V\) by prime-field simplicity.

The dot product on \(A_{\F_p}\) has precisely this radical,
since the orthogonal complement of \(A_{\F_p}\) is the constant line.
In characteristic two the induced form is symplectic. On \(A_{\F_2}\) the polarization of
\(\sum_{i<j}x_i x_j\) is the dot product by the sum-zero condition.
This invariant refinement descends for
odd \(b\), and for even \(b\) exactly when \(4\mid b\), by
evaluation on \(\mathbf1\). No other invariant refinement can
change this test. Their difference would be an invariant linear
functional, constant on all coordinate differences and hence
zero by adding two differences through a common letter.
The deleted case requires no equality with the derived isometry
group.
\end{proof}

\subsection{Isomorphisms of the simple central quotients}\label{app:projective}
\begin{proof}[Proof of \cref{lin:matching}]
\phantomsection\label{lin:models}\emph{Identify the matrix images.}
Consider either space, say \(X\), and its field \(K\).
Evaluating scalars on a nonzero vector shows that \(K\) is
finite, necessarily of characteristic \(p\). Since
\(|X|^{35}<|R|\le |X|^{\dim_K X}\), again \(t=\dim_K X>35\).
For linear type, perfection and the determinant give equality
with \(\SL_t(K)\). For form type let \(J\) be the group of
linear isometries of the specified data. We have
\(J'\le\rho_X(R)\le J\), so perfection gives \(\rho_X(R)=J'\).

To locate \(J\), write \(B\) linear in its second argument with
\(B(y,x)=\epsilon\sigma(B(x,y))\), where \(\sigma\) is a field
automorphism. Swapping twice and using a nonzero row, which is
onto, gives \(\sigma^2=1\) and \(\epsilon\sigma(\epsilon)=1\).
If \(\sigma\ne1\), then \(K=\F_{q^2}\) with \(\sigma(c)=c^q\).
There is \(b\ne0\) with \(\sigma(b)/b=\epsilon\), since
\(b\mapsto b^{q-1}\) has image the norm-one subgroup. Replacing
\(B\) by \(bB\) gives a Hermitian form. A quadratic marking would
force \(B\) symmetric and bilinear by polarization, so is impossible
in this case.

For \(\sigma=1\) and odd characteristic the two signs give a
symmetric or alternating form. In the symmetric case
\(B(x,x)/2\) has polar form \(B\) and is the only possible
marking. For \(\sigma=1\) in characteristic two, an unmarked form is
alternating.
Indeed \(x\mapsto B(x,x)^{1/2}\) is an invariant linear functional
over \(K\). If nonzero its kernel contradicts irreducibility over
\(\F_p\), since \(t>1\). For a marked form the polar form is
alternating, forcing even dimension by nondegeneracy. We keep
\(Q_0\) itself when determining \(J\). Thus the marked case is
orthogonal even though its polar form alone is symplectic.

These reductions give the table in Appendix~\ref{lin:matrix-models}.
Nondegenerate alternating and Hermitian forms have the standard
bases of \cite[Propositions 1.5.26 and 1.5.28--1.5.29]{BHR13}.
In odd dimension and odd characteristic there is one similarity
class of nonsingular quadratic forms. In even dimension over any
finite field the Witt indices \(t/2\) and \(t/2-1\) distinguish
the two isometry classes, respectively \(+\) and \(-\)
\cite[Theorem 1.5.31 and Proposition 1.5.42(i)]{BHR13}.
Scaling a form does not change its isometry group.

\emph{Identify the two rows.}
We may now apply the complete list of identifications in
\cite[Proposition 1.10.1]{BHR13} to the projective groups
\(L_t(q),U_t(q),S_t(q),O_t^\delta(q)\) in that reference.
It covers the first three families from dimension two, and
orthogonal groups from dimension three with \(q\) odd when \(t\)
is odd. These last restrictions are essential. In characteristic
two we have already excluded the odd orthogonal model. In odd
characteristic the odd orthogonal and symplectic groups of the
same rank can have the same order, but the list gives no such
identification in our dimensions. The list consists of the rank-one coincidences, the
four- and six-dimensional orthogonal identifications, the
five-dimensional orthogonal identification with dimension four
symplectic, and \(L_2(4)\simeq L_2(5)\), \(L_2(7)\simeq L_3(2)\),
\(S_4(3)\simeq U_4(2)\). No dimension exceeds six. Thus the given \(\alpha\)
forces the same row, sign, \(t\) and \(q\). Identify both matrix
fields with the same \(K\) over \(\F_p\), and choose additive
coordinates \(u_X,u_Y\) in which the images are the same \(T\).
Then \(\alpha\) becomes a specified automorphism of \(\overline T\).

\leavevmode\phantomsection\label{lin:automorphism}\emph{Realize that automorphism.}
Steinberg's factorization into inner, diagonal, field and graph
automorphisms \cite[Section 2 and Theorem 3.2]{Steinberg60}
concerns an already identified finite group of Lie type.
We use the matrix statement
\cite[Definitions 1.6.16, 1.6.18--1.6.19 and Theorem 1.6.21]{BHR13}.
For simple \(\overline T\) it gives the full automorphism group
as the projective image of the semilinear similarities, extended
in the linear case \(t\ge3\) by inverse transpose. Its exceptions
are \(\mathrm{Sp}_4(2^f)\) and \(\Omega_8^+(q)\). Neither the
exceptional graph automorphism in dimension four nor triality
in type \(D_4\) is available here.

More explicitly, inner and diagonal actions are induced by
linear similarities. For \(\SL_t(q)\) we allow all of
\(\GL_t(q)\), field automorphisms and the duality \(A\mapsto A^{-T}\).
For \(\mathrm{SU}_t(q)\) in an orthonormal basis, \(A^{-T}=A^{(q)}\),
where the superscript means entrywise powering. This is already
the \(q\)-power field action on the matrix field \(\F_{q^2}\).
The symplectic and odd orthogonal rows need only semilinear
similarities. For either even orthogonal sign, the order-two
diagram action is represented by a reflection in a nonsingular
vector, outside the determinant-one group in odd characteristic
and outside \(\Omega\) in even characteristic
\cite[Section 1.7, Cases L, U, S and O]{BHR13}.
A field automorphism may move the chosen form, notably in
minus type. Apply it to the coordinates and the form together,
then carry the resulting form back by a linear similarity.
Witt index is unchanged, since the semilinear map carries the
totally singular spaces bijectively. This argument uses the
quadratic form also in characteristic two. It requires no
splitting of the field and graph actions.

Consequently for some invertible semilinear \(h\) on \(K^t\),
our automorphism on projective matrices is
\[
       [A]\longmapsto [h A_0 h^{-1}],\qquad
       A_0=A\quad\text{or}\quad A_0=A^{-T}.
\]
The second choice need only be made in the linear row.
The map \(h\) is \(\F_p\)-linear because field automorphisms
fix the prime field. In the first case take
\(e=u_Y^{-1}hu_X\). In the second, fix any nonzero
\(\F_p\)-linear functional \(\lambda:K\to\F_p\). The map
\[
   j:K^t\longrightarrow X^*,\qquad
   j(v)(x)=\lambda(v^\top u_X(x))
\]
is injective since a nonzero row is onto, and hence bijective
by equality of prime-field dimensions. For
\(A=u_X\rho_X(r)u_X^{-1}\) we have
\(\rho_{X^*}(r)j(v)=j(A^{-T}v)\), so take \(e=u_Y^{-1}hj^{-1}\).
For every pair of lifts with \(\alpha(\bar r)=\bar s\) the
discrepancy in \eqref{lin:projective} is a \(K\)-scalar in the
target coordinates. It therefore commutes with the whole target
image, as required.
\end{proof}

\clearpage
\pdfbookmark[0]{References}{nav.references}
\phantomsection\label{back:references}
\bibliographystyle{alpha}
\begingroup
\let\fullbibitem\bibitem
\renewcommand{\bibitem}{%
  \interlinepenalty=10000
  \setlength{\itemsep}{4pt}\setlength{\parskip}{0pt}\fullbibitem}
\bibliography{refs}

@inproceedings{Miller78,
  author = {Miller, Gary L.},
  title = {On the {$n^{\log n}$} isomorphism technique (A Preliminary Report)},
  year = {1978},
  booktitle = {Proceedings of the 10th Annual ACM Symposium on Theory of Computing (STOC)},
  publisher = {ACM Press},
  pages = {51--58},
  doi = {10.1145/800133.804331},
  url = {https://doi.org/10.1145/800133.804331},
  note = {\href{https://doi.org/10.1145/800133.804331}{doi: 10.1145/800133.804331}}
}

@article{Luks82,
  author = {Luks, Eugene M.},
  title = {Isomorphism of graphs of bounded valence can be tested in polynomial time},
  year = {1982},
  journal = {Journal of Computer and System Sciences},
  volume = {25},
  number = {1},
  pages = {42--65},
  doi = {10.1016/0022-0000(82)90009-5},
  url = {https://doi.org/10.1016/0022-0000(82)90009-5},
  note = {\href{https://doi.org/10.1016/0022-0000(82)90009-5}{doi: 10.1016/0022-0000(82)90009-5}}
}

@inproceedings{Babai16,
  author = {Babai, L{\'a}szl{\'o}},
  title = {Graph isomorphism in quasipolynomial time [extended abstract]},
  year = {2016},
  booktitle = {Proceedings of the 48th Annual ACM Symposium on Theory of Computing (STOC)},
  publisher = {ACM},
  pages = {684--697},
  doi = {10.1145/2897518.2897542},
  url = {https://doi.org/10.1145/2897518.2897542},
  note = {\href{https://doi.org/10.1145/2897518.2897542}{doi: 10.1145/2897518.2897542}}
}

@article{GrochowQiao17,
  author = {Grochow, Joshua A. and Qiao, Youming},
  title = {Algorithms for Group Isomorphism via Group Extensions and Cohomology},
  year = {2017},
  journal = {SIAM Journal on Computing},
  volume = {46},
  number = {4},
  pages = {1153--1216},
  doi = {10.1137/15M1009767},
  url = {https://doi.org/10.1137/15M1009767},
  note = {\href{https://doi.org/10.1137/15M1009767}{doi: 10.1137/15M1009767}}
}

@inproceedings{Sun23,
  author = {Sun, Xiaorui},
  title = {Faster Isomorphism for {$p$}-Groups of Class 2 and Exponent {$p$}},
  year = {2023},
  booktitle = {Proceedings of the 55th Annual ACM Symposium on Theory of Computing (STOC)},
  publisher = {ACM},
  pages = {433--440},
  doi = {10.1145/3564246.3585250},
  url = {https://doi.org/10.1145/3564246.3585250},
  note = {\href{https://doi.org/10.1145/3564246.3585250}{doi: 10.1145/3564246.3585250}}
}

@inproceedings{IvanyosEtAl24,
  author = {Ivanyos, G{\'a}bor and Mendoza, Euan J. and Qiao, Youming and Sun, Xiaorui and Zhang, Chuanqi},
  title = {Faster Isomorphism Testing of {$p$}-Groups of {Frattini} Class 2},
  booktitle = {2024 IEEE 65th Annual Symposium on Foundations of Computer Science (FOCS)},
  publisher = {IEEE},
  pages = {1408--1424},
  year = {2024},
  doi = {10.1109/FOCS61266.2024.00090},
  url = {https://doi.org/10.1109/FOCS61266.2024.00090},
  note = {\href{https://doi.org/10.1109/FOCS61266.2024.00090}{doi: 10.1109/FOCS61266.2024.00090}}
}

@misc{GrochowEtAl26,
  author = {Grochow, Joshua A. and Ivanyos, G{\'a}bor and Qiao, Youming and Sun, Xiaorui},
  title = {Beyond odd characteristic: Faster isomorphism testing of 2-groups of {Frattini} class 2},
  year = {2026},
  url = {https://arxiv.org/abs/2610.00874},
  eprint = {2610.00874},
  archivePrefix = {arXiv},
  howpublished = {\href{https://arxiv.org/abs/2610.00874}{arXiv:2610.00874}},
  note = {FOCS 2026}
}

@article{Gill25,
  author = {Gill, Michael J. and Mammoliti, Adam and Wanless, Ian M.},
  title = {Canonical Labeling of {Latin} Squares in Average-Case Polynomial Time},
  year = {2025},
  journal = {Random Structures \& Algorithms},
  volume = {66},
  number = {4},
  pages = {e70015},
  doi = {10.1002/rsa.70015},
  url = {https://doi.org/10.1002/rsa.70015},
  note = {\href{https://doi.org/10.1002/rsa.70015}{doi: 10.1002/rsa.70015}}
}

@article{Steinberg60,
  author = {Steinberg, Robert},
  title = {Automorphisms of Finite Linear Groups},
  year = {1960},
  journal = {Canadian Journal of Mathematics},
  volume = {12},
  pages = {606--615},
  doi = {10.4153/CJM-1960-054-6},
  url = {https://doi.org/10.4153/CJM-1960-054-6},
  note = {\href{https://doi.org/10.4153/CJM-1960-054-6}{doi: 10.4153/CJM-1960-054-6}}
}

@article{Ronyai90,
  author = {R{\'o}nyai, Lajos},
  title = {Computing the structure of finite algebras},
  year = {1990},
  journal = {Journal of Symbolic Computation},
  volume = {9},
  number = {3},
  pages = {355--373},
  doi = {10.1016/S0747-7171(08)80017-X},
  url = {https://doi.org/10.1016/S0747-7171(08)80017-X},
  note = {\href{https://doi.org/10.1016/S0747-7171(08)80017-X}{doi: 10.1016/S0747-7171(08)80017-X}}
}

@inproceedings{KantorLuks90,
  author = {Kantor, W. M. and Luks, E. M.},
  title = {Computing in quotient groups},
  year = {1990},
  booktitle = {Proceedings of the 22nd Annual ACM Symposium on Theory of Computing (STOC)},
  publisher = {ACM Press},
  pages = {524--534},
  doi = {10.1145/100216.100290},
  url = {https://doi.org/10.1145/100216.100290},
  note = {\href{https://doi.org/10.1145/100216.100290}{doi: 10.1145/100216.100290}}
}

@article{Smith20,
  author = {Smith, Jonathan D. H.},
  title = {Semisymmetrization and {Mendelsohn} quasigroups},
  journal = {Commentationes Mathematicae Universitatis Carolinae},
  volume = {61},
  number = {4},
  pages = {553--566},
  year = {2020},
  doi = {10.14712/1213-7243.2021.001},
  url = {https://cmuc.karlin.mff.cuni.cz/pdf/cmuc2004/smithl.pdf},
  note = {\href{https://doi.org/10.14712/1213-7243.2021.001}{doi:10.14712/1213-7243.2021.001}}
}

@article{HMPQ19,
  author = {Halasi, Zolt{\'a}n and Mar{\'o}ti, Attila and Pyber, L{\'a}szl{\'o} and Qiao, Youming},
  title = {An improved diameter bound for finite simple groups of {Lie} type},
  year = {2019},
  journal = {Bulletin of the London Mathematical Society},
  volume = {51},
  number = {4},
  pages = {645--657},
  doi = {10.1112/blms.12257},
  url = {https://doi.org/10.1112/blms.12257},
  note = {\href{https://doi.org/10.1112/blms.12257}{doi: 10.1112/blms.12257}},
  eprint = {1812.04566}
}

@article{JaikinPyber11,
  author = {Jaikin-Zapirain, Andrei and Pyber, L{\'a}szl{\'o}},
  title = {Random generation of finite and profinite groups and group enumeration},
  year = {2011},
  journal = {Annals of Mathematics},
  volume = {173},
  number = {2},
  pages = {769--814},
  doi = {10.4007/annals.2011.173.2.4},
  url = {https://doi.org/10.4007/annals.2011.173.2.4},
  note = {\href{https://doi.org/10.4007/annals.2011.173.2.4}{doi: 10.4007/annals.2011.173.2.4}}
}

@incollection{BHR13,
  author = {Bray, John N. and Holt, Derek F. and Roney-Dougal, Colva M.},
  title = {Introduction},
  booktitle = {The Maximal Subgroups of the Low-Dimensional Finite Classical Groups},
  publisher = {Cambridge University Press},
  series = {London Mathematical Society Lecture Note Series},
  volume = {407},
  chapter = {1},
  pages = {1--54},
  year = {2013},
  doi = {10.1017/CBO9781139192576.003},
  url = {https://doi.org/10.1017/CBO9781139192576.003},
  note = {\href{https://doi.org/10.1017/CBO9781139192576.003}{doi: 10.1017/CBO9781139192576.003}}
}

@article{LeeLiebeck18,
  author = {Lee, Melissa and Liebeck, Martin W.},
  title = {Bases for quasisimple linear groups},
  journal = {Algebra \& Number Theory},
  volume = {12},
  number = {6},
  pages = {1537--1557},
  year = {2018},
  doi = {10.2140/ant.2018.12.1537},
  url = {https://doi.org/10.2140/ant.2018.12.1537},
  note = {\href{https://doi.org/10.2140/ant.2018.12.1537}{doi: 10.2140/ant.2018.12.1537}}
}

@book{Oxley11,
  author = {Oxley, James},
  title = {Matroid Theory},
  year = {2011},
  publisher = {Oxford University Press},
  edition = {Second},
  doi = {10.1093/acprof:oso/9780198566946.001.0001},
  url = {https://doi.org/10.1093/acprof:oso/9780198566946.001.0001},
  note = {\href{https://doi.org/10.1093/acprof:oso/9780198566946.001.0001}{doi: 10.1093/acprof:oso/9780198566946.001.0001}}
}

@article{Maroti02,
  author = {Mar{\'o}ti, Attila},
  title = {On the orders of primitive groups},
  year = {2002},
  journal = {Journal of Algebra},
  volume = {258},
  number = {2},
  pages = {631--640},
  doi = {10.1016/S0021-8693(02)00646-4},
  url = {https://doi.org/10.1016/S0021-8693(02)00646-4},
  note = {\href{https://doi.org/10.1016/S0021-8693(02)00646-4}{doi: 10.1016/S0021-8693(02)00646-4}}
}

@article{BGH21,
  author = {Burness, Timothy C. and Guralnick, Robert M. and Harper, Scott},
  title = {The spread of a finite group},
  year = {2021},
  journal = {Annals of Mathematics},
  volume = {193},
  number = {2},
  pages = {619--687},
  doi = {10.4007/annals.2021.193.2.5},
  url = {https://doi.org/10.4007/annals.2021.193.2.5},
  note = {\href{https://doi.org/10.4007/annals.2021.193.2.5}{doi: 10.4007/annals.2021.193.2.5}}
}

@book{DixonMortimer96,
  author = {Dixon, John D. and Mortimer, Brian},
  title = {Permutation Groups},
  year = {1996},
  publisher = {Springer New York},
  series = {Graduate Texts in Mathematics},
  volume = {163},
  doi = {10.1007/978-1-4612-0731-3},
  url = {https://doi.org/10.1007/978-1-4612-0731-3},
  note = {\href{https://doi.org/10.1007/978-1-4612-0731-3}{doi: 10.1007/978-1-4612-0731-3}}
}

@article{HuaFeng,
  author = {Hua, Xiao-Hui and Feng, Yan-Quan},
  title = {Cubic graphs admitting transitive non-abelian characteristically simple groups},
  year = {2011},
  journal = {Proceedings of the Edinburgh Mathematical Society},
  volume = {54},
  number = {1},
  pages = {113--123},
  doi = {10.1017/S0013091509000625},
  url = {https://doi.org/10.1017/S0013091509000625},
  note = {\href{https://doi.org/10.1017/S0013091509000625}{doi: 10.1017/S0013091509000625}}
}

@misc{Johnson26,
  author = {Dan Johnson and Michael Levet and Petr Vojt{\v{e}}chovsk{\'y} and Brett Widholm},
  title = {On the Parallel Complexity of Identifying Groups and Quasigroups via Decompositions},
  year = {2026},
  url = {https://arxiv.org/abs/2508.06478},
  eprint = {2508.06478},
  archivePrefix = {arXiv},
  howpublished = {\href{https://arxiv.org/abs/2508.06478}{arXiv:2508.06478}}
}

@misc{Sun26,
  author = {Xiaorui Sun},
  title = {Faster Isomorphism for Groups of Class 2},
  year = {2026},
  url = {https://arxiv.org/abs/2611.05920},
  eprint = {2611.05920},
  archivePrefix = {arXiv},
  howpublished = {\href{https://arxiv.org/abs/2611.05920}{arXiv:2611.05920}}
}

@misc{Correia26,
  author = {Correia, Tom{\'a}s},
  title = {Optimal Logarithmic Exponents for the Bounded-Torsion Polynomial {Freiman--Ruzsa} Conjecture, the {$U^3(\mathbb{F}_p^n)$} Inverse Theorem, and a Six-Variable Ternary Bound},
  year = {2026},
  url = {https://doi.org/10.5281/zenodo.25110264},
  doi = {10.5281/zenodo.25110264},
  howpublished = {Zenodo, version 1.0},
  note = {\href{https://doi.org/10.5281/zenodo.25110264}{doi:10.5281/zenodo.25110264}}
}

@misc{Cameron00,
  author = {Peter J. Cameron},
  title = {Projective and Polar Spaces},
  year = {2000},
  url = {https://webspace.maths.qmul.ac.uk/p.j.cameron/pps/},
  howpublished = {Second edition, lecture notes},
  note = {\url{https://webspace.maths.qmul.ac.uk/p.j.cameron/pps/}}
}

@misc{ChenLiGraph26,
  author = {Minyu Chen and Guoqiang Li},
  title = {Graph Isomorphism in $2^{o(\log^2 n)}$ Time via Common Extensions of Local Bijections},
  year = {2026},
  eprint = {2612.35979},
  archivePrefix = {arXiv},
  primaryClass = {cs.CC},
  url = {https://arxiv.org/abs/2612.35979v2},
  howpublished = {\href{https://arxiv.org/abs/2612.35979v2}{arXiv:2612.35979v2}}
}

@misc{QiaoZhang26,
  author = {Youming Qiao and Chuanqi Zhang},
  title = {Testing isomorphism of finite groups in time polynomial in the group order},
  year = {2026},
  eprint = {2612.33273},
  archivePrefix = {arXiv},
  primaryClass = {cs.DS},
  url = {https://arxiv.org/abs/2612.33273v1},
  howpublished = {\href{https://arxiv.org/abs/2612.33273v1}{arXiv:2612.33273v1}}
}

@misc{Zhao26,
  author = {Ruixue Zhao},
  title = {Polynomial-Time Algorithms for 0-1 Matrix Isomorphism, Graph Isomorphism and {Latin} Squares},
  year = {2026},
  howpublished = {Preprints.org, unrefereed essay, version 4, 17 March},
  doi = {10.20944/preprints202510.0113.v4},
  note = {\href{https://doi.org/10.20944/preprints202510.0113.v4}{doi:10.20944/preprints202510.0113.v4}}
}
\endgroup
\end{document}